\documentclass[12pt,letterpaper]{article}

\PassOptionsToPackage{unicode}{hyperref}
\PassOptionsToPackage{hyphens}{url}
\PassOptionsToPackage{dvipsnames,svgnames,x11names}{xcolor}
\usepackage[nodisplayskipstretch]{setspace}
\usepackage{parskip}
\usepackage{vmargin}
\usepackage{authblk}
\usepackage{caption}
\usepackage{subcaption}
\setpapersize{USletter}
\setmarginsrb{1in}{1in}{1in}{1in}{0pt}{0mm}{0pt}{0mm}
\newcommand{\spacingset}[1]{\renewcommand{\baselinestretch}{#1}\small\normalsize}
\usepackage[T1]{fontenc}
\usepackage[utf8]{inputenc}
\usepackage{lmodern}

\usepackage{microtype}
\usepackage{amsmath,amssymb,amsthm,mathtools}
\usepackage{graphicx}
\usepackage{placeins}
\usepackage{bm}
\usepackage{booktabs}
\usepackage{array}
\newcolumntype{L}[1]{>{\raggedright\arraybackslash}p{#1}}
\usepackage{enumitem}

\IfFileExists{algorithm2e.sty}{\usepackage[ruled,vlined,linesnumbered]{algorithm2e}}{\usepackage{float}
\floatstyle{ruled}\newfloat{algorithm}{tbp}{loa}\floatname{algorithm}{Algorithm}
\newcommand{\KwIn}[1]{\par\noindent\textbf{Input:} ##1\par}
\newcommand{\KwOut}[1]{\par\noindent\textbf{Output:} ##1\par}
\newcommand{\tcp}[1]{\par\smallskip\noindent\textit{##1}\par}
\let\originalsemicolon\;
\AtBeginEnvironment{algorithm}{\renewcommand{\;}{\ifmmode\originalsemicolon\else\par\fi}}
}
\usepackage[authoryear,round]{natbib}
\usepackage{xcolor}
\usepackage{aliascnt}
\usepackage{hyperref}
\usepackage[nameinlink,noabbrev]{cleveref}
\usepackage{url}
\IfFileExists{dsfont.sty}{\usepackage{dsfont}}{}

\hypersetup{
  colorlinks=true,
  linkcolor=black,
  citecolor=black,
  urlcolor=black,
  pdfauthor={Haoyu Jiang, Yuexi Wang and Yun Yang},
  pdftitle={Neural Estimation with Deep Sets: Sample-Size Transfer and Statistical Efficiency}
}

\setlist[itemize]{topsep=0.25em,itemsep=0.15em,parsep=0pt}
\setlist[enumerate]{topsep=0.25em,itemsep=0.2em,parsep=0pt}

\theoremstyle{plain}
\newtheorem{theorem}{Theorem}
\newtheorem{corollary}{Corollary}
\newtheorem{lemma}{Lemma}
\newtheorem{assumption}{Assumption}

\newtheorem{assumptionB}{Assumption}

\crefalias{assumptionB}{assumption}

\theoremstyle{definition}
\newtheorem{definition}{Definition}
\newtheorem{example}{Example}
\newtheorem{remark}{Remark}

\crefname{theorem}{theorem}{theorems}
\Crefname{theorem}{Theorem}{Theorems}
\crefname{corollary}{corollary}{corollaries}
\Crefname{corollary}{Corollary}{Corollaries}
\crefname{lemma}{lemma}{lemmas}
\Crefname{lemma}{Lemma}{Lemmas}
\crefname{assumption}{assumption}{assumptions}
\Crefname{assumption}{Assumption}{Assumptions}
\crefname{definition}{definition}{definitions}
\Crefname{definition}{Definition}{Definitions}
\crefname{example}{example}{examples}
\Crefname{example}{Example}{Examples}
\crefname{remark}{remark}{remarks}
\Crefname{remark}{Remark}{Remarks}

\newcommand{\R}{\mathbb R}
\newcommand{\E}{\mathbb E}
\newcommand{\Pp}{\mathbb P}

\newcommand{\cX}{\mathcal X}
\newcommand{\cT}{\mathcal T}
\newcommand{\cG}{\mathcal G}

\newcommand{\cK}{\mathcal K}
\newcommand{\cL}{\mathcal L}

\newcommand{\tr}{\operatorname{tr}}

\newcommand{\argmin}{\operatorname*{arg\,min}}

\newcommand{\op}{\mathrm{op}}

\newcommand{\gmm}{\mathrm{GMM}}
\newcommand{\mle}{\mathrm{MLE}}

\newcommand{\supp}{\operatorname{supp}}

\newcommand{\Cov}{\operatorname{Cov}}
\newcommand{\Var}{\operatorname{Var}}

\newcommand{\Lip}{\operatorname{Lip}}

\newcommand{\thetahat}{\widehat\theta}
\newcommand{\ghat}{\widehat g_{m,q}}
\newcommand{\That}{\widehat T_{m,q}}
\newcommand{\risk}{\mathfrak R}

\usepackage{chapterbib}
\usepackage{etoc}
\makeatletter
\newwrite\manuscriptbibaux
\newenvironment{manuscriptunit}[1]{  \cbunit
  \let\savedmainaux\@auxout
  \edef\@currentipfile{\jobname-#1}  \immediate\write\savedmainaux{\string\@input{\@currentipfile.aux}}  \immediate\openout\manuscriptbibaux=\@currentipfile.aux
  \let\@auxout\manuscriptbibaux
  \@CB@writeContext
  }{  \clearpage
  \immediate\closeout\manuscriptbibaux
  \let\@auxout\savedmainaux
  \endcbunit
}
\makeatother

\begin{document}
\begin{manuscriptunit}{main}
\etocdepthtag.toc{main}
\spacingset{1}
\title{\bfseries Neural Estimation with Deep Sets: Sample-Size Transfer and Statistical Efficiency}
\author[1]{Haoyu Jiang}
\author[1]{Yuexi Wang}
\author[2]{Yun Yang}
\affil[1]{Department of Statistics, University of Illinois Urbana-Champaign}
\affil[2]{Department of Mathematics, University of Maryland, College Park}
\date{}
\maketitle
\begin{abstract} 
Simulation-based neural estimation uses neural networks to learn mappings from datasets to unknown parameters based on simulated parameter--data pairs. A commonly used architecture for exchangeable observations is Deep Sets, where a shared encoder is applied to each observation and the resulting features are averaged to form a summary statistic before being passed to a decoder. An interesting phenomenon known as sample-size transfer has been empirically observed in the literature, where neural estimators based on the Deep Sets architecture can be trained with a relatively small training sample size $m$ and directly applied to datasets with a much larger inference sample size $n$ without retraining while retaining statistical accuracy. We develop a theoretical framework to explain this phenomenon by revealing a connection between neural estimation with Deep Sets and the generalized method of moments (GMM). For a fixed encoder, we show that the optimal decoder under squared-error loss approximates a map from the population moments of the encoder features to the underlying parameter with an error of order $m^{-1}$. Since this map is independent of the sample size and locally equivalent to optimally weighted GMM, applying the decoder trained at sample size $m$ to the averaged encoder features of $n$ observations yields an estimator with the same first-order behavior as the corresponding GMM estimator whenever $n=o(m^2)$. For jointly learned encoders and decoders, we further establish an oracle inequality showing that the neural estimator performs nearly as well as the best GMM estimator based on the summary statistics induced by the encoder class. Finally, we show that by allowing the dimension of the encoder features to grow, the neural estimator can attain the asymptotic efficiency of the maximum likelihood estimator even in the absence of a sufficient statistic of fixed dimension.
\end{abstract}


\vspace{-2em}
\spacingset{1.7}
\section{Introduction}\label{sec:intro}

In many scientific models, data can be readily simulated for a given parameter even when the likelihood is unavailable or too costly to evaluate. Simulation-based inference (SBI) replaces direct likelihood evaluation with inference based on simulated data. Established approaches include approximate Bayesian computation (ABC), which compares simulated and observed datasets through low-dimensional summary statistics or discrepancies between their empirical distributions \citep{fearnhead2012constructing,bernton2019wasserstein}, and synthetic likelihood, which approximates the distribution of summary statistics using simulated data and evaluates the resulting approximate likelihood \citep{wood2010statistical}.

More recently, neural SBI methods use neural networks to learn inference maps from simulated parameter--dataset pairs that can be reused across datasets \citep{cranmer2020frontier}. These methods commonly formulate the learning problem in one of two ways. The first is a regression formulation in which a neural network maps a simulated dataset directly to a point estimate and is trained by minimizing a prediction loss against the generating parameter \citep{jiang2017learning,sainsbury2024likelihood,lenzi2025blackbox,rodder2025theoretical}. The second is a density estimation formulation in which a neural network learns a conditional density or density ratio, such as the posterior, likelihood, or likelihood-to-evidence ratio, from simulations \citep{papamakarios2019sequential,greenberg2019automatic,radev2022bayesflow}. Both formulations amortize the computational cost of inference across datasets. However, training a generic neural network that takes the entire dataset as input may suffer from the curse of sample size: in the worst case, both the network size and the number of simulated training datasets required to achieve a prescribed accuracy may grow exponentially with the sample size. To alleviate these difficulties, neural SBI methods often use an embedding network that maps each dataset to a representation of fixed dimension before regression or density estimation \citep{chan2018likelihood,radev2022bayesflow,li2026neural}. When trained jointly with the inference network, the embedding network learns summary statistics relevant to the parameter of interest, rather than relying on summary statistics specified in advance. While this approach has been empirically successful and widely adopted, the statistical properties of the learned summary statistics and the resulting estimators remain relatively unexplored.

In this paper, we study the statistical properties of neural estimators based on a commonly used architecture for exchangeable observations known as Deep Sets \citep{zaheer2017deep,bloemreddy2020probabilistic,lee2019set}. Specifically, we consider Deep Sets with mean pooling, where a shared encoder is applied to each observation and the resulting features are averaged to form a summary statistic. Given a collection of $m$ exchangeable observations $\{X_1,\ldots,X_m\}$ with $X_i\in\cX$, a neural estimator for a parameter $\theta\in\Theta\subseteq\R^p$ takes the form
\begin{equation}\label{eq:summary}
  \widehat\theta_m
  =g_\phi\!\left(\overline T_{\psi,m}\right),
  \qquad
  \overline T_{\psi,m}
  :=\frac{1}{m}\sum_{i=1}^m T_\psi(X_i),
\end{equation}
where the encoder network $T_\psi:\cX\to\R^q$, with parameters $\psi$, maps each observation to a $q$-dimensional feature vector, and the decoder network $g_\phi:\R^q\to\R^p$, with parameters $\phi$, maps the summary statistic $\overline T_{\psi,m}$ to the parameter estimate $\widehat\theta_m$. This construction not only makes the estimator invariant to the order of the observations but also allows the same network to process datasets of different sizes. 

An interesting phenomenon observed in neural estimation is \emph{sample-size transfer}: a neural network trained on relatively small datasets can be directly applied to much larger datasets without retraining while retaining good statistical accuracy. Empirical evidence of this phenomenon has been reported in simulation-based inference \citep{chan2018likelihood,sainsbury2024likelihood}, and the related problem of transferring neural posterior estimators across sample sizes has recently been studied by \citep{sun2026sample}. Similar phenomena have also been studied in the literature on in-context learning and foundation models, where pretrained neural networks can generalize to input sequences longer than those encountered during training \citep{garg2022what,bai2023transformers,izzo2026quantitative}. From a statistical perspective, sample-size transfer is particularly desirable as it allows one to reduce the computational cost of training while taking advantage of larger datasets at inference time. A natural question is what properties of a neural network architecture facilitate such transfer. The Deep Sets architecture described above is particularly well suited for this purpose, as the dimension and scale of the summary statistic obtained by averaging the encoder features do not depend on the sample size. A network trained on datasets of size $m$ can therefore be directly applied to a dataset of size $n\ge m$ by averaging the encoder features over the $n$ observations and passing the resulting summary statistic to the same decoder. Throughout the paper, we refer to $m$ and $n$ as the training sample size and the inference sample size, respectively. Ideally, the accuracy of the resulting estimator should continue to improve at a rate comparable to that of classical statistical estimators over a wide range of inference sample sizes.

However, the ability of an architecture to accommodate different sample sizes does not in itself guarantee statistically accurate sample-size transfer. Two issues need to be addressed. First, does there exist a pair of encoder and decoder networks that are independent of the sample size and together yield a statistically accurate estimator when applied to datasets of different sizes? Second, does training on datasets of size $m$ yield encoder and decoder networks that approximate such a pair sufficiently well? The latter is particularly important because, as the inference sample size $n$ increases, the sampling error decreases while the errors in the learned networks may persist. These considerations lead to the first and main question we address in this paper: under what conditions, and for what range of $n$ relative to $m$, can neural estimators based on Deep Sets preserve their first-order statistical properties under sample-size transfer?

A second question concerns \emph{statistical efficiency}. The Deep Sets architecture restricts the information available to the decoder to a fixed number of summary statistics obtained by averaging the encoder features. In models that do not admit a sufficient statistic of fixed dimension, such a restriction may lead to a loss of statistical efficiency. It is therefore natural to ask whether this loss can be eliminated by allowing the dimension $q$ of the encoder features to grow with the training sample size, and whether the resulting neural estimator can attain the asymptotic efficiency of the maximum likelihood estimator (MLE), even when the likelihood is unavailable for training. This question is distinct from that of sample-size transfer, since the potential loss of efficiency due to the choice of summary statistics arises even when the training and inference sample sizes are the same.

We develop a theoretical framework to address these two questions by revealing a connection between neural estimation with Deep Sets and the generalized method of moments (GMM) \citep{hansen1982large,newey1994large}. In classical GMM, a collection of moment functions is typically specified in advance, and the parameter is estimated by minimizing a weighted discrepancy between the corresponding empirical and population moments. In contrast, the moment functions in Deep Sets are represented by the encoder network and learned from simulated data, while the decoder learns the map from these moments to the underlying parameter. Our key observation is that training under squared-error loss implicitly leads to an estimator with the first-order behavior of optimally weighted GMM. This connection provides a common framework for understanding both sample-size transfer and the statistical efficiency of neural estimators.

Our main contributions are threefold. First, we provide a theoretical explanation for the sample-size transfer phenomenon. For a fixed regular encoder, we show that the decoder minimizing the population risk under squared-error loss can be approximated by a map that takes the population moments of the encoder features back to the underlying parameter. Importantly, this map is independent of the training sample size $m$ and locally equivalent to the estimation map of optimally weighted GMM. Using a uniform saddlepoint approximation and a Laplace expansion, we show that the discrepancy between the population-optimal decoder and this map is of order $m^{-1}$. Since this discrepancy is negligible relative to the sampling error of order $n^{-1/2}$ whenever $n=o(m^2)$, applying the same decoder to a larger dataset of size $n$ yields an estimator with the same first-order behavior as the corresponding GMM estimator based on $n$ observations. In regular exponential families with a sufficient encoder, the resulting estimator is asymptotically equivalent to the MLE.

{Second, we extend our analysis to jointly learned encoders and decoders based on a finite number of simulated training datasets. We establish a high-probability oracle inequality showing that the neural estimator performs nearly as well as the GMM estimator based on the best summary statistic within the encoder class. The inequality accounts for neural approximation, generalization, optimization, and sample-size transfer errors, and characterizes how the number of simulated training datasets, the training sample size $m$, the inference sample size $n$, and the encoder dimension $q$ jointly affect the accuracy of the estimator.}

Finally, we investigate how the choice of encoder affects statistical efficiency. Building on the connection to GMM, we characterize the information retained by the summary statistic through the $L_2(P_\theta)$ projection of the likelihood score onto the linear span of the centered encoder features. This characterization is related to classical results on the efficiency of GMM with increasingly rich collections of moment functions \citep{donald2003empirical,carrasco2014asymptotic}. In our setting, however, the moment functions are not specified in advance but are learned through the encoder network. We show that a sufficiently rich class of encoders with a slowly growing feature dimension permits arbitrarily accurate approximation of the likelihood score by linear combinations of the centered encoder features, thereby recovering the full Fisher information. Consequently, even in models that do not admit a sufficient statistic of fixed dimension, the neural estimator can attain the same first-order integrated mean squared error as the MLE while retaining the benefit of sample-size transfer. {We also construct explicit classes of feedforward encoders and decoders satisfying these conditions jointly; see \Cref{rem:concrete-networks} for a discussion and \Cref{app:concrete} for the detailed construction and verification of the assumptions.} Taken together, these results explain how the particular structure of Deep Sets allows the computational cost of neural estimation to be reduced without sacrificing asymptotic statistical efficiency.

\smallskip
\noindent {\bf Notation.}
For a vector $v$, $\|v\|$ denotes its Euclidean norm. For a matrix $A$, $\|A\|_{\op}$, $A^\top$, $\tr(A)$, $A^\dagger$, and $\sigma_{\min}(A)$ denote its operator norm, transpose, trace, Moore--Penrose pseudoinverse, and smallest singular value, respectively. For a symmetric matrix $A$, $\lambda_{\min}(A)$ denotes its smallest eigenvalue. We write $A\succeq B$ if $A-B$ is positive semidefinite and $A\succ0$ if $A$ is positive definite. Let $I_d$ denote the $d\times d$ identity matrix.
For a set $S$, $\operatorname{int}(S)$, $\partial S$, and $\operatorname{conv}(S)$ denote its interior, boundary, and convex hull, respectively, and $\operatorname{dist}(x,S):=\inf_{y\in S}\|x-y\|$.
For a probability measure $\mu$, $\supp(\mu)$ denotes its support and $\|f\|_{L_2(\mu)}:=(\int\|f(x)\|^2\,\mu(dx))^{1/2}$.
We use $C^r$ to denote the class of $r$ times continuously differentiable functions.
{We write $\nabla f$ for the gradient of a scalar function or the Jacobian of a vector-valued map.}
For a statistical model with density $p_\theta$, let $s_\theta(x):=\nabla_\theta\log p_\theta(x)$ denote the score function and $\mathcal I(\theta):=\E_\theta[s_\theta(X)s_\theta(X)^\top]$ the Fisher information matrix.

\smallskip
The remainder of the paper is organized as follows. \Cref{sec:formulation} introduces the problem setup, reviews the relevant literature, and describes neural estimation with Deep Sets and sample-size transfer. \Cref{sec:theory} develops the theoretical results on sample-size transfer, the oracle inequality, and asymptotic efficiency. \Cref{sec:numerics} presents simulation studies illustrating our theoretical findings, and \Cref{sec:discussion} concludes with a discussion of future directions. The supplementary material contains the proofs of the theoretical results, additional technical lemmas, and further details of the numerical studies.

%%%%%%%%%%%%%%%%%%%%%%%%%%%%%%%%%%%%%%%%%%%%%%%%%%%%%%%%%%%%%%%%%%
%%%%%%%%%%%%%%%%%%%%%%%%%%%%%%%%%%%%%%%%%%%%%%%%%%%%%%%%%%%%%%%%%%
\section{Sample-Size Transferable Neural Estimation with Deep Sets}\label{sec:formulation}

In this section, we first introduce the problem setup and review related approaches to neural simulation-based inference. We then describe the Deep Sets architecture with mean pooling and formulate its training objective. Finally, we describe how sample-size transfer is implemented by directly applying a network trained with a training sample size $m$ to datasets with an inference sample size $n\ge m$ without retraining, and discuss uncertainty quantification via bootstrap.

\subsection{Problem setup and neural simulation-based inference}\label{sec:problem-setup}

Consider a statistical model $\{P_\theta:\theta\in\Theta\}$, where $\Theta\subset\R^p$ is a compact parameter space of fixed dimension $p$, and $P_\theta$ denotes a probability distribution on the sample space $\cX\subseteq\R^{d_X}$ indexed by $\theta$. Let $p_\theta$ denote the density of $P_\theta$ with respect to a common dominating measure. We observe a dataset $X_{1:n}=(X_1,\ldots,X_n)$ satisfying
$X_1,\ldots,X_n\stackrel{\mathrm{i.i.d.}}{\sim}P_{\theta_0}$
for an unknown parameter $\theta_0\in\Theta$, and our goal is to estimate $\theta_0$ from $X_{1:n}$. We consider the simulation-based setting in which the likelihood function $\prod_{i=1}^n p_\theta(X_i)$ is unavailable or too costly to evaluate, but independent observations can be readily simulated from $P_\theta$ for any given $\theta\in\Theta$.

Neural simulation-based inference replaces direct likelihood evaluation with learning from simulated parameter--dataset pairs. Let $N$ denote the number of simulated datasets and $m$ the sample size of each simulated dataset, with $m$ not necessarily equal to the inference sample size $n$. Given a proposal distribution $\Pi$ on $\Theta$ with density $\pi$, we generate $N$ independent training pairs $\mathcal D_{N,m}=\{(\theta^{(j)},X_{1:m}^{(j)})\}_{j=1}^N$ according to
\begin{equation}\label{eq:task-generation}
  \theta^{(j)}\sim\Pi,
  \qquad
  X_1^{(j)},\ldots,X_m^{(j)}\mid\theta^{(j)}
  \stackrel{\mathrm{i.i.d.}}{\sim}P_{\theta^{(j)}},
  \qquad j=1,\ldots,N,
\end{equation}
where $X_{1:m}^{(j)}=(X_1^{(j)},\ldots,X_m^{(j)})$ denotes the simulated dataset in the $j$th training pair. The proposal distribution $\Pi$ determines how the parameter space is explored during training. We assume that $\Pi$ is supported on $\Theta$; the regularity conditions on $\pi$ are specified in \Cref{ass:prior-tail}. For convenience, we write $\theta\sim\pi$ to denote sampling from $\Pi$ and use $\E_\pi$ to denote expectation with respect to $\Pi$. We use $p$, $d_X$, and $q$ to denote the dimensions of the parameter, individual observations, and encoder features, respectively.

In conventional neural SBI methods, the training sample size is typically chosen to match the inference sample size, i.e., $m=n$, making it costly to learn the inference map when $n$ is large due to the aforementioned curse of sample size. Two broad strategies have been used to alleviate this difficulty. The first, as discussed in the introduction, reduces the input dimension of the inference network by representing each dataset through a collection of summary statistics. These statistics may be specified in advance, such as empirical moments and sample quantiles, or constructed from simulations to approximate posterior quantities \citep{fearnhead2012constructing,jiang2017learning}. Alternatively, summary statistics can be learned using specialized neural network architectures adapted to the structure of the data \citep{radev2022bayesflow,li2026neural}, including convolutional networks for images, transformers for text, recurrent networks for time series, and permutation-invariant architectures such as Deep Sets and Set Transformers for exchangeable observations \citep{zaheer2017deep,lee2019set}. Although this strategy reduces the input dimension of the inference network, it does not by itself justify using a smaller training sample size $m<n$ to reduce the simulation cost.

The second strategy exploits the compositional structure of the likelihood, such as its product factorization under independent observations. Rather than learning directly from entire datasets, these methods learn quantities associated with individual observations or small subsets of observations, such as likelihoods, likelihood ratios, or scores, and combine them over the observed dataset at inference time \citep{papamakarios2019sequential,geffner2023compositional,linhart2024diffusion,jiang2025simulation}. This strategy allows training with a smaller sample size than is used for inference. Its accuracy, however, depends on how approximation errors in the learned quantities accumulate as the inference sample size increases.

The Deep Sets architecture with mean pooling considered in this paper combines aspects of both strategies: it reduces the input dimension of the inference network and accommodates sample-size transfer through its particular aggregation structure. Unlike the second strategy, which first learns intermediate quantities such as likelihoods, likelihood ratios, or scores and then uses them to perform inference, our approach adopts an end-to-end learning formulation in which the encoder and decoder are trained jointly to learn the summary statistic and the corresponding inference map directly from simulated datasets. In the following subsections, we describe the training procedure and the implementation of sample-size transfer.

\subsection{Deep Sets architecture and training objective}\label{sec:mean-pooling}

Recall the neural estimator based on Deep Sets in \eqref{eq:summary}, given by $g_\phi(\overline T_{\psi,m})$, where $T_\psi$ and $g_\phi$ are the encoder and decoder networks, respectively. Let $\Psi_q$ and $\Phi_q$ denote their respective parameter spaces, determined by the chosen network architectures and parameter constraints, and denote the corresponding neural network classes as
\[
\cT_{\Psi_q}:=\{T_\psi:\psi\in\Psi_q\} \quad \mbox{and}
\qquad
\cG_{\Phi_q}:=\{g_\phi:\phi\in\Phi_q\}.
\]
In the theoretical analysis, we allow the decoder to take values in a fixed bounded set containing $\operatorname{conv}(\Theta)$ to accommodate the posterior mean and smooth approximations near the boundary. Throughout the paper, we suppress the network parameter subscripts when the context is clear and write the estimator as $g(\overline T_m)$.

In this paper, we focus on the regression formulation of neural SBI and train the encoder and decoder jointly under squared-error loss. Given the training sample size $m$, we define the population risk as
\begin{equation}\label{eq:population-risk}
  \risk_m(g,T)
  :=\E_{\theta\sim\pi}\Biggl[\E_{X_{1:m}\sim P_\theta^{m}}\biggl[
  \Bigl\|g\Bigl(\frac{1}{m}\sum_{i=1}^m T(X_i)\Bigr)-\theta\Bigr\|^2
  \biggr]\Biggr].
\end{equation}
The corresponding empirical risk based on the simulated training pairs $\mathcal D_{N,m}$ is given by
\begin{equation}\label{eq:empirical-risk}
  \widehat\risk_{N,m}(g,T)
  :=\frac{1}{N}\sum_{j=1}^N
  \,\biggl\|g\Bigl(\frac{1}{m}\sum_{i=1}^m T(X_i^{(j)})\Bigr)-\theta^{(j)}\biggr\|^2.
\end{equation}
The encoder and decoder networks are learned by jointly minimizing $\widehat\risk_{N,m}(g,T)$ over $T\in\cT_{\Psi_q}$ and $g\in\cG_{\Phi_q}$, or equivalently, by optimizing over their network parameters $\psi\in\Psi_q$ and $\phi\in\Phi_q$.

The choice of squared-error loss facilitates our theoretical analysis through its connection to Bayesian estimation. {Specifically, for a fixed encoder $T$, the decoder that minimizes the population risk \eqref{eq:population-risk} over $\cG_q$ is given by the posterior mean $\E_\pi[\theta\mid\overline T_m]$, with the proposal distribution $\Pi$ serving as the effective prior distribution.} In our analysis, we exploit this connection between neural estimators and Bayes estimators to study the frequentist properties of the former. Accordingly, we may also refer to $\Pi$ and $\pi$ as the prior distribution and prior density, respectively, throughout the rest of the paper. Extending our analysis to other formulations of neural SBI based on conditional density estimation, score estimation, and diffusion models \citep{wang2026generative,pacchiardi2022score,khoo2025direct,sharrock2024sequential} raises additional questions about sample-size transfer beyond point estimation, such as how to account for changes in the dispersion of the sampling distribution of a neural estimator or of a learned posterior distribution as the sample size varies \citep{sun2026sample}. We leave these extensions for future work.

The mean pooling operation in Deep Sets also provides a connection to classical estimation methods based on moments, such as the generalized method of moments (GMM), since the summary statistic $\overline T_m$ consists of empirical moments of the encoder features. In exponential family models, the MLE itself can be viewed as a GMM estimator. The following example illustrates why the learned neural estimator can be asymptotically equivalent to the MLE when the encoder and decoder classes are sufficiently expressive and the training error is sufficiently small.

\begin{example}[Exponential family]\label{ex:exp-family}
Suppose $P_\theta$ belongs to a regular exponential family with natural parameter $\theta$ and density
\begin{equation*}
  p_\theta(x)=\exp\{\theta^\top S(x)-B(\theta)\}h(x),
\end{equation*}
where $S(x)$ is the sufficient statistic for an individual observation, $B(\theta)$ is the log-partition function, and $h(x)$ is the base density. Consider the encoder $U(X)=S(X)$, so that $\overline U_m=m^{-1}\sum_{i=1}^m S(X_i)$ is a sufficient statistic for $\theta$ based on $m$ observations. {For this encoder, the decoder minimizing the population risk \eqref{eq:population-risk} over $\cG_q$ admits the following representation:}
\begin{equation}\label{eq:exp-family-decoder}
\begin{aligned}
  g^\star_{m,U}(t)
  &=\E_\pi[\theta\mid\overline U_m=t]
  =\frac{\int_\Theta \theta \exp\{m(\theta^\top t-B(\theta))\}\pi(\theta)\,d\theta}
  {\int_\Theta \exp\{m(\theta^\top t-B(\theta))\}\pi(\theta)\,d\theta}\\
  &=\underbrace{(\nabla B)^{-1}(t)}_{\text{map to MLE}}+O(m^{-1}).
\end{aligned}
\end{equation}
The last equality follows from a Laplace expansion under standard regularity conditions, for $t$ such that $(\nabla B)^{-1}(t)$ lies in the interior of $\Theta$ and is bounded away from its boundary. Since $\nabla B(\theta)=\E_\theta[S(X)]$, the leading term in \eqref{eq:exp-family-decoder} is precisely the inverse of the map from the parameter to the population moments of the encoder features. Evaluating this map at the empirical moments $\overline U_m$ yields the MLE, which in this case coincides with the method of moments estimator. An important observation is that this map is independent of the training sample size $m$, and the dependence of the optimal decoder on $m$ only enters through the higher-order terms.
\end{example}

In \Cref{sec:theory}, we extend the above analysis to more general statistical models, including those for which a sufficient statistic of fixed dimension does not exist. For a fixed encoder $T\in\cT_{\Psi_q}$ satisfying suitable identification and regularity conditions, we show that {the posterior mean $g^\star_{m,T}:=\E_\pi[\theta\mid\overline T_m]$} can still be approximated by a map independent of the training sample size, with an error of order $m^{-1}$. Evaluating this map at the empirical moments yields an estimator that is asymptotically equivalent to the corresponding optimally weighted GMM estimator. The existence of such a map beyond exponential families provides the theoretical basis for the sample-size transfer approach described in the next subsection.

\subsection{Sample-size transfer and uncertainty quantification}\label{sec:sample-size-transfer}

We now describe how to implement sample-size transfer using the Deep Sets estimator introduced above. The main idea is to train the encoder and decoder on datasets of size $m$ and directly apply the fitted networks to an observed dataset of size $n\ge m$, without retraining.

Specifically, we train the networks on the simulated training pairs $\mathcal D_{N,m}$ by minimizing the empirical risk \eqref{eq:empirical-risk}, obtaining fitted network parameters $(\widehat\psi_{m,q},\widehat\phi_{m,q})$. Given an observed dataset $X_{1:n}$ on which we wish to perform inference, also referred to as the inference dataset, we compute the summary statistic $\widehat t_{m,n,q}:=n^{-1}\sum_{i=1}^n T_{\widehat\psi_{m,q}}(X_i)$. The resulting estimator under sample-size transfer is given by
\begin{equation}\label{eq:transfer-estimator}
  \widehat\theta_{m\to n,q}
  :=g_{\widehat\phi_{m,q}}(\widehat t_{m,n,q})
  =g_{\widehat\phi_{m,q}}\Bigl(\frac{1}{n}\sum_{i=1}^n T_{\widehat\psi_{m,q}}(X_i)\Bigr).
\end{equation}
Although the fitted network parameters also depend on the number of simulated datasets $N$ and the chosen network architectures, we suppress this dependence for notational simplicity and retain the dependence on $m$ and $q$ to emphasize their roles in our analysis. Note that the fitted encoder and decoder, including the encoder dimension $q$, remain unchanged when applied to datasets of different inference sample sizes $n$.

\Cref{alg:mean-pooling-transfer} summarizes the training and inference procedures. Compared with conventional training using datasets of size $n$, sample-size transfer reduces the total number of individual observations that need to be simulated from $Nn$ to $Nm$. Moreover, the mean pooling operation facilitates parallel or distributed computation at inference time, since the encoder outputs computed on different subsets of the observed dataset can be combined before evaluating the decoder.

\begin{algorithm}[t]
\caption{Deep Sets estimator with sample-size transfer}\label{alg:mean-pooling-transfer}
\KwIn{Simulator $P_\theta$; proposal distribution $\Pi$; number of simulated datasets $N$; training sample size $m$; observed dataset $X_{1:n}$ with $n\ge m$; encoder network $T_\psi:\cX\to\R^q$; decoder network $g_\phi:\R^q\to{\R^p}$.}
\tcp{Generate training data}
Generate $N$ independent training pairs $\mathcal D_{N,m}=\{(\theta^{(j)},X_{1:m}^{(j)})\}_{j=1}^N$ according to \eqref{eq:task-generation}\;
\tcp{Train the encoder and decoder networks}
Use stochastic gradient descent (SGD) to minimize the empirical risk
\[
  \min_{\psi\in\Psi_q,\,\phi\in\Phi_q}
  \widehat\risk_{N,m}(g_\phi,T_\psi),
\]
obtaining fitted network parameters $(\widehat\psi_{m,q},\widehat\phi_{m,q})$\;
\tcp{Apply the fitted networks to the observed dataset}
Compute
\[
  \widehat\theta_{m\to n,q}
  =g_{\widehat\phi_{m,q}}\Bigl(\frac{1}{n}\sum_{i=1}^n T_{\widehat\psi_{m,q}}(X_i)\Bigr).
\]
\KwOut{Fitted networks $(T_{\widehat\psi_{m,q}},g_{\widehat\phi_{m,q}})$ and parameter estimate $\widehat\theta_{m\to n,q}$.}
\end{algorithm}

While the implementation of sample-size transfer is straightforward, its statistical accuracy depends on the choice of the training sample size $m$ relative to the inference sample size $n$, as well as the encoder dimension $q$. Ideally, we would like to choose $m$ as small as possible to reduce the computational cost of simulation and training, while retaining the statistical accuracy attainable with $n$ observations. The exponential family example in \Cref{ex:exp-family} provides an illustration of how large $n$ can be relative to $m$ without compromising first-order statistical efficiency.

\begin{example}[Exponential family, continued]\label{ex:exp-family-transfer}
Continuing \Cref{ex:exp-family}, consider the sufficient encoder $U(X)=S(X)$ and the corresponding optimal decoder $g^\star_{m,U}$ in \eqref{eq:exp-family-decoder}. Applying this encoder and decoder to a dataset of size $n$ yields
\begin{equation*}
\begin{aligned}
  \widehat\theta_{m\to n,q}^{\star}
  &=g^\star_{m,U}\Bigl(\frac{1}{n}\sum_{i=1}^n S(X_i)\Bigr)
  =(\nabla B)^{-1}\Bigl(\frac{1}{n}\sum_{i=1}^n S(X_i)\Bigr)
  +O_{P_{\theta_0}}(m^{-1})\\
  &=\widehat\theta_{\mathrm{MLE},n}+O_{P_{\theta_0}}(m^{-1}),
\end{aligned}
\end{equation*}
where $\widehat\theta_{\mathrm{MLE},n}$ denotes the MLE based on all $n$ observations. Under the regularity conditions in \Cref{ex:exp-family}, with $\theta_0$ in the interior of $\Theta$, the estimation error of the MLE satisfies $\widehat\theta_{\mathrm{MLE},n}-\theta_0=O_{P_{\theta_0}}(n^{-1/2})$. Hence, the bias introduced by using a population decoder trained on datasets of size $m$ is asymptotically negligible relative to the estimation error of the MLE whenever $n=o(m^2)$. In this regime, the transferred estimator has the same first-order asymptotic distribution as the MLE.
\end{example}

% In \Cref{sec:theory}, we extend this analysis to general statistical models and account for the additional errors arising from learning the encoder and decoder networks from a finite number of simulated datasets. 
 {Learning the encoder and decoder networks from finitely many simulated datasets introduces additional sources of error, which we account for in our analysis of general statistical models in \Cref{sec:theory}. In particular, our results characterize the interplay among the training sample size $m$, the inference sample size $n$, the encoder dimension $q$, and the number of simulated datasets $N$ in determining the accuracy of the sample size-adjusted neural estimator $\widehat\theta_{m\to n,q}$.} 

\begin{remark}[Uncertainty quantification via bootstrap]\label{rem:bootstrap}
Although our main focus is point estimation, the fitted neural estimator can also be used in conjunction with a parametric bootstrap to quantify statistical uncertainty, as in neural Bayes estimation \citep{sainsbury2024likelihood}. Specifically, given the estimate $\widehat\theta_{m\to n,q}$, we simulate independent bootstrap datasets $X_{1:n}^{*(b)}\sim P_{\widehat\theta_{m\to n,q}}^n$ (after projecting the estimate onto $\Theta$ if necessary) and compute the corresponding estimates
\[
  \widehat\theta_{m\to n,q}^{*(b)}
  :=g_{\widehat\phi_{m,q}}\Bigl(\frac{1}{n}\sum_{i=1}^n T_{\widehat\psi_{m,q}}(X_i^{*(b)})\Bigr).
\]
An advantage of neural estimation in this setting is that the same fitted encoder and decoder can be reused for all bootstrap datasets without retraining, making the computation of bootstrap replicates considerably less expensive. These replicates can then be used to construct confidence intervals, for example, using the percentile or basic bootstrap method. Such intervals quantify the sampling uncertainty of the neural estimator conditional on the fitted networks. Their validity requires additional conditions, including a uniform asymptotic linear expansion and sufficiently small learning and sample-size transfer errors.
Alternatively, the asymptotic equivalence between neural estimation and GMM established in \Cref{sec:theory} suggests using the standard multiplier bootstrap for asymptotically linear estimators \citep{praestgaard1993exchangeably,parzen1994resampling}. Specifically, random multipliers can be applied to the estimated influence functions of the GMM estimator associated with the learned encoder. We leave a detailed analysis of the validity of these bootstrap procedures for future work.
\end{remark}

%%%%%%%%%%%%%%%%%%%%%%%%%%%%%%%%%%%%%%%%%%%%%%%%%%%%%%%%%%%%%%%%%%
%%%%%%%%%%%%%%%%%%%%%%%%%%%%%%%%%%%%%%%%%%%%%%%%%%%%%%%%%%%%%%%%%%
\section{Theoretical Results}\label{sec:theory}
In this section, we establish the sample-size transfer property and statistical efficiency of the Deep Sets-based neural estimator considered in this paper. Throughout this section, we refer to the encoder output dimension $q$ also as the summary dimension. After an overview of the main results in \Cref{sec:theory-overview}, we study sample-size transfer with a fixed $q$ in \Cref{sec:fixed-transfer}, beginning with a fixed encoder and then extending the analysis to the jointly learned encoder and decoder. Finally, in \Cref{sec:growing-summary}, we allow $q$ to grow and establish sufficient conditions for recovering the asymptotic efficiency of the full-data MLE. {We conclude in \Cref{rem:concrete-networks} with a discussion of concrete encoder and decoder classes that jointly satisfy these conditions, with the detailed construction and verification given in \Cref{app:concrete}.}

Recall that $\cT_{\Psi_q}$ and $\cG_{\Phi_q}$ denote the neural encoder and decoder classes, respectively, as introduced in \Cref{sec:mean-pooling}. Throughout this section, we abbreviate the fitted encoder and decoder obtained in \Cref{sec:sample-size-transfer} as
$\That:=T_{\widehat\psi_{m,q}}\in\cT_{\Psi_q}$ and
$\ghat:=g_{\widehat\phi_{m,q}}\in\cG_{\Phi_q}$,
so that the transferred estimator in \eqref{eq:transfer-estimator} can be written as $\widehat\theta_{m\to n,q}=\ghat(\widehat t_{m,n,q})$, where $\widehat t_{m,n,q}=n^{-1}\sum_{i=1}^n\That(X_i)$.
To allow our theory to also account for the numerical error in minimizing the empirical training risk, we consider a fitted encoder and decoder $(\That,\ghat)\in\cT_{\Psi_q}\times\cG_{\Phi_q}$ satisfying
\begin{equation}\label{eq:empirical_risk_minimizer}
\widehat\risk_{N,m}(\ghat,\That)
\le \inf_{\phi\in\Phi_q,\ \psi\in\Psi_q}
\widehat\risk_{N,m}(g_\phi,T_\psi)+\varepsilon_{{\rm op},N,m},
\end{equation}
where $\varepsilon_{{\rm op},N,m}$ denotes the optimization error.

%%%%%%%%%%%%%%%%%%%%%%%%%%%%%%%%%%%%%%%%%%%%%%%%%%%%%%%%%%%%%%%%%%
\subsection{Overview of main results}\label{sec:theory-overview}
The statistical accuracy of a Deep Sets-based estimator depends on the information retained by the encoder features and the accuracy with which the corresponding decoder is learned and transferred across sample sizes. To characterize the information retained by an encoder $T:\cX\to\R^q$, let $\mu_T(\theta):=\E_\theta[T(X)]$ and $\Sigma_T(\theta):=\Cov_\theta\{T(X)\}$ denote the population mean and covariance of its features, respectively. 

As discussed in \Cref{sec:mean-pooling}, the mean-pooled summary $\overline T_m=m^{-1}\sum_{i=1}^m T(X_i)$ can be viewed as a vector of empirical moments. A GMM estimator based on $\overline T_n$ is obtained by solving
\begin{equation}\label{eq:gmm-estimator}
\min_{\vartheta\in\supp(\Pi)}
\{\overline T_n-\mu_T(\vartheta)\}^\top
W(\vartheta)
\{\overline T_n-\mu_T(\vartheta)\},
\end{equation}
where $W(\vartheta)$ is a positive semidefinite weight matrix. We denote by $\widehat\theta_{T,n}^{\gmm}$ the GMM estimator obtained with the optimal weight $W(\vartheta)=\Sigma_T(\vartheta)^\dagger$ (which reduces to the matrix inverse $\Sigma_T(\vartheta)^{-1}$ when nonsingular). This choice minimizes the asymptotic covariance among all regular GMM estimators based on the same moments. Recall that, for a given encoder $T$, the decoder under squared-loss training aims to approximate the posterior mean $g^\star_{m,T}$. Under suitable regularity conditions, this posterior mean is asymptotically equivalent to the optimally weighted GMM estimator at the same sample size, implicitly adapting to the optimal weight matrix \citep{creel2015indirect,creel2017neural,li2018asymptotic}. This connection provides a bridge for establishing the sample-size transfer property and characterizing the asymptotic efficiency of the neural estimator, which, as we show later, can approach that of the MLE as the summary dimension $q$ increases. In particular, when $T$ is the natural sufficient statistic of a regular full exponential family, the GMM estimator coincides with the MLE whenever the latter lies in the interior of $\supp(\Pi)$, as in \Cref{ex:exp-family}.

Under suitable regularity and identification conditions, standard GMM theory \citep{hansen1982large,newey1994large} gives the asymptotic covariance of $\sqrt n(\widehat\theta_{T,n}^{\gmm}-\theta)$ as $J_T(\theta)^{-1}$, where
\begin{equation*}
J_T(\theta):=G_T(\theta)^\top\Sigma_T(\theta)^\dagger G_T(\theta),
\qquad G_T(\theta):=\nabla_\theta\mu_T(\theta)\in\R^{q\times p}.
\end{equation*}
We refer to $J_T(\theta)$ as the moment information matrix associated with the encoder $T$. Under our setting, \Cref{lem:uniform-expansions} further establishes a mean squared error expansion with leading term $n^{-1}\tr\{J_T(\theta)^{-1}\}$ and remainder of order $n^{-3/2}$, uniformly over regular encoders with a common mean-separation constant and parameters in the interior evaluation region. We define the minimum asymptotic risk over $T\in\cT_{\Psi_q}$ as
\begin{equation}\label{eq:oracle-risk}
A_{\Psi_q}^\star:=\inf_{T\in\cT_{\Psi_q}}A(T),
\quad \mbox{with} \quad
A(T):=\E_{\theta\sim\pi}[\tr\{J_T(\theta)^{-1}\}].
\end{equation}
For a regular encoder, $A(T)$ characterizes the leading constant in the interior integrated mean squared error of $\widehat\theta_{T,n}^{\gmm}$, with the integrand taken to be $+\infty$ wherever $J_T(\theta)$ is undefined or singular. When the infimum is finite and attained, we refer to a minimizer $T_q^\star$ as the oracle encoder within $\cT_{\Psi_q}$. For the fixed-dimensional analysis, we require the existence of a regular oracle encoder, as specified in \Cref{ass:decoder}(d). For comparison, the corresponding asymptotic risk of the full-data MLE is $A_{\mle}:=\E_{\theta\sim\pi}[\tr\{\mathcal I(\theta)^{-1}\}]$, assuming that the Fisher information matrix $\mathcal I(\theta)$ is positive definite.

To avoid boundary effects in the asymptotic expansions, we evaluate the mean squared estimation error over a sequence of compact interior regions $\Theta_m\subset\operatorname{int}(\supp(\Pi))$ satisfying $\Pi(\Theta_m)\to1$ as $m\to\infty$ (see \Cref{ass:prior-tail}), so that our analysis covers all parameter values except for a set of vanishing probability under the proposal distribution. Let $\pi_m^{\mathrm{ev}}(\theta):=\pi(\theta)\mathbf1_{\Theta_m}(\theta)/\Pi(\Theta_m)$ denote the normalized restriction of $\pi$ to $\Theta_m$, and write $\E_m^{\mathrm{ev}}[Z]$ for the corresponding expectation over $\theta\sim\pi_m^{\mathrm{ev}}$ and an independent sample from $P_\theta$ of the size indicated by $Z$, conditional on the simulated training pairs $\mathcal D_{N,m}$. Throughout this section, the collection of training pairs $\mathcal D_{N,m}$ is assumed to be independent of the inference dataset $X_{1:n}$. We note that the restricted proposal distribution $\pi_m^{\mathrm{ev}}$ is introduced solely for characterizing the asymptotic risk of the trained estimator, while training is carried out under the original proposal distribution $\pi$.

Our analysis is based on the following decomposition of the root mean squared estimation error of the transferred neural estimator with summary dimension $q$:
\begin{equation}\label{eq:root-risk-roadmap}
\sqrt{\E_m^{\mathrm{ev}}[\|\widehat\theta_{m\to n,q}-\theta\|^2]}
\;\;\le\,\sqrt{D_{m\to n,q}^{\mathrm{dec}}}
\;\;\,+\,\sqrt{D_{m\to n,q}^{\mathrm{tr}}}
\;\;\,+\,\sqrt{\mathcal R_n^{\gmm}(\That)},
\end{equation}
where $D_{m\to n,q}^{\mathrm{dec}}:=\E_m^{\mathrm{ev}}[\|\widehat\theta_{m\to n,q}-g^\star_{m,\That}(\widehat t_{m,n,q})\|^2]$ is the decoder learning error, $D_{m\to n,q}^{\mathrm{tr}}:=\E_m^{\mathrm{ev}}[\|g^\star_{m,\That}(\widehat t_{m,n,q})-\widehat\theta_{\That,n}^{\gmm}\|^2]$ is the population-level transfer error, and $\mathcal R_n^{\gmm}(T):=\E_m^{\mathrm{ev}}[\|\widehat\theta_{T,n}^{\gmm}-\theta\|^2]$ is the GMM risk associated with encoder $T$.
We first study the population-level sample-size transfer error $D_{m\to n,q}^{\mathrm{tr}}$ for a fixed regular encoder in \Cref{sec:moment-geometry}. In \Cref{sec:learned-summary}, we establish the regularity of the learned encoder and characterize its GMM risk $\mathcal R_n^{\gmm}(\That)$. We then control the decoder learning error $D_{m\to n,q}^{\mathrm{dec}}$ at inference sample size $n$ in terms of the training error at sample size $m$ in \Cref{sec:population-decoder}, and combine the three bounds to control the overall estimation risk. Finally, \Cref{sec:growing-summary} investigates under what conditions $A_{\Psi_q}^\star-A_{\mle}\rightarrow0$ as $q\rightarrow\infty$.

To summarize our main results, let $\Delta_{N,m,q}^{\mathrm{train}}$ denote the total training error, formally defined in \eqref{eq:Delta_train}, which accounts for decoder approximation error, generalization error due to the finite number $N$ of simulated training pairs, and numerical optimization error. Under the regularity conditions stated in the subsequent subsections, we establish the following two results.

\smallskip
\noindent {\bf Sample-size transfer with fixed summary dimension.}
We will show (\Cref{thm:root-risk-combination}) that if $\sqrt n\ll m\le n$ and $\Delta_{N,m,q}^{\mathrm{train}}=o_{\Pp}(n^{-1})$, then
\[
n\E_m^{\mathrm{ev}}[\|\widehat\theta_{m\to n,q}-\theta\|^2]
\rightarrow A_{\Psi_q}^\star
\quad\text{in probability with respect to $\mathcal D_{N,m}$}.
\]
Thus, although trained at a smaller sample size $m$, the transferred estimator still attains, at inference sample size $n$, the best first-order integrated risk among the optimally weighted GMM estimators associated with the encoder class $\cT_{\Psi_q}$. The key observation, established through a saddlepoint approximation followed by a Laplace expansion, is that for a regular encoder $T$, the population-optimal decoder $g^\star_{m,T}$ differs from its sample-size-independent approximation $\gamma_T$, defined in \eqref{eq:gamma-def}, by a term of order $m^{-1}$ near the population means. Here, $\gamma_T$ is the limiting estimation map underlying the optimally weighted GMM estimator, mapping the population moments $\mu_T(\theta)$ back to the parameter $\theta$. Moreover, minimizing the training risk leads to an encoder whose asymptotic GMM risk approaches $A_{\Psi_q}^\star$. Provided that the training error $\Delta_{N,m,q}^{\mathrm{train}}$ is sufficiently small, the condition $m\gg\sqrt n$ makes this correction negligible relative to the sampling error of order $n^{-1/2}$, allowing the training sample size to be substantially smaller than the inference sample size without sacrificing first-order statistical accuracy.

\smallskip
\noindent {\bf Statistical efficiency with growing summary dimension.}
For a fixed summary dimension $q$, the minimum asymptotic risk $A_{\Psi_q}^\star$ may be strictly larger than $A_{\mle}$ when the statistical model does not admit a sufficient statistic of fixed dimension. Under suitable conditions on the encoder and decoder classes, this efficiency gap vanishes as $q\rightarrow\infty$. To preserve the sample-size transfer property, however, $q$ cannot grow too quickly. Specifically, we will show (\Cref{thm:growing-efficiency}) that, under additional regularity and approximation conditions, for some constant $\omega>0$, if $m\le n$, $q\rightarrow\infty$, $q^\omega\sqrt n/m\rightarrow0$, and $\Delta_{N,m,q}^{\mathrm{train}}=o_{\Pp}(n^{-1})$, then
\[
n\E_m^{\mathrm{ev}}[\|\widehat\theta_{m\to n,q}-\theta\|^2]
\rightarrow A_{\mle}
\quad\text{in probability with respect to $\mathcal D_{N,m}$}.
\]
Thus, even in the absence of a sufficient statistic of fixed dimension, the neural estimator can attain the same first-order integrated mean squared error as the full-data MLE while being trained on datasets substantially smaller than the inference dataset. {\Cref{rem:concrete-networks} gives concrete encoder and decoder classes satisfying the network conditions jointly, with $\omega=5/2$.}

%%%%%%%%%%%%%%%%%%%%%%%%%%%%%%%%%%%%%%%%%%%%%%%%%%%%%%%%%%%%%%%%%%
\subsection{Sample-size transfer with fixed summary dimension}\label{sec:fixed-transfer}\label{sec:fixed-assumptions}

Throughout this subsection, we treat the summary dimension $q$ and the encoder class $\cT_{\Psi_q}$ as fixed. We first state the regularity conditions on the proposal distribution, statistical model, and encoder and decoder classes. These conditions also form the basis for the analysis with growing $q$ in \Cref{sec:growing-summary}.

\begin{assumption}[Proposal distribution]\label{ass:prior-tail}
The support $\supp(\Pi)\subseteq\Theta$ is compact and equals the closure of its interior, with $\Pi(\partial\supp(\Pi))=0$. Its density $\pi$ is Lipschitz on $\supp(\Pi)$ and bounded away from zero there.
\end{assumption}

For the fixed-dimensional analysis, we use the evaluation region
\begin{equation}\label{eq:fixed-evaluation-region}
\Theta_m:=\{\theta\in\supp(\Pi):\operatorname{dist}(\theta,\supp(\Pi)^c)\ge D\sqrt{\log m/m}\},
\end{equation}
where $D>0$ is chosen sufficiently large depending on the common mean-separation constant $c_\mu$ of the regular encoders under consideration and the regularity of the encoder class (see \eqref{eq:D-threshold}). In the analysis of the jointly learned encoder and decoder, we take $c_\mu=c_{\mu,q}$. Under \Cref{ass:prior-tail}, we have $\Pi(\Theta_m)\rightarrow1$. {For example, if $\supp(\Pi)=\prod_{j=1}^p[a_j,b_j]$, then $\Theta_m=\prod_{j=1}^p[a_j+d_m,b_j-d_m]$ for sufficiently large $m$, where $d_m=D\sqrt{\log m/m}$. Since $\pi$ is bounded, the excluded boundary region has prior mass $O(d_m)$.}

\begin{assumption}[Statistical model]\label{ass:model}
The distributions $P_\theta$, $\theta\in\Theta$, have a common compact support $\cX\subseteq\mathbb R^{d_X}$ and densities $p_\theta$ with respect to Lebesgue measure on $\cX$. There is an open set $U\supset\Theta$ such that $(\theta,x)\mapsto p_\theta(x)$ extends to $U\times \cX$ with the following properties:
\begin{enumerate}[label=\textup{(\alph*)}]
\item $p_\theta(x)>0$ for all $(\theta,x)\in U\times \cX$.
\item For each $x\in\cX$, $\theta\mapsto p_\theta(x)$ is four times continuously differentiable on $U$, and $\partial_\theta^\alpha p_\theta(x)$ is jointly continuous and bounded on $U\times\cX$ for every multi-index $\alpha$ with $|\alpha|\le4$.
\end{enumerate}
\end{assumption}

\begin{assumption}[Encoder class]\label{ass:encoder}
For each $q$, the encoder parameter space $\Psi_q\subset\mathbb R^{d_\psi}$ is compact and satisfies the following conditions:
\begin{enumerate}[label=\textup{(\alph*)}]
\item $(\psi,x)\mapsto T_\psi(x)$ is jointly continuous on $\Psi_q\times \cX$. Let $B_q:=\sup_{\psi\in\Psi_q,\,x\in \cX}\|T_\psi(x)\|<\infty$.
\item There is a connected open set $U_X\supset \cX$ on which each $T_\psi$ is real analytic in $x$, and $(\psi,x)\mapsto\partial_x^\alpha T_\psi(x)$ is jointly continuous on $\Psi_q\times U_X$ for every multi-index $\alpha$.
\item The nonzero eigenvalues of the covariance matrix $\Sigma_T(\theta)$ are uniformly bounded away from zero, i.e., for some $c_{\Sigma,q}>0$,
\[
\operatorname{spec}\{\Sigma_T(\theta)\}\subseteq\{0\}\cup[c_{\Sigma,q},B_q^2],
\quad T\in\cT_{\Psi_q},\quad \theta\in\supp(\Pi).
\]
\end{enumerate}
\end{assumption}

A fixed feedforward neural network architecture with $\tanh$ activations in the hidden layers and a compact parameter space satisfies parts (a) and (b). The analyticity condition in part (b) is used to establish a uniform saddlepoint approximation for the summary likelihood. Part (c) allows for redundant encoder features while requiring the nonzero covariance eigenvalues to be uniformly bounded away from zero. This flexibility is particularly important in the growing-$q$ setting, where our saddlepoint analysis requires a lower bound independent of $q$, {but the approximately sufficient summaries constructed in our proof may have nearly singular covariance matrices. We therefore truncate the directions associated with small eigenvalues.} Although this condition can be enforced through spectral truncation and normalization of the encoder outputs, our numerical results suggest that the method performs well without explicitly enforcing it. We impose this condition primarily to facilitate the theoretical analysis.

\begin{remark}[Effective encoder features]\label{rem:support-gram}
Since the densities $p_\theta$ are positive on the common support $\cX$, the null space of $\Sigma_T(\theta)$ is independent of $\theta$. Let $U_T$ be a matrix with orthonormal columns spanning the orthogonal complement of this null space, and define the effective encoder features as $T^{\mathrm e}=U_T^\top T$. Then $T(X)=b_T+U_TT^{\mathrm e}(X)$ almost surely for some fixed vector $b_T$. The summaries $\overline T_m$ and $\overline T_m^{\mathrm e}$ are in one-to-one correspondence via an affine transformation, and both the GMM objective and the moment information matrix $J_T(\theta)$ are invariant under this summary transformation (\Cref{lem:effective-reduction}). We therefore work with the effective encoder features, whose covariance matrix is nonsingular, when analyzing the summary likelihood below.
\end{remark}

Our analysis of sample-size transfer for a fixed encoder relies on the following global identification condition on the population moment map $\mu_T$. Later, in \Cref{sec:learned-summary}, we show that the learned encoder satisfies this condition when its training risk is sufficiently small.

\begin{definition}[Regular encoder class]\label{def:regular-class}\label{ass:moment-geometry}
For $c_\mu>0$, define
\[
\cT_q^{\mathrm{reg}}(c_\mu)
:=\left\{T\in\cT_{\Psi_q}:
\|\mu_T(\theta)-\mu_T(\vartheta)\|
\ge c_\mu\|\theta-\vartheta\|
\quad\text{for all }\theta,\vartheta\in\supp(\Pi)\right\}.
\]
An encoder $T$ is called regular if $T\in\cT_q^{\mathrm{reg}}(c_\mu)$ for some $c_\mu>0$.
\end{definition}

The separation condition in \Cref{def:regular-class} implies that $\mu_T$ is invertible on its image and that $\sigma_{\min}(G_T(\theta))\ge c_\mu$ on $\supp(\Pi)$. Together with the upper bound on the covariance eigenvalues in \Cref{ass:encoder}, this ensures that $J_T(\theta)$ is uniformly positive definite.
Recall from \Cref{sec:mean-pooling} that, for a given encoder $T$, the population-optimal decoder under squared-error loss is the posterior mean $g^\star_{m,T}(t):=\E_\pi[\theta\mid\overline T_m=t]$. Since $g^\star_{m,T}$ need not belong to the neural decoder class $\cG_{\Phi_q}$, we impose the following conditions on the smoothness of the neural decoders and their ability to approximate $g^\star_{m,T}$.

\begin{assumption}[Decoder class, approximation, and oracle regularity]\label{ass:decoder}\label{ass:decoder-class}
For each $q$, the decoder parameter space $\Phi_q$ is compact and may depend on $m$. Let $\cK_q$ be the closed convex hull of $\bigcup_{T\in\cT_{\Psi_q}}T(\cX)$. There is an open set $V_q\supset\cK_q$ on which each $g_\phi$ is twice continuously differentiable, and $(\phi,t)\mapsto\partial_t^\alpha g_\phi(t)$ is jointly continuous on $\Phi_q\times V_q$ for every multi-index $\alpha$ with $|\alpha|\le2$. The decoder outputs lie in a fixed bounded set containing $\operatorname{conv}(\Theta)$.
\begin{enumerate}[label=\textup{(\alph*)}]
\item For some $L_q\ge1$ independent of $m$, $\sup_{g\in\cG_{\Phi_q},\,t\in\cK_q}\|\nabla g(t)\|_{\op}\le L_q$. For convenience, we write $c_{\mu,q}:=1/(4L_q)$.
\item For some $M_q\ge1$ independent of $m$, every $g\in\cG_{\Phi_q}$ satisfies
$\|\nabla^2g(t)\|_{\op}\le M_q$ whenever $t\in\cK_q$ and $\operatorname{dist}(g(t),\supp(\Pi)^c)\ge (D/2)\sqrt{\log m/m}$.
\item The class $\cT_q^{\mathrm{reg}}(c_{\mu,q})$ is nonempty, and for fixed $q$, the squared approximation error satisfies
\begin{equation}\label{eq:v3-approx-risk}
\varepsilon_{\mathrm{approx},m,q}^2
:=\inf_{\substack{T\in\cT_q^{\mathrm{reg}}(c_{\mu,q})\\ g\in\cG_{\Phi_q}}}\risk_m(g,T)
-\inf_{T\in\cT_q^{\mathrm{reg}}(c_{\mu,q})}\risk_m(g^\star_{m,T},T)
=O_q(m^{-2}).
\end{equation}
\item For fixed $q$, the oracle risk $A_{\Psi_q}^\star$ defined in \eqref{eq:oracle-risk} is attained by an encoder $T_q^\star\in\cT_q^{\mathrm{reg}}(c_{\mu,q})$.
\end{enumerate}
\end{assumption}

The set $\cK_q$ contains all possible mean-pooled summaries and population means associated with the encoder class $\cT_{\Psi_q}$, so part (a) ensures that every decoder is $L_q$-Lipschitz over this set. A fixed feedforward architecture with smooth activations, such as $\tanh$ or softplus, and a compact parameter space has bounded first and second derivatives on $\cK_q$. When the decoder class changes with $m$, however, the derivative bounds in parts (a) and (b) must remain uniform in $m$.
The Lipschitz condition in part (a) allows us to establish the regularity of the learned encoder from a sufficiently small training risk, while the second-derivative bound in part (b) is used to control the decoder learning error when transferring from sample size $m$ to $n$. Since the second derivatives of the posterior mean with respect to the summary statistic may become unbounded as $m$ increases near the population means corresponding to the boundary of $\supp(\Pi)$, we impose the second-derivative bound only {when $g(t)$ lies well within $\supp(\Pi)$, which gives the decoder the flexibility to approximate the posterior mean near the boundary.} The approximation error in part (c) is measured under the original training proposal distribution rather than its restriction to $\Theta_m$. The assumed $O_q(m^{-1})$ rate for the root approximation error ensures that the squared approximation error is negligible relative to the first-order estimation risk of order $n^{-1}$ whenever $n=o(m^2)$. Part (d) allows us to compare the population training risk of the learned estimator with the Bayes risk of the oracle encoder $T_q^\star$. {For sufficiently large $q$, we verify \Cref{ass:decoder} for concrete network classes in \Cref{app:concrete}.}

%%%%%%%%%%%%%%%%%%%%%%%%%%%%%%%%%%%%%%%%%%%%%%%%%%%%%%%%%%%%%%%%%%
\subsubsection{Sample-size transfer for a fixed encoder}\label{sec:moment-geometry}

To control the population-level sample-size transfer error $D_{m\to n,q}^{\mathrm{tr}}$ in \eqref{eq:root-risk-roadmap}, we first consider a fixed regular encoder $T$ under \Cref{ass:prior-tail,ass:model,ass:encoder}. Specifically, we study the discrepancy between the transferred estimator $g^\star_{m,T}(\overline T_n)$ based on the population-optimal decoder and the optimally weighted GMM estimator $\widehat\theta_{T,n}^{\gmm}$ based on the same summary statistic. We aim to bound this discrepancy by $O(m^{-1})$ in root mean square, uniformly over $\theta\in\Theta_m$ and $n\ge m$.

As discussed in \Cref{sec:theory-overview}, the key to establishing sample-size transfer is the estimation map $\gamma_T$, formally defined in \eqref{eq:gamma-def}, which is independent of the sample size and serves as an intermediate approximation to both estimators. Using this map, we decompose 
\begin{equation}\label{eq:gstar_to_GMM}
g^\star_{m,T}(\overline T_n)-\thetahat^{\gmm}_{T,n}
=\{g^\star_{m,T}(\overline T_n)-\gamma_T(\overline T_n)\}
+\{\gamma_T(\overline T_n)-\thetahat^{\gmm}_{T,n}\}.
\end{equation}

\smallskip
\noindent {\bf Approximation of population-optimal decoder.}
Let $p_{m,T}(t\mid\theta)$ denote the density of $\overline T_m$ under $P_\theta$ for sufficiently large $m$. If $\Sigma_T(\theta)$ is singular, we work with the effective encoder features of dimension $d_T$ introduced in \Cref{rem:support-gram}, and retain the notation $T$ and $t$ for the encoder and summary in their effective representation. By Bayes' formula,
\begin{equation}\label{eq:posterior-ratio}
g^\star_{m,T}(t)
=\frac{\int\vartheta\,\pi(\vartheta)\,p_{m,T}(t\mid\vartheta)\,d\vartheta}
      {\int\pi(\vartheta)\,p_{m,T}(t\mid\vartheta)\,d\vartheta}.
\end{equation}
Since the summary likelihood generally has no closed form, existing theoretical analyses of posterior means based on summary statistics often rely on Gaussian approximations or Edgeworth expansions \citep{creel2015indirect,li2018asymptotic}. While these analyses primarily concern the asymptotic behavior of the resulting estimators at a given sample size, establishing sample-size transfer requires characterizing the posterior mean as a function of the summary statistic and quantifying its dependence on the sample size $m$. Moreover, the posterior integrals in \eqref{eq:posterior-ratio} extend over the entire parameter space, including regions where $t$ is far from $\mu_T(\vartheta)$ and the summary likelihood is exponentially small in $m$. This motivates our use of saddlepoint approximation, which, unlike a central Edgeworth expansion, can provide relative error control in such large deviation regions \citep{hall1992bootstrap,daniels1954saddlepoint,jensen1995saddlepoint}; see \Cref{rem:edgeworth-comparison} for further discussion. While saddlepoint approximations have previously been used to construct approximate summary likelihoods in simulation-based inference \citep{fasiolo2018extended}, here we use them to identify a limiting estimation map independent of the sample size and establish a uniform approximation error of order $m^{-1}$ for the exact posterior mean relative to this map.

More specifically, let $\Lambda_T(\lambda,\theta):=\log\E_\theta[e^{\lambda^\top T(X)}]$ denote the cumulant generating function of the encoder features and define the associated Cram\'er rate function as
\[
I_T(t,\theta):=\sup_{\lambda\in\R^{d_T}}
\{\lambda^\top t-\Lambda_T(\lambda,\theta)\}.
\]
The rate function, which originates from large deviation theory, characterizes the exponential decay of the probability that $\overline T_m$ is near $t$ under $P_\theta$ and vanishes exactly at $t=\mu_T(\theta)$.
Under \Cref{ass:prior-tail,ass:model,ass:encoder}, we establish in \Cref{lem:saddlepoint} the following saddlepoint approximation:
\begin{equation}\label{eq:saddlepoint-sketch}
p_{m,T}(t\mid\theta)=c_{m,T}a_T(t,\theta)e^{-mI_T(t,\theta)}\{1+r_{m,T}(t,\theta)\},
\end{equation}
where $c_{m,T}=(m/2\pi)^{d_T/2}$, $a_T(t,\theta)$ is a smooth positive factor independent of $m$, and the relative remainder $r_{m,T}(t,\theta)$ is uniformly of order $m^{-1}$ over $t$ in a fixed neighborhood of $\mu_T(\supp(\Pi))$ and $\theta\in\supp(\Pi)$. A key technical contribution of our analysis is to establish this approximation uniformly over a class of nonlinear encoders, whose feature vectors $T(X)$ need not admit Lebesgue densities, for example when $d_T>d_X$. This requires deriving the regularity of the summary likelihood directly from the conditions on the encoder. The uniformity over encoders is particularly important when we extend our analysis to jointly learned encoders and decoders. The technical details are given in \Cref{sec:primitive}.

{Unlike in the exponential family example in \Cref{ex:exp-family}, when the number of effective encoder features exceeds the parameter dimension, the empirical moments generally do not lie on the image of the population moment map $\mu_T$. We therefore need to extend the inverse of $\mu_T$ to a neighborhood of its image. The saddlepoint approximation in \eqref{eq:saddlepoint-sketch} suggests a natural way to construct such an extension by minimizing the rate function, since the leading exponential term depends on $m$ only through the multiplier of the rate function.} This motivates defining the estimation map
\begin{equation}\label{eq:gamma-def}
\gamma_T(t):=\argmin_{\vartheta\in\supp(\Pi)}I_T(t,\vartheta),
\end{equation}
which is independent of the sample size. For a regular encoder, \Cref{lem:gamma-regularity} establishes the uniqueness and smoothness of $\gamma_T$ in the region $\cK_{T,m}^{\mathrm{loc}}:=\{t:\operatorname{dist}(t,\mu_T(\Theta_m))\le A_q\sqrt{\log m/m}\}$, where $A_q=4B_q$. In particular, $\gamma_T\{\mu_T(\theta)\}=\theta$ for $\theta\in\Theta_m$, and its first and second derivatives are uniformly bounded on this region.

Substituting \eqref{eq:saddlepoint-sketch} into \eqref{eq:posterior-ratio} and applying a standard Laplace expansion \citep{kass1990validity,tierney1986accurate} around $\gamma_T(t)$, we obtain $g^\star_{m,T}(t)=\gamma_T(t)+O(m^{-1})$ uniformly over $t\in\cK_{T,m}^{\mathrm{loc}}$. Combining this approximation with the concentration of $\overline T_n$ in $\cK_{T,m}^{\mathrm{loc}}$ uniformly over $\theta\in\Theta_m$ and $n\ge m$, we further obtain
\begin{equation}\label{eq:posterior-proxy-L2}
\sup_{\theta\in\Theta_m}\E_\theta[\|g^\star_{m,T}(\overline T_n)-\gamma_T(\overline T_n)\|^2]\le C_Tm^{-2},\quad n\ge m,
\end{equation}
where $\gamma_T$ is extended to a bounded measurable map outside its local domain; see \Cref{lem:laplace} for details. This gives the desired bound on the first term in \eqref{eq:gstar_to_GMM}.

\smallskip
\noindent {\bf Connection to optimally weighted GMM.}
To control the second term in \eqref{eq:gstar_to_GMM}, we use a quadratic expansion of the Cram\'er rate function around $t=\mu_T(\vartheta)$:
\[
I_T(t,\vartheta)
=\frac12\{t-\mu_T(\vartheta)\}^\top\Sigma_T(\vartheta)^\dagger\{t-\mu_T(\vartheta)\}
+O(\|t-\mu_T(\vartheta)\|^3).
\]
The leading quadratic term is precisely one half of the optimally weighted GMM objective in \eqref{eq:gmm-estimator}, with $\overline T_n$ replaced by $t$. This explains why training under squared-error loss implicitly adapts to the optimal weighting of the empirical moments. In particular, both $\gamma_T(\overline T_n)$ and $\widehat\theta_{T,n}^{\gmm}$ admit the same first-order expansion
\[
\theta+K_T(\theta)\{\overline T_n-\mu_T(\theta)\},
\quad K_T(\theta):=J_T(\theta)^{-1}G_T(\theta)^\top\Sigma_T(\theta)^\dagger,
\]
with remainders of order $n^{-1}$ in root mean square; see \Cref{lem:uniform-expansions}. Combining this with \eqref{eq:posterior-proxy-L2} yields the following result.

\begin{lemma}[Sample-size transfer for a fixed encoder]\label{lem:fixed-summary-transfer}
Suppose \Cref{ass:prior-tail,ass:model,ass:encoder} hold and the fixed encoder $T\in\cT_{\Psi_q}$ is regular. Then, uniformly over $\theta\in\Theta_m$ and $n\ge m$,
\[
\E_\theta[\|g^\star_{m,T}(\overline T_n)-\thetahat^{\gmm}_{T,n}\|^2]
\le C_Tm^{-2}.
\]
Consequently, if $n=o(m^2)$, then $\sup_{\theta\in\Theta_m}
n\E_\theta[\|g^\star_{m,T}(\overline T_n)-\thetahat^{\gmm}_{T,n}\|^2]
\rightarrow0$.
\end{lemma}

The proof is given in \Cref{app:proof-fixed-transfer}, and the constant $C_T$ can be chosen uniformly over encoders with a common separation constant. Since $K_T(\theta)\Sigma_T(\theta)K_T(\theta)^\top=J_T(\theta)^{-1}$, the common first-order term has covariance $J_T(\theta)^{-1}/n$. Thus, whenever $\sqrt n\ll m\le n$, the population-level transfer discrepancy is negligible relative to the sampling error, and the transferred estimator attains the same first-order risk as the corresponding optimally weighted GMM estimator.

%%%%%%%%%%%%%%%%%%%%%%%%%%%%%%%%%%%%%%%%%%%%%%%%%%%%%%%%%%%%%%%%%%
\subsubsection{Statistical properties of the learned encoder}\label{sec:learned-summary}

We next study the GMM risk $\mathcal R_n^{\gmm}(\That)$ associated with the learned encoder, the third term in \eqref{eq:root-risk-roadmap}. Our goal is to establish the regularity of the learned encoder and show that its asymptotic GMM risk constant $A(\That)$ is close to the oracle benchmark $A_{\Psi_q}^\star$.

{Let $Q_{m,T}$ denote the law of $\overline T_m$ under the training proposal. For a fitted encoder, $Q_{m,T}$ is evaluated on a fresh sample conditional on the training data.} Since $g^\star_{m,T}$ is the conditional mean, the population risk in \eqref{eq:population-risk} satisfies
\[
\risk_m(g,T)=\risk_m(g^\star_{m,T},T)
+\|g-g^\star_{m,T}\|^2_{L_2(Q_{m,T})}.
\]
To account for generalization and optimization errors, we assume that the fitted pair satisfies
\begin{equation}\label{eq:population-training-guarantee}
\risk_m(\ghat,\That)
\le\inf_{g\in\cG_{\Phi_q},\,T\in\cT_{\Psi_q}}\risk_m(g,T)
+\varepsilon_{{\rm gen},N,m,q}+\varepsilon_{{\rm op},N,m},
\end{equation}
where $\varepsilon_{{\rm gen},N,m,q}$ accounts for the discrepancy between empirical and population risks. The generalization error $\varepsilon_{{\rm gen},N,m,q}$ can be controlled using standard localized empirical process techniques. Under a suitable Bernstein condition on the excess losses, it is typically of order $v_{m,q}\log N/N$, where $v_{m,q}$ characterizes the complexity of the encoder and decoder classes \citep{bartlett2005local,koltchinskii2006local}. We discuss the corresponding conditions and bounds in \Cref{app:pdim-proof}.
Restricting the infimum on the right of \eqref{eq:population-training-guarantee} to regular encoders and applying \eqref{eq:v3-approx-risk}, we obtain, simultaneously for all $T\in\cT_q^{\mathrm{reg}}(c_{\mu,q})$,
\begin{equation}\label{eq:Delta_train}
\risk_m(\ghat,\That)-\risk_m(g^\star_{m,T},T)
\le\Delta_{N,m,q}^{\mathrm{train}}:=\varepsilon_{\mathrm{approx},m,q}^2
+\varepsilon_{{\rm gen},N,m,q}+\varepsilon_{{\rm op},N,m}.
\end{equation}

To apply the fixed-encoder results to $\That$, we first establish that a sufficiently small population training risk ensures encoder regularity. To this end, for $\varepsilon>0$, define the sublevel set of the population training risk by
\[
\cT_{m,q}(\varepsilon):=\Bigl\{T\in\cT_{\Psi_q}:\ \inf_{g\in\cG_{\Phi_q}}\risk_m(g,T)\le\varepsilon\Bigr\}.
\]
If $g(\overline T_m)$ approximates $\theta$ well on average, then $g\circ\mu_T$ is close to the identity map on $\supp(\Pi)$. The Lipschitz bound on $g$ then suggests that $\mu_T$ must separate distinct parameters. \Cref{lem:low_risk_T_reg} makes this intuition precise by showing that there exists a constant $\varepsilon_{0,q}>0$ such that $\cT_{m,q}(\varepsilon_{0,q})\subseteq\cT_q^{\mathrm{reg}}(c_{\mu,q})$ for all sufficiently large $m$.

For encoders in this sublevel set, we next relate the population training risk $\risk_m(g^\star_{m,T},T)$ to the asymptotic GMM risk constant $A(T)$ defined in \eqref{eq:oracle-risk}. By \Cref{lem:fixed-summary-transfer} with $n=m$, the estimator based on the population-optimal decoder is asymptotically equivalent to the corresponding GMM estimator on $\Theta_m$. By integrating the risk expansions over $\Theta_m$ and controlling the risk contribution from $\supp(\Pi)\setminus\Theta_m$, we obtain
\begin{equation}\label{eq:training-risk-moment-risk}
\sup_{T\in\cT_{m,q}(\varepsilon_{0,q})}\bigl|m\,\risk_m(g^\star_{m,T},T)-A(T)\bigr|
\le b_{m,q}:=C_q\bigl\{m^{-1/2}+1-\Pi(\Theta_m)\bigr\}\rightarrow0.
\end{equation}
The term $1-\Pi(\Theta_m)$ arises from controlling the risk outside $\Theta_m$ and tends to zero under \Cref{ass:prior-tail}. The detailed argument is given in \Cref{lem:uniform-training-risk} of \Cref{app:proof-learned-gmm}.

Combining \eqref{eq:training-risk-moment-risk} with the population risk comparison in \eqref{eq:Delta_train}, we establish the regularity of the learned encoder and bound its excess asymptotic GMM risk constant $A(\That)-A_{\Psi_q}^\star$ in the following lemma.

\begin{lemma}[GMM risk of the learned encoder]\label{lem:learned-gmm-risk}
Suppose \Cref{ass:prior-tail,ass:model,ass:encoder,ass:decoder} and \eqref{eq:population-training-guarantee} hold. Then, for all sufficiently large $m$, on training data for which $\Delta_{N,m,q}^{\mathrm{train}}\le\varepsilon_{0,q}/2$, we have $\That\in\cT_{m,q}(\varepsilon_{0,q})$ and
\begin{equation}\label{eq:learned-gmm-excess-risk-bound}
0\le A(\That)-A_{\Psi_q}^\star
\le m\Delta_{N,m,q}^{\mathrm{train}}+2b_{m,q}.
\end{equation}
Furthermore, there exists a constant $C_q>0$ independent of $m$, $n$, and the training data such that, for all $n\ge m$,
\begin{equation}\label{eq:learned-gmm-risk-upper}
\mathcal R_n^{\gmm}(\That)
\le\frac{A_{\Psi_q}^\star+m\Delta_{N,m,q}^{\mathrm{train}}}{n}
+C_q\frac{b_{m,q}}{n}.
\end{equation}
\end{lemma}
The proof is given in \Cref{app:proof-learned-gmm}. For fixed $q$, if \eqref{eq:population-training-guarantee} holds with probability tending to one and $\Delta_{N,m,q}^{\mathrm{train}}=o_{\Pp}(m^{-1})$, then $A(\That)\rightarrow A_{\Psi_q}^\star$ in probability. Moreover, together with \eqref{eq:uniform-gmm-risk-integrated}, it implies that $n\mathcal R_n^{\gmm}(\That)\rightarrow A_{\Psi_q}^\star$ in probability for any $n\ge m$ as $m\rightarrow\infty$. Thus, attaining the oracle GMM risk constant $A_{\Psi_q}^\star$ with the learned encoder requires a weaker training error condition than the $o_{\Pp}(n^{-1})$ condition imposed in \Cref{thm:root-risk-combination} in the next subsection to ensure that the transferred neural estimator attains the same asymptotic risk constant when $n\gg m$.

%%%%%%%%%%%%%%%%%%%%%%%%%%%%%%%%%%%%%%%%%%%%%%%%%%%%%%%%%%%%%%%%%%
\subsubsection{Transfer of decoder learning error and overall risk}\label{sec:population-decoder}
We now study the decoder learning error $D_{m\to n,q}^{\mathrm{dec}}$ in \eqref{eq:root-risk-roadmap} by first bounding the error of the fitted decoder at training sample size $m$ and then transferring this bound to inference sample size $n$. Under the conditions of \Cref{lem:learned-gmm-risk}, for all sufficiently large $m$, the learned encoder satisfies $\That\in\cT_q^{\mathrm{reg}}(c_{\mu,q})$ whenever $\Delta_{N,m,q}^{\mathrm{train}}\le\varepsilon_{0,q}/2$. Taking $T=\That$ in \eqref{eq:Delta_train} and applying the risk decomposition gives
\[
\|\ghat-g^\star_{m,\That}\|^2_{L_2(Q_{m,\That})}
\le\Delta_{N,m,q}^{\mathrm{train}},
\]
which bounds the decoder learning error at the training sample size $m$.

To transfer this bound to a larger sample size $n$, we exploit the approximation of $g^\star_{m,\That}$ by $\gamma_{\That}$ in \eqref{eq:posterior-proxy-L2}, which allows us to avoid imposing additional smoothness conditions on the population-optimal decoder. The key observation is that the mean squared error of the affine approximation to the decoder's deviation from the GMM linearization is nonincreasing in the sample size. For a given $\theta$, this affine approximation consists of a deterministic bias term evaluated at $\mu_{\That}(\theta)$ and a linear term in the deviation of the empirical moments from their population counterparts. While the bias term remains unchanged under sample-size transfer, the mean squared norm of the linear term decreases by a factor of $m/n$. Since the linear term has mean zero, the contributions of the two terms to the mean squared error are additive. Combining this observation with the Lipschitz and local second-derivative bounds on $\ghat$ yields the following result (see \Cref{lem:smooth-transfer}).

\begin{lemma}[Decoder learning error]\label{lem:decoder-learning}
Suppose \Cref{ass:prior-tail,ass:model,ass:encoder}, \Cref{ass:decoder}(a)--(c), and \eqref{eq:population-training-guarantee} hold. For all sufficiently large $m$, conditional on training data for which $\That\in\cT_q^{\mathrm{reg}}(c_{\mu,q})$, we have, for every $n\ge m$,
\begin{equation}\label{eq:decoder-learned-bound}
\sqrt{D_{m\to n,q}^{\mathrm{dec}}}
\le\left(1+\frac{C_q}{\sqrt{\log m}}\right)\sqrt{\frac{\Delta_{N,m,q}^{\mathrm{train}}}{\Pi(\Theta_m)}}
\;\;\,+\,\frac{C_q}{m},
\end{equation}
where $C_q$ is independent of $m$, $n$, and the training data.
\end{lemma}

The proof is given in \Cref{app:proof-decoder-learning}. This result shows that the decoder learning error does not accumulate as the inference sample size increases, up to {a multiplicative factor converging to one and} an additive term of order $m^{-1}$ in root mean square. The normalization factor $\Pi(\Theta_m)$ arises from restricting the evaluation to $\Theta_m$ and converges to one under \Cref{ass:prior-tail}.

Combining \Cref{lem:fixed-summary-transfer,lem:learned-gmm-risk,lem:decoder-learning} according to the risk decomposition in \eqref{eq:root-risk-roadmap} yields the following oracle inequality for the transferred neural estimator $\widehat\theta_{m\to n,q}=\ghat(\widehat t_{m,n,q})$ based on the jointly learned encoder and decoder.
\begin{theorem}[Sample-size transfer with fixed summary dimension]\label{thm:root-risk-combination}
Let $q$ and the encoder class be fixed, and suppose \Cref{ass:prior-tail,ass:model,ass:encoder,ass:decoder} hold. For all sufficiently large $m$ and all $n\ge m$, on training data for which \eqref{eq:population-training-guarantee} holds and $\Delta_{N,m,q}^{\mathrm{train}}\le\varepsilon_{0,q}/2$, we have
\begin{equation}\label{eq:combined-risk-bound}
\left|\E_m^{\mathrm{ev}}[\|\widehat\theta_{m\to n,q}-\theta\|^2]-\frac{A_{\Psi_q}^\star}{n}\right|
\le C_q\left(\frac{b_{m,q}}{n}+m^{-2}+\Delta_{N,m,q}^{\mathrm{train}}+\frac{1}{m\sqrt n}+\sqrt{\frac{\Delta_{N,m,q}^{\mathrm{train}}}{n}}\right),
\end{equation}
where $C_q$ is independent of $m$, $n$, and the training data.
Consequently, if $m\le n=o(m^2)$, \eqref{eq:population-training-guarantee} holds with probability tending to one, and $\Delta_{N,m,q}^{\mathrm{train}}=o_{\Pp}(n^{-1})$, then
\[
n\E_m^{\mathrm{ev}}[\|\widehat\theta_{m\to n,q}-\theta\|^2]
\rightarrow A_{\Psi_q}^\star
\quad\text{in probability with respect to $\mathcal D_{N,m}$}.
\]
\end{theorem}

The proof is given in \Cref{app:proof-learned-deepsets}. The bound in \eqref{eq:combined-risk-bound} quantifies how the training error and sample-size transfer error affect the deviation of the estimation risk from the oracle benchmark $A_{\Psi_q}^\star/n$. In particular, taking $m=n^{1/2+\varepsilon}$ for any fixed $0<\varepsilon<1/2$ allows substantially smaller training datasets without sacrificing first-order statistical accuracy, provided that the training error is $o_{\Pp}(n^{-1})$ and the population training guarantee holds with probability tending to one. A sufficient condition on the number of simulated training datasets $N$ is discussed in \Cref{app:pdim-proof}.

\begin{remark}[Exact efficiency at a fixed summary dimension]\label{rem:expfam-efficiency}
Since $J_T(\theta)\preceq\mathcal I(\theta)$, we always have $A_{\Psi_q}^\star\ge A_{\mle}$. Under the preceding regularity conditions, equality holds if and only if the encoder class contains a regular encoder $T$ such that each component of the score $s_\theta(X)$ lies in the linear span of the centered encoder features $T(X)-\mu_T(\theta)$ in $L_2(P_\theta)$ for every $\theta\in\supp(\Pi)$. If $\operatorname{int}(\supp(\Pi))$ is connected, this condition is equivalent to the model admitting an exponential-family representation on $\supp(\Pi)$ with {$T(x)$ as the canonical statistic, so that $\overline T_n$ is sufficient for $\theta$} (see \Cref{app:proof-expfam}). The resulting exponential family may be curved when $p<d_T$. This result is closely related to the classical characterization of sufficient statistics of fixed dimension \citep{koopman1936distributions}. For models without such an encoder, the efficiency gap $A_{\Psi_q}^\star-A_{\mle}$ can be reduced by increasing the summary dimension $q$, as we show in the next subsection.
\end{remark}

%%%%%%%%%%%%%%%%%%%%%%%%%%%%%%%%%%%%%%%%%%%%%%%%%%%%%%%%%%%%%%%%%%
\subsection{Statistical efficiency with growing summary dimension}\label{sec:growing-summary}

For fixed $q$, the preceding analysis shows that the transferred estimator can attain the minimum asymptotic risk $A_{\Psi_q}^\star$ within the given encoder class. We now study under what conditions the efficiency gap $A_{\Psi_q}^\star-A_{\mle}$ vanishes as the summary dimension $q$ tends to infinity. In particular, we address two issues: whether neural encoders can asymptotically recover the full Fisher information and how fast the summary dimension can grow without compromising the accuracy of sample-size transfer for the jointly trained estimator.

\subsubsection{Information loss and score approximation}

We first characterize the information loss induced by an encoder $T$, defined at $\theta$ as $\mathcal L_{\mathrm{info}}(T,\theta):=\tr\{\mathcal I(\theta)-J_T(\theta)\}$. The following lemma relates this information loss to the approximation error of the likelihood score.

\begin{lemma}[Score projection and information loss]\label{lem:score-projection}
{Suppose \Cref{ass:prior-tail,ass:model,ass:encoder} hold. For $\theta\in\supp(\Pi)$ and} an encoder $T\in\cT_{\Psi_q}$, define $s_{T,\theta}(X):=G_T(\theta)^\top\Sigma_T(\theta)^\dagger\{T(X)-\mu_T(\theta)\}$.
Then $s_{T,\theta}$ is the $L_2(P_\theta)$ orthogonal projection of the score $s_\theta$ onto the linear span of the centered encoder features, that is,
\begin{equation}\label{eq:score-projection}
\E_\theta[\|s_\theta(X)-s_{T,\theta}(X)\|^2]
=\inf_{B\in\R^{p\times q}}\E_\theta[\|s_\theta(X)-B\{T(X)-\mu_T(\theta)\}\|^2].
\end{equation}
Moreover, writing $e_{T,\theta}(X):=s_\theta(X)-s_{T,\theta}(X)$ for the projection residual, we have the information decomposition
\begin{equation}\label{eq:information-gap}
J_T(\theta)=\E_\theta[s_{T,\theta}(X)s_{T,\theta}(X)^\top],\quad
\mathcal I(\theta)-J_T(\theta)=\E_\theta[e_{T,\theta}(X)e_{T,\theta}(X)^\top]\succeq0.
\end{equation}
\end{lemma}

The proof is given in \Cref{app:proof-score-projection}. Taking traces in \eqref{eq:information-gap} yields the following variational characterization of the information loss:
\begin{equation}\label{eq:information-loss-variational}
\mathcal L_{\mathrm{info}}(T,\theta)
=\inf_{B\in\R^{p\times q}}\E_\theta[\|s_\theta(X)-B\{T(X)-\mu_T(\theta)\}\|^2].
\end{equation}
The score projection also provides an interpretation of the influence function of the GMM estimator associated with a regular encoder $T$: it is given by $J_T(\theta)^{-1}s_{T,\theta}(X)$, compared with $\mathcal I(\theta)^{-1}s_\theta(X)$ for the full-data MLE. Thus, the effect of data summarization on statistical efficiency can be understood through its effect on the likelihood score. The characterization in \eqref{eq:information-loss-variational} suggests that, to retain as much Fisher information as possible, we should seek an encoder $T$ whose centered features span a sufficiently rich function space to approximate the score $s_\theta$ uniformly over $\theta$.

\begin{assumptionB}[Score regularity and encoder approximation]\label{ass:score-approximation}
We assume:
\begin{enumerate}[label=\textup{(\alph*)}]
\item $\mathcal I(\theta)$ is uniformly positive definite, i.e., $\inf_{\theta\in\supp(\Pi)}\lambda_{\min}\{\mathcal I(\theta)\}\ge\underline\iota>0$.
\item There exists a sequence of encoders $T_q\in\cT_{\Psi_q}$ such that, as $q\to\infty$,
\begin{equation}\label{eq:score-dictionary}
\rho_q:=\sup_{\theta\in\supp(\Pi)}\inf_{B\in\R^{p\times q}}\E_\theta\big[\|s_\theta(X)-B\{T_q(X)-\mu_{T_q}(\theta)\}\|^2\big]\longrightarrow0.
\end{equation}
\end{enumerate}
\end{assumptionB}
{Part (b) can be satisfied under suitable smoothness conditions on the score $s_\theta(x)$ as a function of either $\theta$ or $x$, together with sufficient expressiveness of the encoder class; see \Cref{app:constructive-score,app:concrete-encoder}.} The following lemma quantifies the resulting efficiency gap.

\begin{lemma}[{Vanishing efficiency gap}]\label{lem:constructive-score}
Suppose {\Cref{ass:score-approximation} holds in addition to \Cref{ass:prior-tail,ass:model,ass:encoder}.} Then, for all sufficiently large $q$, {the encoders $T_q$ in \eqref{eq:score-dictionary} satisfy}
\begin{equation}\label{eq:constructive-score-rate}
0\le A_{\Psi_q}^\star-A_{\mle}\le A(T_q)-A_{\mle}\le {C\rho_q,}
\end{equation}
{where $C>0$ is independent of $q$.}
\end{lemma}

This result follows from the score projection identity in \eqref{eq:score-projection}, which allows us to translate the score approximation error $\rho_q$ into a bound on the efficiency gap between the oracle GMM estimator and the MLE. The proof is given in \Cref{app:constructive-score}.
%%%%%%%%%%%%%%%%%%%%%%%%%%%%%%%%%%%%%%%%%%%%%%%%%%%%%%%%%%%%%%%%%%
\subsubsection{Asymptotic efficiency of the learned estimator}

While \Cref{lem:constructive-score} establishes that $A_{\Psi_q}^\star\rightarrow A_{\mle}$ as $q\rightarrow\infty$, extending this result to the jointly learned estimator requires controlling the dependence of our fixed-dimensional bounds on $q$. In addition, accurate score approximation ensures local identification but does not necessarily imply global identification through the population moment map $\mu_T$. We impose the following additional conditions.

\begin{assumptionB}[Regularity with growing summary dimension]\label{ass:growing-regularity}\label{ass:growing-saddlepoint}
We assume:
\begin{enumerate}[label=\textup{(\alph*)}]
\item $\supp(\Pi)=\Theta$ is convex with nonempty interior.

\item $B_q=O(q^b)$ for some fixed $b>0$, and the nonzero eigenvalues of $\Sigma_T(\theta)$ are uniformly bounded above and away from zero, independently of $q$. For every regular encoder $T$, the saddlepoint approximation in \eqref{eq:saddlepoint-form} has relative error $O(q^\nu/k)$ uniformly over $\theta\in\Theta$ and $\|t-\mu_{T^{\mathrm e}}(\theta)\|\le c_\rho/(1+2B_q)$ whenever $k\ge C_0q^\nu$, where $\nu,C_0,c_\rho>0$ are constants independent of $q$ and $T$.

\item The decoder derivative bounds in \Cref{ass:decoder}(a)--(b) satisfy $L_q,M_q=O(q^a)$ for some fixed $a\ge0$. The encoders $T_q$ in \Cref{lem:constructive-score} can be chosen to satisfy $T_q\in\cT_q^{\mathrm{reg}}(c_{\mu,q})$.
\end{enumerate}
\end{assumptionB}

The encoders constructed in \Cref{app:constructive-score} by approximating the score at a finite collection of parameter values have nonzero covariance eigenvalues uniformly bounded above and away from zero and satisfy $\sup_{x\in\cX}\|T_q(x)\|=O(q^{1/2+1/p})$. Saddlepoint approximations with relative error bounds depending polynomially on the dimension have been established under suitable regularity conditions \citep{10.3150/24-BEJ1758,katsevich2025saddle}. \Cref{app:score-smoothness-details} provides a sufficient condition for the saddlepoint error bound based on the smoothness of one-dimensional marginal densities of the tilted encoder distribution. In \Cref{app:concrete}, we construct encoder and decoder classes that jointly satisfy the assumptions, including the global identification and decoder approximation requirements.

For the growing-dimensional analysis, we use the evaluation region
\begin{equation}\label{eq:growing-evaluation-region}
\Theta_{m,q}:=\{\theta\in\Theta:\operatorname{dist}(\theta,\Theta^c)\ge Dq^{a+1/2}\sqrt{\log m/m}\},
\end{equation}
where $D>0$ is sufficiently large and independent of $m$ and $q$. By convexity of $\Theta$, the excluded prior mass satisfies $1-\Pi(\Theta_{m,q})=O(q^{a+1/2}\sqrt{\log m/m})$, which tends to zero under the growth condition in the theorem below. Throughout this subsection, we replace $\Theta_m$ with $\Theta_{m,q}$ in the definitions of $\pi_m^{\mathrm{ev}}$ and $\E_m^{\mathrm{ev}}$, and adjust the distance threshold in \Cref{ass:decoder}(b) to $(D/2)q^{a+1/2}\sqrt{\log m/m}$.

The following theorem establishes the asymptotic efficiency of the transferred neural estimator while allowing the summary dimension to grow polynomially.
\begin{theorem}[Asymptotic efficiency with growing summary dimension]\label{thm:growing-efficiency}
Suppose the regularity assumptions of \Cref{thm:root-risk-combination}, except for \Cref{ass:decoder}(d), {hold for all sufficiently large $q$}, and assume additionally \Cref{ass:score-approximation,ass:growing-regularity}. Assume that the fitted encoder and decoder satisfy \eqref{eq:empirical_risk_minimizer} and that the population training guarantee in \eqref{eq:population-training-guarantee} holds with probability tending to one. Then there exists a constant $\omega>0$ such that, if $m\le n$, $q\rightarrow\infty$, $q^\omega\sqrt n/m\rightarrow0$, and $\Delta_{N,m,q}^{\mathrm{train}}=o_{\Pp}(n^{-1})$, we have
\[
\E_m^{\mathrm{ev}}[\|\widehat\theta_{m\to n,q}-\theta\|^2]
=\frac{A_{\mle}}{n}+o_{\Pp}(n^{-1}),
\]
where $o_{\Pp}$ is with respect to the simulated training data $\mathcal D_{N,m}$.
\end{theorem}

The proof is given in \Cref{app:proof-growing-efficiency}. The exponent $\omega$ depends on the parameter dimension $p$ and the growth exponents $a,b,\nu$ in \Cref{ass:growing-regularity}. The condition $q^\omega\sqrt n/m\rightarrow0$ extends the fixed-dimensional requirement $m\gg\sqrt n$ to accommodate the growing summary dimension.

For example, if $m\asymp n^\alpha$ for some $1/2<\alpha<1$, the summary dimension can grow polynomially as $q\asymp n^\beta$ for any $0<\beta<(\alpha-1/2)/\omega$. Without knowing $\omega$, one may instead take $q\asymp(\log n)^c$ for any fixed $c>0$. Thus, even in models without a sufficient statistic of fixed dimension, the neural estimator using the Deep Sets architecture can attain the same first-order integrated mean squared error as the full-data MLE while being trained on datasets of substantially smaller size, provided that the training error is sufficiently small.

\begin{remark}[Concrete encoder and decoder classes]\label{rem:concrete-networks}
In \Cref{app:concrete}, we construct classes of feedforward encoders with square activations and decoders with $\tanh$ activations that jointly satisfy the network conditions of \Cref{thm:growing-efficiency} under additional model regularity conditions stated therein. The encoder networks have depth $O(\log q)$ and width $O(q)$, and their polynomial representation facilitates both the approximation of the score function and the uniform control of the saddlepoint error over the encoder class. For the decoder, we use the mean of a truncated Gaussian distribution to construct a smooth approximation to the population-optimal decoder that accounts for boundary effects, and then approximate this map and its derivatives by neural networks. A key step in combining the two constructions is to establish that encoders with a sufficiently small efficiency gap satisfy the global mean separation condition with a constant independent of $q$, allowing us to choose the decoder derivative bounds independently of $m$ and $q$. The resulting network classes satisfy $B_q=O(q)$, $L_q,M_q=O(1)$, $\rho_q=O(q^{-2/d_X})$, and $\varepsilon_{\mathrm{approx},m,q}=O(q^{5/2}/m)$, with $\omega=5/2$ in \Cref{thm:growing-efficiency}. Thus, if $m\le n$, $q\to\infty$, and $q^{5/2}\sqrt n/m\to0$, the decoder approximation requirement in \Cref{thm:growing-efficiency} will be satisfied.
\end{remark}

%%%%%%%%%%%%%%%%%%%%%%%%%%%%%%%%%%%%%%%%%%%%%%%%%%%%%%%%%%%%%%
%%%%%%%%%%%%%%%%%%%%%%%%%%%%%%%%%%%%%%%%%%%%%%%%%%%%%%%%%%%%%%
\section{Empirical Analysis}\label{sec:numerics}
We illustrate sample-size transfer at a fixed summary dimension in \Cref{sec:numerical-transfer} and the recovery of statistical efficiency as the summary dimension grows in \Cref{sec:numerical-efficiency}. We also examine bootstrap uncertainty quantification and apply the method to human genetic variation data. Further numerical results and implementation details are given in \Cref{app:dgp-details}.

\subsection{Validity of sample-size transfer}\label{sec:numerical-transfer}

We consider three models: (1) a two-parameter Gamma model, which belongs to the exponential family and has a known two-dimensional mean-pooling sufficient statistic; (2) a two-parameter Student-$t$ location-scale model, which has a known likelihood but no sufficient statistic of fixed dimension; and (3) a three-parameter $M/G/1$ queueing model whose likelihood is intractable. The summary dimension $q$ used for the three models is fixed at 16, 64, and 256, respectively.
For the Gamma model, we also train a decoder on the mean-pooled sufficient statistic, which isolates the effect of transfer from that of learning the encoder. All risks are evaluated on common test datasets generated from interior parameter distributions and averaged over ten independent training repetitions. Since the parameter coordinates have different scales, we report a normalized MSE: the MSE of each coordinate is scaled by a model-specific constant and the results are averaged over coordinates. The precise definitions are given in \Cref{app:transfer-dgps}.

We first ask how large the training sample size $m$ needs to be for a given evaluation sample size $n$. \Cref{fig:small-m-n-risk-vs-m-overlay} shows the MSE as a function of $m$ for $n\in\{200,400,800,1600\}$. In all three models, the MSE curve has an elbow shape: it decreases quickly with $m$ at first and then levels off. This is in line with the condition $n=o(m^2)$ in \Cref{thm:root-risk-combination}. For $n=1600$, for example, the MSE reaches its plateau when $m$ is around $200$ in all three models. In the Gamma model, the curves for the learned encoder and for the sufficient statistic largely overlap, which suggests that the deterioration in accuracy at small $m$ arises mainly from transferring the decoder rather than from learning the encoder.

\begin{figure}[!htbp]
  \centering
  \includegraphics[width=\textwidth]{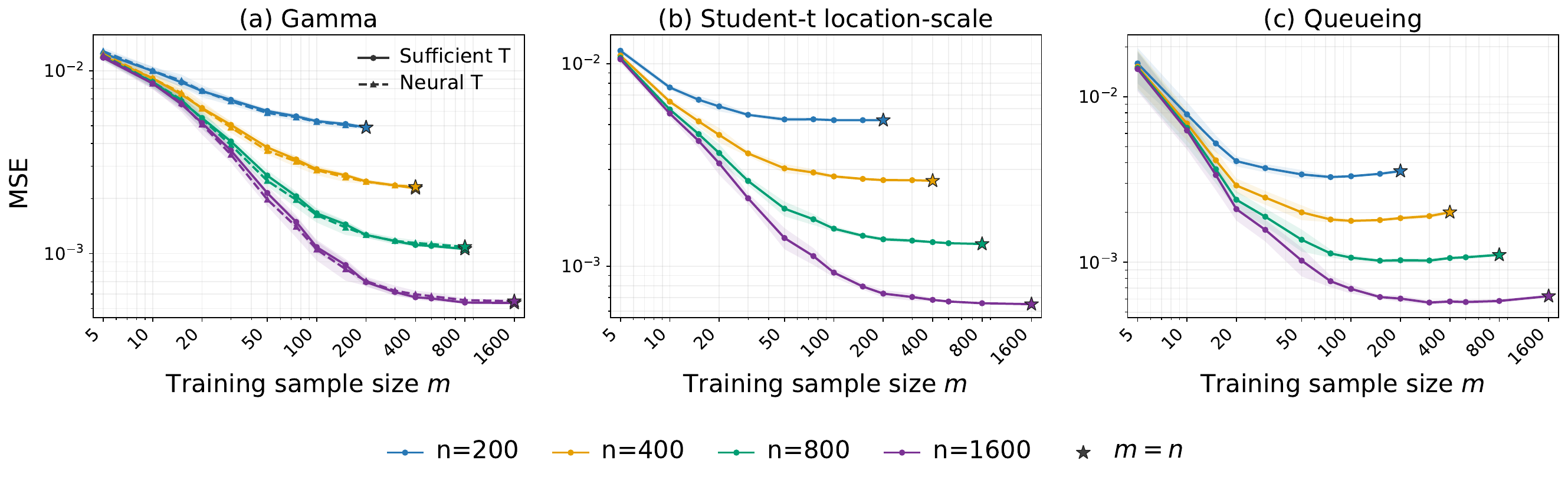}
  \caption{Normalized MSE versus training sample size $m$ for different evaluation sample sizes $n\ge m$. Stars mark $m=n$. Shading shows one standard deviation across ten training repetitions. In panel (a), solid lines use the sufficient statistic and dashed lines use the learned summary.}
  \label{fig:small-m-n-risk-vs-m-overlay}
\end{figure}

\Cref{fig:small-m-n-transfer-n-ge-m} follows each network as it is applied to increasingly large datasets without retraining. In all three models, the MSE initially decays at the rate $n^{-1}$, and the range over which this decay persists widens with $m$. The curves for $m=20$ level off soon after $n=100$, whereas those for $m=300$ (Gamma), $m=200$ (Student-$t$), and $m=150$ (queueing) continue to decay up to $n=1600$, more than five times their respective training sample sizes. This is consistent with \Cref{thm:root-risk-combination}: the $O(m^{-1})$ population-level transfer error is negligible relative to the $O(n^{-1/2})$ sampling error when $n=o(m^2)$, but can dominate for larger $n$. Unlike the curves in \Cref{fig:small-m-n-risk-vs-m-overlay}, which compare networks trained at different sample sizes, these curves show how much additional statistical accuracy can be gained from a single fitted network.

\begin{figure}[!htbp]
  \centering
  \includegraphics[width=\textwidth]{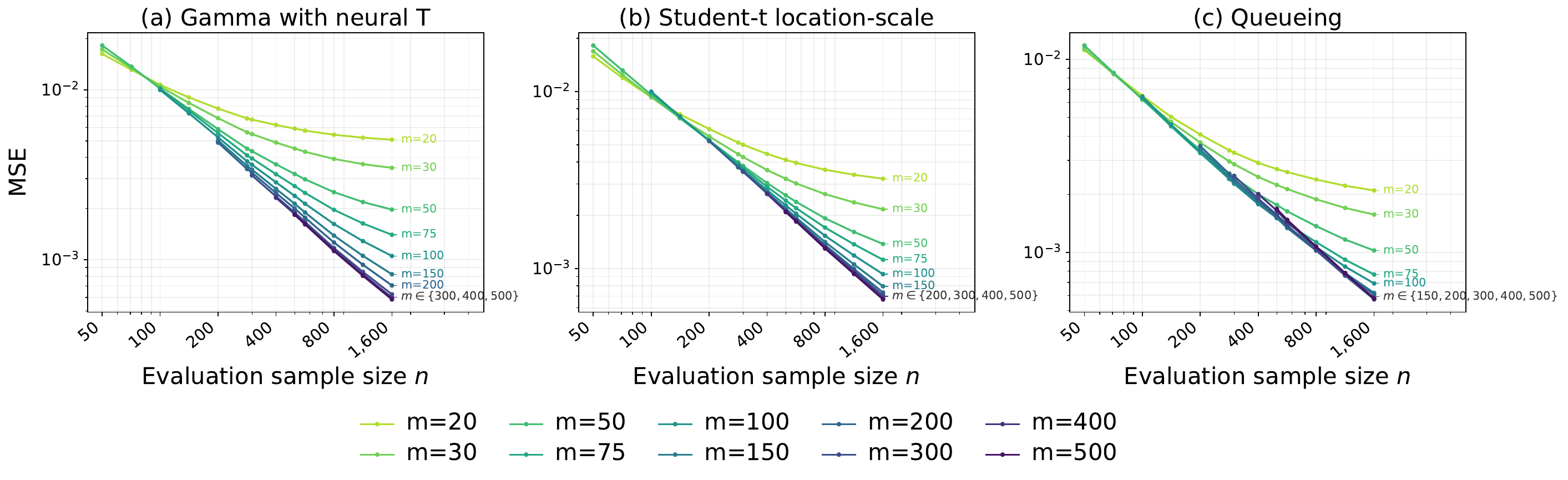}
  \caption{Normalized MSE versus evaluation sample size $n$ for different training sample sizes $m$, shown for $n\ge m$ and averaged over ten training repetitions. Both axes are on a logarithmic scale. Curves that are visually indistinguishable share one label.}
  \label{fig:small-m-n-transfer-n-ge-m}
\end{figure}

We also examine whether the accuracy of bootstrap confidence intervals is preserved under sample-size transfer. We construct nominal 95\% basic bootstrap intervals using 2,000 bootstrap replicates for each inference dataset, with nonparametric resampling for the Gamma and Student-$t$ models and parametric resampling for the queueing model. The same fitted network is used for all replicates without retraining. The coverage curves in \Cref{fig:small-m-bootstrap-coverage} exhibit a pattern similar to the MSE curves: coverage increases with $m$ and approaches the matched-size benchmark well before $m$ reaches $n$. Once coverage has levelled off, the intervals are no wider than those obtained at $m=n$ (results not shown). At $n=200$, coverage is somewhat below the nominal level even for $m=n$, indicating that this shortfall is not attributable solely to transfer. The comparison between the $O(m^{-1})$ transfer error and the $O(n^{-1/2})$ sampling error also explains why coverage may deteriorate with $n$ at a fixed small $m$, as the intervals become narrower while the transfer error persists. Details are given in \Cref{app:transfer-dgps}.

\FloatBarrier

\subsection{Recovering efficiency by increasing the embedding dimension}\label{sec:numerical-efficiency}
To study the effect of the summary dimension $q$ on statistical efficiency, we fix $m=n$ and examine whether increasing $q$ can reduce the efficiency gap relative to the full-data MLE. 
We consider two models that lie outside the exponential family but have tractable likelihoods, so that the full-data MLE is available as a benchmark: a heteroskedastic Gaussian model with a scalar parameter ($p=1$, $n=1000$), and an AR(2) model with logistic innovations and three parameters ($p=3$, $n=400$), in which each observation is an independent trajectory of length five. Details are given in \Cref{app:efficiency-dgps}. We report relative excess MSE over the full-data MLE as
$\{{\operatorname{MSE}(\widehat\theta_{m\to n,q})}/
       {\operatorname{MSE}(\widehat\theta_{\mathrm{MLE}})}-1\}.$

\begin{figure}[!th]
  \centering
  \includegraphics[width=0.46\textwidth]{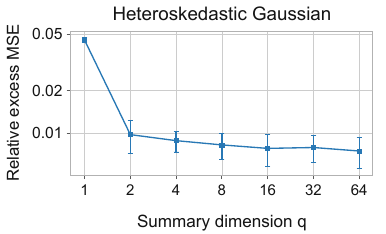}\hspace{0.015\textwidth}
  \includegraphics[width=0.46\textwidth]{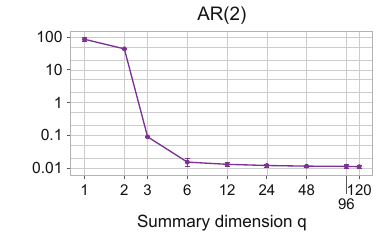}
  \caption{Relative excess MSE versus embedding dimension $q$. Left: heteroskedastic Gaussian, $m=n=1000$. Right: AR(2), $m=n=400$.}
  \label{fig:growing-summary-relative-mse}
\end{figure}

\FloatBarrier

\Cref{fig:growing-summary-relative-mse} shows that increasing $q$ generally reduces relative excess MSE: from around $4.6\%$ at $q=1$ to $0.78\%$ at $q=64$ for the Gaussian model, and from approximately $9.0\%$ at $q=3$ to $1.1\%$ at $q=120$ for the AR(2) model. These results show that increasing the summary dimension allows Deep Sets to capture more moment information and reduce the efficiency gap relative to the full-data MLE, consistent with our theoretical analysis in \Cref{sec:growing-summary}. For the AR(2) model, the excess MSE is particularly large when $q<p=3$. In this case, the mean map $\mu_T$ cannot be injective on an open parameter region, and its Jacobian $G_T(\theta)$ cannot have full column rank, so the identification conditions of our theory cannot hold.

\smallskip
\noindent {\bf Real-data analysis.}
We also apply sample-size transfer to a demographic model fitted to human genetic variation data from chromosome~18, following \citet{sun2026sample}. The two parameters characterize the mutation rate and population growth. Since the true parameters are unknown, we assess agreement with the estimator trained at the inference sample size, as well as predictive performance on held-out genomic windows. To account for dependence among neighboring windows, we use a block bootstrap. At $n=200$, estimators trained with $30\le m<200$ closely agree with the matched-size estimator: the average standardized point-estimate difference is $0.21$--$0.27$, and the average marginal confidence interval overlap is $0.90$--$0.91$. Training at $m=30$ requires only 6 million simulated windows per network, compared with 40 million at $m=200$. Moreover, for the network trained at $m=30$, the energy distance between data simulated from the fitted model and held-out data decreases as $n$ increases to 500, suggesting that the estimator continues to benefit from additional observations. The full analysis is given in \Cref{sec:real-data}.

%%%%%%%%%%%%%%%%%%%%%%%%%%%%%%%%%%%%%%%%%%%%%%%%%%%%%%%%%%%%%%%%%%
%%%%%%%%%%%%%%%%%%%%%%%%%%%%%%%%%%%%%%%%%%%%%%%%%%%%%%%%%%%%%%%%%%
\section{Discussion}\label{sec:discussion}
In this paper, we establish the sample-size transfer property and statistical efficiency of neural estimators based on Deep Sets through their connection to optimally weighted GMM. Our results show how the mean-pooling architecture facilitates sample-size transfer and how learning the encoder features can reduce the loss of statistical information due to data summarization. A natural direction for future work is to extend our analysis from point estimation to neural posterior estimation \citep{sun2026sample}. Since both approaches can use the same mean-pooling Deep Sets representation, our characterization of the moment information and analysis of the summary likelihood may also be useful for neural posterior estimation. An additional difficulty is that accurate sample-size transfer requires not only the posterior center to be accurately estimated but also the posterior dispersion to adjust appropriately to the inference sample size. Addressing this difficulty may require modifications to the network architecture and more refined control of approximation errors. Another related direction is to establish the validity of bootstrap uncertainty quantification for the transferred neural estimator, accounting for the effects of neural learning and sample-size transfer on coverage.
It would also be interesting to extend our analysis beyond independent observations, for example, to time series and network data. Such extensions may require alternative aggregation schemes that account for the dependence structure and a corresponding analysis of the distribution of the resulting summary statistics. In particular, we would like to understand how dependence affects the range of sample sizes over which accurate transfer is possible and the summary dimension needed to achieve statistical efficiency.

\section*{Statement on AI Use}
The authors used ChatGPT (OpenAI) to assist with language editing, code development, and some routine technical details in the proofs. The authors developed the main ideas and proof strategies, carefully reviewed and verified all proofs and code, and take full responsibility for the content and correctness of the paper.

\label{measure:main-end}
\begingroup
\footnotesize
\setstretch{0.8}

\endgroup
\end{manuscriptunit}

\clearpage

\begin{manuscriptunit}{supp}

\clearpage
\appendix
\setstretch{1.25}
\renewcommand{\thesection}{S\arabic{section}}
\renewcommand{\thesubsection}{\thesection.\arabic{subsection}}
\renewcommand{\thesubsubsection}{\thesubsection.\arabic{subsubsection}}

\setcounter{page}{1}
\renewcommand{\thepage}{S\arabic{page}}

\renewcommand{\theHsection}{supplement.\arabic{section}}
\renewcommand{\theHsubsection}{\theHsection.\arabic{subsection}}
\renewcommand{\theHsubsubsection}{\theHsubsection.\arabic{subsubsection}}
\setcounter{figure}{0}
\renewcommand{\thefigure}{S\arabic{figure}}
\renewcommand{\theHfigure}{supplement.\arabic{figure}}

\numberwithin{theorem}{section}
\numberwithin{corollary}{section}
\numberwithin{lemma}{section}
\numberwithin{definition}{section}
\numberwithin{example}{section}
\numberwithin{remark}{section}
\counterwithout{equation}{section}

\renewcommand{\theHtheorem}{supp.\thesection.\arabic{theorem}}
\renewcommand{\theHcorollary}{supp.\thesection.\arabic{corollary}}
\renewcommand{\theHlemma}{supp.\thesection.\arabic{lemma}}
\renewcommand{\theHdefinition}{supp.\thesection.\arabic{definition}}
\renewcommand{\theHexample}{supp.\thesection.\arabic{example}}
\renewcommand{\theHremark}{supp.\thesection.\arabic{remark}}

\setcounter{equation}{0}
\renewcommand{\theequation}{S\arabic{equation}}
\renewcommand{\theHequation}{supplement.\arabic{equation}}

\begin{center}
{\Large\bfseries Supplementary Material to ``Neural Estimation with Deep Sets: Sample-Size Transfer and Statistical Efficiency''}
\end{center}

\Cref{app:technical} develops the uniform likelihood and risk expansions needed for the analysis with fixed summary dimension. The proofs of the fixed-dimensional results in the main text are given in \Cref{app:proofs}. \Cref{app:proofs-efficiency} treats score approximation, sufficient conditions for the additional assumptions, and the dependence of the bounds on the summary dimension. {\Cref{app:concrete} gives the construction and joint verification of the encoder and decoder classes described in \Cref{rem:concrete-networks}.} \Cref{app:implementation} gives further implementation details and numerical results.

\etocdepthtag.toc{supplement}
\etocsettagdepth{main}{none}
\etocsettagdepth{supplement}{subsection}
\etocsettocstyle{\bigskip\noindent{\large\bfseries Supplementary Contents}\par\medskip}{}
\makeatletter
\renewcommand{\@pnumwidth}{2.4em}
\edef\savedbibcontext{\the@ipfilectr}
\tableofcontents
\xdef\the@ipfilectr{\savedbibcontext}
\makeatother

\newpage 

\section{Likelihood and Risk Expansions for Fixed Summary Dimension}\label{app:technical}

Our aim is to approximate the population-optimal decoder $g^\star_{m,T}$ by the minimum-divergence map $\gamma_T$ and to establish its first-order equivalence to the GMM estimator. To this end, we first reduce the summary statistic to its effective affine subspace, on which the encoder covariance is nonsingular. A uniform saddlepoint approximation for the summary likelihood then allows us to apply Laplace's method to the posterior mean. The resulting expansions are used to establish the risk bounds for regular encoders.

Throughout this section, $q$ is fixed. Constants are uniform over the encoder class, or over $\cT_q^{\mathrm{reg}}(c_\mu)$ when mean separation is required. They may depend on $q$, the model, the prior and $c_\mu$, but not on the sample sizes. We write
\[
a_m=\sqrt{\log m/m},\qquad
A_m^{\mathrm{ev}}(T)=\E_{\theta\sim\pi_m^{\mathrm{ev}}}[\tr\{J_T(\theta)^{-1}\}].
\]
Thus $A_m^{\mathrm{ev}}(T)$ is the risk constant in \eqref{eq:oracle-risk} averaged under the evaluation prior. All posterior distributions use the full prior $\Pi$.

\subsection{Effective coordinates and moment bounds}\label{app:moment-conditions}

We first show that removing redundant encoder features leaves both the posterior distribution and the GMM estimator unchanged. The nonzero covariance eigenvalue bound allows the reduction to be made uniformly over the encoder class.

\begin{lemma}[Effective affine reduction]\label{lem:effective-reduction}\label{lem:covariance-lower-bound}
Under \Cref{ass:model,ass:encoder}, the nullspace of $\Sigma_T(\theta)$ does not depend on $\theta$. Let $E_T$ be its orthogonal complement, $d_T=\dim(E_T)$, $P_T$ its orthogonal projector, and
\[
b_T=(I_q-P_T)|\cX|^{-1}\int_{\cX} T(x)\,dx.
\]
For any matrix $U_T\in\R^{q\times d_T}$ whose columns form an orthonormal basis of $E_T$, put $T^{\mathrm e}=U_T^\top T$. Then
\begin{equation}\label{eq:effective-reduction}
T(X)=b_T+U_TT^{\mathrm e}(X),\quad
\Sigma_T=U_T\Sigma_{T^{\mathrm e}}U_T^\top,\quad
\Sigma_T^\dagger=U_T\Sigma_{T^{\mathrm e}}^{-1}U_T^\top
\end{equation}
almost surely under every $P_\theta$, and $\Sigma_{T^{\mathrm e}}\succeq c_{\Sigma,q}I_{d_T}$ when $d_T>0$. The pooled summaries generated by $T$ and $T^{\mathrm e}$ determine each other. This reduction preserves the summary experiment, its posterior, the GMM objective, $J_T$, the resulting parameter influence function and the risk of every pair $(g,T)$, with reduced decoder $z\mapsto g(b_T+U_Tz)$.

For fixed $q$, the set of encoders of each rank, together with their corresponding orthonormal frames, is compact. It therefore suffices to establish uniform bounds for each rank $d_T\le q$.
\end{lemma}

\begin{proof}
For $a\in\R^q$, $a^\top\Sigma_T(\theta)a=0$ precisely when $a^\top T$ is constant almost everywhere on $\cX$. The positive densities in \Cref{ass:model} have the same null sets, so this condition and the constant are independent of $\theta$. Equivalently, this is the nullspace of
\[
\Gamma_T=\int_{\cX}\{T(x)-\overline T\}\{T(x)-\overline T\}^\top dx,
\quad \overline T=|\cX|^{-1}\int_{\cX}T(x)\,dx.
\]
Consequently $(I_q-P_T)T=b_T$ almost surely. Projection gives \eqref{eq:effective-reduction}, and {differentiating $\mu_{T^{\mathrm e}}=U_T^\top\mu_T$ gives $G_{T^{\mathrm e}}=U_T^\top G_T$}. For any attainable $t=b_T+U_Tz$,
\[
\{t-\mu_T(\theta)\}^\top\Sigma_T(\theta)^\dagger\{t-\mu_T(\theta)\}
=\{z-\mu_{T^{\mathrm e}}(\theta)\}^\top\Sigma_{T^{\mathrm e}}(\theta)^{-1}\{z-\mu_{T^{\mathrm e}}(\theta)\}.
\]
The information matrices therefore agree, as do the parameter influence functions. The inverse affine maps between the two summaries give equality of their generated sigma fields, hence of their posterior distributions. The identity $g(\overline T_k)=g(b_T+U_T\overline T_k^{\mathrm e})$ proves risk preservation. Orthogonal projection preserves the envelope bound and cannot increase the decoder derivative bounds on the relevant affine subspace.

For uniformity, let $p_1=\sup_{\theta,x}p_\theta(x)<\infty$. The variational characterization of variance gives $\Sigma_T(\theta)\preceq p_1\Gamma_T$. Thus every nonzero eigenvalue of $\Gamma_T$ is at least $c_{\Sigma,q}/p_1$. Since $\psi\mapsto\Gamma_{T_\psi}$ is continuous, its rank is locally constant on $\Psi_q$, and each rank stratum is compact. On a rank-$d$ stratum the set of pairs $(\psi,U)$ with $U^\top U=I_d$ and $UU^\top=P_{T_\psi}$ is compact.

The projector is continuous because its spectrum is separated from zero; equivalently it is the spectral projector for eigenvalues at least $c_{\Sigma,q}/p_1$.

The functions $U^\top T_\psi$ and all their input derivatives are jointly continuous on these compact lifted sets and remain analytic. Uniform arguments may therefore be applied on each lifted set. The rank-zero case is a constant summary and needs no density calculation; it cannot satisfy mean separation when $p\ge1$.
\end{proof}

In the remainder of this section, we work in effective coordinates whenever a summary density is involved, and write $T$ and $t$ for the projected encoder and summary. We denote their dimension by $d=d_T\le q$. Summary derivatives and neighborhoods are taken in these coordinates. In the original coordinates, the covariance inverse is replaced by $\Sigma_T^\dagger$.

\begin{lemma}[Moment bounds on the regular class]\label{lem:regular-moment-bounds}
Suppose \Cref{ass:prior-tail,ass:model,ass:encoder} hold. The derivatives of $\mu_T$ and $\Sigma_T$ through order four are uniformly bounded. In effective coordinates,
$\|\mu_T(\theta)\|\le B_q$ and $c_{\Sigma,q}I_d\preceq\Sigma_T(\theta)\preceq B_q^2I_d$. Writing $\Delta_\ell=\overline T_\ell-\mu_T(\theta)$, we have
\begin{equation}
\label{eq:fourth-moment}
\E_\theta[\|\Delta_\ell\|^2]=\frac{\tr\{\Sigma_T(\theta)\}}{\ell},\quad \E_\theta[\|\Delta_\ell\|^4]\le
\frac{3\tr\{\Sigma_T(\theta)\}^2}{\ell^2}
+\frac{4B_q^2\tr\{\Sigma_T(\theta)\}}{\ell^3}.
\end{equation}
For $T\in\cT_q^{\mathrm{reg}}(c_\mu)$,
\begin{equation*}
\begin{aligned}
J_T(\theta)&=G_T(\theta)^\top\Sigma_T(\theta)^\dagger G_T(\theta)
\succeq c_JI_p,\quad c_J=c_\mu^2/B_q^2,\\
K_T(\theta)&=J_T(\theta)^{-1}G_T(\theta)^\top\Sigma_T(\theta)^\dagger,
\quad K_T\Sigma_TK_T^\top=J_T^{-1},\quad
\|K_T\|_{\op}\le(c_{\Sigma,q}c_J)^{-1/2}.
\end{aligned}
\end{equation*}
The same bounds hold in the original coordinates, with the covariance inequalities restricted to $E_T$.
\end{lemma}

\begin{proof}
Differentiation under the integral sign is justified by the bounded density derivatives and the envelope. For $Y_i=T(X_i)-\mu_T(\theta)$, write $S_\ell=\sum_{i=1}^\ell Y_i$ and abbreviate $\Sigma=\Sigma_T(\theta)$. The second moment follows immediately from $\Cov(S_\ell)=\ell\Sigma$. For the fourth moment, decompose
\[
\|S_\ell\|^2=\sum_{i=1}^\ell\|Y_i\|^2+2\sum_{1\le i<j\le\ell}Y_i^\top Y_j.
\]
On squaring and taking expectations, the mixed product of the two sums vanishes by independence and centering. Products of distinct unordered pairs in the second sum vanish for the same reason. For $i\ne j$,
\[
\E_\theta[(Y_i^\top Y_j)^2]=\E_\theta[Y_i^\top\Sigma Y_i]=\tr(\Sigma^2),\quad i\ne j.
\]
The cross terms in the square of the first sum equal $\{\tr(\Sigma)\}^2$ by independence. Summing these terms gives
\[
\E_\theta[\Bigl\|\sum_{i=1}^\ell Y_i\Bigr\|^4]
=\ell\E_\theta[\|Y_1\|^4]
+\ell(\ell-1)\bigl[\tr(\Sigma_T)^2+2\tr(\Sigma_T^2)\bigr].
\]
Since $\|Y_i\|\le2B_q$, $\E[\|Y_1\|^4]\le4B_q^2\tr(\Sigma_T)$, while $\tr(\Sigma_T^2)\le\tr(\Sigma_T)^2$. This proves \eqref{eq:fourth-moment}. Differentiating mean separation at interior points gives $\sigma_{\min}(G_T)\ge c_\mu$; continuity extends the bound to $\supp(\Pi)$. The covariance upper bound then gives $J_T\succeq c_JI_p$. The displayed covariance identity follows by direct multiplication, and $c_{\Sigma,q}K_TK_T^\top\preceq K_T\Sigma_TK_T^\top$ gives the stated bound on $K_T$.
\end{proof}

\subsection{Existence and regularity of the saddlepoint}\label{app:tilting-geometry}

For an effective encoder, let $P_{\theta,\lambda}$ have density $\exp\{\lambda^\top T(x)-\Lambda_T(\lambda,\theta)\}$ with respect to $P_\theta$. The mean and covariance of $T(X)$ under this law are $\nabla_\lambda\Lambda_T$ and $\nabla^2_{\lambda\lambda}\Lambda_T$, respectively. We establish the existence and uniqueness of the saddlepoint on a fixed neighborhood of the population mean surface, uniformly over the encoder class.

\begin{lemma}[Tilting geometry]\label{lem:tilting-geometry}
Under \Cref{ass:model,ass:encoder}, let
\[
\begin{gathered}
p_0=\inf_{\theta\in \supp(\Pi),x\in \cX}p_\theta(x)>0,\quad
p_1=\sup_{\theta\in \supp(\Pi),x\in \cX}p_\theta(x),\\
{\eta_q}=\frac{c_{\Sigma,q}}{16B_q},\quad
p_* =\frac{p_0c_{\Sigma,q}}{16p_1B_q^2},\quad
\bar\lambda_q=1+{\eta_q}^{-1}\log(1/p_*).
\end{gathered}
\]
For every positive-rank encoder, put
\[
\cK_T^{\mathrm{sp}}=\{t:\operatorname{dist}(t,\mu_T(\supp(\Pi)))\le{\eta_q}\}.
\]
This set lies in the interior of the effective convex support. For every $t\in\cK_T^{\mathrm{sp}}$ and $\theta\in \supp(\Pi)$, the equation $\nabla_\lambda\Lambda_T(\lambda,\theta)=t$ has a unique solution $\lambda_T(t,\theta)$ with $\|\lambda_T(t,\theta)\|\le\bar\lambda_q$. Moreover,
\[
I_T(t,\theta)=\lambda_T(t,\theta)^\top t-\Lambda_T\{\lambda_T(t,\theta),\theta\},
\quad \lambda_T\{\mu_T(\theta),\theta\}=0.
\]
For $\|\lambda\|\le\bar\lambda_q+1$,
\begin{equation}\label{eq:uniform-tilted-covariance}
c_VI_d\preceq\nabla^2_{\lambda\lambda}\Lambda_T(\lambda,\theta)\preceq C_VI_d,
\quad c_V=e^{-2B_q(\bar\lambda_q+1)}c_{\Sigma,q},\quad C_V=B_q^2.
\end{equation}
The mixed derivatives through total order four of $\lambda_T$, $I_T$ and $\log\det V_T$ are uniformly bounded, where
$V_T(t,\theta)=\nabla^2_{\lambda\lambda}\Lambda_T\{\lambda_T(t,\theta),\theta\}$.
\end{lemma}

\begin{proof}
Fix the effective rank $d$. By \Cref{lem:effective-reduction}, the covariance matrix in these coordinates is positive definite, with a uniform lower bound on its eigenvalues.

\smallskip\noindent {\bf Step 1: Interior of the convex support.}
Fix an encoder $T$, a parameter $\theta_0\in \supp(\Pi)$, and a unit vector $a\in\R^d$. Let
\[
Y=a^\top\{T(X)-\mu_T(\theta_0)\},\quad Y_+=\max(Y,0).
\]
By boundedness of the encoder and the positive covariance lower bound, $|Y|\le2B_q$, $\E_{\theta_0}[Y]=0$, and $\E_{\theta_0}[Y^2]\ge c_{\Sigma,q}$. In particular,
\[
c_{\Sigma,q}\le \E_{\theta_0}[Y^2]
\le 2B_q\E_{\theta_0}[|Y|]=4B_q\E_{\theta_0}[Y_+].
\]
For any $u>0$, splitting the expectation of $Y_+$ according to whether $Y\ge u$ gives
\[
\E_{\theta_0}[Y_+]\le u+2B_qP_{\theta_0}(Y\ge u).
\]
With $u=2{\eta_q}=c_{\Sigma,q}/(8B_q)$, the preceding two bounds imply
\[
P_{\theta_0}(Y\ge2{\eta_q})\ge\frac{c_{\Sigma,q}}{16B_q^2}.
\]
Since $p_\theta(x)/p_{\theta_0}(x)\ge p_0/p_1$ on the common support, the probability of the same event under any $P_\theta$ is at least $p_*$. If $t\in\cK_T^{\mathrm{sp}}$, choose $\theta_0$ with $\|t-\mu_T(\theta_0)\|\le{\eta_q}$, which is possible by compactness. On the event $Y\ge2{\eta_q}$,
\[
a^\top\{T(X)-t\}=Y+a^\top\{\mu_T(\theta_0)-t\}\ge{\eta_q}.
\]
Consequently,
\[
P_\theta\{a^\top(T(X)-t)\ge{\eta_q}\}\ge p_*,\quad \|a\|=1.
\]
Let $C_T$ denote the closed convex hull of the support of the effective encoder under $P_\theta$, which is independent of $\theta$. Its support function therefore satisfies $\sup_{z\in C_T}a^\top z\ge a^\top t+{\eta_q}$ in every unit direction. For any $y$ with $\|y-t\|<{\eta_q}$, it follows that $a^\top y<\sup_{z\in C_T}a^\top z$ for every unit $a$. By the supporting-hyperplane characterization of closed convex sets, $B(t,{\eta_q})\subset C_T$. In particular, $\cK_T^{\mathrm{sp}}$ is contained in the interior of the effective convex support.

\smallskip\noindent {\bf Step 2: Existence and boundedness of the tilt.}
For a fixed pair $(t,\theta)$, define $F(\lambda)=\Lambda_T(\lambda,\theta)-\lambda^\top t$. For $\lambda\ne0$, take $a=\lambda/\|\lambda\|$ in the probability bound of Step~1. Then
\begin{align*}
F(\lambda)
&=\log\E_\theta[e^{\lambda^\top\{T(X)-t\}}]\\
&\ge\log\E_\theta[e^{\|\lambda\|a^\top\{T(X)-t\}}
                 \mathbf1_{\{a^\top(T(X)-t)\ge{\eta_q}\}}] \ge\log p_*+{\eta_q}\|\lambda\|.
\end{align*}
Thus, including $\lambda=0$, we have the coercivity bound
\begin{equation*}
\Lambda_T(\lambda,\theta)-\lambda^\top t\ge\log p_*+{\eta_q}\|\lambda\|.
\end{equation*}
In particular, $F(\lambda)>F(0)=0$ for $\|\lambda\|\ge\bar\lambda_q$. Continuity gives a minimizer in the interior of that ball. Uniqueness follows from strict convexity. In fact,
\[
\nabla_\lambda\Lambda_T(\lambda,\theta)=\E_{\theta,\lambda}[T(X)],\quad
\nabla^2_{\lambda\lambda}\Lambda_T(\lambda,\theta)=\Cov_{\theta,\lambda}\{T(X)\}.
\]
Every finite tilt is equivalent to the original law, so no nonzero linear combination of the effective features is constant under the tilted law. Its covariance is therefore positive definite, and $F$ is strictly convex. The minimizer is unique and satisfies the saddlepoint equation by the first-order condition. The representation of $I_T$ follows by evaluating its defining supremum at this minimizer. When $t=\mu_T(\theta)$, the tilt $\lambda=0$ solves the equation and hence is its unique solution.

\smallskip\noindent {\bf Step 3: Covariance and derivative bounds.}
For any finite $\lambda$, boundedness of $T$ yields $|\Lambda_T(\lambda,\theta)|\le B_q\|\lambda\|$, and therefore
\[
e^{-2B_q\|\lambda\|}\le
\frac{dP_{\theta,\lambda}}{dP_\theta}(x)
=\exp\{\lambda^\top T(x)-\Lambda_T(\lambda,\theta)\}
\le e^{2B_q\|\lambda\|}.
\]
For $a\in\R^d$, the variational characterization of variance gives
\begin{align*}
a^\top\nabla^2_{\lambda\lambda}\Lambda_T(\lambda,\theta)a
&=\inf_{v\in\R}\E_{\theta,\lambda}[(a^\top T(X)-v)^2]\\
&=\inf_{v\in\R}\E_\theta\left[
\frac{dP_{\theta,\lambda}}{dP_\theta}(X)(a^\top T(X)-v)^2\right]\\
&\ge e^{-2B_q\|\lambda\|}\inf_{v\in\R}\E_\theta[(a^\top T(X)-v)^2] \ge e^{-2B_q\|\lambda\|}c_{\Sigma,q}\|a\|^2.
\end{align*}
The corresponding upper bound follows from
$\Var_{\theta,\lambda}(a^\top T(X))\le\E_{\theta,\lambda}[(a^\top T(X))^2]\le B_q^2\|a\|^2$.
Taking $\|\lambda\|\le\bar\lambda_q+1$ proves \eqref{eq:uniform-tilted-covariance}.

For the derivative bounds, write
$Z_T(\lambda,\theta)=\int_{\cX} e^{\lambda^\top T(x)}p_\theta(x)\,dx$.
On a bounded set of tilts, $Z_T$ is bounded above and below by positive constants. For multi-indices $\alpha,\beta$, with $|\beta|\le4$, differentiation under the integral gives
\[
\partial_\lambda^\alpha\partial_\theta^\beta Z_T(\lambda,\theta)
=\int_{\cX} T(x)^\alpha e^{\lambda^\top T(x)}\partial_\theta^\beta p_\theta(x)\,dx.
\]
The right-hand side is uniformly bounded for each fixed $\alpha,\beta$ by the model and encoder assumptions. Differentiation under the integral is justified by the same integrable bound, since $\cX$ is compact. As $\Lambda_T=\log Z_T$, the mixed derivatives of $\Lambda_T$ of these orders are bounded as well.

The implicit function theorem applies to $\nabla_\lambda\Lambda_T(\lambda,\theta)-t=0$ because the derivative with respect to $\lambda$ is the tilted covariance, whose inverse has norm at most $c_V^{-1}$. In particular,
\[
{\nabla_t}\lambda_T=V_T^{-1},\quad
{\nabla_\theta}\lambda_T=-V_T^{-1}{\nabla^2_{\lambda\theta}}\Lambda_T.
\]
Repeated differentiation expresses each higher derivative of $\lambda_T$ through order four in terms of $V_T^{-1}$, derivatives of $\Lambda_T$ and lower derivatives of $\lambda_T$. Induction gives common bounds for all these derivatives. Substituting into the representation of $I_T$ and into $V_T={\nabla^2_{\lambda\lambda}}\Lambda_T$ gives the stated derivative bounds for $I_T$ and $\log\det V_T$, using the positive lower bound on $V_T$ for the latter. The implicit function theorem applies on a neighborhood of each point, including boundary parameters via the open model domain. No smoothness of the boundary of $\cX$ or derivatives of $p_\theta$ with respect to $x$ are needed.
\end{proof}

\subsection{The saddlepoint approximation}\label{sec:primitive}

Although $T(X)$ may not have a density on its effective feature space, the analyticity assumption implies that a sufficiently high convolution of its distribution does. We first establish the Fourier bounds needed for inversion and then apply a standard tilted Fourier expansion. These arguments are for fixed $q$. Bounds with explicit dependence on $q$ are developed in \Cref{app:score-smoothness-details,app:v3-fourier}.

\begin{lemma}[Fourier regularity]\label{lem:fourier-regularity}\label{app:fourier-regularity}
Under \Cref{ass:model,ass:encoder}, for every positive-rank effective encoder let
$\chi_{T,\theta,\lambda}(u)=\E_{\theta,\lambda}[e^{iu^\top T(X)}]$.
There are an integer $n_0$, a constant $C<\infty$ and, for every $\varepsilon>0$, a constant $\varrho_\varepsilon<1$, uniform over the class, $\theta\in \supp(\Pi)$ and $\|\lambda\|\le\bar\lambda_q$, such that
\begin{equation}\label{eq:uniform-fourier-integrability}
\int_{\R^d}|\chi_{T,\theta,\lambda}(u)|^{2n_0}\,du\le C,
\quad
\sup_{\|u\|\ge\varepsilon}|\chi_{T,\theta,\lambda}(u)|\le\varrho_\varepsilon.
\end{equation}
These bounds also hold for the centered, standardized variables
$V_T(t,\theta)^{-1/2}\{T(X)-t\}$.
\end{lemma}

\begin{proof}
Fix a positive rank $d$. Let $\mathcal Z_d$ be the compact set of encoders and orthonormal frames from \Cref{lem:effective-reduction}, and let $\mathcal F_d=\{T_\zeta:\zeta\in\mathcal Z_d\}$ be the corresponding effective encoder class. We establish the bounds for this class and then take the maximum over the finitely many positive ranks.

\smallskip\noindent {\bf Step 1: Oscillatory integral bound.}
We first show that for each $h\in C_c^\infty(U_X)$ there exist $C_h<\infty$ and $\beta>0$ such that
\begin{equation}\label{eq:uniform-vdc-proof}
\sup_{T\in\mathcal F_d}\left|\int_{U_X}e^{iu^\top T(x)}h(x)\,dx\right|
\le C_h(1+\|u\|)^{-\beta}.
\end{equation}
Let $K$ be a compact neighborhood of $\operatorname{supp}(h)$ contained in $U_X$. For every $\zeta\in\mathcal Z_d$, unit vector $a\in\R^d$, and $x\in K$, some positive-order derivative of the real analytic function $a^\top T_\zeta$ at $x$ must be nonzero. Otherwise its Taylor series at $x$ would be constant in a neighborhood of $x$, and by analyticity and connectedness of $U_X$ it would be constant on $U_X$. This contradicts
$a^\top\Sigma_{T_\zeta}(\theta)a\ge c_{\Sigma,q}$.

For each triple $(\zeta,a,x)$ choose a nonzero partial derivative $\partial^{\alpha}_x(a^\top T_\zeta)(x)$ with $|\alpha|\ge1$. Joint continuity provides a product neighborhood of the triple on which the absolute value of that derivative is bounded below by a positive constant. A finite subcover of $\mathcal Z_d\times\mathbb S^{d-1}\times K$ gives an integer $d_0$ and a constant $c>0$ such that
\[
\inf_{\substack{\zeta\in\mathcal Z_d,\ \|a\|=1,\ x\in K}}
\max_{1\le|\alpha|\le d_0}|\partial_x^\alpha(a^\top T_\zeta)(x)|\ge c.
\]
{We denote the $j$th derivative of $f$ at $x$ applied to directions $v_1,\ldots,v_j$ by $\nabla^j f(x)[v_1,\ldots,v_j]$ and set $\nabla^0 f=f$.}
For each order $1\le j\le d_0$, the map $v\mapsto {\nabla_x^j}(a^\top T_\zeta)(x)[v,\ldots,v]$ is a homogeneous polynomial of degree $j$. Its coefficients determine the symmetric derivative tensor by polarization. A finite set of unit directions can be chosen so that evaluation on those directions determines every such polynomial; equivalence of norms in this finite-dimensional space then bounds the largest tensor entry by a constant times the maximum of these directional evaluations. Taking the union of the finite direction sets gives a finite collection $\mathcal V$ and $c_1>0$ with
\[
\max_{\substack{v\in\mathcal V\\1\le j\le d_0}}
|{\nabla_x^j(a^\top T_\zeta)(x)[v,\ldots,v]}|\ge c_1
\]
uniformly in the same triples.

Uniform continuity of the finitely many directional derivatives on the compact parameter and spatial sets gives a radius $r_h>0$ independent of $(\zeta,a)$. Whenever a derivative is at least $c_1$ in absolute value at a point of $\operatorname{supp}(h)$, it is at least $c_1/2$ throughout the ball of radius $r_h$ about that point. The radius can be decreased so these balls lie in $K$. Choose a finite cover of $\operatorname{supp}(h)$ by such balls with centers $x_l$, and a smooth partition of unity subordinate to the cover. Write $h=\sum_{l=1}^J h_l$, where each $h_l$ is compactly supported in the corresponding ball. For each $(\zeta,a,l)$ choose a direction $v_l$ and order $j_l\le d_0$ for which the lower bound holds at $x_l$ and hence throughout that ball.

For $u=\|u\|a$, rotate the coordinates so that $v_l$ is the first coordinate direction, keeping the other coordinates fixed. The one-dimensional phase along that direction has a derivative of order $j_l$ bounded away from zero on the intersection with the ball, which is an interval. When $j_l\ge2$, the one-dimensional van der Corput estimate bounds the integral along this interval by $C\|u\|^{-1/j_l}$ times the sum of the supremum norm of the amplitude and the integral of its first derivative. When $j_l=1$, integration by parts yields the same bound with exponent one: the reciprocal of the phase derivative and its derivative are bounded using the first-derivative lower bound and the common second-derivative upper bound. Boundary terms vanish for the compactly supported amplitudes. The spatial projection of each ball is bounded, so Fubini's theorem gives
\[
\left|\int_{U_X}e^{iu^\top T_\zeta(x)}h_l(x)\,dx\right|
\le C_l\|u\|^{-1/j_l},\quad \|u\|\ge1.
\]
These bounds are uniform in the encoder and frequency direction because the cover and amplitudes are fixed, the directions are taken from a finite set, and all the required derivative bounds are uniform. Summing over $l$ proves \eqref{eq:uniform-vdc-proof} with $\beta=1/d_0$; the case $\|u\|<1$ follows by bounding the integral by $\|h\|_{L_1}$. See \citet[Chapter VIII]{stein1993harmonic} for the one-dimensional oscillatory-integral estimates.

\smallskip\noindent {\bf Step 2: Fourier integrability.}
The tilted observation densities need not be smooth in $x$. Instead, we dominate them by a smooth reference density to which \eqref{eq:uniform-vdc-proof} applies.

Choose a smooth probability density $h_0\in C_c^\infty(U_X)$ satisfying $\inf_{x\in \cX}h_0(x)>0$. Let $\nu_T$ denote the distribution of $T(Z)$ for $Z\sim h_0$, with characteristic function $\widehat\nu_T$. By \eqref{eq:uniform-vdc-proof},
\[
|\widehat\nu_T(u)|
\le C(1+\|u\|)^{-\beta}.
\]
Choose an integer $n_0$ with $n_0\beta>d$. Then
\[
\sup_{T\in\mathcal F_d}
\int_{\R^d}|\widehat\nu_T(u)|^{n_0}\,du
\le C^{n_0}\int_{\R^d}
(1+\|u\|)^{-n_0\beta}\,du<\infty.
\]
Therefore, {the Fourier inversion theorem} shows that the $n_0$-fold convolution $\nu_T^{*n_0}$ has a bounded density $f_{T,n_0}$ satisfying
\[
\sup_{T\in\mathcal F_d}
\|f_{T,n_0}\|_\infty<\infty.
\]

For $\theta\in \supp(\Pi)$ and $\|\lambda\|\le \bar\lambda_q$, the tilted observation density is
\[
p_{T,\theta,\lambda}(x)
=e^{\lambda^\top T(x)-\Lambda_T(\lambda,\theta)}
p_\theta(x).
\]
Since the tilted densities are uniformly bounded above and $h_0$ is bounded away from zero on $\cX$, there exists $C_0<\infty$ such that $p_{T,\theta,\lambda}\le C_0h_0$. Consequently, if $Q_{T,\theta,\lambda}$ denotes the tilted distribution of $T(X)$, then
\[
Q_{T,\theta,\lambda}^{*n_0}
\le C_0^{n_0}\nu_T^{*n_0}.
\]
Hence $Q_{T,\theta,\lambda}^{*n_0}$ has a density $g_{T,\theta,\lambda,n_0}$ with uniformly bounded $L^\infty$ norm.

Denote
\[
\chi_{T,\theta,\lambda}(u)
=\E_{\theta,\lambda}[e^{iu^\top T(X)}],
\]
then Plancherel's theorem gives
\[
\int_{\R^d}
|\chi_{T,\theta,\lambda}(u)|^{2n_0}\,du =(2\pi)^d\int_{\R^d} g_{T,\theta,\lambda,n_0}(z)^2\,dz \le(2\pi)^d
\|g_{T,\theta,\lambda,n_0}\|_\infty \le C.
\]
Therefore, the Fourier integrability condition holds uniformly over $T\in\mathcal F_d$, $\theta\in \supp(\Pi)$, and $\|\lambda\|\le \bar\lambda_q$, with $\xi=2n_0$.

\smallskip\noindent {\bf Step 3: Uniform Cram\'er condition.}
First, for every $T\in\mathcal F_d$, $\theta\in \supp(\Pi)$, $\|\lambda\|\le \bar\lambda_q$, and $u\ne0$, we have
\[
|\chi_{T,\theta,\lambda}(u)|<1.
\]
Indeed, equality would imply that $u^\top T(X)$ is supported on a translate of $2\pi\mathbb Z$. Its $n_0$-fold convolution would then be supported on a countable union of hyperplanes, contradicting the existence of a Lebesgue density established in Step 2.

To establish uniform decay at infinity, consider the tilted densities
\[
\{p_{T_\zeta,\theta,\lambda}:
\zeta\in \mathcal Z_d,\ \theta\in \supp(\Pi),\ \|\lambda\|\le \bar\lambda_q\}
\]
form a compact subset of $L^1(U_X)$, because their parameterization is jointly continuous in $L^1$ on a compact set. Hence, for any $\tau>0$, there exist finitely many $\tilde h_1,\ldots,\tilde h_J\in C_c^\infty(U_X)$ such that, for every $(\zeta,\theta,\lambda)$, some $j\in\{1,\ldots,J\}$ satisfies
\[
\|p_{T_\zeta,\theta,\lambda}-\tilde h_j\|_{L^1}<\tau.
\]
Using the triangle inequality and \eqref{eq:uniform-vdc-proof}, we obtain
\begin{align*}
|\chi_{T_\zeta,\theta,\lambda}(u)|
\le&
\left|\int_{U_X}
e^{iu^\top T_\zeta(x)}\tilde h_j(x)\,dx\right| +\|p_{T_\zeta,\theta,\lambda}-\tilde h_j\|_{L^1}\\
\le&
C_{\tilde h_j}(1+\|u\|)^{-\beta_j}+\tau,
\end{align*}
where $C_{\tilde h_j}$ and $\beta_j>0$ are independent of $\zeta,\theta,\lambda$. Since there are finitely many $\tilde h_j$, letting $\|u\|\to\infty$ and then $\tau\to0$ gives
\[
\sup_{\substack{\zeta\in \mathcal Z_d,\ \theta\in \supp(\Pi)\\
\|\lambda\|\le \bar\lambda_q}} |\chi_{T_\zeta,\theta,\lambda}(u)| \rightarrow0 \quad\text{as }\|u\|\to\infty.
\]

Now fix $\varepsilon>0$. The uniform decay above gives a common $R_\varepsilon>\varepsilon$ such that
\[
\sup_{\substack{\zeta\in \mathcal Z_d,\ \theta\in \supp(\Pi)\\
\|\lambda\|\le \bar\lambda_q,\ \|u\|\ge R_\varepsilon}} |\chi_{T_\zeta,\theta,\lambda}(u)| \le\frac12.
\]
By continuity and compactness of the parameter space and $\{u:\varepsilon\le\|u\|\le R_\varepsilon\}$, the pointwise bound $|\chi_{T,\theta,\lambda}(u)|<1$ implies
\[
\sup_{\substack{T\in\mathcal F_d,\
\theta\in \supp(\Pi),\ \|\lambda\|\le \bar\lambda_q\\
\varepsilon\le\|u\|\le R_\varepsilon}} |\chi_{T,\theta,\lambda}(u)|<1.
\]
Combining this with the bound for $\|u\|\ge R_\varepsilon$, we obtain
\begin{equation*}
\sup_{\substack{T\in\mathcal F_d,\
\theta\in \supp(\Pi)\\
\|\lambda\|\le \bar\lambda_q,\ \|u\|\ge\varepsilon}} |\chi_{T,\theta,\lambda}(u)| \le\varrho_\varepsilon<1.
\end{equation*}

\smallskip\noindent {\bf Step 4: Standardization.}
Centering and standardization preserve both bounds in \eqref{eq:uniform-fourier-integrability}.

For the saddlepoint tilt, define
\[
V_T(t,\theta)=\nabla_{\lambda\lambda}^2\Lambda_T
\{\lambda_T(t,\theta),\theta\},\quad Z_{T,t,\theta} =V_T(t,\theta)^{-1/2}\{T(X)-t\}.
\]
By \eqref{eq:uniform-tilted-covariance},
\[
c_VI_d\preceq V_T(t,\theta)\preceq C_VI_d.
\]

Let $\varphi_{T,t,\theta}$ denote the characteristic function of $Z_{T,t,\theta}$, then we have
\[
|\varphi_{T,t,\theta}(u)|
=
\left|
\chi_{T,\theta,\lambda_T(t,\theta)} \bigl(V_T(t,\theta)^{-1/2}u\bigr) \right|.
\]
By the change of variables $v=V_T(t,\theta)^{-1/2}u$ and \eqref{eq:uniform-fourier-integrability}, we obtain
\[
\int_{\R^d}
|\varphi_{T,t,\theta}(u)|^{2n_0}\,du \le C\,\det\{V_T(t,\theta)\}^{1/2} \le C C_V^{d/2}.
\]
Moreover, if $\|u\|\ge\varepsilon$, then
\[
\|V_T(t,\theta)^{-1/2}u\|
\ge\frac{\varepsilon}{\sqrt{C_V}}.
\]
Thus \eqref{eq:uniform-fourier-integrability} gives
\[
\sup_{\substack{T\in\mathcal F_d,\
\theta\in \supp(\Pi),\ t\in\cK_T^{\mathrm{sp}}\\
\|u\|\ge\varepsilon}} |\varphi_{T,t,\theta}(u)| \le\varrho_{\varepsilon/\sqrt{C_V}}<1.
\]

To obtain bounds uniform over all positive ranks, take the maximum of the convolution orders $n_0$ and of the integral and Cram\'er bounds over the finitely many rank strata. Increasing the convolution order can only decrease the integrals, since characteristic functions have modulus at most one.
\end{proof}

\begin{lemma}[Saddlepoint approximation for a family]\label{lem:primitive-saddlepoint}\label{app:primitive-saddlepoint}
Consider a family for which the saddlepoint equation has a solution, and the resulting $d$-dimensional tilted laws have uniformly bounded fourth moments after centering and standardization, uniformly positive definite tilted covariance, and uniformly bounded tilts. Suppose their standardized characteristic functions $\varphi$ satisfy, for some $\xi\ge1$,
\[
\int|\varphi(u)|^\xi\,du\le C_\xi,
\quad \sup_{\|u\|\ge\varepsilon}|\varphi(u)|\le\varrho_\varepsilon<1
\quad(\varepsilon>0).
\]
Then, uniformly over the family for all sufficiently large $k$,
\begin{equation}\label{eq:saddlepoint-family}
p_{k,T}(t\mid\theta)
=\left(\frac{k}{2\pi}\right)^{d/2}\det\{V_T(t,\theta)\}^{-1/2}
e^{-kI_T(t,\theta)}\{1+O(k^{-1})\}.
\end{equation}
The density is continuous at $t$.
\end{lemma}

\begin{proof}
Fix a member of the family and abbreviate the saddlepoint and tilted covariance by $\lambda$ and $V$. The tilted density of the sample of size $k$, relative to the original sample distribution, is
\[
\exp\{k\lambda^\top\overline T_k-k\Lambda_T(\lambda,\theta)\}.
\]
This density ratio depends on the data only through $\overline T_k$, and is therefore also the Radon--Nikodym derivative of the corresponding summary distributions. At $\overline T_k=t$, its reciprocal equals $e^{-kI_T(t,\theta)}$. Under the tilted law the variable
\[
Z_k=k^{-1/2}\sum_{i=1}^k V^{-1/2}\{T(X_i)-t\}
=\sqrt{k}V^{-1/2}(\overline T_k-t)
\]
has mean zero and identity covariance. Denote its density by $f_k$. The Jacobian of the affine transformation from $\overline T_k$ to $Z_k$ equals $k^{d/2}\det(V)^{-1/2}$. Consequently the density of the original summary at $t$ satisfies
\[
p_{k,T}(t\mid\theta)=e^{-kI_T(t,\theta)}k^{d/2}\det(V)^{-1/2}f_k(0).
\]
The characteristic function of $Z_k$ is $\varphi(u/\sqrt k)^k$. It is integrable for $k\ge\xi$, since $|\varphi|\le1$ and the assumed integrability bound is preserved by scaling. {The Fourier inversion theorem} gives a continuous density and yields
\[
f_k(0)=(2\pi)^{-d}\int\varphi(u/\sqrt{k})^k\,du.
\]
To approximate $f_k(0)$, write $Z$ for a single standardized summand and $\kappa_3$ for its cubic cumulant form. The uniform fourth moment and centering give, by the Taylor expansion of the complex exponential,
\[
\varphi(v)=1-\frac{\|v\|^2}{2}+\frac{\E[(iv^\top Z)^3]}6+O(\|v\|^4).
\]
The remainder is uniform over the family, being bounded by $\E[|v^\top Z|^4]/24$. On a sufficiently small common ball about zero, $\varphi$ lies in a disk centered at one not containing zero, so the continuous logarithm with value zero at the origin is well-defined. Using $\log(1+w)=w+O(|w|^2)$ there gives
\[
\log\varphi(v)=-\frac{\|v\|^2}{2}+\frac{\kappa_3(iv)}6+O(\|v\|^4).
\]
Substituting $v=u/\sqrt k$ gives a common $\epsilon>0$ such that
\[
\left|\varphi(u/\sqrt{k})^k-e^{-\|u\|^2/2}
\left\{1+\frac{\kappa_3(iu)}{6\sqrt{k}}\right\}\right|
\le\frac Ck e^{-\|u\|^2/4}(\|u\|^4+\|u\|^6),
\quad \|u\|\le\epsilon\sqrt{k}.
\]
To see this, write $k\log\varphi(u/\sqrt k)=-\|u\|^2/2+iA_k(u)+B_k(u)$, where $|A_k(u)|\le C\|u\|^3/\sqrt k$ and $|B_k(u)|\le C\|u\|^4/k$. Decrease $\epsilon$ so that $|B_k(u)|\le\|u\|^2/4$ on the stated ball. Then
\[
|e^{iA_k+B_k}-1-iA_k|\le |B_k|e^{|B_k|}+A_k^2/2.
\]
Multiplication by $e^{-\|u\|^2/2}$ gives the displayed bound. The integral of the right-hand side over $\R^d$ is at most $C/k$, since $d$ is fixed and the Gaussian moments are finite. The cubic term is odd in $u$ and integrates to zero on the centered ball. The Gaussian integral over the ball differs from $(2\pi)^{d/2}$ by an exponentially small quantity. Outside this ball, use the substitution $v=u/\sqrt k$ and split $|\varphi(v)|^k$ into powers $k-\xi$ and $\xi$. By the uniform Cram\'er and integrability bounds,
\[
\int_{\|u\|>\epsilon\sqrt{k}}|\varphi(u/\sqrt{k})|^k\,du
\le k^{d/2}\varrho_\epsilon^{\,k-\xi}C_\xi=o(k^{-1}).
\]
Thus $f_k(0)=(2\pi)^{-d/2}\{1+O(k^{-1})\}$, proving \eqref{eq:saddlepoint-family}. See also \citet{jensen1995saddlepoint}.
\end{proof}

\begin{lemma}[Saddlepoint approximation for the summary likelihood]\label{lem:saddlepoint}\label{lem:low-risk-uniform-saddlepoint}
Under \Cref{ass:model,ass:encoder}, let
$a_T(t,\theta)=\det\{V_T(t,\theta)\}^{-1/2}$ in effective coordinates. For every positive-rank encoder, $t\in\cK_T^{\mathrm{sp}}$, $\theta\in \supp(\Pi)$ and all sufficiently large $k$,
\begin{equation}
\label{eq:saddlepoint-form}
\begin{gathered}
p_{k,T}(t\mid\theta)=\left(\frac{k}{2\pi}\right)^{d_T/2} a_T(t,\theta)e^{-kI_T(t,\theta)}\{1+r_{k,T}(t,\theta)\},\\
\sup_{T,t,\theta}|r_{k,T}(t,\theta)|\le C_q/k.
\end{gathered}
\end{equation}
The amplitude is bounded above and away from zero, and is Lipschitz in $\theta$, uniformly over the class.
\end{lemma}

\begin{proof}\label{app:proof-saddlepoint}
Apply \Cref{lem:primitive-saddlepoint} using \Cref{lem:tilting-geometry,lem:fourier-regularity}. Bounded encoders and the tilted covariance gap bound the standardized fourth moments. The amplitude bounds and its Lipschitz property follow from \Cref{lem:tilting-geometry}.
\end{proof}

\begin{remark}[Comparison with a central Edgeworth expansion]\label{rem:edgeworth-comparison}
In effective coordinates, a central Edgeworth expansion takes the form
\[
\begin{aligned}
p_{m,T}(t\mid\theta)
={}&\left(\frac m{2\pi}\right)^{d_T/2}
\det\{\Sigma_T(\theta)\}^{-1/2}e^{-mI_T^{\mathrm G}(t,\theta)}\\
&\times\left\{1+\frac{P_{1,T}(z;\theta)}{\sqrt m}
+\frac{P_{2,T}(z;\theta)}m+R^E_{m,T}(t,\theta)\right\},
\end{aligned}
\]
where $I_T^{\mathrm G}(t,\theta)=\tfrac12\{t-\mu_T(\theta)\}^\top\Sigma_T(\theta)^{-1}\{t-\mu_T(\theta)\}$ and $z=\sqrt m\,\Sigma_T(\theta)^{-1/2}\{t-\mu_T(\theta)\}$. The polynomials depend on the cumulants of the standardized features; see \citet{kolassa2006series}. The first correction is generally of order $m^{-1/2}$ in the central region, but the error after retaining further terms may be smaller. The usual central expansion does not by itself give uniform relative control when $t$ is far from $\mu_T(\theta)$. For fixed $q$, the saddlepoint form uses the exact Cram\'er rate and controls the full parameter integral uniformly. For growing $q$, \Cref{lem:growing-posterior-expansion} instead localizes the exact posterior first and only then uses a local likelihood approximation.
\end{remark}

\subsection{The minimum-divergence map}\label{app:cramer-geometry}

The rate function is the least $\operatorname{KL}(Q,P_\vartheta)$ among distributions $Q$ satisfying $\E_Q[T]=t$; the exponentially tilted law attains this minimum. Indeed,
$\operatorname{KL}(Q,P_\vartheta)=\operatorname{KL}(Q,P_{\vartheta,\lambda_T})+I_T(t,\vartheta)$ whenever $Q$ has that mean. Thus minimizing $I_T(t,\vartheta)$ over $\vartheta$ gives the minimum-divergence map $\gamma_T$. The following derivatives explain its relation to optimally weighted GMM.

\begin{lemma}[Derivatives of the Cram\'er rate]\label{lem:cramer-derivatives}
{Suppose \Cref{ass:prior-tail,ass:model,ass:encoder} hold and fix $\theta\in\supp(\Pi)$. At} $(t,\vartheta)=\{\mu_T(\theta),\theta\}$,
\begin{equation*}
\nabla^2_{tt}I_T=\Sigma_T(\theta)^\dagger,\quad
\nabla^2_{\vartheta t}I_T=-G_T(\theta)^\top\Sigma_T(\theta)^\dagger,\quad
\nabla^2_{\vartheta\vartheta}I_T=J_T(\theta).
\end{equation*}
Summary derivatives are taken on the effective subspace.
\end{lemma}

\begin{proof}
The envelope identities are $\nabla_tI_T=\lambda_T$ and
$\nabla_\vartheta I_T=-\nabla_\vartheta\Lambda_T(\lambda_T,\vartheta)$.
Implicit differentiation of $\nabla_\lambda\Lambda_T(\lambda_T,\vartheta)=t$ gives
${\nabla_t}\lambda_T=V_T^{-1}$ and
${\nabla_\vartheta}\lambda_T=-V_T^{-1}{\nabla^2_{\lambda\vartheta}}\Lambda_T$.
{On $\supp(\Pi)$, we have $\Lambda_T(0,\vartheta)=0$ and $\nabla_\lambda\Lambda_T(0,\vartheta)=\mu_T(\vartheta)$. We differentiate these identities in the interior of $\supp(\Pi)$ and extend the resulting identities to the boundary by continuity under \Cref{ass:prior-tail,ass:model}.} At $(t,\vartheta)=(\mu_T(\theta),\theta)$, the tilt is zero, $V_T=\Sigma_T(\theta)$, and ${\nabla^2_{\lambda\vartheta}}\Lambda_T(0,\theta)={\nabla_\theta}\mu_T(\theta)=G_T(\theta)$. Differentiating the envelope identities gives
\[
{\nabla^2_{tt}I_T}=V_T^{-1},\quad {\nabla^2_{\vartheta t}I_T}=-{\nabla^2_{\vartheta\lambda}\Lambda_T}V_T^{-1},
\]
where all derivatives of $\Lambda_T$ are evaluated at $(\lambda_T(t,\vartheta),\vartheta)$. Differentiating the parameter envelope identity once more, including the derivative of $\lambda_T$ with respect to $\vartheta$, gives
\[
{\nabla^2_{\vartheta\vartheta}I_T}=-{\nabla^2_{\vartheta\vartheta}\Lambda_T}+{\nabla^2_{\vartheta\lambda}\Lambda_T}V_T^{-1}{\nabla^2_{\lambda\vartheta}\Lambda_T}.
\]
{Since $\nabla^2_{\vartheta\vartheta}\Lambda_T(0,\theta)=0$,} the first term vanishes at the mean, leaving $G_T^\top\Sigma_T^{-1}G_T$. The first two Hessian blocks are $\Sigma_T^{-1}$ and $-G_T^\top\Sigma_T^{-1}$ at the mean. These identities hold in effective coordinates; lifting the summary derivatives to the ambient space by \Cref{lem:effective-reduction} replaces $\Sigma_T^{-1}$ by $\Sigma_T^\dagger$ and leaves the parameter Hessian unchanged.
\end{proof}

\begin{lemma}[Geometry of the minimum-divergence map]\label{lem:min-divergence-geometry}
Suppose \Cref{ass:prior-tail,ass:model,ass:encoder} hold. Fix $c_\mu>0$, set
\[
A_q=4B_q,\quad C_\gamma=\frac{1+B_q/\sqrt{c_V}}{c_\mu},\quad
c_H=\frac{c_\mu^2}{2B_q^2},
\]
and
\[
\cK_{T,m}^{\mathrm{loc}}=\{t:\operatorname{dist}(t,\mu_T(\Theta_m))\le A_qa_m\}.
\]
It suffices to choose $D$ in \eqref{eq:fixed-evaluation-region} so that
\begin{equation}\label{eq:D-threshold}
D>C_\gamma A_q+4/\sqrt{c_H}+1.
\end{equation}
Uniformly over $T\in\cT_q^{\mathrm{reg}}(c_\mu)$, for all sufficiently large $m$:
\begin{enumerate}[label=\textup{(\alph*)}]
\item $\cK_{T,m}^{\mathrm{loc}}\subset\cK_T^{\mathrm{sp}}$, and
\begin{equation*}
\sup_{\theta\in \supp(\Pi)}P_\theta\{\|\overline T_\ell-\mu_T(\theta)\|>A_qa_m\}\le \ell^{-4}\le m^{-4},\quad \ell\ge m.
\end{equation*}
\item Every global minimizer of $I_T(t,\cdot)$ over $\supp(\Pi)$ satisfies
\begin{equation*}
\|\gamma-\theta\|\le C_\gamma\|t-\mu_T(\theta)\|
\quad\text{if }\|t-\mu_T(\theta)\|\le{\eta_q}.
\end{equation*}
\item On $\cK_{T,m}^{\mathrm{loc}}$ the minimizer is unique and interior, with
\begin{equation}\label{eq:uniform-interior-ball-short}
\operatorname{dist}\{\gamma_T(t),\supp(\Pi)^c\}
\ge(D-C_\gamma A_q)a_m>\frac4{\sqrt{c_H}}\sqrt{\frac{\log k}{k}},\quad k\ge m.
\end{equation}
For every sufficiently small fixed $\delta>0$, there is a common $\varepsilon_\delta>0$ such that
\begin{equation}\label{eq:uniform-separation-short}
\inf_{\|\vartheta-\gamma_T(t)\|\ge\delta}
[I_T(t,\vartheta)-I_T\{t,\gamma_T(t)\}]\ge\varepsilon_\delta.
\end{equation}
\item $I_T$ has bounded mixed derivatives through order four. There is a fixed neighborhood of $(\mu_T(\theta),\theta)$ on which
\begin{equation*}
\nabla^2_{\vartheta\vartheta}I_T(t,\vartheta)\succeq c_HI_p.
\end{equation*}
The map $\gamma_T$ is $C^3$ on the localized region, through its implicit extension, and
\begin{equation*}
\begin{gathered}
\sup_{T,t}\sum_{j=1}^3\|\nabla^j\gamma_T(t)\|_{\op}\le C,\\
\gamma_T\{\mu_T(\theta)\}=\theta,\quad
\nabla\gamma_T\{\mu_T(\theta)\}=K_T(\theta),\quad \theta\in\Theta_m.
\end{gathered}
\end{equation*}
\end{enumerate}
\end{lemma}

\begin{proof}
For $\Delta_\ell=\overline T_\ell-\mu_T(\theta)$, $\E[\|\Delta_\ell\|]\le B_q/\sqrt\ell$.
Changing one observation changes $\|\Delta_\ell\|$ by at most $2B_q/\ell$. The bounded-differences inequality therefore gives
$P\{\|\Delta_\ell\|>B_q/\sqrt\ell+s\}\le e^{-\ell s^2/(2B_q^2)}$.
Taking the threshold $4B_q\sqrt{\log\ell/\ell}$ gives a bound $\ell^{-4}$ for large $\ell$. Since $a_m\ge a_\ell$ for $\ell\ge m\ge3$, this proves (a), without a coordinatewise union bound.

Two rate bounds give global localization:
\begin{equation}\label{eq:uniform-rate-bounds-short}
I_T(t,\vartheta)\ge\frac{\|t-\mu_T(\vartheta)\|^2}{2B_q^2},\quad
I_T(t,\theta)\le\frac{\|t-\mu_T(\theta)\|^2}{2c_V}
\quad\text{if }\|t-\mu_T(\theta)\|\le{\eta_q}.
\end{equation}
For the first inequality, Hoeffding's lemma applied to $\lambda^\top\{T(X)-\mu_T(\vartheta)\}$ gives
\[
\Lambda_T(\lambda,\vartheta)-\lambda^\top\mu_T(\vartheta)
\le\tfrac12 B_q^2\|\lambda\|^2.
\]
Inserting this bound into the defining supremum of $I_T$ and evaluating at $\lambda=B_q^{-2}\{t-\mu_T(\vartheta)\}$ proves the lower bound. For the upper bound, let $\lambda_*=\lambda_T(t,\theta)$. The covariance lower bound along the segment from $0$ to $\lambda_*$ gives
\[
\Lambda_T(\lambda_*,\theta)\ge\lambda_*^\top\mu_T(\theta)+\tfrac12c_V\|\lambda_*\|^2.
\]
Consequently
\begin{align*}
I_T(t,\theta)
&\le\lambda_*^\top\{t-\mu_T(\theta)\}-\tfrac12c_V\|\lambda_*\|^2\\
&\le\sup_{\lambda\in\R^d}\left[\lambda^\top\{t-\mu_T(\theta)\}-\tfrac12c_V\|\lambda\|^2\right]
=\frac{\|t-\mu_T(\theta)\|^2}{2c_V}.
\end{align*} Compactness of $\supp(\Pi)$ and continuity of the rate function give existence of a minimizer $\gamma$. Comparing its value with $I_T(t,\theta)$ gives
\[
\frac{\|t-\mu_T(\gamma)\|^2}{2B_q^2}\le I_T(t,\gamma)\le I_T(t,\theta)\le\frac{\|t-\mu_T(\theta)\|^2}{2c_V}.
\]
Consequently, mean separation and the triangle inequality give
\begin{align*}
c_\mu\|\gamma-\theta\|&\le\|\mu_T(\gamma)-\mu_T(\theta)\|\\
&\le\|t-\mu_T(\gamma)\|+\|t-\mu_T(\theta)\| \le(1+B_q/\sqrt{c_V})\|t-\mu_T(\theta)\|,
\end{align*}
which proves part (b).

At $(\mu_T(\theta),\theta)$ the parameter Hessian is $J_T(\theta)\succeq2c_HI_p$. The uniformly bounded third derivatives of $I_T$ preserve this bound with constant $c_H$ in a fixed neighborhood: if $(t,\vartheta)$ is sufficiently close to $(\mu_T(\theta),\theta)$, the operator norm of the difference between the two parameter Hessians is at most $c_H$. This comparison is taken on the local implicit extension of the rate to the open model domain. For a localized $t$, choose $\theta_0\in\Theta_m$ such that $\|t-\mu_T(\theta_0)\|\le A_qa_m$. By (b), every global minimizer lies in $\overline B(\theta_0,C_\gamma A_qa_m)$. This ball is contained in the interior of the support because
\[
\operatorname{dist}(\theta_0,\supp(\Pi)^c)\ge Da_m>C_\gamma A_qa_m.
\]
For large $m$, the rate Hessian is at least $c_HI_p$ throughout the ball by the uniform local derivative bounds. If two distinct minimizers existed, the line segment between them would lie in this ball, where strict convexity would force the rate at their midpoint to be smaller than the minimum. Hence the global minimizer is unique. Its distance from the complement of the support is bounded below by
$\operatorname{dist}(\theta_0,\supp(\Pi)^c)-\|\gamma_T(t)-\theta_0\|\ge(D-C_\gamma A_q)a_m$.
Since $\sqrt{\log k/k}\le a_m$ for $k\ge m\ge3$, \eqref{eq:D-threshold} yields \eqref{eq:uniform-interior-ball-short}.
If $\|\vartheta-\gamma_T(t)\|\ge\delta$, then $\|\vartheta-\theta_0\|\ge\delta/2$ for large $m$. Applying \eqref{eq:uniform-rate-bounds-short} and mean separation gives
\[
I_T(t,\vartheta)-I_T\{t,\gamma_T(t)\}
\ge\frac{(c_\mu\delta/2-A_qa_m)^2}{2B_q^2}
-\frac{A_q^2a_m^2}{2c_V}
\ge\frac{c_\mu^2\delta^2}{16B_q^2}.
\]
Finally, apply the implicit function theorem to $F(t,\gamma_T(t))=0$, where $F=\nabla_\vartheta I_T$. The first derivative satisfies
\[
{\nabla}\gamma_T(t)=-\{{\nabla_\vartheta} F(t,\gamma_T(t))\}^{-1}{\nabla_t}F(t,\gamma_T(t)).
\]
The inverse is uniformly bounded by $c_H^{-1}$, and the derivatives of $F$ are uniformly bounded through order three. For two unit summary directions $u,v$, differentiating $F(t,\gamma_T(t))=0$ twice gives
\begin{align*}
{\nabla_\vartheta} F\,{\nabla^2}\gamma_T[u,v]={}&-{\nabla_{tt}^2}F[u,v]-{\nabla_{t\vartheta}^2}F[u,{\nabla}\gamma_T v]\\
&-{\nabla_{t\vartheta}^2}F[v,{\nabla}\gamma_T u]-{\nabla_{\vartheta\vartheta}^2}F[{\nabla}\gamma_T u,{\nabla}\gamma_T v].
\end{align*}
Thus the second derivatives of $\gamma_T$ are uniformly bounded as well. Differentiating once more gives ${\nabla_\vartheta} F$ times ${\nabla^3}\gamma_T$ equal to a sum of products of derivatives of $F$ through order three and derivatives of $\gamma_T$ through order two. Each factor has already been bounded; multiplication by $({\nabla_\vartheta} F)^{-1}$ gives the third-derivative bound. To see that the local implicit solutions describe the globally defined map, note that the rate is continuous on $\cK_T^{\mathrm{sp}}\times \supp(\Pi)$ and $\supp(\Pi)$ is compact. If $t_j\to t$ within the localized region, any convergent subsequence of the minimizers has limit minimizing $I_T(t,\cdot)$ by passing to the limit in the minimizing inequality. Uniqueness at $t$ forces that limit to be $\gamma_T(t)$, proving continuity of the minimizer. Hence, in a sufficiently small neighborhood of each $t$, it agrees with the implicit solution. These solutions give the asserted derivatives throughout the localized region. At $t=\mu_T(\theta)$, the rate is zero at $\theta$, and mean separation makes $\theta$ the unique minimizer. Substituting the Hessian blocks of \Cref{lem:cramer-derivatives} into the first derivative formula yields ${\nabla}\gamma_T\{\mu_T(\theta)\}=K_T(\theta)$.
\end{proof}

The following consequence of \Cref{lem:min-divergence-geometry} summarizes the properties of $\gamma_T$ used in \Cref{sec:moment-geometry}.

\begin{lemma}[Existence and regularity of $\gamma_T$]\label{lem:gamma-regularity}
Suppose {\Cref{ass:prior-tail,ass:model,ass:encoder}} hold, $T$ is regular with separation constant $c_{\mu,T}>0$, and the constant $D$ in \eqref{eq:fixed-evaluation-region} is sufficiently large. Then, for all sufficiently large $m$ and uniformly over $t\in\cK_{T,m}^{\mathrm{loc}}$:
\begin{enumerate}[label=\textup{(\alph*)}]
\item The map $\vartheta\mapsto I_T(t,\vartheta)$ has a unique global minimizer over $\supp(\Pi)$, which lies in the interior of $\supp(\Pi)$. In particular, $\gamma_T(t)$ in \eqref{eq:gamma-def} is well defined and satisfies $\gamma_T\{\mu_T(\theta)\}=\theta$ for $\theta\in\Theta_m$.
\item The Hessian satisfies $\nabla_{\vartheta\vartheta}^2I_T(t,\vartheta)\succeq c_{H,T}I_p$ on a fixed neighborhood of $\gamma_T(t)$ for some $c_{H,T}>0$, and equals $J_T(\theta)$ at $t=\mu_T(\theta)$ and $\vartheta=\theta$.
\item The map $\gamma_T$ is $C^3$, with first and second derivatives bounded by constants depending only on the cumulant bounds, $c_{\mu,T}$, and $c_{\Sigma,q}$, hence common over encoders sharing the constant $c_{\mu,T}$.
\end{enumerate}
\end{lemma}

\begin{proof}
Apply \Cref{lem:min-divergence-geometry}(c)--(d) with separation constant $c_{\mu,T}$, and use \Cref{lem:cramer-derivatives} for the Hessian identity at the population mean. The choice of the interior margin $D$ is given in \eqref{eq:D-threshold}.
\end{proof}

\subsection{Laplace expansion of the population-optimal decoder}\label{app:laplace}

Throughout, we use the version of $g^\star_{m,T}$ defined by Bayes' formula wherever the marginal density of the summary is positive, and assign it a fixed value in $\supp(\Pi)$ elsewhere. {For sufficiently large $m$ in the fixed-dimensional setting, we take the continuous conditional densities supplied by Fourier inversion at zero tilt. These densities are jointly measurable in $(t,\theta)$, as follows by taking limits of probabilities of shrinking balls divided by their volumes. By \eqref{eq:saddlepoint-form}, the marginal density is strictly positive on $\cK_T^{\mathrm{sp}}$ for all sufficiently large $m$.} For a constant summary, the population-optimal decoder is simply the prior mean.

\begin{lemma}[Laplace expansion]\label{lem:laplace}
Under the conditions of \Cref{lem:min-divergence-geometry}, uniformly over the regular class,
\begin{equation}\label{eq:uniform-laplace-short}
\sup_{t\in\cK_{T,m}^{\mathrm{loc}}}\|g^\star_{k,T}(t)-\gamma_T(t)\|\le C/k,
\quad k\ge m.
\end{equation}
Consequently, after any bounded measurable extension of $\gamma_T$ outside the localized region,
\begin{equation}\label{eq:posterior-proxy-L2-proof}
\sup_{T\in\cT_q^{\mathrm{reg}}(c_\mu),\,\theta\in\Theta_m}
\E_\theta[\|g^\star_{k,T}(\overline T_\ell)-\gamma_T(\overline T_\ell)\|^2]
\le C(k^{-2}+\ell^{-4}),\quad k,\ell\ge m.
\end{equation}
\end{lemma}

\begin{proof}
All posterior integrals use the full training prior $\pi$. The saddlepoint representation is that of \Cref{lem:saddlepoint}, which applies because $\cK_{T,m}^{\mathrm{loc}}\subseteq\cK_T^{\mathrm{sp}}$.

Fix $T\in\cT_q^{\mathrm{reg}}(c_\mu)$, $k\ge m$ and $t\in\cK_{T,m}^{\mathrm{loc}}$, and write $\gamma=\gamma_T(t)$. Constants below do not depend on $T$, $t$, $k$ or $m$. Let $\alpha_T(t,\vartheta):=\pi(\vartheta)a_T(t,\vartheta)$. Substituting the saddlepoint form \eqref{eq:saddlepoint-form} into \eqref{eq:posterior-ratio} and cancelling the common factor $(k/2\pi)^{d_T/2}e^{-kI_T(t,\gamma)}$ gives, for each coordinate $j\in\{1,\ldots,p\}$,
\begin{equation}\label{eq:posterior-ratio-laplace}
g^\star_{k,T,j}(t)-\gamma_j
=\frac{\int_{\supp(\Pi)}N_{k,T}(\vartheta,t)\,d\vartheta}{\int_{\supp(\Pi)}D_{k,T}(\vartheta,t)\,d\vartheta},
\end{equation}
where, with $j$ fixed,
\[
\begin{aligned}
D_{k,T}(\vartheta,t)&:=\alpha_T(t,\vartheta)e^{-k[I_T(t,\vartheta)-I_T(t,\gamma)]}\{1+r_{k,T}(t,\vartheta)\},\\
N_{k,T}(\vartheta,t)&:=(\vartheta_j-\gamma_j)D_{k,T}(\vartheta,t).
\end{aligned}
\]
The derivative bounds in \Cref{lem:min-divergence-geometry}(d) give constants $C_I<\infty$ and $\delta>0$ such that
\begin{equation}\label{eq:m3_bound}
\sup_{\substack{t\in\cK_{T,m}^{\mathrm{loc}}\\\|\vartheta-\gamma_T(t)\|\le\delta}}\|\nabla_\vartheta^3 I_T(t,\vartheta)\|_{\mathrm{op}}\le C_I,
\end{equation}
and such that $H:=\nabla^2_{\vartheta\vartheta}I_T(t,\gamma)\succeq c_HI_p$. We take $\delta$ small enough that $C_I\delta/6\le c_H/4$, and recall that $R=4/\sqrt{c_H}$ and that $D$ satisfies \eqref{eq:D-threshold}, so that \eqref{eq:uniform-interior-ball-short} holds. Partition the parameter domain into
\[
\begin{aligned}
\mathcal A_1&=\{\vartheta\in \supp(\Pi):\|\vartheta-\gamma\|\le R\sqrt{\log k/k}\},\\
\mathcal A_2&=\{\vartheta\in \supp(\Pi):R\sqrt{\log k/k}<\|\vartheta-\gamma\|\le\delta\},\quad \mathcal A_3=\supp(\Pi)\setminus(\mathcal A_1\cup \mathcal A_2).
\end{aligned}
\]
By \eqref{eq:uniform-interior-ball-short}, $\mathcal A_1$ is a complete Euclidean ball in $\operatorname{int}(\supp(\Pi))$, so the local change of variables is not truncated by the parameter boundary.

Since $\gamma$ is an interior minimizer, $\nabla_\vartheta I_T(t,\gamma)=0$, and Taylor's theorem with \eqref{eq:m3_bound} gives, for $\|\vartheta-\gamma\|\le\delta$,
\begin{equation}
\label{eq:A1_taylor_I}
\begin{aligned}
&\Bigl|I_T(t,\vartheta)-I_T(t,\gamma)-\tfrac12(\vartheta-\gamma)^\top H(\vartheta-\gamma)\Bigr|\le\frac{C_I}{6}\|\vartheta-\gamma\|^3,\\
&I_T(t,\vartheta)-I_T(t,\gamma)\ge\frac{c_H}{4}\|\vartheta-\gamma\|^2 .
\end{aligned}
\end{equation}

\smallskip\noindent {\bf Integral over $\mathcal A_1$.} With the change of variables $v=\sqrt{k}(\vartheta-\gamma)$,
\begin{align*}
\int_{\mathcal A_1}D_{k,T}\,d\vartheta&=k^{-p/2}\int_{\|v\|\le R\sqrt{\log k}}w_k(v)\,dv,\\
\int_{\mathcal A_1}N_{k,T}\,d\vartheta&=k^{-p/2-1/2}\int_{\|v\|\le R\sqrt{\log k}}v_j\,w_k(v)\,dv,
\end{align*}
where $w_k(v):=D_{k,T}(\gamma+v/\sqrt k,t)$. The amplitude $\alpha_T(t,\cdot)$ is Lipschitz near $\gamma$, because $\pi$ is Lipschitz by \Cref{ass:prior-tail} and $a_T(t,\cdot)$ is continuously differentiable, and $|r_{k,T}|\le C/k$ by \eqref{eq:saddlepoint-form}. Together with \eqref{eq:A1_taylor_I} and the inequality $|e^{-x}-e^{-y}|\le|x-y|e^{-\min(x,y)}$, this gives, for $\|v\|\le R\sqrt{\log k}$,
\begin{equation}
\label{eq:A1_weight}
\bigl|w_k(v)-\alpha_T(t,\gamma)e^{-v^\top Hv/2}\bigr|
\le Ce^{-c_H\|v\|^2/4}\bigl\{k^{-1/2}(\|v\|+\|v\|^3)+k^{-1}\bigr\}.
\end{equation}
The leading weight $\alpha_T(t,\gamma)e^{-v^\top Hv/2}$ is even in $v$ and the integration ball is symmetric, so its integral against $v_j$ vanishes. Hence, by \eqref{eq:A1_weight},
\begin{equation}
\label{eq:res_A1_N}
\begin{aligned}
&\left|\int_{\mathcal A_1}N_{k,T}(\vartheta,t)\,d\vartheta\right|\\
&\quad\le Ck^{-p/2-1}\int_{\R^p}\|v\|e^{-c_H\|v\|^2/4}\bigl(\|v\|+\|v\|^3+k^{-1/2}\bigr)\,dv \le Ck^{-p/2-1}.
\end{aligned}
\end{equation}
For the denominator, $\alpha_T(t,\gamma)$ is bounded away from zero because $\pi$ and $a_T$ are, so \eqref{eq:A1_weight} gives $w_k(v)\ge c>0$ on $\|v\|\le1$ for all sufficiently large $k$, and
\begin{equation}\label{eq:res_A1_D}
\int_{\mathcal A_1}D_{k,T}(\vartheta,t)\,d\vartheta\ge ck^{-p/2}.
\end{equation}

\smallskip\noindent {\bf Integral over $\mathcal A_2$.} On $\mathcal A_2$ the quadratic lower bound in \eqref{eq:A1_taylor_I} holds, $|\vartheta_j-\gamma_j|\le\delta$, and $\alpha_T$ and $1+r_{k,T}$ are bounded. After the change of variables $v=\sqrt{k}(\vartheta-\gamma)$,
\begin{equation}
\label{eq:res_A2_D}
\begin{aligned}
&\left|\int_{\mathcal A_2}D_{k,T}(\vartheta,t)\,d\vartheta\right|+\left|\int_{\mathcal A_2}N_{k,T}(\vartheta,t)\,d\vartheta\right|\\
&\quad \le Ck^{-p/2}\int_{\|v\|>R\sqrt{\log k}}e^{-c_H\|v\|^2/4}\,dv \le Ck^{-p/2-2},
\end{aligned}
\end{equation}
because $R=4/\sqrt{c_H}$ makes the Gaussian tail $O(k^{-2})$.

\smallskip\noindent {\bf Integral over $\mathcal A_3$.} The global separation \eqref{eq:uniform-separation-short} in \Cref{lem:min-divergence-geometry}(c) gives $I_T(t,\vartheta)-I_T(t,\gamma)\ge\varepsilon_\delta>0$ when $\|\vartheta-\gamma\|>\delta$. The saddlepoint form holds for every $\vartheta\in \supp(\Pi)$, with bounded amplitude and bounded relative remainder, and $\supp(\Pi)$ is bounded, so
\begin{equation}\label{eq:res_A3_D}
\left|\int_{\mathcal A_3}D_{k,T}(\vartheta,t)\,d\vartheta\right|
+\left|\int_{\mathcal A_3}N_{k,T}(\vartheta,t)\,d\vartheta\right|\le Ce^{-k\varepsilon_\delta}.
\end{equation}

\smallskip\noindent {\bf Combining the three integrals.} By \eqref{eq:res_A1_N}, \eqref{eq:res_A2_D} and \eqref{eq:res_A3_D}, the numerator in \eqref{eq:posterior-ratio-laplace} is at most $Ck^{-p/2-1}$ in absolute value. By \eqref{eq:res_A1_D}, \eqref{eq:res_A2_D} and \eqref{eq:res_A3_D}, the denominator is at least $ck^{-p/2}$ for all sufficiently large $k$. Taking the ratio for each coordinate gives
\begin{equation}\label{eq:posterior-map-expansion}
\sup_{t\in\cK_{T,m}^{\mathrm{loc}}}\|g_{k,T}^\star(t)-\gamma_T(t)\|\le C/k,\quad k\ge m.
\end{equation}
The constant in \eqref{eq:posterior-map-expansion} does not depend on $T$, which proves \eqref{eq:uniform-laplace-short}. For \eqref{eq:posterior-proxy-L2-proof}, fix $\theta\in\Theta_m$. On the event $\{\|\overline T_\ell-\mu_T(\theta)\|\le A_qa_m\}$ the summary $\overline T_\ell$ lies in $\cK_{T,m}^{\mathrm{loc}}$ and \eqref{eq:uniform-laplace-short} applies. Its complement has probability at most $\ell^{-4}$ by \Cref{lem:min-divergence-geometry}(a), and there both $g^\star_{k,T}$ and the chosen extension of $\gamma_T$ are bounded.
\end{proof}

\subsection{Linearizations and risk expansions}\label{app:uniform-low-risk-transfer}

The preceding results give a common linearization for the population-optimal decoder and the optimally weighted GMM estimator. The following lemma records the corresponding mean squared error bounds, including the case where the decoder is evaluated at a different sample size.

\begin{lemma}[Uniform linearizations and risk expansions]\label{lem:uniform-expansions}
Under the conditions of \Cref{lem:min-divergence-geometry}, let $T\in\cT_q^{\mathrm{reg}}(c_\mu)$, $\theta\in\Theta_m$, $\Delta_\ell=\overline T_\ell-\mu_T(\theta)$ and
$E_\ell=\{\|\Delta_\ell\|\le A_qa_m\}$. Uniformly for $k,\ell\ge m$:
\begin{enumerate}[label=\textup{(\alph*)}]
\item On $E_\ell$,
\[
\begin{aligned}
\gamma_T(\overline T_\ell)&=\theta+K_T(\theta)\Delta_\ell+O(\|\Delta_\ell\|^2),\\
g^\star_{k,T}(\overline T_\ell)&=\theta+K_T(\theta)\Delta_\ell+O(\|\Delta_\ell\|^2+k^{-1}),\\
\widehat\theta^{\gmm}_{T,\ell}&=\theta+K_T(\theta)\Delta_\ell+O(\|\Delta_\ell\|^2).
\end{aligned}
\]
\item The risks satisfy
\begin{equation}\label{eq:uniform-risk-short}
\left|\E_\theta[\|g^\star_{k,T}(\overline T_\ell)-\theta\|^2]
-\frac{\tr\{J_T(\theta)^{-1}\}}\ell\right|
\le C\left(\ell^{-3/2}+\frac1{k\sqrt\ell}+k^{-2}+m^{-4}\right),
\end{equation}
\begin{equation}\label{eq:uniform-gmm-risk}
\left|\E_\theta[\|\widehat\theta^{\gmm}_{T,\ell}-\theta\|^2]
-\frac{\tr\{J_T(\theta)^{-1}\}}\ell\right|
\le C(\ell^{-3/2}+m^{-4}).
\end{equation}
\item The transfer distance satisfies
\begin{equation*}
\E_\theta[\|g^\star_{k,T}(\overline T_\ell)-\widehat\theta^{\gmm}_{T,\ell}\|^2]
\le C(k^{-2}+\ell^{-2}+m^{-4}).
\end{equation*}
\item If $m\le n=o(m^2)$, then for $(k,\ell)\in\{(m,m),(m,n),(n,n)\}$,
\begin{equation*}
\sup_T\left|\E_{\pi_m^{\mathrm{ev}}}[\|g^\star_{k,T}(\overline T_\ell)-\theta\|^2]
-A_m^{\mathrm{ev}}(T)/\ell\right|=o(\ell^{-1}).
\end{equation*}
\end{enumerate}
In \textup{(b)--(c)}, the terms $m^{-4}$ may be replaced by $\ell^{-4}$.
\end{lemma}

\begin{proof}
Taylor expansion of $\gamma_T$ and \Cref{lem:laplace} give the first two linearizations. For GMM, write $u=\widehat\theta^{\gmm}_{T,\ell}-\theta$ and $t=\overline T_\ell$. Since every residual lies in $E_T$, the covariance bounds and minimality give, for all $\theta\in \supp(\Pi)$ and every attainable $t$,
\begin{equation}\label{eq:gmm-location}
\|u\|\le\frac{1+B_q/\sqrt{c_{\Sigma,q}}}{c_\mu}\,\|t-\mu_T(\theta)\|.
\end{equation}
To verify \eqref{eq:gmm-location}, let $r(\vartheta)=t-\mu_T(\vartheta)$. In effective coordinates the objective at the minimizer is no larger than at $\theta$, so $B_q^{-2}\|r(\widehat\theta^{\gmm}_{T,\ell})\|^2\le c_{\Sigma,q}^{-1}\|\Delta_\ell\|^2$. Combine this with mean separation and the triangle inequality. On $E_\ell$ the minimizer is interior by \eqref{eq:D-threshold}, since $c_V\le c_{\Sigma,q}$. Write $W(\vartheta)=\Sigma_T(\vartheta)^{-1}$ in effective coordinates. The $j$th component of the first-order condition is
\[
0=-2\{\partial_j\mu_T(\theta+u)\}^\top W(\theta+u)r(\theta+u)
+r(\theta+u)^\top\{\partial_jW(\theta+u)\}r(\theta+u).
\]
Since $r(\theta+u)=\Delta_\ell-G_T(\theta)u+O(\|u\|^2)$, $G_T(\theta+u)=G_T(\theta)+O(\|u\|)$, and $W(\theta+u)=W(\theta)+O(\|u\|)$, substitution gives
\[
2J_T(\theta)u
=2G_T(\theta)^\top\Sigma_T(\theta)^\dagger\Delta_\ell
+O(\|u\|^2+\|u\|\,\|\Delta_\ell\|+\|\Delta_\ell\|^2).
\]
The lower bound for $J_T$ and \eqref{eq:gmm-location} prove the GMM linearization. Pseudoinverse derivatives cause no additional term: $E_T$ is independent of $\theta$, so these are ordinary inverse derivatives on that subspace.

For either estimator write its error as $K_T\Delta_\ell+\varrho$ on $E_\ell$, with
$\|\varrho\|\le C(\|\Delta_\ell\|^2+\varkappa)$, where $\varkappa=k^{-1}$ for the posterior mean and zero for GMM. The leading second moment is
$\E_\theta[\|K_T\Delta_\ell\|^2]=\tr(J_T^{-1})/\ell$.
Writing $e$ for the error of the corresponding estimator, we have the exact identity
\begin{align*}
\E_\theta[\|e\|^2]-\frac{\tr(J_T^{-1})}{\ell}
={}&\E_\theta[\mathbf1_{E_\ell}\{2\langle K_T\Delta_\ell,\varrho\rangle+\|\varrho\|^2\}]\\
&+\E_\theta[\mathbf1_{E_\ell^c}\{\|e\|^2-\|K_T\Delta_\ell\|^2\}].
\end{align*}
The fourth-moment bound implies
\[
\begin{gathered}
\E[\|\Delta_\ell\|^3]\le C\ell^{-3/2},\quad \E[\|\varrho\|^2\mathbf1_{E_\ell}]\le C(\ell^{-2}+\varkappa^2),\\
\E[\|\Delta_\ell\|\,\|\varrho\|\mathbf1_{E_\ell}]
\le C(\ell^{-3/2}+\varkappa\ell^{-1/2}).
\end{gathered}
\]
The GMM estimator and posterior mean are bounded, as is $K_T\Delta_\ell$ for fixed $q$. Thus the difference between their squared errors and the squared linear term on $E_\ell^c$ is bounded by a constant times $P_\theta(E_\ell^c)\le\ell^{-4}$. Combining the cross term, squared remainder and exceptional-event bound proves (b).

For (c), subtract the second and third expansions in part (a). On $E_\ell$, the common linear term cancels, so
\[
\|g^\star_{k,T}(\overline T_\ell)-\widehat\theta^{\gmm}_{T,\ell}\|^2\le C(\|\Delta_\ell\|^4+k^{-2}).
\]
On $E_\ell^c$ both estimators are bounded. Integration and the fourth-moment bound give $C(k^{-2}+\ell^{-2}+\ell^{-4})$.

For (d), integrate \eqref{eq:uniform-risk-short} over $\pi_m^{\mathrm{ev}}$. The error after multiplying by $\ell$ is bounded by
\[
C\left(\ell^{-1/2}+\frac{\sqrt\ell}{k}+\frac{\ell}{k^2}+\ell m^{-4}\right).
\]
Each term tends to zero for $(k,\ell)=(m,m),(m,n),(n,n)$ when $m\le n=o(m^2)$. The constants are independent of the encoder, so the convergence is uniform.
\end{proof}

\subsection{Bayes risk under the full prior}\label{app:prior-truncation}

{The risk expansions in \Cref{lem:uniform-expansions} hold on $\Theta_m$, while the population training risk averages over the full prior. The following lemma bounds the contribution of parameters outside $\Theta_m$ and gives an expansion for the Bayes risk under the full prior.}

\begin{lemma}[Prior truncation and full-prior risk]\label{lem:prior-truncation}
For a uniformly bounded encoder family with common mean-separation constant $c_\mu>0$,
\begin{equation}\label{eq:posterior-fourth-moment}
\sup_T\E_\pi[\|g^\star_{k,T}(\overline T_k)-\theta\|^4]\le Ck^{-2},
\end{equation}
and, for any measurable evaluation set $\Theta_m$,
\begin{equation}\label{eq:posterior-boundary-risk}
\sup_T\E_\pi\bigl[\mathbf1_{\{\theta\notin\Theta_m\}}
\|g^\star_{k,T}(\overline T_k)-\theta\|^2\bigr]
\le Ck^{-1}\sqrt{1-\Pi(\Theta_m)}.
\end{equation}
Under the additional conditions of \Cref{lem:uniform-expansions}, {with $\Theta_m$ as in \eqref{eq:fixed-evaluation-region}, we have}
\begin{equation}\label{eq:full-prior-bayes-expansion}
\sup_{T\in\cT_q^{\mathrm{reg}}(c_\mu)}
|m{\risk_m(g^\star_{m,T},T)}-A(T)|
\le C\{m^{-1/2}+1-\Pi(\Theta_m)\}.
\end{equation}
\end{lemma}

\begin{proof}
To prove \eqref{eq:posterior-fourth-moment}, let $\theta'$ be an independent copy of $\theta$ conditional on $\overline T_k$. Since $\E_\pi[\theta'\mid\theta,\overline T_k]=g^\star_{k,T}(\overline T_k)$, conditional Jensen's inequality and mean separation give
\[
\|g^\star_{k,T}(\overline T_k)-\theta\|_{L_4}\le\|\theta'-\theta\|_{L_4}\le c_\mu^{-1}\|\mu_T(\theta')-\mu_T(\theta)\|_{L_4}.
\]
The pairs $(\theta',\overline T_k)$ and $(\theta,\overline T_k)$ have the same distribution. Thus, by the triangle inequality and \eqref{eq:fourth-moment},
\[
\|\mu_T(\theta')-\mu_T(\theta)\|_{L_4}\le 2\|\overline T_k-\mu_T(\theta)\|_{L_4}\le Ck^{-1/2}
\]
uniformly in $T$. This proves \eqref{eq:posterior-fourth-moment}. By the Cauchy--Schwarz inequality,
\begin{align*}
&\E_\pi[\mathbf1_{\{\theta\notin\Theta_m\}}\|g^\star_{k,T}(\overline T_k)-\theta\|^2]\\
&\quad\le\{1-\Pi(\Theta_m)\}^{1/2}
 \{\E_\pi[\|g^\star_{k,T}(\overline T_k)-\theta\|^4]\}^{1/2} \le Ck^{-1}\{1-\Pi(\Theta_m)\}^{1/2},
\end{align*}
which proves \eqref{eq:posterior-boundary-risk}.

For the lower bound in \eqref{eq:full-prior-bayes-expansion}, we retain only the contribution of $\Theta_m$ to the Bayes risk. Applying \eqref{eq:uniform-risk-short} with $k=\ell=m$ and using the uniform bound on $\tr\{J_T(\theta)^{-1}\}$ from \Cref{lem:regular-moment-bounds}, we obtain
\begin{align*}
m\risk_m(g^\star_{m,T},T)
&\ge \int_{\Theta_m}\tr\{J_T(\theta)^{-1}\}\,d\Pi(\theta)-Cm^{-1/2}\\
&\ge A(T)-C\{m^{-1/2}+1-\Pi(\Theta_m)\}.
\end{align*}
For the upper bound, a direct application of \eqref{eq:posterior-boundary-risk} would introduce a term of order $\sqrt{1-\Pi(\Theta_m)}$ in the scaled risk. We obtain the sharper bound in \eqref{eq:full-prior-bayes-expansion} by comparing the full Bayes risk with the risk of the GMM estimator. Since $\widehat\theta^{\gmm}_{T,m}$ is a function of $\overline T_m$, Bayes optimality gives
\[
\risk_m(g^\star_{m,T},T)\le\E_\pi[\|\widehat\theta^{\gmm}_{T,m}-\theta\|^2].
\]
On $\Theta_m$, \eqref{eq:uniform-gmm-risk} gives the leading term and an error bounded by $Cm^{-3/2}$. {To control the risk on the remaining region, we use \eqref{eq:gmm-location} and \eqref{eq:fourth-moment}, which give}
\[
\sup_{\theta\in \supp(\Pi)}\E_\theta[\|\widehat\theta^{\gmm}_{T,m}-\theta\|^2]
\le C\sup_{\theta\in \supp(\Pi)}\E_\theta[\|\Delta_m\|^2]\le C/m.
\]
Splitting the full-prior GMM risk over the two parameter regions therefore yields
\begin{align*}
m{\risk_m(g^\star_{m,T},T)}
&\le\int_{\Theta_m}\tr\{J_T(\theta)^{-1}\}\,d\Pi(\theta)
  +Cm^{-1/2}+C\{1-\Pi(\Theta_m)\}\\
&\le A(T)+C\{m^{-1/2}+1-\Pi(\Theta_m)\}.
\end{align*}
This and the lower bound establish \eqref{eq:full-prior-bayes-expansion}.
\end{proof}

\section{Proofs of the Fixed-Dimensional Results}\label{app:proofs}

We first prove sample-size transfer for a fixed regular encoder using the expansions in \Cref{app:technical}. For the jointly learned encoder and decoder, we establish a population training-risk comparison and show that small risk implies regularity of the learned encoder. We then bound its GMM risk and the decoder error after transfer, and combine these bounds to prove \Cref{thm:root-risk-combination}. Throughout this section, $q$ is fixed and the constants are uniform over the relevant encoder and decoder classes and sample sizes.

\subsection{Proof of sample-size transfer to GMM}\label{app:proof-fixed-transfer}

\begin{proof}[Proof of \Cref{lem:fixed-summary-transfer}]
Apply the results of \Cref{app:technical} to the regular class with separation constant $c_{\mu,T}$. The existence, curvature, and smoothness assertions for $\gamma_T$ are established in \Cref{lem:gamma-regularity}. The interior margin in \eqref{eq:fixed-evaluation-region} is chosen using these common constants. \Cref{lem:laplace} gives
\[
\sup_{\theta\in\Theta_m}
\E_\theta[\|g^\star_{m,T}(\overline T_n)-\gamma_T(\overline T_n)\|^2]
\le C_Tm^{-2},\quad n\ge m.
\]
By \Cref{lem:uniform-expansions}, the local expansions of $\gamma_T(\overline T_n)$ and $\widehat\theta_{T,n}^{\gmm}$ have the same linear term
$K_T(\theta)\{\overline T_n-\mu_T(\theta)\}$,
where
$K_T=J_T^{-1}G_T^\top\Sigma_T^\dagger$,
and their quadratic remainders have squared expectation $O(n^{-2})$, apart from the negligible localization event. Consequently,
\[
\sup_{\theta\in\Theta_m}
\E_\theta[\|g^\star_{m,T}(\overline T_n)-\widehat\theta_{T,n}^{\gmm}\|^2]
\le C_T(m^{-2}+n^{-2}+m^{-4})\le3C_Tm^{-2}.
\]
Multiplication by $n$ proves the asymptotic equivalence when $n=o(m^2)$. The identity $K_T\Sigma_TK_T^\top=J_T^{-1}$ gives the leading covariance. All covariance inverses in the local calculation are taken in the effective coordinates established in \Cref{app:technical}.
\end{proof}

\subsection{Training-risk comparisons}\label{app:preliminaries}

\begin{lemma}[Training-risk comparison]\label{lem:training-risk-comparison}
Under \Cref{ass:decoder}(a)--(c), the population training guarantee \eqref{eq:population-training-guarantee} implies that, simultaneously for all $T\in\cT_q^{\mathrm{reg}}(c_{\mu,q})$,
\begin{equation}\label{eq:neural-excess-risk}
\risk_m(g^\star_{m,\That},\That)
\le \risk_m(\ghat,\That)
\le \risk_m(g^\star_{m,T},T)+\Delta_{N,m,q}^{\mathrm{train}}.
\end{equation}
If $\That\in\cT_q^{\mathrm{reg}}(c_{\mu,q})$, then
\begin{equation}\label{eq:decoder-training-guarantee}
{\|\ghat-g^\star_{m,\That}\|^2_{L_2(Q_{m,\That})}\le\Delta_{N,m,q}^{\mathrm{train}}.}
\end{equation}
\end{lemma}

\begin{proof}
Condition on training data satisfying \eqref{eq:population-training-guarantee}. The fitted pair is then fixed, and we evaluate its risk on an independent sample. Since $g^\star_{m,\That}$ is the conditional mean given the fitted summary, the risk decomposition in \Cref{sec:learned-summary} gives
\[
\risk_m(\ghat,\That)=\risk_m(g^\star_{m,\That},\That)+\|\ghat-g^\star_{m,\That}\|^2_{L_2(Q_{m,\That})}.
\]
This proves the first inequality in \eqref{eq:neural-excess-risk}.

For the second inequality, we restrict the infimum in \eqref{eq:population-training-guarantee} to encoders in $\cT_q^{\mathrm{reg}}(c_{\mu,q})$, which can only increase the right-hand side. By \eqref{eq:v3-approx-risk}, the restricted infimum equals the infimum of the Bayes risks over the same encoders plus $\varepsilon_{\mathrm{approx},m,q}^2$. Using the definition of $\Delta_{N,m,q}^{\mathrm{train}}$ in \eqref{eq:Delta_train}, we obtain
\begin{align*}
\risk_m(\ghat,\That)
&\le\inf_{\substack{T'\in\cT_q^{\mathrm{reg}}(c_{\mu,q})\\ g\in\cG_{\Phi_q}}}\risk_m(g,T')+\varepsilon_{{\rm gen},N,m,q}+\varepsilon_{{\rm op},N,m}\\
&=\inf_{T'\in\cT_q^{\mathrm{reg}}(c_{\mu,q})}\risk_m(g^\star_{m,T'},T')+\Delta_{N,m,q}^{\mathrm{train}}\\
&\le\risk_m(g^\star_{m,T},T)+\Delta_{N,m,q}^{\mathrm{train}}.
\end{align*}
The training event is the same for all $T\in\cT_q^{\mathrm{reg}}(c_{\mu,q})$. If $\That$ belongs to this class, we may therefore take $T=\That$ in the preceding bound. The risk decomposition then gives \eqref{eq:decoder-training-guarantee}.
\end{proof}

\subsection{Small risk implies encoder regularity}\label{app:proof-low-risk-regularity}

\begin{lemma}[Small risk implies encoder regularity]\label{lem:low_risk_T_reg}
Under \Cref{ass:prior-tail,ass:model,ass:encoder} and \Cref{ass:decoder}(a), there exist constants $\varepsilon_{0,q}>0$ and $m_{0,q}$ such that, for all $m\ge m_{0,q}$, every admissible pair $(g,T)$ with $\risk_m(g,T)\le\varepsilon_{0,q}$ satisfies
\begin{equation}\label{eq:small-risk-identification}
\begin{aligned}
\|\mu_T(\theta)-\mu_T(\vartheta)\|
&\ge\frac{1}{4L_q}\|\theta-\vartheta\|
&& (\theta,\vartheta\in \supp(\Pi)),\\
\inf_{\theta\in \supp(\Pi)}\sigma_{\min}\{G_T(\theta)\}
&\ge\frac{1}{2L_q}.
\end{aligned}
\end{equation}
The thresholds are common to the encoder and decoder classes. In particular, $\cT_{m,q}(\varepsilon_{0,q})\subseteq\cT_q^{\mathrm{reg}}(c_{\mu,q})$ with $c_{\mu,q}=1/(4L_q)$.
\end{lemma}

\begin{proof}
Small training risk forces $g\{\mu_T(\theta)\}$ to be uniformly close to $\theta$ on the prior support. {The Lipschitz bound on $g$ then gives mean separation for parameters that are sufficiently far apart. For nearby parameters, we first use finite differences to bound the smallest singular value of $G_T$ from below.}

Since $\supp(\Pi)$ is compact, its closed $\eta_0$-neighborhood lies in $U$ for some $\eta_0>0$. Under \Cref{ass:model,ass:encoder}, differentiating the integral defining $\mu_T$ gives uniform bounds $B_G$ and $M_G$ on $\|G_T\|_{\op}$ and $\|\nabla^2\mu_T\|_{\op}$, respectively, throughout this neighborhood.
Define
\[
h(\theta)=g\{\mu_T(\theta)\}-\theta,\quad
r_m(\theta)=\E_\theta[\|g(\overline T_m)-\theta\|^2].
\]

\smallskip\noindent\textbf{Step 1. Uniform error at the population means.}
We show that, for any $b_0>0$, we can choose $\varepsilon_{0,q}$ sufficiently small and $m_{0,q}$ sufficiently large to ensure that
\[
b:=\sup_{\theta\in\supp(\Pi)}\|h(\theta)\|<b_0
\]
whenever $\risk_m(g,T)\le\varepsilon_{0,q}$ and $m\ge m_{0,q}$.

We first bound the error in $L_2(\Pi)$. Since $\overline T_m$ and $\mu_T(\theta)$ both lie in $\cK_q$, the triangle inequality in $L_2(P_\theta^m)$ and the Lipschitz bound on $g$ give
\begin{align*}
\|h(\theta)\|
&\le r_m(\theta)^{1/2}
 +L_q\{\E_\theta[\|\overline T_m-\mu_T(\theta)\|^2]\}^{1/2}\\
&=r_m(\theta)^{1/2}+L_q\sqrt{\tr\{\Sigma_T(\theta)\}/m}.
\end{align*}
Since $\tr\{\Sigma_T(\theta)\}\le B_q^2$ and $\int r_m(\theta)\,d\Pi(\theta)=\risk_m(g,T)$, taking the $L_2(\Pi)$ norm gives
\begin{equation}\label{eq:small-risk-integrated-bias}
\|h\|_{L_2(\Pi)}\le\sqrt{\risk_m(g,T)}+L_q B_q/\sqrt m.
\end{equation}
To pass from \eqref{eq:small-risk-integrated-bias} to a uniform bound, observe that if $\theta,\vartheta\in\supp(\Pi)$ and $\|\theta-\vartheta\|\le\eta_0$, then the segment joining them lies in the neighborhood on which $\|G_T\|_{\op}\le B_G$. Hence
\[
\|h(\theta)-h(\vartheta)\|
\le L_q\|\mu_T(\theta)-\mu_T(\vartheta)\|+\|\theta-\vartheta\|
\le (L_qB_G+1)\|\theta-\vartheta\|.
\]
If $b\ge b_0$, choose $\theta_b\in\supp(\Pi)$ where the maximum is attained. The preceding inequality implies that $\|h(\theta)\|\ge b_0/2$ for every $\theta\in\supp(\Pi)$ within distance $\delta=\min\{\eta_0,b_0/[2(L_qB_G+1)]\}$ of $\theta_b$.

The prior mass of such a ball is bounded away from zero uniformly in its center. Indeed, cover the compact support by finitely many balls $B(\theta_j,\delta/2)$ centered in $\supp(\Pi)$. Each has positive prior mass, and every ball of radius $\delta$ centered in the support contains at least one of them. Thus
\[
\inf_{\theta\in \supp(\Pi)}\Pi\{B(\theta,\delta)\}
\ge \min_j\Pi\{B(\theta_j,\delta/2)\}=:\kappa>0.
\]
Consequently, $b\ge b_0$ implies $\|h\|_{L_2(\Pi)}\ge b_0\sqrt\kappa/2$. Choosing $\varepsilon_{0,q}$ and $m_{0,q}$ so that $\sqrt{\varepsilon_{0,q}}+L_qB_q/\sqrt{m_{0,q}}<b_0\sqrt\kappa/2$ rules this out by \eqref{eq:small-risk-integrated-bias}.

\smallskip\noindent\textbf{Step 2. Lower bound on the smallest singular value.}
For any $\theta,\vartheta\in\supp(\Pi)$, the definition of $b$ and the Lipschitz bound on $g$ give
\[
\|\theta-\vartheta\|\le 2b+L_q\|\mu_T(\theta)-\mu_T(\vartheta)\|.
\]
To bound $\|G_T(\theta)v\|$ for a unit vector $v$, we apply this inequality to two points a fixed distance $s$ apart in the direction $v$. At a boundary point $\theta$, the segment from $\theta$ to $\theta+sv$ may leave the support. We therefore take the finite difference at a nearby interior point.

Choose $0<\rho\le\eta_0/2$ with $L_qM_G\rho\le1/8$.
Since $\supp(\Pi)$ is the closure of its interior, we may cover $\supp(\Pi)$ by finitely many balls of radius $\rho$ with centers $c_j\in\operatorname{int}(\supp(\Pi))$. {Choose $0<s\le\rho$ such that $B(c_j,2s)\subset\supp(\Pi)$ for every $j$.} For an arbitrary $\theta\in \supp(\Pi)$ and unit vector $v\in\R^p$, choose $c_j$ within distance $\rho$ of $\theta$. Both $c_j$ and $c_j+sv$ belong to the support. {Applying the preceding inequality to these two points gives}
\[
{s\le 2b+L_q\|\mu_T(c_j+sv)-\mu_T(c_j)\|.}
\]
{For $0\le t\le s$, we have $\|c_j+tv-\theta\|\le\rho+t\le\eta_0$. Thus the bound on $\nabla^2\mu_T$ and the fundamental theorem of calculus give}
\begin{align*}
\|\mu_T(c_j+sv)-\mu_T(c_j)-sG_T(\theta)v\|
&\le\int_0^s\|G_T(c_j+tv)-G_T(\theta)\|_{\op}\,dt\\
&\le M_Gs\rho+M_Gs^2/2.
\end{align*}
{Combining these inequalities and dividing by $L_qs$, we obtain}
\[
\|G_T(\theta)v\|\ge L_q^{-1}-\frac{2b}{L_qs}-M_G\rho-M_Gs/2.
\]
If $b<s/8$, the choices of $\rho,s$ ensure that the right-hand side is at least $(2L_q)^{-1}$. Since $v$ was arbitrary, this proves
\begin{equation*}
\inf_{\theta\in \supp(\Pi)}\sigma_{\min}\{G_T(\theta)\}\ge\frac{1}{2L_q}.
\end{equation*}

\smallskip\noindent\textbf{Step 3. Global mean separation.}
For $\theta,\vartheta\in\supp(\Pi)$ with $\|\theta-\vartheta\|\le\rho$, Taylor's theorem and the lower bound from Step~2 give
\begin{align*}
\|\mu_T(\vartheta)-\mu_T(\theta)\|
&\ge\|G_T(\theta)(\vartheta-\theta)\|-\frac{M_G}{2}\|\vartheta-\theta\|^2\\
&\ge{\left(\frac{1}{2L_q}-\frac{M_G\rho}{2}\right)}\|\vartheta-\theta\| \ge\frac{1}{4L_q}\|\vartheta-\theta\|.
\end{align*}
For $\|\theta-\vartheta\|>\rho$, the first inequality in Step~2 gives
\[
L_q\|\mu_T(\theta)-\mu_T(\vartheta)\|\ge\|\theta-\vartheta\|-2b\ge\tfrac12\|\theta-\vartheta\|
\]
provided that $b<\rho/4$. Since $s\le\rho$, choosing $b_0=s/8$ in Step~1 suffices for both steps. This proves \eqref{eq:small-risk-identification} with thresholds independent of $(g,T)$.

Finally, for fixed $T$, the risk is continuous in the decoder parameters by bounded convergence. Compactness of $\Phi_q$ therefore ensures that the infimum defining $\cT_{m,q}(\varepsilon_{0,q})$ is attained. Applying \eqref{eq:small-risk-identification} to a minimizing decoder proves the stated inclusion.
\end{proof}

\subsection{Proof of the learned-encoder GMM bound}\label{app:proof-learned-gmm}

\begin{lemma}[Training risk and GMM risk on the sublevel set]\label{lem:uniform-training-risk}
Suppose that \Cref{ass:prior-tail,ass:model,ass:encoder} and \Cref{ass:decoder}(a) hold. Then, for fixed $q$, all sufficiently large $m$ and all $n\ge m$,
\begin{equation}\label{eq:uniform-training-risk-approx}
\sup_{T\in\cT_{m,q}(\varepsilon_{0,q})}
|m{\risk_m(g^\star_{m,T},T)}-A(T)|
\le b_{m,q}:=C_q\{m^{-1/2}+1-\Pi(\Theta_m)\},
\end{equation}
and
\begin{equation}\label{eq:uniform-gmm-risk-integrated}
\sup_{T\in\cT_{m,q}(\varepsilon_{0,q})}
\left|\mathcal R_n^{\gmm}(T)-\frac{A(T)}n\right|
\le C_q\left[n^{-3/2}+\frac{1-\Pi(\Theta_m)}n\right].
\end{equation}
\end{lemma}

\begin{proof}
By \Cref{lem:low_risk_T_reg}, every encoder in $\cT_{m,q}(\varepsilon_{0,q})$ belongs to $\cT_q^{\mathrm{reg}}(c_{\mu,q})$ for all sufficiently large $m$. Hence \eqref{eq:uniform-training-risk-approx} follows from the full-prior expansion \eqref{eq:full-prior-bayes-expansion}.

For \eqref{eq:uniform-gmm-risk-integrated}, we integrate \eqref{eq:uniform-gmm-risk} with $\ell=n$ against the evaluation density $\pi_m^{\mathrm{ev}}$. Since \Cref{lem:uniform-expansions} allows us to replace $m^{-4}$ by $n^{-4}$ in the remainder, we obtain
\[
\left|\mathcal R_n^{\gmm}(T)-\frac{A_m^{\mathrm{ev}}(T)}{n}\right|\le C_q n^{-3/2}
\]
uniformly over $\cT_q^{\mathrm{reg}}(c_{\mu,q})$ and $n\ge m$. It remains to compare $A_m^{\mathrm{ev}}(T)$ with $A(T)$. By the definition of $\pi_m^{\mathrm{ev}}$,
\[
\int_{\supp(\Pi)}|\pi_m^{\mathrm{ev}}(\theta)-\pi(\theta)|\,d\theta=2\{1-\Pi(\Theta_m)\}.
\]
Since $\tr\{J_T(\theta)^{-1}\}$ is uniformly bounded by \Cref{lem:regular-moment-bounds}, it follows that
\begin{equation}\label{eq:A-ev-vs-A}
\sup_{T\in\cT_q^{\mathrm{reg}}(c_{\mu,q})}|A_m^{\mathrm{ev}}(T)-A(T)|\le C_q\{1-\Pi(\Theta_m)\}.
\end{equation}
Combining the two bounds gives \eqref{eq:uniform-gmm-risk-integrated}.
\end{proof}

\begin{proof}[Proof of \Cref{lem:learned-gmm-risk}]
Fix training data for which \eqref{eq:population-training-guarantee} holds and $\Delta_{N,m,q}^{\mathrm{train}}\le\varepsilon_{0,q}/2$. We first show that $\That$ belongs to the sublevel set in \Cref{lem:uniform-training-risk} by comparing the fitted risk with the Bayes risk of the oracle encoder. By \Cref{ass:decoder}(d), $T_q^\star\in\cT_q^{\mathrm{reg}}(c_{\mu,q})$ and $A(T_q^\star)=A_{\Psi_q}^\star$. Applying \eqref{eq:full-prior-bayes-expansion} at $T_q^\star$ and increasing the constant in $b_{m,q}$ if necessary, we obtain
\[
\big|m\risk_m(g^\star_{m,T_q^\star},T_q^\star)-A_{\Psi_q}^\star\big|\le b_{m,q}.
\]
In particular, the Bayes risk of $T_q^\star$ is at most $\varepsilon_{0,q}/2$ for all sufficiently large $m$. By \eqref{eq:neural-excess-risk},
\[
\risk_m(\ghat,\That)
\le{\risk_m(g^\star_{m,T_q^\star},T_q^\star)}+\Delta_{N,m,q}^{\mathrm{train}}
\le\varepsilon_{0,q}{.}
\]
Thus $\That\in\cT_{m,q}(\varepsilon_{0,q})$.

We can now apply \eqref{eq:uniform-training-risk-approx} to $\That$. Combining this expansion with \eqref{eq:neural-excess-risk} and the preceding expansion for $T_q^\star$ gives
\[
\begin{aligned}
A(\That)
&\le m{\risk_m(g^\star_{m,\That},\That)}+b_{m,q}\\
&\le m{\risk_m(g^\star_{m,T_q^\star},T_q^\star)}+m\Delta_{N,m,q}^{\mathrm{train}}+b_{m,q}\\
&\le A_{\Psi_q}^\star+m\Delta_{N,m,q}^{\mathrm{train}}+2b_{m,q}.
\end{aligned}
\]
{Since $A_{\Psi_q}^\star$ is the infimum of $A(T)$ over $\cT_{\Psi_q}$, this proves \eqref{eq:learned-gmm-excess-risk-bound}.} Substituting the upper bound into \eqref{eq:uniform-gmm-risk-integrated} gives, for every $n\ge m$,
\[
\mathcal R_n^{\gmm}(\That)
\le\frac{A_{\Psi_q}^\star+m\Delta_{N,m,q}^{\mathrm{train}}+2b_{m,q}}{n}
+C_q\left\{n^{-3/2}+\frac{1-\Pi(\Theta_m)}{n}\right\}.
\]
Since $n^{-1/2}\le m^{-1/2}$ and $b_{m,q}=C_q\{m^{-1/2}+1-\Pi(\Theta_m)\}$, the terms of order $n^{-3/2}$ and $\{1-\Pi(\Theta_m)\}/n$ are bounded by a constant multiple of $b_{m,q}/n$. This proves \eqref{eq:learned-gmm-risk-upper}, with a constant independent of $m$, $n$, and the training data.
\end{proof}

\subsection{Transfer under a local curvature condition}\label{app:proof-smooth-transfer}

For a regular encoder $T$ and $\theta\in\Theta_m$, let $\Delta_k=\overline T_k-\mu_T(\theta)$. By \Cref{lem:uniform-expansions}(a), the posterior mean $g^\star_{m,T}(\overline T_k)$ admits the same first-order approximation $\theta+K_T(\theta)\Delta_k$ at $k=m$ and $k=n$. To transfer the decoder learning error from $m$ to $n$, we therefore compare the errors of the neural decoder relative to this common approximation. The following lemma establishes this comparison for an arbitrary matrix $K$ in place of $K_T(\theta)$ and applies to both fixed and growing $q$.

Fix $T\in\cT_{\Psi_q}$ and $g\in\cG_{\Phi_q}$. As in \Cref{lem:effective-reduction}, we work in effective coordinates, writing $T$ for $T^{\mathrm e}$ and $g$ for the reduced decoder $t\mapsto g(b_T+U_Tt)$. By convexity of $\cK_q$, the affine isometry $t\mapsto b_T+U_Tt$ maps the segment from $\mu_T(\theta)$ to $\overline T_k$ into $\cK_q$ almost surely. The reduced decoder thus satisfies the gradient bound in \Cref{ass:decoder}(a) along this segment and the Hessian bound in \Cref{ass:decoder}(b) wherever its output meets the distance condition.

\begin{lemma}[Transfer of the linearization error]\label{lem:smooth-transfer}
Suppose that parts (a) and (b) of \Cref{ass:decoder} hold. Let $\delta_{m,q}>0$ be the width of the boundary strip in \eqref{eq:fixed-evaluation-region} or \eqref{eq:growing-evaluation-region}, so that the distance threshold in \Cref{ass:decoder}(b) is $\delta_{m,q}/2$. Fix $\theta$ with $\operatorname{dist}(\theta,\supp(\Pi)^c)\ge \delta_{m,q}$. Write $\mu=\mu_T(\theta)$, $Y_i=T(X_i)-\mu$, $\Delta_k=\overline T_k-\mu=k^{-1}\sum_{i=1}^kY_i$ and $v=\E_\theta\|Y_1\|^2$. For a fixed matrix $K\in\R^{p\times d_T}$, define
\[
Z_k=g(\mu+\Delta_k)-\theta-K\Delta_k,\qquad \eta=\frac{4(L_q+\|K\|_{\op})}{\delta_{m,q}}\sqrt{\frac vm}.
\]
Let $w>0$ satisfy $L_qw\le \delta_{m,q}/4$ and set $p_k=P_\theta^k(\|\Delta_k\|>w)$. If $\eta\le 1/2$, then, for every $n\ge m$,
\begin{equation}\label{eq:smooth-transfer}
\begin{split}
\|Z_n\|_2\le{}&(1+4\eta)\|Z_m\|_2+M_q\left(\frac{3v^2}{m^2}+\frac{\E_\theta\|Y_1\|^4}{m^3}\right)^{1/2}\\
&+4L_q B_q(\sqrt{p_m}+\sqrt{p_n}),
\end{split}
\end{equation}
where $\|\cdot\|_2$ denotes the root mean square under $P_\theta^k$ for a sample of size $k$.
\end{lemma}

\begin{proof}
The proof depends on the error $e=\|g(\mu)-\theta\|$ at the population mean. When $e\le \delta_{m,q}/4$, we use the local Hessian bound in \Cref{ass:decoder}(b) to control the Taylor remainder of $g$ on $\{\|\Delta_k\|\le w\}$. When $e>\delta_{m,q}/4$, we use only the Lipschitz bound in \Cref{ass:decoder}(a) to show that the fluctuations of $Z_k$ around $g(\mu)-\theta$ are small relative to $e$.

\smallskip\noindent\textbf{Case 1. $e\le \delta_{m,q}/4$.}
The mean square of the affine approximation to $Z_k$ is nonincreasing in $k$. Write $Z_k=\ell_k+r_k$, where
\[
\ell_k=g(\mu)-\theta+\{\nabla g(\mu)-K\}\Delta_k.
\]
By independence and centering of the $Y_i$,
\[
\|\ell_k\|_2^2=e^2+\frac{1}{k}\E_\theta\|\{\nabla g(\mu)-K\}Y_1\|^2.
\]
Thus $\|\ell_n\|_2\le\|\ell_m\|_2$, and the triangle inequality gives
\[
\|Z_n\|_2\le\|\ell_n\|_2+\|r_n\|_2\le\|Z_m\|_2+\|r_m\|_2+\|r_n\|_2.
\]

To bound the Taylor remainder $r_k$, consider first the event $\{\|\Delta_k\|\le w\}$. Since the distance to a set is 1-Lipschitz, \Cref{ass:decoder}(a) gives, for every $s\in[0,1]$,
\[
\operatorname{dist}(g(\mu+s\Delta_k),\supp(\Pi)^c)\ge \delta_{m,q}-e-L_q\|\Delta_k\|\ge \delta_{m,q}/2.
\]
Hence \Cref{ass:decoder}(b) applies along the entire segment, and Taylor's theorem gives $\|r_k\|\le M_q\|\Delta_k\|^2/2$. On the complementary event, \Cref{ass:decoder}(a) gives
\[
\|r_k\|\le\|g(\mu+\Delta_k)-g(\mu)\|+\|\nabla g(\mu)\Delta_k\|\le 2L_q\|\Delta_k\|\le 4L_q B_q.
\]
Combining these bounds and using the fourth moment calculation in the proof of \Cref{lem:regular-moment-bounds}, we obtain
\[
\begin{aligned}
\|r_k\|_2&\le\frac{M_q}{2}\bigl(\E_\theta\|\Delta_k\|^4\bigr)^{1/2}+4L_q B_q\sqrt{p_k}\\
&\le\frac{M_q}{2}\left(\frac{3v^2}{k^2}+\frac{\E_\theta\|Y_1\|^4}{k^3}\right)^{1/2}+4L_q B_q\sqrt{p_k}.
\end{aligned}
\]
Applying this bound at $k=m$ and $k=n$ proves \eqref{eq:smooth-transfer} in this case.

\smallskip\noindent\textbf{Case 2. $e>\delta_{m,q}/4$.}
In this case, the fluctuation of $Z_k$ around $g(\mu)-\theta$ is small relative to $e$. Indeed, by the reverse triangle inequality and \Cref{ass:decoder}(a), for every $k\ge m$,
\[
\bigl|\|Z_k\|_2-e\bigr|\le\|g(\mu+\Delta_k)-g(\mu)-K\Delta_k\|_2\le(L_q+\|K\|_{\op})\sqrt{v/k}\le\eta e.
\]
Since $\eta\le 1/2$, we conclude that
\[
\|Z_n\|_2\le(1+\eta)e\le\frac{1+\eta}{1-\eta}\|Z_m\|_2\le(1+4\eta)\|Z_m\|_2.
\]
\end{proof}

\subsection{Proof of the decoder-learning bound}\label{app:proof-decoder-learning}

\begin{proof}[Proof of \Cref{lem:decoder-learning}]
Condition on the training data and write $g=\ghat$ and $T=\That$. By hypothesis, $T\in\cT_q^{\mathrm{reg}}(c_{\mu,q})$. Working in effective coordinates as in \Cref{lem:smooth-transfer}, we define, for $\theta\in\supp(\Pi)$ and $k\in\{m,n\}$,
\[
e_k(\theta)=\|g(\overline T_k)-g^\star_{m,T}(\overline T_k)\|_2.
\]
To apply \Cref{lem:smooth-transfer}, we replace the posterior mean in $e_k(\theta)$ by its first-order approximation $\theta+K_T(\theta)\Delta_k$. We show that the resulting error norm $\|Z_k\|_2$ differs from $e_k(\theta)$ by at most $C_q/m$ uniformly over $\theta\in\Theta_m$ and $k\in\{m,n\}$.

Take $K=K_T(\theta)$, $\delta_{m,q}=D\sqrt{\log m/m}$ and $w=4B_q\sqrt{\log m/m}$ in \Cref{lem:smooth-transfer}. With $c_\mu=c_{\mu,q}=1/(4L_q)$, \eqref{eq:D-threshold} gives $D>C_\gamma A_q\ge16L_qB_q$, so $L_qw\le \delta_{m,q}/4$. Moreover, $\|K_T(\theta)\|_{\op}\le C_q$ by \Cref{lem:regular-moment-bounds} and $v\le B_q^2$. Hence $\eta\le C_q/\sqrt{\log m}\le 1/2$ for sufficiently large $m$.

On $\{\|\Delta_k\|\le w\}$, \Cref{lem:uniform-expansions}(a) bounds the approximation error by $C_q(\|\Delta_k\|^2+m^{-1})$. On the complementary event, the error is uniformly bounded since the posterior mean is bounded and $\|\Delta_k\|\le 2B_q$. By \Cref{lem:min-divergence-geometry}(a), this event has probability $p_k\le m^{-4}$. Thus the reverse triangle inequality and \eqref{eq:fourth-moment} give
\[
\bigl|e_k(\theta)-\|Z_k\|_2\bigr|\le\|g^\star_{m,T}(\overline T_k)-\theta-K_T(\theta)\Delta_k\|_2\le C_q/m.
\]

Since $\|Y_1\|\le 2B_q$ and $p_m,p_n\le m^{-4}$, the additive terms in \eqref{eq:smooth-transfer} are $O_q(m^{-1})$. Combining \eqref{eq:smooth-transfer} with the preceding bound at $k=m$ and $k=n$ gives, uniformly over $\theta\in\Theta_m$ and $n\ge m$,
\[
e_n(\theta)\le\left(1+\frac{C_q}{\sqrt{\log m}}\right)e_m(\theta)+\frac{C_q}{m}.
\]

To control the error at sample size $m$ over the evaluation region, we apply \eqref{eq:decoder-training-guarantee} under the full proposal. This gives
\[
\int_{\Theta_m}e_m(\theta)^2\,d\Pi(\theta)\le\int_{\supp(\Pi)}e_m(\theta)^2\,d\Pi(\theta)=\|g-g^\star_{m,T}\|_{L_2(Q_{m,T})}^2\le\Delta_{N,m,q}^{\mathrm{train}}.
\]
Since $\pi_m^{\mathrm{ev}}$ is the normalized restriction of $\pi$ to $\Theta_m$, taking the $L_2(\pi_m^{\mathrm{ev}})$ norm of the bound on $e_n$ yields
\[
\sqrt{D_{m\to n,q}^{\mathrm{dec}}}=\|e_n\|_{L_2(\pi_m^{\mathrm{ev}})}\le\left(1+\frac{C_q}{\sqrt{\log m}}\right)\sqrt{\frac{\Delta_{N,m,q}^{\mathrm{train}}}{\Pi(\Theta_m)}}+\frac{C_q}{m},
\]
as claimed.
\end{proof}

\subsection{A sufficient condition for the fast generalization rate}\label{app:pdim-proof}

We give a sufficient condition for the fast generalization rate discussed in \Cref{sec:learned-summary}. Let $P$ be the law of one training pair and $P_N$ its empirical measure. Define the joint squared-loss class
\[
\cL_{m,q}:=\{\ell_{g,T}:g\in\cG_{\Phi_q},\ T\in\cT_{\Psi_q}\},
\quad
\ell_{g,T}(\theta,X_{1:m}):=\|g(\overline T_m)-\theta\|^2.
\]
Let $\ell_0$ minimize $P\ell$ over $\cL_{m,q}$, and write $\widehat\ell=\ell_{\ghat,\That}$. Suppose the losses are uniformly bounded by $H$ and satisfy the Bernstein condition
\begin{equation}\label{eq:learning-bernstein}
P(\ell-\ell_0)^2\le C_B\,P(\ell-\ell_0),
\quad \ell\in\cL_{m,q}.
\end{equation}
For $u>0$, let $\{\ell_j\}_{j=1}^K$ be a supremum-norm $u$-cover of $\cL_{m,q}$ with centers in the class, where $K=\mathcal N(u,\cL_{m,q},\|\cdot\|_\infty)$. Write $d_j=\ell_j-\ell_0$ and $t=\log(K/\eta)$. By Bernstein's inequality and a union bound, with probability at least $1-\eta$,
\[
(P-P_N)d_j\le\sqrt{\frac{2C_B(Pd_j)t}{N}}+\frac{2Ht}{3N},\quad j=1,\ldots,K.
\]
On this event, choose a cover center within distance $u$ of $\widehat\ell$ and let $x=P(\widehat\ell-\ell_0)$. Since $P_N(\widehat\ell-\ell_0)\le\varepsilon_{{\rm op},N,m}$ by \eqref{eq:empirical_risk_minimizer}, we have
\[
x\le\varepsilon_{{\rm op},N,m}+2u
+\sqrt{\frac{2C_B(x+u)t}{N}}+\frac{2Ht}{3N}.
\]
Writing $r=u+(C_B+H)t/N$ and solving this inequality for $x$ gives, for an absolute constant $C$,
\begin{equation*}
P\widehat\ell-P\ell_0
\le\varepsilon_{{\rm op},N,m}
+C\{r+\sqrt{r\varepsilon_{{\rm op},N,m}}\}.
\end{equation*}
Consequently, suppose $H$ and $C_B$ are uniformly bounded. If $\log\mathcal N(N^{-1},\cL_{m,q},\|\cdot\|_\infty)=O(v_{m,q}\log N)$ for $v_{m,q}\ge1$, then taking $u=N^{-1}$ gives $\varepsilon_{{\rm gen},N,m,q}=O_{\Pp}(v_{m,q}\log N/N)$ in \eqref{eq:population-training-guarantee}, provided $\varepsilon_{{\rm op},N,m}=O_{\Pp}(v_{m,q}\log N/N)$. In particular, $N\gg nv_{m,q}\log N$ suffices for both errors to be $o_{\Pp}(n^{-1})$ under these conditions. More refined bounds can be obtained using localized empirical process techniques \citep{bartlett2005local,koltchinskii2006local}.

For bounded squared loss, the Bernstein condition \eqref{eq:learning-bernstein} holds, for example, if the joint prediction class contains the conditional mean of $\theta$ given the full training dataset $X_{1:m}$. In that case, conditional orthogonality identifies the excess risk with the squared $L_2(P)$ distance between the corresponding predictors, and the squared loss difference is bounded by $4H$ times their squared prediction difference.

\subsection{Proof of the fixed-dimensional oracle inequality}\label{app:proof-learned-deepsets}

\begin{proof}[Proof of \Cref{thm:root-risk-combination}]
Fix sufficiently large $m$, $n\ge m$, and training data for which \eqref{eq:population-training-guarantee} holds and $\Delta_{N,m,q}^{\mathrm{train}}\le\varepsilon_{0,q}/2$, and put $\Delta=\Delta_{N,m,q}^{\mathrm{train}}$. By \Cref{lem:learned-gmm-risk,lem:low_risk_T_reg}, the learned encoder belongs to $\cT_{m,q}(\varepsilon_{0,q})\subseteq\cT_q^{\mathrm{reg}}(c_{\mu,q})$. Let $r_n$ denote the conditional root mean squared error of the transferred estimator and let $r_n^{\gmm}=\{\mathcal R_n^{\gmm}(\That)\}^{1/2}$. Integrating the uniform transfer bound in \Cref{lem:uniform-expansions}(c) gives $D_{m\to n,q}^{\mathrm{tr}}\le C_qm^{-2}$. By the triangle and reverse triangle inequalities and \Cref{lem:decoder-learning},
\[
|r_n-r_n^{\gmm}|\le \sqrt{D_{m\to n,q}^{\mathrm{dec}}}+\sqrt{D_{m\to n,q}^{\mathrm{tr}}}
\le C_q(\sqrt\Delta+m^{-1})=:e_{m,n},
\]
where we use $\Pi(\Theta_m)\ge1/2$ for all sufficiently large $m$.

To bound $r_n^{\gmm}$ uniformly for all $n\ge m$, apply the global GMM location bound \eqref{eq:gmm-location} and the identity $\E_\theta[\|\overline T_n-\mu_T(\theta)\|^2]=n^{-1}\tr\{\Sigma_T(\theta)\}$. By \Cref{ass:encoder}, $\tr\{\Sigma_T(\theta)\}\le B_q^2$, so $r_n^{\gmm}\le C_q/\sqrt n$. Consequently,
\begin{align*}
|r_n^2-(r_n^{\gmm})^2|
&\le e_{m,n}(2r_n^{\gmm}+e_{m,n})\\
&\le C_q\left(\Delta+m^{-2}+\sqrt{\Delta/n}+\frac{1}{m\sqrt n}\right),
\end{align*}
where $2m^{-1}\sqrt\Delta\le m^{-2}+\Delta$.

Since $\That\in\cT_{m,q}(\varepsilon_{0,q})$, the uniform GMM risk bound \eqref{eq:uniform-gmm-risk-integrated} gives
\[
\left|(r_n^{\gmm})^2-\frac{A(\That)}{n}\right|
\le C_q\left\{n^{-3/2}+\frac{1-\Pi(\Theta_m)}{n}\right\}
\le C_q\frac{b_{m,q}}{n},
\]
where the last inequality uses $n\ge m$ and the definition of $b_{m,q}$ in \eqref{eq:training-risk-moment-risk}. Moreover, \eqref{eq:learned-gmm-excess-risk-bound} implies
\[
0\le\frac{A(\That)-A_{\Psi_q}^\star}{n}\le\frac mn\Delta+\frac{2b_{m,q}}n\le\Delta+\frac{2b_{m,q}}n.
\]
Combining the preceding three bounds proves \eqref{eq:combined-risk-bound}. All constants are uniform over the specified realizations of the training data.

For the asymptotic assertion, $\Delta=o_{\Pp}(n^{-1})$ implies that $\Delta\le\varepsilon_{0,q}/2$ with probability tending to one. On the training data satisfying both this condition and \eqref{eq:population-training-guarantee}, multiplying \eqref{eq:combined-risk-bound} by $n$ bounds the absolute difference between $nr_n^2$ and $A_{\Psi_q}^\star$ by
\[
C_q\left(b_{m,q}+\frac{n}{m^2}+n\Delta+\frac{\sqrt n}{m}+\sqrt{n\Delta}\right).
\]
This tends to zero in probability since $b_{m,q}\to0$, $n=o(m^2)$, and $n\Delta=o_{\Pp}(1)$. The risk limit follows because the population training guarantee and $\Delta\le\varepsilon_{0,q}/2$ hold with probability tending to one.
\end{proof}

\section{Proofs of the Statistical Efficiency Results}\label{app:proofs-efficiency}

We first prove the score-projection identity and use it to characterize exact efficiency at fixed dimension. We then construct encoders that approximate the likelihood score as $q$ increases and discuss sufficient conditions for the assumptions in \Cref{sec:growing-summary}. The remainder of this section tracks the dependence on $q$ in the identification, posterior and learning bounds needed for \Cref{thm:growing-efficiency}.

\subsection{Proof of the score-projection identity}\label{app:proof-score-projection}

\begin{proof}[Proof of \Cref{lem:score-projection}]
For a matrix $B\in\R^{p\times q}$, consider
\[
  \E_\theta[\|s_\theta(X)-B\{T(X)-\mu_T(\theta)\}\|^2].
\]
Writing $Z=T(X)-\mu_T(\theta)$ and expanding the square gives
\[
\E_\theta[\|s_\theta-BZ\|^2]=\tr\{\mathcal I(\theta)\}-2\tr\{B\E_\theta[Zs_\theta^\top]\}+\tr\{B\Sigma_T(\theta)B^\top\}.
\]
The derivative with respect to $B$ is $2B\Sigma_T-2\E_\theta[s_\theta Z^\top]$. Hence the normal equations are
\[
  B\Sigma_T(\theta)
  =\E_\theta[s_\theta(X)\{T(X)-\mu_T(\theta)\}^\top]
  =G_T(\theta)^\top,
\]
where the last equality follows by differentiating $\mu_T(\theta)=\E_\theta[T(X)]$ under the integral sign and using $\E_\theta[s_\theta(X)]=0$. {The latter identity follows by differentiating $\int_{\cX}p_\theta(x)\,dx=1$ in the interior of $\supp(\Pi)$ and extending to the boundary by continuity under \Cref{ass:prior-tail,ass:model}.} For any $a\in\ker\Sigma_T(\theta)$, we have $a^\top\{T(X)-\mu_T(\theta)\}=0$ almost surely, so $G_T(\theta)^\top a=0$ by the same identity. Since $\Sigma_T^\dagger\Sigma_T$ is the orthogonal projector onto the range of $\Sigma_T$, the matrix $B=G_T^\top\Sigma_T^\dagger$ solves the normal equations. The coefficient may be nonunique, but the projected random vector is unique in $L_2(P_\theta)$, establishing the projection property in \Cref{lem:score-projection}. Its covariance satisfies
\[
\E_\theta[s_{T,\theta}(X)s_{T,\theta}(X)^\top]
=G_T^\top\Sigma_T^\dagger\Sigma_T\Sigma_T^\dagger G_T =G_T^\top\Sigma_T^\dagger G_T=J_T,
\]
which proves the first identity in \eqref{eq:information-gap}. Let $e_\theta=s_\theta-s_{T,\theta}$. The normal equations give $\E_\theta[e_\theta Z^\top]=0$. Since $s_{T,\theta}$ is a linear function of $Z$, it follows that $\E_\theta[e_\theta s_{T,\theta}^\top]=0$. Both vectors have mean zero. Expanding the score second moment therefore gives
\[
\mathcal I(\theta)=\E_\theta[s_{T,\theta}s_{T,\theta}^\top]+\E_\theta[e_\theta e_\theta^\top]=J_T(\theta)+\E_\theta[e_\theta e_\theta^\top].
\]
This proves the second identity in \eqref{eq:information-gap}.
\end{proof}

\subsection{Exact efficiency at a fixed dimension}\label{app:proof-expfam}

\begin{proof}[Proof of \Cref{rem:expfam-efficiency}]
{By \Cref{ass:decoder}(d), the oracle risk is attained by a regular encoder. Its moment information is positive definite, so the information inequality implies that $\mathcal I$ is also positive definite.} Work in the effective coordinates of a {regular encoder} $T$. The positive semidefinite identity \eqref{eq:information-gap} implies $J_T\preceq\mathcal I$, and hence $\tr(J_T^{-1})\ge\tr(\mathcal I^{-1})$. Equality of the integrated risks, positivity of the prior density and continuity imply $J_T(\theta)=\mathcal I(\theta)$ throughout $\supp(\Pi)$. By the same identity, the score equals
\[
s_\theta(x)=G_T(\theta)^\top\Sigma_T(\theta)^{-1}\{T(x)-\mu_T(\theta)\}
\]
for almost every $x$. A countable dense set of parameters and continuity give a common null set. Integrating along a path in $\operatorname{int}(\supp(\Pi))$ from a fixed $\theta_0$ to $\theta$ yields
\[
p_\theta(x)=h(x)\exp\{\eta(\theta)^\top T(x)-A(\theta)\},
\quad h(x)=p_{\theta_0}(x).
\]
This is an exponential-family representation, possibly curved when $p<d_T$. {To justify the coefficients and extension to the boundary, let $r_\theta=\log(p_\theta/p_{\theta_0})$. The path integration shows that $r_\theta$ belongs to the span of $1$ and the coordinates of $T$ in $L_2(P_{\theta_0})$. This finite-dimensional space is closed, and $\theta\mapsto r_\theta$ is continuous in $L_2(P_{\theta_0})$. Hence the representation extends to $\supp(\Pi)$, with unique coefficients in effective coordinates given by
\[
\eta(\theta)=\Sigma_T(\theta_0)^{-1}\E_{\theta_0}[\{T(X)-\mu_T(\theta_0)\}r_\theta(X)],\qquad
 A(\theta)=\eta(\theta)^\top\mu_T(\theta_0)-\E_{\theta_0}[r_\theta(X)].
\]
These coefficients inherit differentiability in the interior from $r_\theta$. Conversely, the same coefficient formulas justify differentiating any such representation in effective coordinates.} The score then belongs to the centered coordinate span of $T$, so \Cref{lem:score-projection} gives $J_T=\mathcal I$ and $A(T)=A_{\mle}$.
\end{proof}

\subsection{Vanishing efficiency gap and neural score approximation}\label{app:constructive-score}

\begin{proof}[Proof of \Cref{lem:constructive-score}]
By \Cref{lem:score-projection}, $J_T(\theta)\preceq\mathcal I(\theta)$ for every $T\in\cT_{\Psi_q}$. Inversion reverses this order when $J_T(\theta)$ is positive definite, and we take $\tr\{J_T(\theta)^{-1}\}=+\infty$ when $J_T(\theta)$ is singular. Thus $A(T)\ge A_{\mle}$ for every $T$, and \eqref{eq:oracle-risk} gives $A_{\mle}\le A_{\Psi_q}^\star\le A(T_q)$.

To bound $A(T_q)-A_{\mle}$, we first show that $J_{T_q}(\theta)$ is uniformly positive definite for all sufficiently large $q$. The information gap in \eqref{eq:information-gap} is positive semidefinite, so its operator norm is bounded by its trace. By \eqref{eq:information-loss-variational} and \eqref{eq:score-dictionary},
\[
\|\mathcal I(\theta)-J_{T_q}(\theta)\|_{\op}\le\mathcal L_{\mathrm{info}}(T_q,\theta)\le\rho_q,\qquad \theta\in\supp(\Pi).
\]
Since $\rho_q\to0$, \Cref{ass:score-approximation}(a) gives $J_{T_q}(\theta)\succeq(\underline\iota-\rho_q)I_p\succeq(\underline\iota/2)I_p$ for all sufficiently large $q$. Suppressing the dependence on $\theta$, we have
\begin{equation}\label{eq:inverse-J-convergence}
J_{T_q}^{-1}-\mathcal I^{-1}=J_{T_q}^{-1}(\mathcal I-J_{T_q})\mathcal I^{-1}.
\end{equation}
By cyclicity of the trace and the inequality $|\tr(HD)|\le\|H\|_{\op}\tr(D)$ for $D\succeq0$, \eqref{eq:inverse-J-convergence} gives
\[
\tr(J_{T_q}^{-1}-\mathcal I^{-1})\le\|\mathcal I^{-1}J_{T_q}^{-1}\|_{\op}\tr(\mathcal I-J_{T_q})\le 2\rho_q/\underline\iota^2.
\]
Integrating with respect to $\Pi$ gives $A(T_q)-A_{\mle}\le 2\rho_q/\underline\iota^2$, proving \eqref{eq:constructive-score-rate}.
\end{proof}

We next give sufficient conditions for \Cref{ass:score-approximation}(b) based on neural approximations to the score on a finite grid of parameter values.

\begin{lemma}[Neural score approximation]\label{lem:score-grid}
Suppose that \Cref{ass:prior-tail,ass:model,ass:encoder} and the following conditions hold.
\begin{enumerate}[label=\textup{(\roman*)}]
\item There exists a constant $L<\infty$ such that
\begin{equation}\label{eq:score-holder-main}
\E_\theta[\|s_\theta(X)-s_\vartheta(X)\|^2]\le L^2\|\theta-\vartheta\|^2,\quad \theta,\vartheta\in\supp(\Pi).
\end{equation}
\item There exists a constant $B<\infty$ such that, for every $\vartheta\in\supp(\Pi)$ and $\varepsilon\in(0,1]$, there is a neural network $f_{\vartheta,\varepsilon}:\cX\to\R^p$ satisfying
\begin{equation}\label{eq:neural-score-grid-error}
\sup_{\theta\in\supp(\Pi)}\E_\theta[\|f_{\vartheta,\varepsilon}(X)-s_\vartheta(X)\|^2]\le\varepsilon^2,\quad \sup_{x\in\cX}\|f_{\vartheta,\varepsilon}(x)\|\le B.
\end{equation}
\item {There exists a sequence $\varepsilon_q\rightarrow0$ such that, for any $\vartheta_1,\ldots,\vartheta_{\lfloor q/p\rfloor}\in\supp(\Pi)$, the encoder class $\cT_{\Psi_q}$ contains the encoder obtained by concatenating the networks $f_{\vartheta_j,\varepsilon_q}$ from part \textup{(ii)}, followed by spectral truncation at level $q^{-2/p}$ and normalization with respect to a fixed reference distribution $P_{\theta_0}$, as described in Step~2 of the proof (with zero padding to dimension $q$).}
\end{enumerate}
Then, for all sufficiently large $q$, there exists an encoder $T_q\in\cT_{\Psi_q}$ satisfying
\[
\rho_q=\sup_{\theta\in\supp(\Pi)}\mathcal L_{\mathrm{info}}(T_q,\theta)\le C(q^{-2/p}+\varepsilon_q^2).
\]
Moreover, $\sup_{x\in\cX}\|T_q(x)\|\le Cq^{1/2+1/p}$, and all nonzero eigenvalues of $\Sigma_{T_q}(\theta)$ lie in $[c_\Sigma,C_\Sigma]$ uniformly over $\theta\in\supp(\Pi)$, where $C,c_\Sigma,C_\Sigma>0$ are independent of $q$.
\end{lemma}

\begin{proof}
We first approximate the score using all the network outputs. We then show that retaining only the directions of sufficiently large variance preserves the approximation rate.

\smallskip\noindent\textbf{Step 1{.} Approximation on a parameter grid.}
{For $q\ge p$, let $K=\lfloor q/p\rfloor$, so that concatenating $K$ networks with $p$ outputs each uses at most $q$ coordinates. Choose} covering points $\vartheta_1,\ldots,\vartheta_K\in \supp(\Pi)$ satisfying
\begin{equation}\label{eq:parameter-covering-radius}
\sup_{\theta\in \supp(\Pi)}\min_{1\le j\le K}\|\theta-\vartheta_j\|\le CK^{-1/p}.
\end{equation}
Such a covering exists since $\supp(\Pi)$ is compact in $\R^p$. {Taking $f_{j,q}=f_{\vartheta_j,\varepsilon_q}$ in \eqref{eq:neural-score-grid-error}, we obtain}
\begin{equation}\label{eq:neural-score-grid-constructed-error}
\max_{1\le j\le K}\sup_{\theta\in \supp(\Pi)}\E_\theta[\|f_{j,q}(X)-s_{\vartheta_j}(X)\|^2]\le\varepsilon_q^2,\quad
\max_{1\le j\le K}\sup_{x\in \cX}\|f_{j,q}(x)\|\le B.
\end{equation}
Let $F_q=(f_{1,q}^\top,\ldots,f_{K,q}^\top)^\top\in\R^{pK}$ be their concatenation.

For any $\theta\in\supp(\Pi)$, choose a nearest grid point $\vartheta_j$. The $j$th block of $F_q$ then approximates $s_\theta$ with squared error
\[
\begin{aligned}
\E_\theta[\|s_\theta-f_{j,q}\|^2]&\le 2\E_\theta[\|s_\theta-s_{\vartheta_j}\|^2]+2\E_\theta[\|s_{\vartheta_j}-f_{j,q}\|^2]\\
&\le CL^2K^{-2/p}+2\varepsilon_q^2,
\end{aligned}
\]
where the last inequality follows from \eqref{eq:score-holder-main}, \eqref{eq:parameter-covering-radius} and \eqref{eq:neural-score-grid-constructed-error}.

\smallskip\noindent\textbf{Step 2{.} Spectral truncation and normalization.}
{Since $F_q$ may have a nearly singular covariance matrix, we first identify directions of small variance under a reference distribution.} Fix $\theta_0\in \supp(\Pi)$ and write
\[
\Gamma_q:=\Cov_{\theta_0}\{F_q(X)\}
=\sum_{\ell=1}^{pK}\lambda_\ell v_\ell v_\ell^\top,
\]
where $\lambda_\ell\geq0$ and the eigenvectors $v_1,\ldots,v_{pK}$ form an orthonormal basis of $\R^{pK}$. Set $\tau_q=q^{-2/p}$, retain the indices $\mathcal J_q:=\{\ell:\lambda_\ell\geq\tau_q\}$, and let $r_q=|\mathcal J_q|\leq q$. Define
\[
U_q(x):=
\left(
\frac{v_\ell^\top\{F_q(x)-\E_{\theta_0}[F_q(X)]\}}{\sqrt{\lambda_\ell}}
\right)_{\ell\in\mathcal J_q},
\quad T_q(x):=\begin{pmatrix}U_q(x)\\0_{q-r_q}\end{pmatrix}\in\R^q.
\]
Equivalently, write $T_q(x)=W_qF_q(x)+b_q$, where the nonzero rows of $W_q$ are $v_\ell^\top/\sqrt{\lambda_\ell}$ for $\ell\in\mathcal J_q$, the remaining rows are zero, and $b_q=-W_q\E_{\theta_0}[F_q(X)]$. By orthonormality of the retained eigenvectors and {\eqref{eq:neural-score-grid-constructed-error}},
\begin{align*}
\|W_q\|_{\op}&\le\tau_q^{-1/2}=q^{1/p},\\
\|b_q\|&\le\|W_q\|_{\op}\|\E_{\theta_0}[F_q(X)]\|\le B\sqrt K\,q^{1/p}\le Bq^{1/2+1/p}.
\end{align*}
By construction, $\E_{\theta_0}[U_q(X)]=0$ and $\Sigma_{U_q}(\theta_0)=I_{r_q}$.

{To bound the covariance at other parameter values, we compare variances under $P_\theta$ and $P_{\theta_0}$. By \Cref{ass:model} and compactness,} there exist constants $0<c_0\leq C_0<\infty$, independent of $q$, such that
\[
c_0\le\frac{p_\theta(x)}{p_{\theta_0}(x)}\le C_0,\quad \theta\in \supp(\Pi),\ x\in \cX.
\]
To compare the variances of a scalar function $h(X)$, apply these bounds to $\E_\theta[\{h(X)-b\}^2]$ for each $b\in\R$. Minimizing over $b$ gives
\[
c_0\Var_{\theta_0}\{h(X)\}\le\Var_\theta\{h(X)\}\le C_0\Var_{\theta_0}\{h(X)\}.
\]
Taking $h(X)=a^\top U_q(X)$, we have $\Var_{\theta_0}\{h(X)\}=\|a\|^2$ for every $a\in\R^{r_q}$.{} Thus $c_0I_{r_q}\preceq\Sigma_{U_q}(\theta)\preceq C_0I_{r_q}$ uniformly over $\theta\in \supp(\Pi)$ and $q$. Since
\[
\Sigma_{T_q}(\theta)=\begin{pmatrix}\Sigma_{U_q}(\theta)&0\\0&0\end{pmatrix},
\]
its rank is $r_q$, and all its nonzero eigenvalues lie in $[c_0,C_0]$. {Combining the bound on $\|W_q\|_{\op}$ with \eqref{eq:neural-score-grid-constructed-error} gives}
\[
\sup_{x\in \cX}\|T_q(x)\|
\le\tau_q^{-1/2}\sup_{x\in \cX}\|F_q(x)-\E_{\theta_0}[F_q(X)]\| \le2B\sqrt{K/\tau_q}
\le Cq^{1/2+1/p}.
\]
Thus the constructed encoder belongs to $\cT_{\Psi_q}$ by part (iii) and satisfies the spectral and output-norm bounds in \Cref{ass:growing-regularity}(b) with $b=1/2+1/p$.

\smallskip\noindent\textbf{Step 3{.} Information loss.}
{Fix $\theta\in\supp(\Pi)$ and choose a nearest grid point $\vartheta_j$ as in Step 1. To use \eqref{eq:information-loss-variational}, we need to approximate the score by a linear combination of the centered coordinates of $T_q$. We therefore reconstruct the centered $j$th block of $F_q$ from the retained coordinates and bound the error due to the discarded directions.}

{Write} $v_\ell^{(j)}\in\R^p$ for the $j$th block of $v_\ell$, and define the centered vectors
\[
F_q^c(X)=F_q(X)-\E_\theta[F_q(X)],\quad f_{j,q}^c(X)=f_{j,q}(X)-\E_\theta[f_{j,q}(X)].
\]
{Rescaling the retained coordinates by $\sqrt{\lambda_\ell}$ gives the reconstruction}
\[
\widetilde f_{j,q,\theta}(X)=\sum_{\ell\in\mathcal J_q}\sqrt{\lambda_\ell}\,v_\ell^{(j)}\{U_{q,\ell}(X)-\E_\theta[U_{q,\ell}(X)]\}.
\]
{Centering $U_q$ under $P_\theta$ removes the shift by $\E_{\theta_0}[F_q(X)]$ in its definition. Thus $\sqrt{\lambda_\ell}\{U_{q,\ell}(X)-\E_\theta[U_{q,\ell}(X)]\}=v_\ell^\top F_q^c(X)$ for each retained direction. Expanding $F_q^c$ in the full eigenvector basis and taking its $j$th block yields}
\[
f_{j,q}^c-\widetilde f_{j,q,\theta}=\sum_{\ell\notin\mathcal J_q}v_\ell^{(j)}v_\ell^\top F_q^c.
\]

{The sum has mean zero under $P_\theta$, so its expected squared norm is the sum of the variances of its $p$ components. By Step 2, each variance is bounded by $C_0$ times the corresponding variance under $P_{\theta_0}$. Under $P_{\theta_0}$, the projections $v_\ell^\top F_q(X)$ are uncorrelated with variances $\lambda_\ell$. Hence}
\begin{equation}\label{eq:score-reconstruction-error}
\E_\theta[\|f_{j,q}^c-\widetilde f_{j,q,\theta}\|^2]\mathrel{\le} C_0\sum_{\ell\notin\mathcal J_q}\lambda_\ell\|v_\ell^{(j)}\|^2\le C_0p\tau_q.
\end{equation}
{For the last inequality, each discarded eigenvalue is less than $\tau_q$,} and $\sum_\ell\|v_\ell^{(j)}\|^2=p$ by taking the trace of the $j$th diagonal block of $\sum_\ell v_\ell v_\ell^\top=I_{pK}$.

{Since $\E_\theta[s_\theta(X)]=0$, centering $f_{j,q}$ under $P_\theta$ can only decrease its squared $L_2(P_\theta)$ approximation error.} The reconstruction $\widetilde f_{j,q,\theta}$ lies in the span of the centered coordinates of $T_q$, so the variational characterization in \eqref{eq:information-loss-variational} gives
\begin{align}
\mathcal L_{\mathrm{info}}(T_q,\theta)
&\le\E_\theta[\|s_\theta-\widetilde f_{j,q,\theta}\|^2]\notag\\
&\le2\E_\theta[\|s_\theta-f_{j,q}^c\|^2]+2\E_\theta[\|f_{j,q}^c-\widetilde f_{j,q,\theta}\|^2]\notag\\
&\le2\E_\theta[\|s_\theta-f_{j,q}\|^2]+2C_0p\tau_q\notag\\
&\le CL^2K^{-2/p}+4\varepsilon_q^2+2C_0p\tau_q
\le C(q^{-2/p}+\varepsilon_q^2).\label{eq:constructive-projection-bound}
\end{align}
Here we used \eqref{eq:score-reconstruction-error} in the third line and the approximation bound in Step 1 in the last line, together with $K\asymp q$ and $\tau_q=q^{-2/p}$. Taking the supremum over $\theta\in\supp(\Pi)$ in \eqref{eq:constructive-projection-bound} gives $\rho_q\le C(q^{-2/p}+\varepsilon_q^2)\to0$, as required by \Cref{ass:score-approximation}(b). In particular, if $\varepsilon_q=O(q^{-1/p})$, then $\rho_q=O(q^{-2/p})$.
\end{proof}

\subsection{Additional sufficient conditions}\label{app:score-smoothness-details}

\smallskip\noindent\textbf{A sufficient condition for score regularity.}

A sufficient condition for the score smoothness bound \eqref{eq:score-holder-main} is that the log density is twice differentiable on a convex neighborhood $V$ of $\supp(\Pi)$ and
\begin{equation}\label{eq:score-hessian-condition}
\sup_{\theta\in \supp(\Pi),\,\eta\in V}\E_\theta[\|\nabla_\eta^2\log p_\eta(X)\|_{\op}^2]\le L^2.
\end{equation}
\begin{proof}[Verification of the score-smoothness sufficient condition]
For $\theta,\vartheta\in \supp(\Pi)$, the line segment between them lies in $V$, and
\[
s_\theta(X)-s_\vartheta(X)=\int_0^1\nabla_\eta^2\log p_{\vartheta+t(\theta-\vartheta)}(X)(\theta-\vartheta)\,dt.
\]
Jensen's inequality and \eqref{eq:score-hessian-condition} therefore give \eqref{eq:score-holder-main}.
\end{proof}

Uniform approximation of the scores on $\cX$ by neural networks yields \eqref{eq:neural-score-grid-error}; the finite parameter grid permits parallel concatenation, followed by the linear transformation in Step~2. For an $\alpha$-smooth target on a fixed box in $\R^d$, with integer $\alpha>2$, standard $\tanh$ network approximation results (e.g., \citet[Theorem~5.1]{deryck2021tanh}) give width $O(H^d)$, function error $O(H^{-\alpha})$ and derivative errors of order $O((\log H)^jH^{-(\alpha-j)})$, $j=1,2$, with constants depending on $d,\alpha$, the box and target smoothness norms. Thus width of order $\epsilon^{-d/\alpha}$ suffices for function error $\epsilon$ when these quantities are fixed. For score approximation one takes $d=d_X$; {uniform smoothness bounds over the parameter values give a common approximation bound for the score family.}

\smallskip\noindent\textbf{Saddlepoint approximation with growing summary dimension.}
For the polynomial relative error bound in \Cref{ass:growing-regularity}(b), retain the output-norm and covariance bounds in that part, and let $f_{T,\theta,\lambda,v}$ denote the density of $v^\top T^{\mathrm e}(X)$ under the exponentially tilted distribution with tilt $\lambda$, for a unit vector $v$ in the effective feature space. Suppose that for some constants $C,\kappa>0$ and $\beta\in(0,1]$,
\begin{equation}\label{eq:growing-marginal-smoothness}
\int_{\R}|f_{T,\theta,\lambda,v}(z+h)-f_{T,\theta,\lambda,v}(z)|\,dz
\le Cq^\kappa |h|^\beta,\quad |h|\le1,
\end{equation}
uniformly over regular encoders, $\theta\in\Theta$, unit vectors $v$, and $\|\lambda\|\le c/(1+2B_q)$ for some $c>0$. Then the relative saddlepoint error is $O(q^\nu/k)$ for $k\ge C_0q^\nu$, for some fixed $\nu>0$ and $C_0<\infty$ and sufficiently small $c_\rho>0$ in \Cref{ass:growing-regularity}(b).

\begin{proof}
For small enough $c_\rho$, the uniform covariance bounds imply that the tilted covariance remains uniformly bounded above and away from zero for $\|\lambda\|\le c/(1+2B_q)$, since exponential tilting changes density ratios by bounded factors. Minimizing the tilted cumulant generating function minus $\lambda^\top t$ on this ball gives an interior minimizer by its uniform Hessian lower bound and the bound on $\|t-\mu_{T^{\mathrm e}}(\theta)\|$. Thus the saddlepoint exists and its tilt lies in the stated ball. Standardize the tilted feature vector to obtain $Z$ of dimension $d\le q$ with mean zero, identity covariance and $\|Z\|\le H_q:=C(1+B_q)=O(q^b)$, where we take $H_q\ge1$. The marginal densities of $Z$ along unit vectors satisfy \eqref{eq:growing-marginal-smoothness} with possibly a different constant, since the standardization rescales each projection by a factor bounded above and away from zero{; for shifts outside the original range, use the bound $2$ on the $L_1$ distance}. Write $\varphi(u)=\E[e^{iu^\top Z}]$.

\smallskip\noindent {\bf Characteristic-function bounds.}
For $\|u\|\le c_1/H_q$, applying $1-\cos x\ge c_2x^2$ for small $|x|$ to $u^\top(Z-Z')$, where $Z'$ is an independent copy of $Z$, gives $|\varphi(u)|\le e^{-c_3\|u\|^2}$. For larger frequencies, put $r=\|u\|$ and let $f$ denote the density of $u^\top Z/r$. Choose $\delta=c_4q^{-\kappa/\beta}\le1$ so that the right-hand side of \eqref{eq:growing-marginal-smoothness} is at most $1/2$ for $|h|\le\delta$. Then $\int\min\{f(z),f(z-h)\}\,dz\ge3/4$. For $w$ on the unit circle with $\overline w\varphi(u)=|\varphi(u)|$, we have
\[
\int |e^{irz}-w|^2 f(z)\,dz
=\int |e^{irz}-we^{irh}|^2 f(z-h)\,dz=2(1-|\varphi(u)|).
\]
Bounding the sum of the two integrands from below on their common density by $|1-e^{irh}|^2/2$ gives $1-|\varphi(u)|\ge c_5|1-e^{irh}|^2$. With $h=\min(\delta,1/r)$, this yields
\[
\sup_{\|u\|\ge c_1/H_q}|\varphi(u)|\le1-c_6q^{-D_0},\quad D_0=2b+2\kappa/\beta.
\]
Also, taking $h=\pi/r$ for $r\ge\pi$ in the Fourier transform of the difference of the two marginal densities gives $|\varphi(u)|\le Cq^\kappa r^{-\beta}$. Thus, for $R_q=C_7q^{\kappa/\beta}\ge\pi$ with $C_7$ sufficiently large, $|\varphi(u)|\le (R_q/r)^\beta/2$ whenever $r\ge R_q$.

\smallskip\noindent {\bf Fourier expansion near zero.}
As in \Cref{lem:primitive-saddlepoint}, {the Fourier inversion theorem} reduces the problem to showing that the integral of $\varphi(u/\sqrt k)^k$, divided by $(2\pi)^{d/2}$, equals $1+O(q^\nu/k)$. On the ball $\|u\|\le k^{1/12}$, expansion of the logarithm of the characteristic function gives
\[
k\log\varphi(u/\sqrt k)=-\|u\|^2/2+iA_k(u)+B_k(u),
\]
Here $A_k$ is a real odd cubic polynomial. We have $|A_k(u)|\le CH_q^3\|u\|^3/\sqrt k$ and $|B_k(u)|\le CH_q^4\|u\|^4/k$. For $k\ge C_0q^\nu$ with $\nu$ sufficiently large, the entire ball lies in the logarithm expansion region and $\sup|B_k|\le1$. Hence
\[
\left|\varphi(u/\sqrt k)^k-e^{-\|u\|^2/2}(1+iA_k(u))\right|
\le \frac Ck e^{-\|u\|^2/2}(H_q^4\|u\|^4+H_q^6\|u\|^6).
\]
The cubic term integrates to zero. After division by $(2\pi)^{d/2}$, integration of the bound is at most $C(H_q^4d^2+H_q^6d^3)/k$ by Gaussian moments.

\smallskip\noindent {\bf Fourier tail bounds.}
For the remaining integral, split the frequencies into $k^{1/12}<\|u\|\le c_1\sqrt k/H_q$, $c_1\sqrt k/H_q<\|u\|\le R_q\sqrt k$, and $\|u\|>R_q\sqrt k$. The first part, after Gaussian normalization, is at most $C^d e^{-c_8 k^{1/6}}$ by the small-frequency bound. The second is at most $(C R_q\sqrt k)^d e^{-c_6 kq^{-D_0}}$ by the intermediate-frequency bound. For the third, radial integration of $(R_q/r)^{\beta k}2^{-k}$ after the change of variable $u=\sqrt k\,v$ gives an upper bound $(C R_q\sqrt k)^d 2^{-k}d/(\beta k-d)$ whenever $\beta k>d$. Each bound, and the omitted Gaussian tail, is $O(k^{-1})$ uniformly for $k\ge C_0q^\nu$ upon increasing the fixed exponent $\nu$ and constant $C_0$. Indeed $d\le q$, $H_q,R_q$ are polynomial in $q$, and $k^{1/6}$ and $kq^{-D_0}$ then dominate $q\log k$. The integral is absolutely convergent by the high-frequency bound, so the inversion formula applies. Taking $\nu$ also large enough that $H_q^4d^2+H_q^6d^3=O(q^\nu)$ proves the stated relative error. Only one-dimensional marginal densities, not a joint density for $T^{\mathrm e}(X)$, are required.
\end{proof}

\smallskip\noindent\textbf{Global identification.} Under the assumptions of \Cref{lem:v3-separation}, the encoders constructed in \Cref{app:constructive-score} with vanishing information loss have a common positive mean-separation constant $c_*$. To verify \Cref{ass:growing-regularity}(c), the decoder class must have a Lipschitz bound $L_q$ with $1/(4L_q)\le c_*$. The decoder approximation requirement in \Cref{ass:decoder}(c) must also be verified for the resulting classes. The joint verification in \Cref{app:concrete-joint} addresses this issue for the concrete polynomial encoder class.

\subsection{Uniform bounds as the summary dimension grows}\label{app:redundant-encoder-extension}
{We extend the risk and transfer bounds to growing $q$ by tracking the dependence of their constants on the summary dimension. We first determine how small the training risk must be to guarantee mean separation. We then obtain a uniform expansion of the Bayes risk and combine it with the transfer bound in \Cref{lem:smooth-transfer}.}

Throughout this subsection, $c,C$ denote positive constants independent of $q,m,n,T$ and the effective rank, and may vary from line to line. Write $B=1\vee 2B_q=O(q^b)$ and $L=1+L_q+M_q=O(q^a)$. The model, prior and covariance eigenvalue bounds are fixed. All derivative norms are multilinear operator norms, and calculations are in effective coordinates. A sufficient choice of the exponent in \Cref{thm:growing-efficiency} is
\begin{equation}\label{eq:growing-exponents}
{\omega:=\max\{1+b+5a,\ \nu/2+a,\ (p+1)a,\ 2+3a\}.}
\end{equation}

\begin{lemma}[Low-risk identification for growing summaries]\label{lem:growing-small-risk-identification}
Under \Cref{ass:prior-tail,ass:model,ass:encoder}, \Cref{ass:growing-regularity}, and \Cref{ass:decoder}(a), the thresholds in \Cref{lem:low_risk_T_reg} may be chosen as
\begin{equation}\label{eq:growing-small-risk-thresholds}
\varepsilon_{0,q}=c q^{-(2p+2)a},\quad
m_{0,q}=\left\lceil C q^{1+4a}\right\rceil.
\end{equation}
For $m\ge m_{0,q}$, every pair with $\risk_m(g,T)\le\varepsilon_{0,q}$ satisfies \eqref{eq:small-risk-identification}. The constants are uniform over the effective ranks.
\end{lemma}

\begin{proof}
{We follow the proof of \Cref{lem:low_risk_T_reg}, tracking how the error bound at the population means and the step size in the finite differences depend on $q$.}

\smallskip\noindent{\textbf{Step~1. Uniform error at the population means.}} {Write $h(\theta)=g\{\mu_T(\theta)\}-\theta$. We first show that the thresholds in \eqref{eq:growing-small-risk-thresholds} can be chosen so that $\sup_{\theta\in\Theta}\|h(\theta)\|<c_0/L$ for any fixed $c_0>0$.}

{For unit vectors $v$ and $\xi$ in the summary and parameter spaces, respectively, differentiation gives}
\[
{v^\top\nabla_\theta\mu_T(\theta)\xi=\E_\theta\big[v^\top\{T(X)-\mu_T(\theta)\}\,s_\theta(X)^\top\xi\big].}
\]
{By the Cauchy--Schwarz inequality and the covariance bound, this is $O(1)$ uniformly in $q$.} {For the second derivative, replace the score by $\nabla_\theta^2p_\theta(X)/p_\theta(X)$ applied to two unit directions. This ratio is uniformly bounded by \Cref{ass:model} and has mean zero by differentiation of $\int p_\theta(x)\,dx=1$ in the interior and continuity at the boundary. Thus $\|\nabla_\theta^j\mu_T\|_{\op}\le C$ for $j=1,2$, and $\Lip(h)\le CL$.}

{Let $r_m(\theta)=\E_\theta[\|g(\overline T_m)-\theta\|^2]$. Using $\tr\{\Sigma_T(\theta)\}\le Cq$ in the pointwise bound preceding \eqref{eq:small-risk-integrated-bias} gives}
\[
 r_m(\theta)^{1/2}\ge \|h(\theta)\|-CL\sqrt{q/m}.
\]
{If $\|h(\theta_0)\|\ge c_0/L$ at some $\theta_0\in\Theta$, the Lipschitz bound gives $\|h(\theta)\|\ge c_0/(2L)$ throughout $\Theta\cap B(\theta_0,c_1/L^2)$ for sufficiently small $c_1>0$. To bound the prior mass of this set, fix a ball $B(\theta_{\mathrm c},r)\subset\Theta$. By convexity,}
\[
{B\big((1-t)\theta_0+t\theta_{\mathrm c},tr\big)\subset\Theta\cap B(\theta_0,Ct),\qquad 0<t\le1.}
\]
{Taking $t$ proportional to $L^{-2}$ and using the lower bound on $\pi$ gives prior mass at least $cL^{-2p}$. For $m\ge CqL^4$, the sampling error $CL\sqrt{q/m}$ is at most $c_0/(4L)$. Integrating over this set yields}
\[
\risk_m(g,T)\ge \frac{c_0^2}{16L^2}\Pi\{\supp(\Pi)\cap B(\theta_0,c_1/L^2)\}\ge cL^{-2p-2}.
\]
{Since $L=O(q^a)$, the sample size requirement is met by taking $m_{0,q}$ as in \eqref{eq:growing-small-risk-thresholds} with $C$ sufficiently large. The lower bound on the risk then contradicts $\risk_m(g,T)\le\varepsilon_{0,q}$ for sufficiently small $c$.}

\smallskip\noindent{\textbf{Step~2. Mean separation.}} {To bound $G_T(\theta)$ from below in every direction, we take finite differences inside the ball constructed in Step~1, now with $t=c_3/L$ and center $z=(1-t)\theta+t\theta_{\mathrm c}$. This also covers $\theta\in\partial\Theta$. For a unit vector $v\in\R^p$, put $s=tr/2$. Applying the error bound from Step~1 at $z$ and $z+sv$, followed by Taylor's theorem for $\mu_T$, gives}
\[
{s\le 2c_0/L+L_q\|\mu_T(z+sv)-\mu_T(z)\|\le 2c_0/L+L_qs\{\|G_T(\theta)v\|+C(\|z-\theta\|+s/2)\}.}
\]
Choose $c_3$ sufficiently small that $L_q C(\|z-\theta\|+s/2)\le1/4$, and then $c_0$ so small that $2c_0/(Ls)\le1/4$. Dividing by $L_qs$ yields $\|G_T(\theta)v\|\ge1/(2L_q)$.

{For $\|\theta-\vartheta\|\le c_4/L$ with $c_4$ sufficiently small, Taylor's theorem and the uniform bound on $\nabla^2\mu_T$ now give the mean separation in \eqref{eq:small-risk-identification}. For $\|\theta-\vartheta\|>c_4/L$, the same conclusion follows from}
\[
{\|\theta-\vartheta\|\le 2c_0/L+L_q\|\mu_T(\theta)-\mu_T(\vartheta)\|}
\]
{by taking $c_0\le c_4/4$. All these choices are independent of $q$ and the effective rank.}
\end{proof}

\begin{lemma}[Posterior expansion and full-prior risk]\label{lem:growing-posterior-expansion}
Suppose \Cref{ass:prior-tail,ass:model,ass:encoder} and \Cref{ass:growing-regularity} hold. Fix $c_{\mathrm{sep}}>0$ and let $T\in\cT_q^{\mathrm{reg}}(c_{\mathrm{sep}}/L)$.
Use the evaluation regions \eqref{eq:growing-evaluation-region}, and suppose $q^\omega/\sqrt m\to0$, with $\omega$ as in \eqref{eq:growing-exponents}. In effective coordinates write $\Delta_k=\overline T_k-\mu_T(\theta)$ and $K_T=J_T^{-1}G_T^\top\Sigma_T^{-1}$. Then
\begin{equation}\label{eq:growing-posterior-linear}
\sup_{\theta\in\Theta_{m,q}}
\|g^\star_{m,T}(\overline T_m)-\theta-K_T(\theta)\Delta_m\|_{L_2(P_\theta^m)}
\le C\left\{\frac{q^{1+b+4a}}m+\frac{q^{\nu+a}}{m^{3/2}}\right\}.
\end{equation}
{With $u_{m,q}=1-\Pi(\Theta_{m,q})$, the remainder bound $b_{m,q}$ in \eqref{eq:training-risk-moment-risk} has the following analogue for growing $q$.}
\begin{equation}\label{eq:growing-training-remainder-definition}
\begin{split}
|m{\risk_m(g^\star_{m,T},T)}-A(T)|\le b_{m,q}:=C\bigg\{&
\frac{q^{1+b+5a}}{\sqrt m}+
\frac{q^{2+2b+8a}}m+\frac{q^{\nu+2a}}m\\
&+
\frac{q^{2\nu+2a}}{m^2}+q^{1+2a}u_{m,q}\bigg\}=o(1).
\end{split}
\end{equation}
The bounds hold uniformly over these encoders and their effective ranks.
\end{lemma}

\begin{proof}
{We first prove the interior expansion \eqref{eq:growing-posterior-linear}. Because the saddlepoint approximation in \Cref{ass:growing-regularity}(b) is available only near the population mean, we localize the posterior using concentration of the summary statistic before applying Laplace's method. We then compare the Bayes risk under the full prior with the GMM risk, as in \Cref{lem:prior-truncation}, to obtain \eqref{eq:growing-training-remainder-definition}.}

\smallskip\noindent{\textbf{Step~1. Moment and concentration bounds.}} {We need a fourth moment bound for $\Delta_k$ and a radius within which the sample mean lies with high probability. For $Y=T(X)-\mu_T(\theta)$, we have $\E_\theta\|Y\|^2\le Cq$ and $\|Y\|\le B$, so $\E_\theta\|Y\|^4\le CB^2q$.} Expanding the fourth moment of a sum of independent centered vectors gives
\begin{equation}\label{eq:growing-summary-fourth}
\E_\theta[\|\Delta_k\|^4]\le C\left(\frac{q^2}{k^2}+\frac{B^2q}{k^3}\right).
\end{equation}
{Since $B^2/(mq)=o(1)$, it follows that $(\E_\theta\|\Delta_k\|^4)^{1/2}\le Cq/k$ for $k\ge m$.}

{For the concentration bound, take a $1/2$-net of the unit sphere in $\R^{d_T}$ with at most $5^{d_T}$ points. Each projection $v^\top Y$ along a net direction is bounded in absolute value by $B$ and has variance at most $C$. Bernstein's inequality gives}
\[
{P_\theta^k\left\{|v^\top\Delta_k|>C\left(\sqrt{y/k}+By/k\right)\right\}\le 2e^{-y},\qquad y>0.}
\]
{Since $\|\Delta_k\|\le2\max_v|v^\top\Delta_k|$, taking a union bound with $y=d_T\log 5+x$ and using $d_T\le q$ yields}
\[
{P_\theta^k\left\{\|\Delta_k\|>C\left[\sqrt{\frac{q+x}{k}}+\frac{B(q+x)}k\right]\right\}\le 2e^{-x},\qquad x>0.}
\]
{Fix a sufficiently large $K$ and set}
\[
h=C_h\sqrt{q\log m/m},\quad E_\theta=\{\|\Delta_m\|\le h\}{.}
\]
{As $\omega>b+1/2$ and $q\le m^{1/(2\omega)}$ eventually, we have $Bh=o(1)$. Taking $x=(p+K)\log m$ and $C_h$ sufficiently large gives $\sup_{\theta\in\Theta}P_\theta^m(E_\theta^c)\le Cm^{-(p+K)}$.}

\smallskip\noindent{\textbf{Step~2. Posterior localization.}} {We show that the posterior concentrates within distance $C_1Lh$ of $\theta$. More precisely, for $C_1$ sufficiently large,}
\begin{equation}\label{eq:growing-posterior-tail}
\E_\theta\left[\mathbf1_{E_\theta}
\Pi\{\|\vartheta-\theta\|>C_1Lh\mid\overline T_m\}\right]
\le Cm^{-K}.
\end{equation}

{Let $F_\theta=\{\vartheta\in\Theta:\|\vartheta-\theta\|>C_1Lh\}$. For $\vartheta\in F_\theta$, mean separation implies that on $E_\theta$,}
\[
\|\overline T_m-\mu_T(\vartheta)\|\ge\|\mu_T(\theta)-\mu_T(\vartheta)\|-h\ge({c_{\mathrm{sep}}}C_1-1)h{.}
\]
{Choosing $C_1$ so that $c_{\mathrm{sep}}C_1-1>1$, we obtain $\sup_{\vartheta\in F_\theta}P_\vartheta^m(E_\theta)\le Cm^{-(p+K)}$ by Step~1.}

{To convert this testing bound into a posterior concentration bound, we lower-bound the denominator in Bayes' formula. The likelihood ratio based on the summary is}
\[
R_\vartheta(\overline T_m)
=\E_\theta\left[\prod_{i=1}^m\frac{p_\vartheta(X_i)}{p_\theta(X_i)}\,\middle|\,\overline T_m\right].
\]
{Using a regular conditional distribution of the sample given $\overline T_m$ under $P_\theta^m$, we define $R_\vartheta$ simultaneously for all $\vartheta$. By convexity of $\Theta$ and boundedness of the score, the absolute log likelihood ratio for the full sample is at most $Cm\|\vartheta-\theta\|$. Thus $R_\vartheta\ge e^{-C}$ whenever $\|\vartheta-\theta\|\le m^{-1}$. The ball construction in the proof of \Cref{lem:growing-small-risk-identification} gives $\Pi\{B(\theta,m^{-1})\}\ge cm^{-p}$ uniformly in $\theta$. Hence}
\[
{\int_\Theta R_\vartheta(\overline T_m)\,d\Pi(\vartheta)\ge cm^{-p}\qquad P_\theta^m\text{-almost surely}.}
\]
{Since $E_\theta$ depends on the sample only through $\overline T_m$, Bayes' formula and a change of measure give}
\begin{align*}
\E_\theta[\mathbf1_{E_\theta}\Pi(F_\theta\mid\overline T_m)]
&\le Cm^p\int_{F_\theta}\E_\theta[\mathbf1_{E_\theta}R_\vartheta(\overline T_m)]\,d\Pi(\vartheta)\\
&=Cm^p\int_{F_\theta}P_\vartheta^m(E_\theta)\,d\Pi(\vartheta)\le Cm^{-K},
\end{align*}
which proves \eqref{eq:growing-posterior-tail}.

\smallskip\noindent{\textbf{Step~3. Derivatives of the local rate function.}} {We next quantify the dependence on $q$ of the derivatives used in the local posterior expansion. We claim that, for $\|t-\mu_T(\vartheta)\|\le c/B$ with $c$ sufficiently small,}
\begin{equation}\label{eq:growing-rate-derivatives}
\|{\nabla^2}I_T\|_{\op}\le C,\quad
\|{\nabla^3}I_T\|_{\op}\le CB,\quad
\|{\nabla_\vartheta}\log\det V_T\|\le CqB.
\end{equation}

{First, for $\|\lambda\|\le 1/B$, the density of the tilted law relative to $P_\vartheta$ is bounded above and away from zero. Comparing variances as in the proof of \eqref{eq:uniform-tilted-covariance} and using \Cref{ass:growing-regularity}(b) gives $c_1I\preceq\nabla^2_{\lambda\lambda}\Lambda_T\preceq CI$ on this ball. Thus}
\[
{\Lambda_T(\lambda,\vartheta)-\lambda^\top t\ge (c_1/2)\|\lambda\|^2-\|t-\mu_T(\vartheta)\|\,\|\lambda\|.}
\]
{For $c<c_1/2$, the right-hand side is positive on the boundary, whereas the objective vanishes at zero. Its minimum is attained in the interior and solves the saddlepoint equation. Strict convexity in effective coordinates gives uniqueness, and the same inequality at the minimum yields}
\begin{equation*}
\|\lambda_T(t,\vartheta)\|\le C\|t-\mu_T(\vartheta)\|,
\quad cI\preceq V_T(t,\vartheta)\preceq CI.
\end{equation*}

{To bound mixed derivatives of $\Lambda_T$, fix $(t,\vartheta)$ in this region, set $\lambda=\lambda_T(t,\vartheta)$ and center $T(X)$ at its tilted mean $\mu_\lambda=\E_{\vartheta,\lambda}[T(X)]$. Writing $Y_\lambda=T(X)-\mu_\lambda$, we have, for increments $v$ and $u$,}
\begin{align*}
&\Lambda_T(\lambda+v,\vartheta+u)-\Lambda_T(\lambda,\vartheta)-v^\top\mu_\lambda\\
&\quad=\log Z(v,u),\quad
Z(v,u)=\E_{\vartheta,\lambda}\left[e^{v^\top Y_\lambda}\frac{p_{\vartheta+u}(X)}{p_\vartheta(X)}\right].
\end{align*}
{At $(v,u)=(0,0)$, each derivative in a summary direction $a$ inserts a factor $a^\top Y_\lambda$, while derivatives in parameter directions act on the density ratio. By \Cref{ass:model}, the latter derivatives through order three are bounded uniformly over unit directions. For any such derivative $D(X)$ and unit summary directions $a_1,a_2$, the Cauchy--Schwarz inequality gives}
\[
|\E_{\vartheta,\lambda}[(a_1^\top Y_\lambda)(a_2^\top Y_\lambda)D(X)]|
\le \|D\|_\infty(a_1^\top V_Ta_1)^{1/2}(a_2^\top V_Ta_2)^{1/2}\le C.
\]
{The same bound holds with at most one centered factor. With three factors, bounding one by $B$ gives $CB$. Since $Z(0,0)=1$, these bounds carry over to the derivatives of $\log Z$ through order three. Thus all second and third derivatives of $\Lambda_T$ are bounded by $C$ except for $\nabla^3_{\lambda\lambda\lambda}\Lambda_T$, whose norm is at most $CB$.}

{By the identities in the proof of \Cref{lem:cramer-derivatives}, the first derivatives of $\lambda_T$ and the Hessian blocks of $I_T$ are uniformly bounded. Differentiating those blocks once more gives $\|\nabla^3 I_T\|_{\op}\le CB$. Likewise, the total derivative of $V_T=\nabla^2_{\lambda\lambda}\Lambda_T(\lambda_T,\vartheta)$ has norm at most $CB$. For every unit parameter direction $\xi$,}
\[
{|\xi^\top\nabla_\vartheta\log\det V_T|=\big|\tr\{V_T^{-1}(\nabla_\vartheta V_T)[\xi]\}\big|\le d_T\|V_T^{-1}\|_{\op}\|(\nabla_\vartheta V_T)[\xi]\|_{\op}\le CqB,}
\]
{which completes the proof of \eqref{eq:growing-rate-derivatives}.}

{At $(t,\vartheta)=(\mu_T(\theta),\theta)$, \Cref{lem:cramer-derivatives} gives
\[
\nabla^2_{\vartheta\vartheta}I_T=J_T(\theta)\qquad\text{and}\qquad \nabla^2_{\vartheta t}I_T=-G_T(\theta)^\top\Sigma_T(\theta)^{-1}.
\]
Taking directional derivatives in the mean separation bound gives $\sigma_{\min}\{G_T(\theta)\}\ge c_{\mathrm{sep}}/L$ in the interior and hence, by continuity, throughout $\Theta$. Thus $J_T\succeq cL^{-2}I_p$. By the definition of $K_T$ and the covariance eigenvalue bounds,}
\begin{equation}\label{eq:growing-influence-bounds}
\|K_T\|_{\op}\le CL,\quad
K_T\Sigma_TK_T^\top=J_T^{-1},\quad
\tr(J_T^{-1})\le CL^2.
\end{equation}

\smallskip\noindent{\textbf{Step~4. Location of the minimum-divergence estimator.}} {Fix $\theta\in\Theta_{m,q}$ and $\|t-\mu_T(\theta)\|\le h$. We show that the minimizer $\gamma_T(t)$ is unique and satisfies}
\begin{equation}\label{eq:growing-gamma-location}
\|\gamma_T(t)-\theta\|\le CL\|t-\mu_T(\theta)\|.
\end{equation}

{For any $\vartheta\in\Theta$, put $x=\|t-\mu_T(\vartheta)\|$. The upper Hessian bound for $\Lambda_T$ in Step~3 gives a global lower bound on the rate function. Indeed, restricting the supremum defining $I_T$ to tilts of length $s\le1/B$ in the direction of $t-\mu_T(\vartheta)$ gives}
\[
{I_T(t,\vartheta)\ge\sup_{0\le s\le1/B}\{sx-Cs^2\}\ge\frac{cx^2}{1+Bx},}
\]
{where the last inequality follows by taking $s$ to be a sufficiently small constant times $x/(1+Bx)$. At $\vartheta=\theta$, the rate function and its first summary derivative vanish at $\mu_T(\theta)$. Hence \eqref{eq:growing-rate-derivatives} gives $I_T(t,\theta)\le Cy^2$ for $y=\|t-\mu_T(\theta)\|\le h$.}

{A minimizer $\gamma$ exists by compactness of $\Theta$ and lower semicontinuity of $I_T(t,\cdot)$. With $x=\|t-\mu_T(\gamma)\|$, we obtain}
\[
\frac{cx^2}{1+Bx}\le I_T(t,\gamma)\le I_T(t,\theta)\le Cy^2.
\]
{Solving the quadratic inequality gives $x\le C(y+By^2)\le Cy$ since $Bh=o(1)$. Mean separation now yields $\|\gamma-\theta\|\le CL(x+y)\le CLy$, proving \eqref{eq:growing-gamma-location} for every minimizer.}

{Let $w=C_wLh$, with $C_w$ large enough that $B(\gamma,w)$ contains $B(\theta,C_1Lh)$ and is contained in $B(\theta,2w)$. For sufficiently large $D$ in \eqref{eq:growing-evaluation-region}, $B(\theta,2w)$ lies in the interior of $\Theta$. Since $\omega>b+1/2+3a$, we have $BL^2w=o(1)$. Thus, throughout $B(\theta,2w)$, the uniform Lipschitz bound on $\mu_T$ gives $\|t-\mu_T(\vartheta)\|\le Cw=o(B^{-1})$. By \eqref{eq:growing-rate-derivatives}, the parameter Hessian differs from $J_T(\theta)$ by at most $CBw=o(L^{-2})$, so}
\[
cL^{-2}I_p\preceq {\nabla^2_{\vartheta\vartheta}I_T}(t,\vartheta)\preceq CI_p.
\]
{Strict convexity on this ball gives uniqueness. As in \Cref{lem:min-divergence-geometry}, the minimizer is measurable on the indicated neighborhood of the population means and can be defined to be constant elsewhere.}

\smallskip\noindent{\textbf{Step~5. Laplace expansion of the posterior mean.}} {We show that, uniformly over $\theta\in\Theta_{m,q}$,}
\[
{\|g^\star_{m,T}(\overline T_m)-\gamma_T(\overline T_m)\|_{L_2(P_\theta^m)}\le C\left(\frac{qBL^4}{m}+\frac{q^\nu L}{m^{3/2}}\right).}
\]
{Fix $t$ with $\|t-\mu_T(\theta)\|\le h$ and write $\gamma=\gamma_T(t)$. We first apply Laplace's method to bound the difference between $\gamma$ and the mean of the posterior restricted to $B(\gamma,w)$. We then use \eqref{eq:growing-posterior-tail} to control the effect of this restriction in $L_2(P_\theta^m)$.}

{For $\vartheta\in B(\gamma,w)$, Step~4 gives $\|t-\mu_T(\vartheta)\|=o(B^{-1})$. Also $q^\nu/m=o(1)$ by \eqref{eq:growing-exponents}. Thus \Cref{ass:growing-regularity}(b) applies throughout the ball. Write $z=\vartheta-\gamma$ and $f(z)=I_T(t,\gamma+z)-I_T(t,\gamma)$, and put}
\[
a(z)=\frac{\pi(\gamma+z)\det V_T(t,\gamma+z)^{-1/2}}
{\pi(\gamma)\det V_T(t,\gamma)^{-1/2}}.
\]
{Omitting the relative remainder and cancelling the factors independent of $z$, we obtain the approximate local posterior mean}
\[
\widetilde g_m^{\mathrm{loc}}(t)-\gamma
=\frac{\int_{\|z\|\le w}za(z)e^{-mf(z)}\,dz}{\int_{\|z\|\le w}a(z)e^{-mf(z)}\,dz}.
\]

{The leading quadratic approximation to $f$ is $Q(z)=z^\top Hz/2$, where $H=\nabla^2_{\vartheta\vartheta}I_T(t,\gamma)$. Since $\gamma$ is an interior minimizer, \eqref{eq:growing-rate-derivatives} and Taylor's theorem give}
\[
{|f(z)-Q(z)|\le CB\|z\|^3\le CBL^2w\,z^\top Hz.}
\]
{As $BL^2w=o(1)$, we have $f(z)\ge c z^\top Hz$. The bound on $\nabla_\vartheta\log\det V_T$ in \eqref{eq:growing-rate-derivatives} and the Lipschitz continuity of $\log\pi$ give}
\[
|\log a(z)|\le CqB\|z\|,\quad
|a(z)-1|\le CqB\|z\|e^{CqB\|z\|}.
\]

{To bound the denominator from below, we integrate over the ellipsoid $mz^\top Hz\le1$. Under the change of variables $y=\sqrt m H^{1/2}z$, we have $\|z\|\le CL\|y\|/\sqrt m$. Thus the ellipsoid lies inside $\{\|z\|\le w\}$ for sufficiently large $m$. On this ellipsoid, $mf(z)$ is bounded and $|\log a(z)|\le CqBL/\sqrt m=o(1)$ by \eqref{eq:growing-exponents}. The integrand is therefore bounded away from zero, giving a lower bound of $cm^{-p/2}\det(H)^{-1/2}$ for the denominator.}

{For the numerator, we use the following Gaussian bound for fixed $j\ge0$.}
\[
\int_{\R^p}\|z\|^j e^{CqB\|z\|-cmz^\top Hz}\,dz
\le C m^{-p/2}\det(H)^{-1/2}(L/\sqrt m)^j.
\]
{Indeed, under the same change of variables, $CqB\|z\|\le CqBL\|y\|/\sqrt m\le c\|y\|^2/2+C$, and the remaining Gaussian integral is finite.}

{By symmetry, $\int_{\|z\|\le w}ze^{-mQ(z)}\,dz=0$. Subtracting this integral and using}
\[
a(z)e^{-mf(z)}-e^{-mQ(z)}=(a(z)-1)e^{-mf(z)}+e^{-mf(z)}-e^{-mQ(z)}
\]
{together with $|e^{-u}-e^{-v}|\le|u-v|e^{-\min(u,v)}$, we bound the norm of the numerator by}
\[
C\int_{\|z\|\le w}\{qB\|z\|^2 e^{CqB\|z\|}+mB\|z\|^4\}e^{-cmz^\top Hz}\,dz.
\]
{Applying the Gaussian integral bound with $j=2,4$ and dividing by the denominator yields}
\begin{equation}\label{eq:growing-laplace-inner}
\|\widetilde g_m^{\mathrm{loc}}(t)-\gamma\|
\le C\{qBL^2+BL^4\}/m\le CqBL^4/m.
\end{equation}

{Let $\widetilde\Pi$ denote the approximate local posterior with density proportional to $a(z)e^{-mf(z)}$ on $\|z\|\le w$. The same integral bound with $j=2$ gives $\E_{\widetilde\Pi}\|z\|^2\le CL^2/m$. By \Cref{ass:growing-regularity}(b), the exact local posterior is obtained by reweighting $\widetilde\Pi$ by $1+r$, where $r=r_{m,T}(t,\gamma+z)$ satisfies $\sup|r|\le Cq^\nu/m$. Writing $\bar z=\E_{\widetilde\Pi}[z]$, the change in the posterior mean is}
\[
\frac{\E_{\widetilde\Pi}[z(1+r)]}{1+\E_{\widetilde\Pi}[r]}-\bar z=\frac{\E_{\widetilde\Pi}[(z-\bar z)r]}{1+\E_{\widetilde\Pi}[r]}.
\]
{The denominator is at least $1/2$ for sufficiently large $m$. By the Cauchy--Schwarz inequality and the second moment bound, the exact local posterior mean $g_m^{\mathrm{loc},\star}(t)$ therefore satisfies}
\begin{equation}\label{eq:growing-sp-mean-perturbation}
\|g_m^{\mathrm{loc},\star}(t)-\widetilde g_m^{\mathrm{loc}}(t)\|
\le C\frac{q^\nu}{m}\frac L{\sqrt m}.
\end{equation}

{We next control the contribution of the posterior mass outside the local ball. On $E_\theta$, set $t=\overline T_m$ and $\gamma=\gamma_T(t)$. By Step~4, $B(\theta,C_1Lh)\subseteq B(\gamma,w)$, so the posterior mass outside $B(\gamma,w)$ is at most $\Pi(F_\theta\mid\overline T_m)$. The full posterior mean is a mixture of the conditional means inside and outside this ball. Since these means differ by at most $\operatorname{diam}(\Theta)$,}
\[
{\|g^\star_{m,T}(\overline T_m)-g_m^{\mathrm{loc},\star}(\overline T_m)\|^2\le \operatorname{diam}(\Theta)^2\,\Pi(F_\theta\mid\overline T_m).}
\]
{Multiplying by $\mathbf1_{E_\theta}$ and taking expectations gives an upper bound of $Cm^{-K}$ by \eqref{eq:growing-posterior-tail}. On $E_\theta^c$, both $g^\star_{m,T}$ and $\gamma_T$ are bounded, and $P_\theta^m(E_\theta^c)\le Cm^{-(p+K)}$ by Step~1. Combining these bounds with \eqref{eq:growing-laplace-inner} and \eqref{eq:growing-sp-mean-perturbation} on $E_\theta$ proves the claimed $L_2$ bound for sufficiently large $K$.}

\smallskip\noindent{\textbf{Step~6. Linearization of the posterior mean and the GMM estimator.}} {To complete the proof of \eqref{eq:growing-posterior-linear}, it remains to linearize $\gamma_T(\overline T_m)$. We then derive the same leading term for the GMM estimator to compare the two risks.}

{For $\theta\in\Theta_{m,q}$, work first on $E_\theta$ and put $t=\overline T_m$ and $u=\gamma_T(t)-\theta$. Since $\gamma_T(t)$ is an interior minimizer, expanding $\nabla_\vartheta I_T(t,\gamma_T(t))=0$ about $(\mu_T(\theta),\theta)$ and using Step~3 gives}
\[
{0=J_T(\theta)u-G_T(\theta)^\top\Sigma_T(\theta)^{-1}\Delta_m+O\big(B(\|\Delta_m\|+\|u\|)^2\big).}
\]
{By \eqref{eq:growing-gamma-location}, $\|u\|\le CL\|\Delta_m\|$. Multiplying by $J_T(\theta)^{-1}$, whose norm is at most $CL^2$, yields}
\[
{\|\gamma_T(\overline T_m)-\theta-K_T(\theta)\Delta_m\|\le CBL^4\|\Delta_m\|^2.}
\]
{The right-hand side is $O(BqL^4/m)$ in root mean square by \eqref{eq:growing-summary-fourth}. On $E_\theta^c$, the left-hand side is at most $C(1+LB)$ by \eqref{eq:growing-influence-bounds} and compactness of $\Theta$. Its contribution to the root mean square is $O(m^{-2})$ for sufficiently large $K$. Together with Step~5, this proves \eqref{eq:growing-posterior-linear}.}

{For the GMM estimator, we first derive a bound valid for all $\theta\in\Theta$. The objective at the minimizer is no larger than at $\theta$, so the covariance bounds give $\|\overline T_m-\mu_T(\widehat\theta^{\gmm}_{T,m})\|\le C\|\Delta_m\|$. Mean separation then implies}
\[
\|\widehat\theta^{\gmm}_{T,m}-\theta\|\le CL\|\Delta_m\|,
\quad
\sup_{\theta\in \supp(\Pi)}\E_\theta[\|\widehat\theta^{\gmm}_{T,m}-\theta\|^2]\le CL^2q/m{.}
\]

{For $\theta\in\Theta_{m,q}$ and on $E_\theta$, this location bound places the GMM estimator in the interior for sufficiently large $D$. To expand its first-order condition, note that $G_T$, $\nabla^2\mu_T$ and $\nabla\Sigma_T$ are mixed derivatives of $\Lambda_T$ at $\lambda=0$ with at most two summary arguments. Step~3 therefore bounds their norms by $C$, and the same holds for $\nabla(\Sigma_T^{-1})$ by the covariance lower bound. Writing $u=\widehat\theta^{\gmm}_{T,m}-\theta$, we have}
\[
{\overline T_m-\mu_T(\theta+u)=\Delta_m-G_T(\theta)u+O(\|u\|^2).}
\]
{In the gradient of the GMM objective, differentiating the weight $\Sigma_T^{-1}$ gives a term quadratic in this residual. Substituting the expansion and using the Lipschitz bound on $G_T^\top\Sigma_T^{-1}$ thus gives}
\[
{0=J_T(\theta)u-G_T(\theta)^\top\Sigma_T(\theta)^{-1}\Delta_m+O\big((\|\Delta_m\|+\|u\|)^2\big).}
\]
{As for $\gamma_T$, we conclude that $\|u-K_T(\theta)\Delta_m\|\le CL^4\|\Delta_m\|^2$ on $E_\theta$. Including the contribution from $E_\theta^c$ as above gives a root mean square remainder of at most $CqL^4/m$.}

\smallskip\noindent\textbf{Step~7. Bayes risk under the full proposal.} We use the interior expansion of the posterior mean for a lower bound and the risk of the GMM estimator for an upper bound. For either estimator $\widetilde\theta$ and $\theta\in\Theta_{m,q}$, Step~6 gives
\[
\widetilde\theta-\theta=K_T(\theta)\Delta_m+e_m,\qquad
\{\E_\theta\|e_m\|^2\}^{1/2}\le C\left(\frac{qBL^4}{m}+\frac{q^\nu L}{m^{3/2}}\right).
\]
By \eqref{eq:growing-influence-bounds} and the Cauchy--Schwarz inequality,
\begin{align*}
\left|\E_\theta\|\widetilde\theta-\theta\|^2-\frac{\tr(J_T^{-1})}{m}\right|
&\le 2\sqrt{\frac{\tr(J_T^{-1})}{m}}\{\E_\theta\|e_m\|^2\}^{1/2}+\E_\theta\|e_m\|^2\\
&\le \frac{C}{m}\left(\frac{qBL^5}{\sqrt m}+\frac{q^\nu L^2}{m}
+\frac{q^2B^2L^8}{m}+\frac{q^{2\nu}L^2}{m^2}\right).
\end{align*}
Integrating the risk of the posterior mean over $\Theta_{m,q}$ alone gives a lower bound on the Bayes risk. The omitted integral of $\tr(J_T^{-1})/m$ is at most $CL^2u_{m,q}/m$. By Bayes optimality, the integrated risk of the GMM estimator gives an upper bound, with a contribution of at most $CL^2qu_{m,q}/m$ from $\Theta\setminus\Theta_{m,q}$ by Step~6. Combining the two bounds gives
\begin{align*}
&\big|m\risk_m(g^\star_{m,T},T)-A(T)\big|\\
&\qquad\le C\left(\frac{qBL^5}{\sqrt m}+\frac{q^\nu L^2}{m}
+\frac{q^2B^2L^8}{m}+\frac{q^{2\nu}L^2}{m^2}+L^2q u_{m,q}\right).
\end{align*}
Substituting $B=O(q^b)$ and $L=O(q^a)$ gives the bound in \eqref{eq:growing-training-remainder-definition}.

To see that the boundary contribution vanishes, fix $B(\theta_{\mathrm c},r_0)\subset\Theta$. By the ball construction in the proof of \Cref{lem:growing-small-risk-identification}, the contracted set $(1-\eta/r_0)\Theta+(\eta/r_0)\theta_{\mathrm c}$ lies at distance at least $\eta$ from $\Theta^c$ for $0<\eta<r_0$. Its volume is $(1-\eta/r_0)^p\operatorname{vol}(\Theta)$, so the omitted strip has volume at most $C\eta$. Since $\pi$ is bounded, taking $\eta$ equal to the width in \eqref{eq:growing-evaluation-region} gives
\begin{equation}\label{eq:growing-boundary-mass}
u_{m,q}\le Cq^{a+1/2}\sqrt{\log m/m}.
\end{equation}
By the assumed condition $q^\omega/\sqrt m\to0$ and the definition of $\omega$,
\[
\frac{q^{1+b+5a}}{\sqrt m}\le\frac{q^\omega}{\sqrt m},\quad \frac{q^{\nu+2a}}m\le\left(\frac{q^\omega}{\sqrt m}\right)^2.
\]
The second term in $b_{m,q}$ is bounded by the square of the first and the fourth by the square of the third. Finally,
\[
q^{1+2a}u_{m,q}\le C q^{3/2+3a}\sqrt{\log m/m}\to0.
\]
{Indeed, $\omega>3/2+3a$ and $q\le m^{1/(2\omega)}$ eventually, so the last bound tends to zero even with the factor $\sqrt{\log m}$. This also shows that $\Pi(\Theta_{m,q})\to1$.}
\end{proof}

\begin{lemma}[Learning and transfer with growing summaries]\label{lem:redundant-encoder-extension}

{Suppose the conditions of \Cref{thm:growing-efficiency} hold, and choose $T_q$ as in \Cref{ass:growing-regularity}(c). Then, with probability tending to one over the training data, $\That$ satisfies \eqref{eq:small-risk-identification} and}
\begin{equation}\label{eq:growing-oracle-comparison}
A(\That)\le A(T_q)+m\Delta_{N,m,q}^{\mathrm{train}}+2b_{m,q}.
\end{equation}
{With $A_m^{\mathrm{ev}}(T)$ evaluated under the normalized restriction of $\Pi$ to $\Theta_{m,q}$, we also have}
\begin{equation}
\label{eq:extended-root-risk-upper}
\begin{aligned}
&\left|\{n\E_m^{\mathrm{ev}}[\|\widehat\theta_{m\to n,q}-\theta\|^2]\}^{1/2}
-\{A_m^{\mathrm{ev}}(\That)\}^{1/2}\right|\\
&\quad \le {(1+C/\sqrt{\log m})}\left\{\frac{n\Delta_{N,m,q}^{\mathrm{train}}}{\Pi(\Theta_{m,q})}\right\}^{1/2} +C\sqrt n\left\{\frac{q^{1+b+4a}}m+\frac{q^{\nu+a}}{m^{3/2}}\right\}=o_{\Pp}(1).
\end{aligned}
\end{equation}
Moreover, $|A_m^{\mathrm{ev}}(\That)-A(\That)|\le Cq^{2a}u_{m,q}=o(1)$ {on the same event.}
\end{lemma}

\begin{proof}
{We first use the Bayes risk expansion for $T_q$ to establish the regularity of $\That$. We can then apply the same expansion to $\That$ and use \Cref{lem:smooth-transfer} to compare the linearization errors at sample sizes $m$ and $n$.}

\smallskip\noindent{\textbf{Step~1. Regularity and risk comparison.}} {We work on the event that \eqref{eq:population-training-guarantee} holds and $m\Delta_{N,m,q}^{\mathrm{train}}\le1$. This event has probability tending to one by the assumed training guarantee and the bound $m\Delta_{N,m,q}^{\mathrm{train}}\le n\Delta_{N,m,q}^{\mathrm{train}}=o_{\Pp}(1)$.}

{Since $m\le n$, the transfer condition implies $q^\omega/\sqrt m\le q^\omega\sqrt n/m\to0$. By \Cref{lem:constructive-score}, $A(T_q)=O(1)$. As $T_q\in\cT_q^{\mathrm{reg}}(c_{\mu,q})$ and $c_{\mu,q}=1/(4L_q)\ge 1/(4L)$, \Cref{lem:growing-posterior-expansion} gives $\risk_m(g^\star_{m,T_q},T_q)=O(m^{-1})$. The risk comparison in \eqref{eq:neural-excess-risk} therefore gives}
\[
\risk_m(\ghat,\That)\le{\risk_m(g^\star_{m,T_q},T_q)}+\Delta_{N,m,q}^{\mathrm{train}}\mathrel{\le}{C/m.}
\]
{The thresholds in \eqref{eq:growing-small-risk-thresholds} satisfy $m\varepsilon_{0,q}\to\infty$ and $m\ge m_{0,q}$ eventually, since $\omega\ge(p+1)a$ and $2\omega\ge1+4a$. Thus $\risk_m(\ghat,\That)\le\varepsilon_{0,q}$ for all sufficiently large $m$, and \Cref{lem:growing-small-risk-identification} gives \eqref{eq:small-risk-identification} for $\That$. Applying \eqref{eq:growing-training-remainder-definition} to both encoders and using \eqref{eq:neural-excess-risk} yields}
\[
\begin{aligned}
A(\That)-b_{m,q}
&\le m{\risk_m(g^\star_{m,\That},\That)}
\le m\risk_m(\ghat,\That)\\
&\le m{\risk_m(g^\star_{m,T_q},T_q)}+m\Delta_{N,m,q}^{\mathrm{train}}\\
&\le A(T_q)+b_{m,q}+m\Delta_{N,m,q}^{\mathrm{train}},
\end{aligned}
\]
which proves \eqref{eq:growing-oracle-comparison}.

\smallskip\noindent\textbf{Step~2. Transfer of the linearization error.} Condition on the training data. In effective coordinates, write $T=\That$ and $g=\ghat$. For $\theta\in\Theta_{m,q}$, we compare the remainders $Z_k=g(\overline T_k)-\theta-K_T(\theta)\Delta_k$ at $k=m$ and $k=n$ using \Cref{lem:smooth-transfer}.

In \Cref{lem:smooth-transfer}, take $K=K_T(\theta)$, $\delta_{m,q}=Dq^{a+1/2}\sqrt{\log m/m}$ and $w=C_h\sqrt{q\log m/m}$. By \eqref{eq:growing-influence-bounds}, $\|K_T(\theta)\|_{\op}\le CL$. Since $\tr\{\Sigma_T(\theta)\}\le Cq$, the quantity $\eta$ in \Cref{lem:smooth-transfer} is at most $C/\sqrt{\log m}$. By Step~1 of the proof of \Cref{lem:growing-posterior-expansion}, we can choose $C_h$ so that $p_k=P_\theta^k(\|\Delta_k\|>w)\le Cm^{-A}$ for all $k\ge m$, with $A$ large enough that $L_qB_qm^{-A/2}=O(m^{-2})$. We then take $D$ sufficiently large that $L_qw\le \delta_{m,q}/4$. Using the moment bounds from the same step in \eqref{eq:smooth-transfer} gives
\[
\|Z_n\|_2\le (1+C/\sqrt{\log m})\|Z_m\|_2+C(M_q q/m+m^{-2}).
\]

At sample size $m$, decompose $Z_m$ as
\[
Z_m=\{g(\overline T_m)-g^\star_{m,T}(\overline T_m)\}+\{g^\star_{m,T}(\overline T_m)-\theta-K_T(\theta)\Delta_m\}.
\]
Since $T\in\cT_q^{\mathrm{reg}}(c_{\mu,q})$ by Step~1, \eqref{eq:decoder-training-guarantee} bounds the mean square of the first term under the full proposal by $\Delta_{N,m,q}^{\mathrm{train}}$. Restricting the integral to $\Theta_{m,q}$ and normalizing introduces the factor $1/\Pi(\Theta_{m,q})$. The second term is bounded in root mean square uniformly on $\Theta_{m,q}$ by \eqref{eq:growing-posterior-linear}. Taking the $L_2$ norm under the evaluation distribution and using $M_q q\le Cq^{1+b+4a}$, we obtain
\begin{align*}
\big\{\E_m^{\mathrm{ev}}\|Z_n\|^2\big\}^{1/2}
&\le (1+C/\sqrt{\log m})
\left\{\frac{\Delta_{N,m,q}^{\mathrm{train}}}{\Pi(\Theta_{m,q})}\right\}^{1/2}\\
&\quad+C\left\{\frac{q^{1+b+4a}}m+\frac{q^{\nu+a}}{m^{3/2}}\right\}.
\end{align*}
By \eqref{eq:growing-influence-bounds}, the leading term satisfies
$n\E_m^{\mathrm{ev}}[\|K_T\Delta_n\|^2]=A_m^{\mathrm{ev}}(T)$.
The reverse triangle inequality applied in $L_2$ to $g(\overline T_n)-\theta$ and $K_T\Delta_n$, followed by multiplication by $\sqrt n$, now proves the absolute-value bound in \eqref{eq:extended-root-risk-upper}.

\smallskip\noindent{\textbf{Step~3. Convergence of the risk bounds.}} {By \eqref{eq:growing-boundary-mass}, $\Pi(\Theta_{m,q})\to1$, so the training term in \eqref{eq:extended-root-risk-upper} is $o_{\Pp}(1)$ by assumption.} The first deterministic transfer term vanishes because $\omega\ge1+b+4a$. For the second, write
\[
\frac{q^{\nu+a}\sqrt n}{m^{3/2}}
=\frac{q^\omega\sqrt n}{m}\frac{q^{\nu+a-\omega}}{\sqrt m}=o(1),
\]
{since $2\omega\ge\nu+a$ and $q^\omega/\sqrt m\to0$. Finally, restricting the average of $\tr(J_T^{-1})$ to $\Theta_{m,q}$ and renormalizing changes it by at most $CL^2u_{m,q}$ by \eqref{eq:growing-influence-bounds}. This is $O(q^{2a}u_{m,q})=o(1)$ by \eqref{eq:growing-boundary-mass}.}
\end{proof}

\subsection{Proof of the growing-dimensional efficiency theorem}\label{app:proof-growing-efficiency}

\begin{proof}[Proof of \Cref{thm:growing-efficiency}]
Choose $T_q$ as in \Cref{ass:growing-regularity}(c). On the event in \Cref{lem:redundant-encoder-extension}, the information inequality in \Cref{lem:score-projection} and the comparison in \eqref{eq:growing-oracle-comparison} give
\[
0\le A(\That)-A_{\mle}\le A(T_q)-A_{\mle}+m\Delta_{N,m,q}^{\mathrm{train}}+2b_{m,q}.
\]
By \Cref{lem:constructive-score}, $A(T_q)-A_{\mle}\le C\rho_q\to0$. Moreover, $m\Delta_{N,m,q}^{\mathrm{train}}=o_{\Pp}(1)$ since $m\le n$, and $b_{m,q}\to0$ by \Cref{lem:growing-posterior-expansion}. As the event has probability tending to one, $A(\That)=A_{\mle}+o_{\Pp}(1)$.

By \Cref{lem:redundant-encoder-extension}, replacing $A(\That)$ by $A_m^{\mathrm{ev}}(\That)$ changes it by $o_{\Pp}(1)$. Thus \eqref{eq:extended-root-risk-upper} yields
\[
\{n\E_m^{\mathrm{ev}}[\|\widehat\theta_{m\to n,q}-\theta\|^2]\}^{1/2}
=\sqrt{A_{\mle}}+o_{\Pp}(1).
\]
Squaring proves the claimed risk expansion.
\end{proof}

%%%%%%%%%%%%%%%%%%%%%%%%%%%%%%%%%%%%%%%%%%%%%%%%%%%%%%%%%%%%%%%%%%%
%%%%%%%%%%%%%%%%%%%%%%%%%%%%%%%%%%%%%%%%%%%%%%%%%%%%%%%%%%%%%%%%%%%
\section{Verification for Concrete Encoder and Decoder Classes}\label{app:concrete}

We construct classes of encoders with square activations and decoders with $\tanh$ activations that jointly satisfy the network assumptions of \Cref{thm:growing-efficiency}. The polynomial representation of the encoders facilitates both score approximation and uniform control of the saddlepoint error. \Cref{tab:concrete-networks} summarizes the architectures and constraints; \Cref{thm:s4-efficiency} states the resulting bounds.

\begin{table}[!htbp]
\renewcommand{\thetable}{S\arabic{table}}
\caption{Overview of the encoder and decoder classes}\label{tab:concrete-networks}
\centering
\small
\renewcommand{\arraystretch}{1.16}
\begin{tabular}{@{}>{\raggedright\arraybackslash}p{.266\linewidth}@{\hspace{.024\linewidth}}>{\raggedright\arraybackslash}p{.350\linewidth}@{\hspace{.024\linewidth}}>{\raggedright\arraybackslash}p{.334\linewidth}@{}}
\toprule
& \textbf{Encoder} $T_\psi$ & \textbf{Decoder} $g_\phi$ \\
\midrule
Input dimension & $d_X$ & $q$ \\
Output dimension & $q$ & $p$ \\
Hidden activation & $\sigma(x)=x^2$ & $\tanh(x)$ \\
Output layer & Affine & Scaled $\tanh$ \\
Number of hidden layers & $O(\log q)$ & $1$ \\
Hidden width & $O(q)$ & Sufficiently large, depending on $m,q$ \\
Parameter space & Compact, depending on $q$ & Compact, depending on $m,q$ \\
Additional constraints & First and second moment constraints under the uniform distribution & First and second derivative constraints \\
\bottomrule
\end{tabular}
\end{table}
\FloatBarrier

\begin{assumptionB}[Additional model conditions for the concrete construction]\label{ass:s4-model}
Suppose that Assumptions~\ref{ass:prior-tail}, \ref{ass:model}, \ref{ass:score-approximation}(a), and \ref{ass:growing-regularity}(a) hold. We additionally assume the following.
\begin{enumerate}[label=\textup{(\alph*)}]
\item The model is identifiable on $\Theta$.
\item The observation space is $\cX=[-1,1]^{d_X}$ for some fixed $d_X$.
\item The score $s_\theta(x)$ is continuously differentiable in $x$ and satisfies
\[
\sup_{\theta\in\Theta}\int_{\cX}\|\nabla_x s_\theta(x)\|_{\mathrm F}^2\,dU_{\cX}(x)<\infty,
\]
where $U_{\cX}$ denotes the uniform probability measure on $\cX$ and $\|\cdot\|_{\mathrm F}$ denotes the Frobenius norm.
\end{enumerate}
\end{assumptionB}

\begin{corollary}[Asymptotic efficiency for concrete encoder and decoder classes]\label{thm:s4-efficiency}
Suppose \Cref{ass:s4-model} holds. There exist constants $q_0,C_0,D>0$ and classes of feedforward encoders with square activations and decoders with $\tanh$ activations, defined in \Cref{def:s4-encoder,def:s4-decoder} for which the following hold.
\begin{enumerate}[label=\textup{(\alph*)}]
\item For all $q\ge q_0$ and $m\ge C_0q^5$, the two classes jointly satisfy Assumptions~\ref{ass:encoder}, \ref{ass:decoder}, \ref{ass:score-approximation}(b), and \ref{ass:growing-regularity}(b)--(c) with $a=0$, $b=1$, and $\nu=5$. Moreover,
\[
 B_q=O(q),\quad L_q,M_q=O(1),\quad \rho_q=O(q^{-2/d_X}),\quad \varepsilon_{\mathrm{approx},m,q}=O(q^{5/2}/m),
\]
where $\rho_q$ is the uniform information loss of the comparison encoders $T_q$ in \eqref{eq:score-dictionary}.
\item Suppose the fitted encoder and decoder satisfy \eqref{eq:empirical_risk_minimizer} and the population training guarantee \eqref{eq:population-training-guarantee} holds with probability tending to one. If $m\le n$, $q\to\infty$, $q^{5/2}\sqrt n/m\to0$, and $\varepsilon_{{\rm gen},N,m,q}+\varepsilon_{{\rm op},N,m}=o_{\Pp}(n^{-1})$, then
\[
 \E_m^{\mathrm{ev}}\big[\|\widehat\theta_{m\to n,q}-\theta\|^2\big]=\frac{A_{\mle}}{n}+o_{\Pp}(n^{-1}).
\]
\end{enumerate}
For both parts, we use $\Theta_{m,q}$ in \eqref{eq:growing-evaluation-region} with $a=0$ for evaluation and the corresponding threshold $(D/2)\sqrt{q\log m/m}$ in \Cref{ass:decoder}(b).
\end{corollary}

{Unless stated otherwise, we work under \Cref{ass:s4-model} throughout this section.} By \Cref{ass:model} and compactness, the Lebesgue densities $p_\theta$ satisfy $c_f\le p_\theta(x)\le C_f$ uniformly over $(\theta,x)\in\Theta\times\cX$ for some constants $0<c_f<C_f<\infty$.

We verify the encoder and decoder conditions in \Cref{app:concrete-encoder,app:concrete-decoder}, respectively, and combine the constructions in \Cref{app:concrete-joint}.

\subsection{Verification of the encoder conditions}\label{app:concrete-encoder}

We establish the moment bounds, vanishing efficiency gap and global mean separation, and the uniform saddlepoint approximation for the polynomial encoder class.

\subsubsection{Construction of the encoder class}\label{app:square-class}

The encoder depth determines the maximal degree of its polynomial features. We choose the width so that any collection of $q$ polynomials up to this degree can be represented simultaneously.

\begin{definition}[Square-activation encoder class]\label{def:s4-encoder}
Consider a fully connected neural network with $\ell_q$ hidden layers, each of width $w_q$, and an affine output layer,
\[
\begin{gathered}
 h_0=x,\qquad h_j=(W_jh_{j-1}+b_j)^{\odot2},\quad 1\le j\le\ell_q,\\
 T_\psi(x)=W_{\ell_q+1}h_{\ell_q}+b_{\ell_q+1}\in\R^q,
\end{gathered}
\]
where the square is applied coordinatewise and $\psi$ collects all weights and biases.

For $k\ge0$, let $D_k=\binom{k+d_X}{d_X}-1$. We choose $\ell_q$ to be the smallest positive integer satisfying $D_{2^{\ell_q}}\ge2q$, and set $w_q=2D_{2^{\ell_q}}$. These choices yield $\ell_q=O(\log q)$ and $w_q=O(q)$ for fixed $d_X$.

Fix $0<a_0\le1\le a_1$ and $a_2>0$, independently of $q$. For $R_q>0$, let $\Psi_q$ consist of all $\psi\in[-R_q,R_q]^{d_\psi}$ for which $T=T_\psi$ satisfies
\begin{equation}\label{eq:v3-moments}
 \|\E_{U_{\cX}} T\|\le a_2 q,\qquad \operatorname{spec}(\Cov_{U_{\cX}} T)\subseteq\{0\}\cup[a_0,a_1].
\end{equation}
Define $\cT_{\Psi_q}=\{T_\psi:\psi\in\Psi_q\}$.
\end{definition}

Here $D_k$ is the number of nonconstant monomials of total degree at most $k$. Writing $K=2^{\ell_q}$, we have $K\asymp q^{1/d_X}$ since $D_k\asymp k^{d_X}$. The choice of width ensures that all $D_K$ monomials can be constructed simultaneously, as shown in \Cref{lem:s4-polynomial}.

\begin{lemma}[Polynomial representation]\label{lem:s4-polynomial}
For the architecture in \Cref{def:s4-encoder}, every coordinate of $T_\psi$ is a polynomial of total degree at most $K$. Conversely, any $q$ polynomials of total degree at most $K$ can be represented simultaneously by a single such network with unrestricted weights and biases.
\end{lemma}

\begin{proof}
Each hidden layer at most doubles the polynomial degree, which proves the first assertion.

For the converse, let $M_k(x)\in\R^{D_k}$ denote the vector of all nonconstant monomials of total degree at most $k$. Since every polynomial of total degree at most $K$ is an affine function of $M_K(x)$, it suffices to construct the hidden layers such that
\[
 M_K(x)=A_Mh_{\ell_q}(x)+b_M
\]
for some matrix $A_M$ and vector $b_M$.

We show by induction that the hidden weights and biases can be chosen so that $M_{2^j}(x)$ is an affine function of $h_j(x)$ for every $j=0,\ldots,\ell_q$. The claim holds for $j=0$ since $M_1(x)=h_0(x)=x$. Suppose it holds for $j-1$. Each component of $M_{2^j}(x)$ can be written as a product $ab$, where each factor is either a component of $M_{2^{j-1}}(x)$ or the constant $1$. By induction, $a+b$ and $a-b$ are affine functions of $h_{j-1}(x)$. We can therefore choose two neurons in layer $j$ to produce $(a+b)^2$ and $(a-b)^2$. Their outputs yield $ab$ by the identity
\[
 ab=\tfrac14\big[(a+b)^2-(a-b)^2\big].
\]
Repeating this construction for all components of $M_{2^j}(x)$ requires at most $2D_{2^j}\le w_q$ neurons, completing the induction. Taking $j=\ell_q$, we can thus represent any $q$ polynomials of total degree at most $K$ simultaneously by a single affine output layer.
\end{proof}

The choice $D_K\ge2q$ allows full-rank encoders to span different subspaces after centering. If $D_K=q$, any two full-rank encoders would differ only by an invertible affine transformation.

\begin{samepage}
\begin{lemma}[Properties of the encoder class]\label{lem:s4-encoder-properties}
Under \Cref{ass:s4-model}, for each $q$ there exists a finite $R_q>0$ such that the class in \Cref{def:s4-encoder} satisfies \Cref{ass:encoder} and has the following properties.
\begin{enumerate}[label=\textup{(\alph*)}]
\item Every polynomial map $T:\cX\to\R^q$ of total degree at most $K$ satisfying \eqref{eq:v3-moments} belongs to $\cT_{\Psi_q}$.
\item For all $T\in\cT_{\Psi_q}$ and $\theta\in\Theta$, the nonzero eigenvalues of $\Sigma_T(\theta)$ are bounded above and away from zero uniformly in $q$, $T$, and $\theta$.
\item The encoder output bound $B_q$ in \Cref{ass:encoder}(a) satisfies $B_q=O(q)$.
\end{enumerate}
\end{lemma}
\end{samepage}

\begin{proof}
The moment maps and the eigenvalues of the covariance matrix are continuous in $\psi$, so $\Psi_q$ is a closed subset of a compact box. The network is polynomial in $(\psi,x)$ and hence real analytic in $x$ on $\R^{d_X}$, with all input derivatives jointly continuous in $(\psi,x)$. This proves \Cref{ass:encoder}(a)--(b).

\smallskip\noindent\textbf{Part (a).}
Consider any polynomial map $T:\cX\to\R^q$ of total degree at most $K$ satisfying \eqref{eq:v3-moments}. By \Cref{lem:s4-polynomial}, there exists $\psi\in\R^{d_\psi}$ such that $T_\psi=T$. It remains to show that $\psi$ can be chosen to satisfy $\|\psi\|_\infty\le R_q$ for some finite $R_q$ independent of $T$.

Let $P=(P_\alpha)_{1\le|\alpha|\le K}$ be the vector of nonconstant tensor Legendre polynomials, ordered by total degree and normalized so that $1$ and the components of $P$ form an orthonormal basis for the space of polynomials of total degree at most $K$ under $U_{\cX}$. Writing $\mathsf L_j$ for the univariate Legendre polynomial with $\mathsf L_j(1)=1$, we have
\[
 P_\alpha(x)=\prod_{i=1}^{d_X}\sqrt{2\alpha_i+1}\,\mathsf L_{\alpha_i}(x_i).
\]
We can uniquely represent $T$ as
\[
 T(x)=b+AP(x),
\]
where $b\in\R^q$ and $A\in\R^{q\times D_K}$. By orthonormality,
\[
 \E_{U_{\cX}}T=b,\qquad \Cov_{U_{\cX}}T=AA^\top.
\]
Hence, \eqref{eq:v3-moments} implies that $\|b\|\le a_2q$ and $\|A\|_{\op}\le\sqrt{a_1}$.

By the construction in the proof of \Cref{lem:s4-polynomial}, we can fix the hidden weights and biases so that
\[
 P(x)=A_Ph_{\ell_q}(x)+b_P
\]
for some $A_P$ and $b_P$ independent of $T$. Consequently,
\[
 T(x)=AA_Ph_{\ell_q}(x)+(b+Ab_P).
\]
The resulting output weights and biases satisfy
\[
\begin{aligned}
 \|AA_P\|_{\op}&\le \|A\|_{\op}\|A_P\|_{\op}\le \sqrt{a_1}\|A_P\|_{\op},\\
 \|b+Ab_P\|&\le \|b\|+\|A\|_{\op}\|b_P\|\le a_2q+\sqrt{a_1}\|b_P\|.
\end{aligned}
\]
Both upper bounds are independent of $T$. Hence, for each $q$, we can choose a finite $R_q$ such that $\|\psi\|_\infty\le R_q$ for all polynomial maps in part (a). Moreover, $T_\psi=T$ satisfies \eqref{eq:v3-moments} by construction. Thus, $\psi\in\Psi_q$, proving part (a).

\smallskip\noindent\textbf{Part (b).}
Fix $T\in\cT_{\Psi_q}$ and $\theta\in\Theta$, and write $\Sigma_{T,U_{\cX}}=\Cov_{U_{\cX}}T$. Since $dx=2^{d_X}\,dU_{\cX}(x)$, the density bounds imply that for every $v\in\R^q$ and $z\in\R$,
\begin{equation}\label{eq:s4-density-comparison}
 2^{d_X}c_f\E_{U_{\cX}}(v^\top T-z)^2
 \le \E_\theta(v^\top T-z)^2
 \le 2^{d_X}C_f\E_{U_{\cX}}(v^\top T-z)^2.
\end{equation}
Since
\[
 \min_{z\in\R}\E_\theta(v^\top T-z)^2=\Var_\theta(v^\top T)=v^\top\Sigma_T(\theta)v,
\]
and similarly for $U_{\cX}$, minimizing each term in \eqref{eq:s4-density-comparison} over $z$ yields
\[
 2^{d_X}c_f v^\top\Sigma_{T,U_{\cX}}v\le v^\top\Sigma_T(\theta)v\le 2^{d_X}C_f v^\top\Sigma_{T,U_{\cX}}v.
\]
As $v$ is arbitrary, it follows that
\[
 2^{d_X}c_f\Sigma_{T,U_{\cX}}\preceq\Sigma_T(\theta)\preceq 2^{d_X}C_f\Sigma_{T,U_{\cX}}.
\]
Thus $\Sigma_T(\theta)$ and $\Sigma_{T,U_{\cX}}$ have the same null space. On its orthogonal complement, \eqref{eq:v3-moments} bounds the eigenvalues of $\Sigma_{T,U_{\cX}}$ between $a_0$ and $a_1$. Hence the nonzero eigenvalues of $\Sigma_T(\theta)$ lie in $[2^{d_X}c_fa_0,2^{d_X}C_fa_1]$, proving part (b) and \Cref{ass:encoder}(c).

\smallskip\noindent\textbf{Part (c).}
By \Cref{lem:s4-polynomial}, every $T\in\cT_{\Psi_q}$ is a polynomial map of total degree at most $K$. As in part (a), we can therefore write $T(x)=b+AP(x)$. Since $\|\mathsf L_j\|_\infty=1$ on $[-1,1]$,
\[
 \|P(x)\|^2\le\prod_{i=1}^{d_X}\sum_{j=0}^K(2j+1)=(K+1)^{2d_X}.
\]
Combining this with the bounds on $b$ and $A$ gives
\begin{equation}\label{eq:v3-envelope}
 B_q=\sup_{T\in\cT_{\Psi_q},x\in\cX}\|T(x)\|\le a_2q+\sqrt{a_1}(K+1)^{d_X}=O(q),
\end{equation}
which proves part (c).
\end{proof}

Parts (b) and (c) of \Cref{lem:s4-encoder-properties} verify the first two assertions of \Cref{ass:growing-regularity}(b).

\subsubsection{Vanishing efficiency gap and encoder regularity}\label{app:v3-ident}

We construct a sequence of encoders in \Cref{def:s4-encoder} with a vanishing efficiency gap by approximating the likelihood score with linear combinations of their centered features.

\begin{lemma}[Score approximation and vanishing efficiency gap]\label{lem:s4-score}
Suppose \Cref{ass:s4-model} holds and choose $R_q$ as in \Cref{lem:s4-encoder-properties}. Then there exists a sequence of encoders $T_q\in\cT_{\Psi_q}$ such that
\begin{equation}\label{eq:v3-score}
 \sup_{\theta\in\Theta}\mathcal L_{\mathrm{info}}(T_q,\theta)\le Cq^{-2/d_X}.
\end{equation}
Consequently, for all sufficiently large $q$,
\[
 0\le A_{\Psi_q}^\star-A_{\mle}\le A(T_q)-A_{\mle}\le Cq^{-2/d_X},
\]
where $C>0$ is independent of $q$.
\end{lemma}

\begin{proof}
\textbf{Step 1. Construction of the encoder.}
Let $P$ be the vector of Legendre polynomials defined in the proof of \Cref{lem:s4-encoder-properties}, and take $T_q$ to be its first $q$ components. By orthonormality, $T_q$ has mean zero and covariance $I_q$ under $U_{\cX}$. Thus $T_q$ satisfies \eqref{eq:v3-moments} and is an admissible full-rank encoder by \Cref{lem:s4-encoder-properties}(a).

Let $j_q$ be the largest integer such that $D_{j_q}\le q$. Since the components of $P$ are ordered by total degree, $T_q$ contains all nonconstant basis polynomials of total degree at most $j_q$. Every polynomial of total degree at most $j_q$ is therefore an affine function of $T_q$. We approximate each score component by such a polynomial. The inequalities $D_{j_q}\le q<D_{j_q+1}$ and $D_k\asymp k^{d_X}$ give $j_q+1\asymp q^{1/d_X}$.

\smallskip\noindent\textbf{Step 2. Legendre expansion of the score.}
Fix $\theta\in\Theta$ and a score component $f=s_{\theta,r}$. The normalized tensor Legendre polynomials $P_\alpha$ of all degrees, including $P_0=1$, form an orthonormal basis of $L_2(U_{\cX})$. Hence
\[
 f=\sum_\alpha c_\alpha P_\alpha\quad\text{in }L_2(U_{\cX}),\qquad c_\alpha=\int_{\cX} f(x)P_\alpha(x)\,dU_{\cX}(x).
\]
For $k\ge0$, let $f_k=\sum_{|\alpha|\le k}c_\alpha P_\alpha$. By Parseval's identity,
\begin{equation}\label{eq:s4-legendre-tail}
 \|f-f_{j_q}\|_{L_2(U_{\cX})}^2=\sum_{|\alpha|>j_q}c_\alpha^2.
\end{equation}

\smallskip\noindent\textbf{Step 3. Bounding the approximation error.}
To bound the tail sum, the Legendre differential equation gives
\[
 -\sum_{i=1}^{d_X}\partial_i[(1-x_i^2)\partial_iP_\alpha]=\lambda_\alpha P_\alpha,\qquad \lambda_\alpha=\sum_{i=1}^{d_X}\alpha_i(\alpha_i+1).
\]
Multiplying by $f$ and integrating by parts gives
\[
 \mathcal E(f,P_\alpha)=\lambda_\alpha c_\alpha,\qquad \mathcal E(f,h):=\sum_{i=1}^{d_X}\int_{\cX}(1-x_i^2)\partial_i f\,\partial_i h\,dU_{\cX}.
\]
The boundary terms vanish because $1-x_i^2=0$ at $x_i=\pm1$. Applying the same identity to $f_k$ and using orthonormality, we obtain
\[
 \mathcal E(f,f_k)=\mathcal E(f_k,f_k)=\sum_{|\alpha|\le k}\lambda_\alpha c_\alpha^2.
\]
Thus $0\le\mathcal E(f-f_k,f-f_k)=\mathcal E(f,f)-\sum_{|\alpha|\le k}\lambda_\alpha c_\alpha^2$. Letting $k\to\infty$ yields
\begin{equation}\label{eq:s4-legendre-energy}
 \sum_\alpha\lambda_\alpha c_\alpha^2\le\mathcal E(f,f)\le\int_{\cX}\|\nabla_x f(x)\|^2\,dU_{\cX}(x).
\end{equation}
For $|\alpha|>j_q$, the Cauchy--Schwarz inequality gives $\lambda_\alpha\ge|\alpha|^2/d_X\ge(j_q+1)^2/d_X$. Applying this bound to the tail sum in \eqref{eq:s4-legendre-tail} gives
\begin{equation}\label{eq:s4-legendre-scalar}
 \|f-f_{j_q}\|_{L_2(U_{\cX})}^2=\sum_{|\alpha|>j_q}c_\alpha^2\le\frac{d_X}{(j_q+1)^2}\sum_{|\alpha|>j_q}\lambda_\alpha c_\alpha^2\le\frac{d_X}{(j_q+1)^2}\mathcal E(f,f),
\end{equation}
where the last inequality follows from \eqref{eq:s4-legendre-energy}.

For each $r=1,\ldots,p$, let $s_{\theta,r}^{(j_q)}$ denote the Legendre expansion of $s_{\theta,r}$ truncated at total degree $j_q$, and set $s_\theta^{(j_q)}=(s_{\theta,1}^{(j_q)},\ldots,s_{\theta,p}^{(j_q)})^\top$. Summing \eqref{eq:s4-legendre-scalar} over the score components and applying the second inequality in \eqref{eq:s4-legendre-energy}, we obtain
\[
\begin{aligned}
 \|s_\theta-s_\theta^{(j_q)}\|_{L_2(U_{\cX})}^2&=\sum_{r=1}^p\|s_{\theta,r}-s_{\theta,r}^{(j_q)}\|_{L_2(U_{\cX})}^2\\
 &\le\frac{d_X}{(j_q+1)^2}\sum_{r=1}^p\mathcal E(s_{\theta,r},s_{\theta,r})\\
 &\le\frac{d_X}{(j_q+1)^2}\int_{\cX}\|\nabla_x s_\theta(x)\|_{\mathrm F}^2\,dU_{\cX}(x)\\
 &\le Cq^{-2/d_X},
\end{aligned}
\]
where the last inequality holds uniformly in $\theta\in\Theta$ by \Cref{ass:s4-model}(c) and $j_q+1\asymp q^{1/d_X}$.

\smallskip\noindent\textbf{Step 4. Information loss and efficiency gap.}
By Step 1, we can write $s_\theta^{(j_q)}(x)=b+BT_q(x)$. The same error bound holds up to a constant under $P_\theta$ since $\|h\|_{L_2(P_\theta)}^2\le 2^{d_X}C_f\|h\|_{L_2(U_{\cX})}^2$. Centering the approximant under $P_\theta$ can only reduce the squared error because the score has mean zero. Thus
\[
 \E_\theta\big[\|s_\theta(X)-B\{T_q(X)-\mu_{T_q}(\theta)\}\|^2\big]\le Cq^{-2/d_X}.
\]
Consequently, $\mathcal L_{\mathrm{info}}(T_q,\theta)\le Cq^{-2/d_X}$ for all $\theta\in\Theta$, which gives \eqref{eq:v3-score}. The efficiency bound follows from \Cref{lem:constructive-score} with $\rho_q\le Cq^{-2/d_X}$.
\end{proof}

To verify \Cref{ass:growing-regularity}(c), we also need global mean separation for $T_q$. The next lemma establishes this property for any encoder whose risk is sufficiently close to $A_{\mle}$, with a separation constant independent of $q$ and the decoder class. This independence is essential for the joint construction in \Cref{app:concrete-joint}.

\begin{lemma}[Mean separation near the information optimum]\label{lem:v3-separation}
Suppose that Assumptions~\ref{ass:prior-tail}, \ref{ass:model}, \ref{ass:score-approximation}(a), and \ref{ass:growing-regularity}(a) hold, that the model is identifiable on $\Theta$, and that the encoder class satisfies the covariance eigenvalue bounds in \Cref{ass:growing-regularity}(b). Then there exist constants $\xi,c_*>0$, independent of $q$ and the decoder class, such that
\[
A(T)\le A_{\mle}+\xi\quad\Longrightarrow\quad T\in\cT_q^{\mathrm{reg}}(c_*).
\]
\end{lemma}

\begin{proof}
We first establish separation through the expected likelihood scores, then use the score projection in \Cref{lem:score-projection} to transfer this bound to the encoder means.

\smallskip\noindent\textbf{Step 1. Separation by the likelihood score.}
For each $\vartheta\in\Theta$, we compare the expectations of the same score $s_{\vartheta}(X)$ under $P_\theta$ and $P_{\theta'}$. We measure their difference by
\[
 D(\theta,\theta'):=\left\{\int_\Theta\|\E_\theta s_{\vartheta}(X)-\E_{\theta'} s_{\vartheta}(X)\|^2\,d\Pi(\vartheta)\right\}^{1/2}.
\]
We show that $D(\theta,\theta')\ge c_0\|\theta-\theta'\|$ for all $\theta,\theta'\in\Theta$ and some $c_0>0$ depending only on the model and $\Pi$.

We establish this bound separately for parameter pairs that are bounded away from each other and for those that are sufficiently close. For any fixed $\delta>0$, the ratio $D(\theta,\theta')/\|\theta-\theta'\|$ is continuous on the compact set of pairs satisfying $\|\theta-\theta'\|\ge\delta$. Thus, to bound this ratio away from zero on this set, it suffices to show that $D(\theta,\theta')>0$ whenever $\theta\ne \theta'$.

To this end, suppose that $D(\theta,\theta')=0$. We will show that $\theta=\theta'$. By continuity in $\vartheta$ and $\supp(\Pi)=\Theta$, we have
\[
 \E_\theta s_{\vartheta}(X)=\E_{\theta'} s_{\vartheta}(X),\qquad \vartheta\in\Theta.
\]
Since the score is the gradient of the log density, the function
\[
 F(\vartheta):=(\E_\theta-\E_{\theta'})\log p_{\vartheta}(X)
\]
satisfies
\[
 \nabla F(\vartheta)=(\E_\theta-\E_{\theta'})s_{\vartheta}(X)=0.
\]
Hence $F$ is constant by convexity of $\Theta$. In particular,
\[
 0=F(\theta)-F(\theta')=\int_{\cX}(p_\theta-p_{\theta'})(\log p_\theta-\log p_{\theta'})\,dx.
\]
Since the logarithm is strictly increasing, the integrand is nonnegative and vanishes only where $p_\theta=p_{\theta'}$. Hence $P_\theta=P_{\theta'}$, and identifiability gives $\theta=\theta'$. We have therefore shown that, for every $\delta>0$, there exists $c_\delta>0$ such that
\begin{equation}\label{eq:s4-score-separation-away}
 D(\theta,\theta')\ge c_\delta\|\theta-\theta'\|\qquad\text{whenever }\|\theta-\theta'\|\ge\delta.
\end{equation}

It remains to establish a uniform lower bound for $D(\theta,\theta')/\|\theta-\theta'\|$ as $\theta$ approaches $\theta'$. To this end, we use a first-order Taylor expansion of the expected score.

Let $h=\theta-\theta'$. Expanding $p_\theta$ about $\theta'$ and using $\nabla_{\theta'} p_{\theta'}=p_{\theta'} s_{\theta'}$, we obtain
\[
\begin{aligned}
 \E_\theta s_{\vartheta}(X)-\E_{\theta'} s_{\vartheta}(X)&=\int_{\cX}s_{\vartheta}(x)\{p_\theta(x)-p_{\theta'}(x)\}\,dx\\
 &=M(\vartheta,\theta')h+O(\|h\|^2),
\end{aligned}
\]
where
\[
 M(\vartheta,\theta'):=\E_{\theta'}[s_{\vartheta}(X)s_{\theta'}(X)^\top].
\]
The remainder is uniform in $\vartheta,\theta'$ by \Cref{ass:model} and compactness.

We next bound the $L_2(\Pi)$ norm of the leading term from below by a constant multiple of $\|h\|$. For any unit vector $a\in\R^p$, we have
\[
 M(\theta',\theta')a=\mathcal I(\theta')a\ne0
\]
by \Cref{ass:score-approximation}(a). By continuity in $\vartheta$ and full support of $\Pi$, it follows that
\[
 \int_\Theta\|M(\vartheta,\theta')a\|^2\,d\Pi(\vartheta)>0.
\]
Since this integral is continuous in $(\theta',a)$ on the compact product of $\Theta$ and the unit sphere,
\[
 \kappa:=\inf_{\theta'\in\Theta,\,\|a\|=1}\left\{\int_\Theta\|M(\vartheta,\theta')a\|^2\,d\Pi(\vartheta)\right\}^{1/2}>0.
\]
Applying the reverse triangle inequality in $L_2(\Pi)$ to the Taylor expansion gives
\[
 D(\theta,\theta')\ge\left\{\int_\Theta\|M(\vartheta,\theta')h\|^2\,d\Pi(\vartheta)\right\}^{1/2}-C\|h\|^2\ge\kappa\|h\|-C\|h\|^2.
\]
Choose $\delta>0$ sufficiently small that $C\delta\le\kappa/2$. Then
\[
 D(\theta,\theta')\ge\frac{\kappa}{2}\|\theta-\theta'\|\qquad\text{whenever }\|\theta-\theta'\|\le\delta.
\]
Combining this bound with \eqref{eq:s4-score-separation-away} proves the desired result with $c_0=\min\{\kappa/2,c_\delta\}$.

\smallskip\noindent\textbf{Step 2. From score separation to encoder mean separation.}
We now use the score projection in \Cref{lem:score-projection} to relate the difference in expected scores under $P_\theta$ and $P_{\theta'}$ to the difference in encoder means $\mu_T(\theta)-\mu_T(\theta')$.

The finite second moments of $T$ and the uniform density lower bound imply $T\in L_2(dx)$. Thus \Cref{ass:model} permits differentiation under the integral defining $\mu_T$, and the projection argument in the proof of \Cref{lem:score-projection} applies. For each $\vartheta\in\Theta$, we can write
\[
 s_{\vartheta}(X)=B_{\vartheta}\{T(X)-\mu_T(\vartheta)\}+e_{T,\vartheta}(X),\qquad B_{\vartheta}:=G_T(\vartheta)^\top\Sigma_T(\vartheta)^\dagger.
\]
When we subtract the expectations under $P_\theta$ and $P_{\theta'}$, the centering term cancels and we obtain
\[
 (\E_\theta-\E_{\theta'})s_{\vartheta}(X)=B_{\vartheta}\{\mu_T(\theta)-\mu_T(\theta')\}+(\E_\theta-\E_{\theta'})e_{T,\vartheta}(X).
\]
We bound the two terms on the right-hand side separately.

For the first term, we bound $\|B_{\vartheta}\|_{\op}$ uniformly in $\vartheta$, $T$, and $q$. Let $c_\Sigma>0$ be the uniform lower bound on the nonzero eigenvalues of $\Sigma_T(\vartheta)$ in \Cref{ass:growing-regularity}(b). For any $a\in\R^p$, the vector $B_{\vartheta}^\top a=\Sigma_T(\vartheta)^\dagger G_T(\vartheta)a$ lies in the orthogonal complement of the null space of $\Sigma_T(\vartheta)$. Hence
\[
 c_\Sigma\|B_{\vartheta}^\top a\|^2\le (B_{\vartheta}^\top a)^\top\Sigma_T(\vartheta)(B_{\vartheta}^\top a).
\]
Since $a$ is arbitrary, combining this inequality with \eqref{eq:information-gap} yields
\[
 c_\Sigma B_{\vartheta}B_{\vartheta}^\top\preceq B_{\vartheta}\Sigma_T(\vartheta)B_{\vartheta}^\top=J_T(\vartheta)\preceq\mathcal I(\vartheta)\preceq\overline\iota I_p,
\]
where $\overline\iota:=\sup_{\vartheta\in\Theta}\|\mathcal I(\vartheta)\|_{\op}<\infty$. Thus $\|B_{\vartheta}\|_{\op}\le C_1:=\sqrt{\overline\iota/c_\Sigma}$.

To bound the second term, we first control the difference between the densities. Since $\Theta$ is convex and the parameter derivatives of the densities are uniformly bounded by \Cref{ass:model}, the mean value theorem gives $|p_\theta(x)-p_{\theta'}(x)|\le C\|\theta-\theta'\|$ uniformly in $x$. By compactness of $\cX$,
\[
 \|p_\theta-p_{\theta'}\|_{L_2(dx)}\le C\|\theta-\theta'\|.
\]
The lower bound $p_{\vartheta}\ge c_f$ and the trace of the second identity in \eqref{eq:information-gap} give
\[
 \|e_{T,\vartheta}\|_{L_2(dx)}^2\le c_f^{-1}\E_{\vartheta}\|e_{T,\vartheta}(X)\|^2=c_f^{-1}\mathcal L_{\mathrm{info}}(T,\vartheta).
\]
Applying the Cauchy--Schwarz inequality and using these two bounds, we obtain
\[
\begin{aligned}
 \|(\E_\theta-\E_{\theta'})e_{T,\vartheta}(X)\|&=\left\|\int_{\cX}e_{T,\vartheta}(x)\{p_\theta(x)-p_{\theta'}(x)\}\,dx\right\|\\
 &\le\|p_\theta-p_{\theta'}\|_{L_2(dx)}\|e_{T,\vartheta}\|_{L_2(dx)}\\
 &\le C_2\|\theta-\theta'\|\sqrt{\mathcal L_{\mathrm{info}}(T,\vartheta)}.
\end{aligned}
\]
Applying the triangle inequality in $L_2(\Pi)$ to the two terms in the difference of score expectations gives
\begin{equation}\label{eq:s4-score-separation-upper}
 D(\theta,\theta')\le C_1\|\mu_T(\theta)-\mu_T(\theta')\|+C_2\|\theta-\theta'\|\left\{\int_\Theta\mathcal L_{\mathrm{info}}(T,\vartheta)\,d\Pi(\vartheta)\right\}^{1/2}.
\end{equation}

\smallskip\noindent\textbf{Step 3. Controlling the integrated information loss.}
To complete the proof, it remains to bound the integrated information loss in \eqref{eq:s4-score-separation-upper} in terms of the efficiency gap $A(T)-A_{\mle}$. To this end, we compare the difference between the traces of the two information matrices with the corresponding difference between the traces of their inverses.

Fix $\vartheta\in\Theta$ and let $\lambda_j$ and $\eta_j$ denote the eigenvalues of $J_T(\vartheta)$ and $\mathcal I(\vartheta)$, respectively, both in increasing order. Since $J_T(\vartheta)\preceq\mathcal I(\vartheta)$, we have $0\le\lambda_j\le\eta_j\le\overline\iota$. If $J_T(\vartheta)$ is invertible, then
\[
 \eta_j-\lambda_j=\lambda_j\eta_j(\lambda_j^{-1}-\eta_j^{-1})\le\overline\iota^2(\lambda_j^{-1}-\eta_j^{-1}).
\]
Summing over $j$ gives
\[
 \mathcal L_{\mathrm{info}}(T,\vartheta)\le\overline\iota^2\left[\tr\{J_T(\vartheta)^{-1}\}-\tr\{\mathcal I(\vartheta)^{-1}\}\right].
\]
This inequality also holds when $J_T(\vartheta)$ is singular under our convention for the inverse trace. Integrating with respect to $\Pi$ and using \eqref{eq:oracle-risk} and the definition of $A_{\mle}$, we obtain
\[
 \int_\Theta\mathcal L_{\mathrm{info}}(T,\vartheta)\,d\Pi(\vartheta)\le\overline\iota^2\{A(T)-A_{\mle}\}.
\]
Choose $\xi>0$ such that $C_2\overline\iota\sqrt{\xi}\le c_0/2$. Whenever $A(T)-A_{\mle}\le\xi$, combining the preceding bound with Step 1 and \eqref{eq:s4-score-separation-upper} gives
\[
 c_0\|\theta-\theta'\|\le C_1\|\mu_T(\theta)-\mu_T(\theta')\|+\frac{c_0}{2}\|\theta-\theta'\|.
\]
The desired conclusion follows with $c_*=c_0/(2C_1)$. Both $\xi$ and $c_*$ are independent of $q$ and the decoder class.
\end{proof}

In particular, \Cref{lem:s4-score,lem:v3-separation} give $T_q\in\cT_q^{\mathrm{reg}}(c_*)$ for all sufficiently large $q$.

\subsubsection{Uniform saddlepoint approximation with growing summary dimension}\label{app:v3-fourier}

We follow the fixed-$q$ argument in \Cref{sec:primitive} based on exponential tilting and Fourier inversion. To make the dependence of the relative error on $q$ explicit, we use the encoder output bound to control the Taylor remainder near the origin and the polynomial structure of the encoders to bound the Fourier tails.

Fix a square-activation encoder $T\in\cT_{\Psi_q}$ with $1\le d_T\le q${, taking $R_q$ as in \Cref{lem:s4-encoder-properties}}. We work with $T^{\mathrm e}=U_T^\top T$ as in \Cref{lem:effective-reduction} and use the notation of \Cref{lem:tilting-geometry,lem:saddlepoint}. The following lemma gives a local version of \eqref{eq:saddlepoint-form} for growing $q$.

\begin{lemma}[Relative saddlepoint error]\label{lem:v3-sp}
There exist $c_\rho,C_0,C>0$ independent of $q,T,\theta,t,k$ such that, for $k\ge C_0q^5$, $\overline T^{\mathrm e}_k$ has a continuous density. Whenever $\|t-\mu_{T^{\mathrm e}}(\theta)\|\le c_\rho/(1+2B_q)$, we have
\begin{equation}\label{eq:v3-sp}
 p_{k,T}(t\mid\theta)=
 (k/2\pi)^{d_T/2}a_T(t,\theta)e^{-kI_T(t,\theta)}
 (1+r_{k,T}(t,\theta)),\qquad |r_{k,T}(t,\theta)|\le Cq^5/k.
\end{equation}
\end{lemma}

\begin{proof}
\textbf{Step 1. Exponential tilting.}
Fix $\theta$ and $t$ as in the statement. As in the proof of \Cref{lem:primitive-saddlepoint}, we first tilt the distribution so that $T^{\mathrm e}$ has mean $t$. To keep the eigenvalues of the tilted covariance matrix bounded above and away from zero as $q$ grows, we sharpen the tilt bound in \Cref{lem:tilting-geometry}. Specifically, we show that the saddlepoint equation
\[
 \nabla_\lambda\Lambda_T(\lambda,\theta)=\E_{\theta,\lambda}[T^{\mathrm e}]=t
\]
admits a solution with $\|\lambda\|\le(1+2B_q)^{-1}$.

Throughout this ball, $\|T^{\mathrm e}\|\le B_q$ gives $e^{-1}\le dP_{\theta,\lambda}/dP_\theta\le e$. The tilted input density therefore lies between $e^{-1}c_f$ and $eC_f$, so $cU_{\cX}\le P_{\theta,\lambda}\le CU_{\cX}$ as measures. By the variance comparison in the proof of \Cref{lem:tilting-geometry}, these density ratio bounds also extend the eigenvalue bounds in \Cref{lem:s4-encoder-properties}(b) to the tilted covariance matrix. Thus
\[
 \underline v I_{d_T}\preceq\Cov_{\theta,\lambda}(T^{\mathrm e})=\nabla^2_{\lambda\lambda}\Lambda_T(\lambda,\theta)\preceq\overline v I_{d_T}
\]
for constants $0<\underline v\le\overline v<\infty$ independent of $q,T,\theta$ and $\lambda$.

To see that the ball contains the desired tilt, note that the saddlepoint equation is the first-order condition for minimizing $F(\lambda)=\Lambda_T(\lambda,\theta)-\lambda^\top t$. We have $F(0)=0$, whereas on the boundary Taylor's theorem and the lower covariance bound give
\[
 F(\lambda)\ge -\|\lambda\|\|t-\mu_{T^{\mathrm e}}(\theta)\|+\tfrac12\underline v\|\lambda\|^2\ge(\underline v/2-c_\rho)\|\lambda\|^2>0
\]
for $c_\rho<\underline v/2$. The minimum of $F$ over the ball is therefore attained at an interior point $\lambda_T(t,\theta)$, which by strict convexity is the unique solution of the saddlepoint equation.

Under this tilt, $T^{\mathrm e}$ has mean $t$ and covariance $V_T(t,\theta)$. We therefore standardize $T^{\mathrm e}$ by setting
\[
 Y(x)=V_T(t,\theta)^{-1/2}\{T^{\mathrm e}(x)-t\}.
\]
We write $Y$ for $Y(X)$ and take expectations and variances under the tilted distribution unless otherwise indicated. By the covariance bounds above and \eqref{eq:v3-envelope},
\[
 \E Y=0,\quad\Cov Y=I_{d_T},\quad\sup_{x\in\cX}\|Y(x)\|\le Cq.
\]
Moreover, each component of $Y$ is a polynomial of total degree at most $K$ by \Cref{lem:s4-polynomial}.

Write $\varphi(s)=\E e^{is^\top Y}$ for the characteristic function of $Y$. For independent copies $Y_i$ of $Y$, let $f_k$ denote the density of $k^{-1/2}\sum_{i=1}^k Y_i$, whose existence and continuity we establish in Step~3.

Since $\overline T_k^{\mathrm e}=t$ corresponds to the standardized sum being zero, the change of measure in the proof of \Cref{lem:primitive-saddlepoint} gives
\[
 p_{k,T}(t\mid\theta)=e^{-kI_T(t,\theta)}k^{d_T/2}a_T(t,\theta)f_k(0).
\]
Thus, to establish \eqref{eq:v3-sp}, it suffices to show that
\[
 f_k(0)=(2\pi)^{-d_T/2}\{1+O(q^5/k)\}.
\]

\smallskip\noindent\textbf{Step 2. Bounds on the characteristic function.}
To analyze $f_k(0)$ in Step~3, we establish two bounds on $\varphi$. We first bound $|\varphi(s)|$ away from one for $\|s\|\ge a/q$, where $a>0$ is fixed, and then establish integrability of a sufficiently high power of $|\varphi|$. These bounds justify Fourier inversion and control the tails of the resulting integral.

\smallskip\noindent\textit{Step 2.1. A uniform gap away from the origin.}
For any fixed $a>0$, we show that there exists a constant $c_a>0$, independent of $q,T,\theta$ and $t$, such that
\begin{equation}\label{eq:v3-gap-fourier}
 \sup_{\|s\|\ge a/q}|\varphi(s)|\le1-c_a q^{-2}.
\end{equation}
Write $s=ru$ with $r\ge a/q$ and $\|u\|=1$. Let $P=u^\top Y$ and let $P'$ be an independent copy of $P$. Since $\varphi(ru)=\E e^{irP}$, we have
\[
 1-|\varphi(ru)|^2=\E[1-\cos\{r(P-P')\}].
\]
Let $S=\max_{\cX}P-\min_{\cX}P$. We distinguish two cases according to $rS$, the length of the interval over which the phase $rP$ varies.

\smallskip\noindent\textit{Case 1. $rS\le1$.}
Since $|r(P-P')|\le1$, we can use $1-\cos x\ge cx^2$ for $|x|\le1$. Together with $\Var(P)=1$ from Step~1, this gives
\[
 1-|\varphi(ru)|\ge\tfrac12(1-|\varphi(ru)|^2)\ge\tfrac12cr^2\E(P-P')^2=cr^2\ge ca^2q^{-2}.
\]

\smallskip\noindent\textit{Case 2. $rS>1$.}
The quadratic bound in Case~1 may no longer apply. We obtain a lower bound on $1-|\varphi(ru)|^2$ by integrating along parallel line segments on which $P$ varies by at least a fixed fraction of $S$.

Write $1-|\varphi(ru)|^2=\E[h(P)]$, where $h(v)=\E[1-\cos\{r(v-P')\}]$. On any interval $J$ of length at least $S/(2d_X)$, direct integration of the cosine gives
\begin{equation}\label{eq:v3-interval}
 \frac{1}{|J|}\int_J h(v)\,dv\ge 1-\left|\frac{\sin(r|J|/2)}{r|J|/2}\right|\ge c.
\end{equation}
Indeed, $r|J|/2>1/(4d_X)$, and $|\sin x/x|$ is uniformly below one for $x\ge1/(4d_X)$.

To construct line segments to which \eqref{eq:v3-interval} applies, join a minimizer of $P$ to a maximizer by changing one coordinate at a time. The increments of $P$ along the $d_X$ segments sum to $S$, so $P$ increases by at least $S/d_X$ along one of them. Write $x=(y,z)$, where $y$ is the coordinate that varies along this segment. Its endpoints $(y_1,z_0)$ and $(y_2,z_0)$ satisfy
\[
 P(y_2,z_0)-P(y_1,z_0)\ge S/d_X.
\]

When $d_X>1$, a single segment has zero volume in $\cX$. We keep $y_1$ and $y_2$ fixed and show that the difference remains at least $S/(2d_X)$ for $z$ near $z_0$. By Step~1, $P$ has total degree at most $K$. Applying Markov's inequality for polynomials to $P-(\max P+\min P)/2$ along each coordinate line gives $\|\partial_jP\|_\infty\le K^2S/2$ for every $j$. Hence, for $i=1,2$,
\[
 |P(y_i,z)-P(y_i,z_0)|\le (d_X-1)(K^2S/2)\|z-z_0\|_\infty\le S/(4d_X)
\]
whenever $\|z-z_0\|_\infty\le c_0K^{-2}$ for a sufficiently small constant $c_0>0$. Within $[-1,1]^{d_X-1}$, these $z$ form a box of volume at least $(c_0K^{-2})^{d_X-1}$, even when $z_0$ lies on the boundary. For $d_X=1$, we use the original segment with volume factor one.

For each such $z$, the interval $J_z=[P(y_1,z),P(y_2,z)]$ has length at least $S/(2d_X)$. Applying \eqref{eq:v3-interval} and then the derivative bound gives
\[
 cS\le\int_{J_z}h(v)\,dv\le\int_{-1}^1 h(P(y,z))|\partial_yP(y,z)|\,dy\le\frac{K^2S}{2}\int_{-1}^1 h(P(y,z))\,dy.
\]
The middle inequality follows by integrating the derivative of $H(P(y,z))$ from $y_1$ to $y_2$, where $H'=h\ge0$. It follows that $\int_{-1}^1 h(P(y,z))\,dy\ge cK^{-2}$ on each of these lines. Integrating over $z$ and using the lower bound on the tilted input density from Step~1, we obtain
\[
 1-|\varphi(ru)|\ge\tfrac12\E[h(P)]\ge cK^{-2}K^{-2(d_X-1)}=cK^{-2d_X}\ge c'q^{-2},
\]
since $K\asymp q^{1/d_X}$. This completes the proof of \eqref{eq:v3-gap-fourier}.

\smallskip\noindent\textit{Step 2.2. An integrable power of the characteristic function.}
We show that for some integer $k_0\le Cq^2$, the integral of $|\varphi|^{k_0}$ over $\R^{d_T}$ is at most $\exp(Cq^2)$. We first establish Fourier decay for uniformly distributed inputs and then transfer the integrability bound to the tilted law by comparing the distributions of sums of independent copies of $Y$.

For the same polynomial map $Y$ as in Step~1, let $\varphi_0(s)=\E_{U_{\cX}}e^{is^\top Y}$ denote its characteristic function when $X\sim U_{\cX}$. For $P=u^\top Y$ with $\|u\|=1$, the density comparison in Step~1 gives
\[
 1=\Var(P)\le \E\big[(P-\E_{U_{\cX}}P)^2\big]\le C\Var_{U_{\cX}}(P).
\]

To bound $|\varphi_0(ru)|$, we use the following estimate of \citet[Theorem~2.12]{parissis2007oscillatory}. For any nonconstant polynomial $F$ of total degree at most $K$ with mean zero on $[0,1]^{d_X}$,
\begin{equation}\label{eq:s4-polynomial-fourier}
 \left|\int_{[0,1]^{d_X}}e^{iF(x)}\,dx\right|\le C\min\{d_X,2K\}\,d_X^{1/(2K)}\|F\|_{L_2([0,1]^{d_X})}^{-1/K}.
\end{equation}
The factor multiplying the norm is bounded independently of $K$ since $d_X$ is fixed. See also \citet[Theorem~1.2]{kosov2025oscillatory} for a more general result on convex bodies.

Rescaling the cube and centering $P$, we take $F(x)=r\{P(2x-\mathbf 1)-\E_{U_{\cX}}P\}$ in \eqref{eq:s4-polynomial-fourier}. Then $\|F\|_2^2=r^2\Var_{U_{\cX}}(P)$. Centering changes only the phase of the integral, so the variance bound above yields, uniformly over $\|u\|=1$ and $r\ge1$,
\begin{equation}\label{eq:v3-decay}
 |\varphi_0(ru)|=\left|\int_{[0,1]^{d_X}}e^{iF(x)}\,dx\right|\le C\{r^2\Var_{U_{\cX}}(P)\}^{-1/(2K)}\le C'r^{-1/K}.
\end{equation}
Choose $\ell=2Kd_T$ so that $|\varphi_0(ru)|^\ell\le C^\ell r^{-2d_T}$ for $r\ge1$. Since the unit ball in $\R^{d_T}$ has volume at most $2^{d_T}$, integration in polar coordinates gives
\[
 \int_{\R^{d_T}}|\varphi_0(s)|^\ell\,ds\le 2^{d_T}+C^\ell d_T 2^{d_T}\int_1^\infty r^{-d_T-1}\,dr\le \exp(CKd_T).
\]

Consider the sum $\sum_{j=1}^\ell Y(X_j)$ for independent inputs $X_j$. Under the uniform input law, its characteristic function is $\varphi_0^\ell$. The Fourier inversion theorem therefore gives a continuous density $h_0$ with
\[
 \|h_0\|_\infty\le(2\pi)^{-d_T}\int_{\R^{d_T}}|\varphi_0(s)|^\ell\,ds.
\]
By Step~1 and independence, the joint density of the $\ell$ tilted inputs is at most $C^\ell$ times the joint density of the uniform inputs. Thus, for any Borel set $A\subseteq\R^{d_T}$, the probability under the tilted law that the sum lies in $A$ is at most $C^\ell\int_A h_0(y)\,dy$.

It follows that the sum under the tilted law has a density $h_1$ with $h_1\le C^\ell h_0$ almost everywhere. Since $\int h_1=1$ and the Fourier transform of $h_1$ is $\varphi^\ell$, Plancherel's identity gives
\[
 \int_{\R^{d_T}}|\varphi(s)|^{2\ell}\,ds=(2\pi)^{d_T}\|h_1\|_2^2\le(2\pi)^{d_T}C^\ell\|h_0\|_\infty\le\exp(CKd_T).
\]
Taking $k_0=2\ell=4Kd_T$ and recalling that $d_T\le q$ and $K\asymp q^{1/d_X}$, we conclude that
\begin{equation}\label{eq:v3-integrable}
 k_0\le Cq^2,\qquad \int_{\R^{d_T}}|\varphi(s)|^{k_0}\,ds\le\exp(Cq^2).
\end{equation}

\smallskip\noindent\textbf{Step 3. Fourier inversion and Gaussian approximation.}
Let $Z\sim N(0,I_{d_T})$. By Step~1, it remains to compare the densities of the standardized sum $k^{-1/2}\sum_{j=1}^kY_j$ and $Z$ at the origin. We use Fourier inversion to express the relative error in terms of their characteristic functions.

By \eqref{eq:v3-integrable}, we can choose $C_0\ge1$ so that $k\ge C_0q^5$ implies $k\ge2k_0$. Since $|\varphi|\le1$, the characteristic function $\varphi(v/\sqrt k)^k$ of the standardized sum is integrable. The Fourier inversion theorem therefore gives a continuous density $f_k$, as in the proof of \Cref{lem:primitive-saddlepoint}.

Taking $t=\mu_{T^{\mathrm e}}(\theta)$ gives zero tilt, so $\overline T_k^{\mathrm e}$ also has a continuous density under $P_\theta$ and the change of measure in Step~1 holds pointwise. For fixed $T$, this density is jointly measurable in $(t,\theta)$ as the pointwise limit of $P_\theta^k\{\overline T_k^{\mathrm e}\in B(t,1/j)\}/\operatorname{vol}(B(t,1/j))$ as $j\to\infty$.

The characteristic function of $Z$ is $e^{-\|v\|^2/2}$ and its density at the origin is $(2\pi)^{-d_T/2}$. Applying Fourier inversion to both distributions at the origin gives
\begin{equation}\label{eq:v3-inversion}
 \frac{f_k(0)}{(2\pi)^{-d_T/2}}-1=(2\pi)^{-d_T/2}\int_{\R^{d_T}}\left\{\varphi(v/\sqrt k)^k-e^{-\|v\|^2/2}\right\}\,dv.
\end{equation}
To bound this relative error, we compare the characteristic functions near the origin and bound their tails separately. We first use a Taylor expansion of $\log\varphi$ to determine the size of the neighborhood on which the Gaussian approximation is accurate.

For $j=3,4$, the bounds in Step~1 give
\[
 \E|s^\top Y|^j\le(Cq\|s\|)^{j-2}\E|s^\top Y|^2=(Cq)^{j-2}\|s\|^j.
\]
Since $\E Y=0$ and $|e^{ix}-1-ix|\le x^2/2$, we have $|\varphi(s)-1|\le\|s\|^2/2$. Thus, for a sufficiently small fixed $a>0$, the continuous logarithm with $\log\varphi(0)=0$ is well defined on $\|s\|\le a/q$. Using the fourth moment bound above in the Taylor expansion from the proof of \Cref{lem:primitive-saddlepoint} gives
\begin{equation}\label{eq:v3-logcf}
 \log\varphi(s)=-\frac{\|s\|^2}{2}-\frac{i}{6}\E[(s^\top Y)^3]+O(q^2\|s\|^4),\qquad \|s\|\le a/q.
\end{equation}
The cubic term is purely imaginary. Choosing $a$ small enough that the remainder has modulus at most $\|s\|^2/4$ and setting $s=v/\sqrt k$, we obtain
\[
 |\varphi(v/\sqrt k)|^k\le e^{-\|v\|^2/4},\qquad \|v\|\le a\sqrt k/q.
\]

In the fixed-dimensional proof of \Cref{lem:primitive-saddlepoint}, the factor $e^{-\|v\|^2/4}$ also appears in the bound on the approximation error. With the normalization in \eqref{eq:v3-inversion}, its integral over $\R^{d_T}$ is $2^{d_T/2}$. To avoid this exponential dependence on $d_T$, we retain the factor $e^{-\|v\|^2/2}$ on a smaller ball where the remainder in $k\log\varphi(v/\sqrt k)$ is uniformly bounded.

By \eqref{eq:v3-logcf}, this remainder is $O(q^2\|v\|^4/k)$. We therefore choose $R_k$ so that $q^2R_k^4/k=1$, or equivalently $R_k^2=\sqrt k/q$. Taking $C_0\ge a^{-4}$ ensures that $R_k\le a\sqrt k/q$.

We split the integral in \eqref{eq:v3-inversion} into three regions. We use the Gaussian approximation on $\|v\|\le R_k$, the bound $e^{-\|v\|^2/4}$ on $R_k<\|v\|\le a\sqrt k/q$ and the estimates from Step~2 on $\|v\|>a\sqrt k/q$.

\smallskip\noindent\textit{Step 3.1. The central region.}
Since $q^2\|v\|^4/k\le1$ on $\|v\|\le R_k$, exponentiating the remainder in $k\log\varphi(v/\sqrt k)$ gives $1+O(q^2\|v\|^4/k)$. Hence \eqref{eq:v3-logcf} yields
\[
 \varphi(v/\sqrt k)^k=e^{-\|v\|^2/2}\exp\left\{-\frac{i\,\E[(v^\top Y)^3]}{6\sqrt k}\right\}\left\{1+O\left(\frac{q^2\|v\|^4}{k}\right)\right\}.
\]
Since $\varphi(-s)=\overline{\varphi(s)}$, the imaginary part of the integrand in \eqref{eq:v3-inversion} integrates to zero over the ball. Averaging the expansions at $v$ and $-v$ and using Euler's formula, we obtain
\[
 \int_{\|v\|\le R_k}\varphi(v/\sqrt k)^k\,dv=\int_{\|v\|\le R_k}e^{-\|v\|^2/2}\left[\cos\left(\frac{\E[(v^\top Y)^3]}{6\sqrt k}\right)+O\left(\frac{q^2\|v\|^4}{k}\right)\right]\,dv.
\]
The inequality $1-\cos x\le x^2/2$ and the third moment bound above give
\[
 0\le 1-\cos\left(\frac{\E[(v^\top Y)^3]}{6\sqrt k}\right)\le\frac{\{\E[(v^\top Y)^3]\}^2}{72k}\le\frac{Cq^2\|v\|^6}{k}.
\]
Integrating these bounds against the standard Gaussian density yields
\begin{equation}\label{eq:v3-central}
 \left|\int_{\|v\|\le R_k}\frac{\varphi(v/\sqrt k)^k-e^{-\|v\|^2/2}}{(2\pi)^{d_T/2}}\,dv\right|\le\frac{Cq^2}{k}\{\E\|Z\|^4+\E\|Z\|^6\}\le\frac{C'q^5}{k}.
\end{equation}
Since $\|Z\|^2\sim\chi^2_{d_T}$, we have $\E\|Z\|^4=O(d_T^2)$ and $\E\|Z\|^6=O(d_T^3)$. Thus $d_T\le q$ gives bounds of $Cq^4/k$ for the fourth-order remainder and $Cq^5/k$ for the squared cubic term.

\smallskip\noindent\textit{Step 3.2. The intermediate region.}
We bound the integral of $|\varphi(v/\sqrt k)|^k$ over $R_k<\|v\|\le a\sqrt k/q$ together with the entire Gaussian tail outside the central ball. Both integrands are bounded by $e^{-\|v\|^2/4}$ on their respective regions. Hence
\begin{equation}\label{eq:v3-innertail}
 \begin{aligned}
 &(2\pi)^{-d_T/2}\int_{R_k<\|v\|\le a\sqrt k/q}|\varphi(v/\sqrt k)|^k\,dv+\Pp(\|Z\|>R_k)\\
 &\qquad\le 2(2\pi)^{-d_T/2}\int_{\|v\|>R_k}e^{-\|v\|^2/4}\,dv\le 2^{d_T+1}e^{-R_k^2/8}.
 \end{aligned}
\end{equation}
The last inequality follows by bounding one factor $e^{-\|v\|^2/8}$ by $e^{-R_k^2/8}$ and integrating the other over $\R^{d_T}$. Since $d_T\le q\le k^{1/5}$ and $R_k^2=\sqrt k/q\ge k^{3/10}$, the bound in \eqref{eq:v3-innertail} is at most $\exp\{Ck^{1/5}-ck^{3/10}\}=O(k^{-1})$.

\smallskip\noindent\textit{Step 3.3. The outer region.}
It remains to integrate $|\varphi(v/\sqrt k)|^k$ over $\|v\|>a\sqrt k/q$. Setting $s=v/\sqrt k$, we apply \eqref{eq:v3-gap-fourier} to $k-k_0\ge k/2$ factors of $|\varphi(s)|$ and integrate the remaining $k_0$ factors using \eqref{eq:v3-integrable}. This gives
\begin{equation}\label{eq:v3-outertail}
 \begin{aligned}
 (k/2\pi)^{d_T/2}\int_{\|s\|>a/q}|\varphi(s)|^k\,ds
 &\le(k/2\pi)^{d_T/2}(1-c_aq^{-2})^{k-k_0}\exp(Cq^2)\\
 &\le\exp\{-ck/q^2+Cq^2+Cq\log k\}.
 \end{aligned}
\end{equation}
Since $q\le k^{1/5}$, the exponent is at most $-ck^{3/5}+Ck^{2/5}+Ck^{1/5}\log k$, so this bound is $O(k^{-1})$.

Combining \eqref{eq:v3-central}, \eqref{eq:v3-innertail} and \eqref{eq:v3-outertail}, we conclude that the relative error in \eqref{eq:v3-inversion} is $O(q^5/k)$. The change of measure in Step~1 now gives \eqref{eq:v3-sp}.
\end{proof}
Together with \eqref{eq:v3-envelope} and the covariance bounds in \Cref{app:square-class}, this proves \Cref{ass:growing-regularity}(b) with $b=1$ and $\nu=5$.

\subsection{Verification of the decoder conditions}\label{app:concrete-decoder}

We construct a class of $\tanh$ decoders satisfying the derivative and approximation conditions in \Cref{ass:decoder}(a)--(c). The main difficulty is that near the boundary of $\Theta$, the posterior mean may have large second derivatives. We therefore first approximate $g^\star_{m,T}$ by the mean of a truncated Gaussian distribution, which accommodates boundary effects, and then approximate this map and its derivatives by neural networks.

\begin{definition}[Decoder class with $\tanh$ activations]\label{def:s4-decoder}
Fix a constant $R>1+\sup_{\theta\in\Theta}\|\theta\|_\infty$ independently of $m$ and $q$. Consider a fully connected neural network with one hidden layer and a scaled $\tanh$ output,
\[
 g_\phi(s)=R\tanh\{W_2\tanh(W_1s+b_1)+b_2\},\qquad s\in\R^q,
\]
where both activations act coordinatewise and $\phi$ collects all weights and biases. The hidden layer width and the bounds on the weights and biases may depend on $m$ and $q$.

For $L_q,M_q\ge1$ and $D>0$, let $\Phi_q$ consist of all $\phi$ in the resulting closed box such that, for every $s\in\cK_q$,
\begin{equation}\label{eq:s4-derivative-constraints}
\begin{aligned}
 \|\nabla g_\phi(s)\|_{\op}&\le L_q,\\
 \|\nabla^2g_\phi(s)\|_{\op}&\le M_q
 \quad\text{if }\operatorname{dist}(g_\phi(s),\Theta^c)>\tfrac{3D}{8}\sqrt{q\log m/m}.
\end{aligned}
\end{equation}
Define $\cG_{\Phi_q}=\{g_\phi:\phi\in\Phi_q\}$.
\end{definition}

By continuity of $g_\phi(s)$ and its derivatives in $\phi$, the constraints in \eqref{eq:s4-derivative-constraints} define a closed subset of the bounded parameter box. Hence $\Phi_q$ is compact. Since $3D/8<D/2$, the Hessian bound holds throughout the region required by \Cref{ass:decoder}(b) with $a=0$ in \eqref{eq:growing-evaluation-region}.

We measure the approximation error in $L_2(Q_{m,T})$, where $Q_{m,T}$ is the law of $\overline T_m$ under the training proposal. For a prescribed mean separation constant $c>0$, the following lemma gives a common architecture and parameter space for all encoders in $\cT_q^{\mathrm{reg}}(c)$.

\begin{lemma}[Decoder approximation at a fixed separation level]\label{lem:s4-decoder}
Fix $c>0${ and choose $R_q$ as in \Cref{lem:s4-encoder-properties}}. There exist constants $C_0,C,L_q,M_q,D>0$ independent of $m$ and $q$ such that, for every $q\ge1$ with $\cT_q^{\mathrm{reg}}(c)\ne\varnothing$ and every $m\ge C_0q^5$, the width and parameter box in \Cref{def:s4-decoder} can be chosen so that $\cG_{\Phi_q}$ satisfies \Cref{ass:decoder}(a)--(b) with $a=0$ in \eqref{eq:growing-evaluation-region} and
\begin{equation}\label{eq:v3-net}
 \sup_{T\in\cT_q^{\mathrm{reg}}(c)}\inf_{g\in\cG_{\Phi_q}}
 \|g-g^\star_{m,T}\|_{L_2(Q_{m,T})}\le Cq^{5/2}/m .
\end{equation}
The width and parameter bounds may depend on $m,q$ and $c$. For fixed $q$, the same conclusion holds by choosing the constant in \eqref{eq:fixed-evaluation-region} and \Cref{ass:decoder}(b) {at least $D\sqrt q$ and large enough to satisfy \eqref{eq:D-threshold}}.
\end{lemma}

The proof constructs a smooth GMM-type estimator (\Cref{app:v3-charts}), incorporates boundary effects through a truncated Gaussian mean and controls its derivatives (\Cref{app:v3-derivative,app:v3-posterior}), and then uses neural approximation in the $C^2$ norm (\Cref{app:concrete-neural}).

\subsubsection{Construction of a smooth GMM-type estimator}\label{app:v3-charts}

Fix $T\in\cT_q^{\mathrm{reg}}(c)$. Throughout the construction, constants may depend on $c$ but are uniform in $T,q$ and $m$ unless stated otherwise. For derivatives of positive order, we use the multilinear operator norm. We work in the effective coordinates of \Cref{lem:effective-reduction}. For $\theta\in\Theta$, write
\[
 \mu(\theta)=\E_\theta T^{\mathrm e},\qquad \Sigma(\theta)=\Cov_\theta T^{\mathrm e},\qquad G(\theta)=\nabla\mu(\theta),
\]
and suppress the argument $\theta$ in $J=G^\top\Sigma^{-1}G$ and $K_T=J^{-1}G^\top\Sigma^{-1}$.

In the following lemma, we construct a smooth estimator $z$ that recovers $\theta$ at $\mu(\theta)$ and has the same derivative $K_T(\theta)$ there as the local GMM solution. The map $z$ is allowed to take values outside $\Theta$ to preserve smoothness near the boundary.

\begin{lemma}[A smooth estimator and its local expansion]\label{lem:s4-smooth-estimator}
There exist bounded $C^3$ maps $z:\R^{d_T}\to\R^p$ and $H:\R^{d_T}\to\R^{p\times p}$ with uniformly bounded derivatives through order three such that $\lambda_-I_p\preceq H(t)\preceq\lambda_+I_p$ for all $t$, where $0<\lambda_-<\lambda_+<\infty$, and
\begin{equation}\label{eq:v3-inverse}
 z(\mu(\theta))=\theta,\qquad \nabla z(\mu(\theta))=K_T(\theta),\qquad H(\mu(\theta))=J(\theta),\qquad \theta\in\Theta.
\end{equation}
For all $\theta\in\Theta$ and $t\in\R^{d_T}$, we have
\begin{equation}\label{eq:v3-taylor}
 z(t)=\theta+K_T(\theta)\{t-\mu(\theta)\}+O(\|t-\mu(\theta)\|^2),\quad H(t)=J(\theta)+O(\|t-\mu(\theta)\|).
\end{equation}
Moreover, for $\|t-\mu(\theta)\|$ sufficiently small, we have
\begin{equation}\label{eq:v3-quadratic}
 \begin{aligned}
 &\{t-\mu(\theta)\}^\top\Sigma(\theta)^{-1}\{t-\mu(\theta)\}-\{t-\mu(z(t))\}^\top\Sigma(z(t))^{-1}\{t-\mu(z(t))\}\\
 &\qquad=(\theta-z(t))^\top H(t)(\theta-z(t))+O(\|t-\mu(\theta)\|^3).
 \end{aligned}
\end{equation}
\end{lemma}

Equation~\eqref{eq:v3-taylor} shows that $z(t)$ has the same first-order expansion as the optimally weighted GMM estimator. By \eqref{eq:v3-quadratic}, a local quadratic expansion of the saddlepoint exponent $-mI_T(t,\theta)$ yields a Gaussian kernel in $\theta$ with center $z(t)$ and precision $mH(t)$. In \Cref{lem:v3-posterior}, we show that the mean of the corresponding Gaussian distribution truncated to $\Theta$ approximates the posterior mean at the required rate.

\begin{proof}
For each $\theta\in\Theta$, we solve a GMM-type estimating equation for $t$ near $\mu(\theta)$. The uniform bounds established in Step~1 allow us to choose the radius of these neighborhoods independently of $\theta$, $T$, and $q$. We then show that the local solutions agree on overlapping neighborhoods and extend the resulting function smoothly to the entire summary space. Finally, we derive the expansions in \eqref{eq:v3-taylor} and \eqref{eq:v3-quadratic}.

\smallskip\noindent\textbf{Step 1. Uniform derivative bounds.}
We first bound the derivatives of $\mu$, $\Sigma$ and the matrices $G^\top\Sigma^{-1}$, $J$ and $K_T$ uniformly in $T$ and $q$.

{Since $z(t)$ may lie outside $\Theta$, we first extend the moment functions to a neighborhood of $\Theta$. By \Cref{ass:model}, the positive extension $p_\theta$ is four times continuously differentiable in $\theta$. Let $U_0$ be a convex open neighborhood of $\Theta$ whose closure is compact and contained in $U$. On $U_0$, replace the extension by
\[
 \widetilde p_\theta(x)=\frac{p_\theta(x)}{\int_{\cX}p_\theta(y)\,dy}.
\]
The denominator is bounded away from zero on $\overline U_0$ and has bounded derivatives through order four. Thus $\widetilde p_\theta$ is a probability density with the same smoothness and uniform derivative bounds on $U_0$; it agrees with $p_\theta$ on $\Theta$, and their parameter derivatives through order four agree on $\Theta$ by continuity from its interior. In the remainder of this proof, we denote the normalized extension by $p_\theta$ and define $\mu$ and $\Sigma$ using this extension.}

To avoid dimension-dependent constants, we work with one-dimensional projections of the encoder output. For any unit vector $v\in\R^{d_T}$, let $h_v(x)=v^\top\{T^{\mathrm e}(x)-\E_{U_{\cX}}T^{\mathrm e}\}$. By \eqref{eq:v3-moments},
\[
 \int_{\cX}h_v(x)^2\,dx=2^{d_X}\Var_{U_{\cX}}(v^\top T^{\mathrm e})\le 2^{d_X}a_1.
\]
Since the centering term is independent of $\theta$, for $1\le j\le4$ and unit vectors $v,w\in\R^{d_T}$ we have
\[
\begin{aligned}
 \nabla_\theta^j\{v^\top\mu(\theta)\}&=\int_{\cX}h_v(x)\nabla_\theta^j p_\theta(x)\,dx,\\
 v^\top\Sigma(\theta)w&=\E_\theta[h_vh_w]-\E_\theta[h_v]\E_\theta[h_w].
\end{aligned}
\]
By the Cauchy--Schwarz inequality, both $\int_{\cX}|h_v|\,dx$ and $\int_{\cX}|h_vh_w|\,dx$ are uniformly bounded. Since $p_\theta$ and its derivatives through order four are uniformly bounded on $U_0$, the first integral in the display is uniformly bounded. Differentiating under the integral sign gives the same bounds for the expectations in the second identity and their derivatives through order four. Taking the supremum over unit vectors $v,w$ yields uniform operator norm bounds for the derivatives of $\mu$ of orders one through four and for $\Sigma$ and its derivatives through order four.

We next establish uniform bounds on $G^\top\Sigma^{-1}$, $J$, and $K_T$, together with their derivatives through order three. In view of the preceding bounds on $G=\nabla\mu$ and $\Sigma$, it suffices to show that the eigenvalues of $\Sigma$ and $J$ are uniformly bounded away from zero on a common neighborhood of $\Theta$. On $\Theta$, \Cref{lem:s4-encoder-properties}(b) bounds the eigenvalues of $\Sigma$ above and away from zero, and mean separation gives $\sigma_{\min}(G)\ge c$. The uniform derivative bounds for $\Sigma$ and $G$ ensure that their smallest singular values remain bounded away from zero on a common convex neighborhood of $\Theta$ in $U_0$. Hence the eigenvalues of $J=G^\top\Sigma^{-1}G$ are uniformly bounded above and away from zero there. The desired bounds now follow by repeatedly applying the identity $\nabla_A(A^{-1})[E]=-A^{-1}EA^{-1}$.

\smallskip\noindent\textbf{Step 2. A local solution of the estimating equation.}
Fix $\theta\in\Theta$ and consider the estimating equation
\[
 \mathcal S(\vartheta,t):=G(\vartheta)^\top\Sigma(\vartheta)^{-1}\{t-\mu(\vartheta)\}=0.
\]
We show that there exist constants $s,\rho>0$, independent of $\theta$, $T$, and $q$, such that, for every $t\in B(\mu(\theta),\rho)$, this equation has a unique solution $z_\theta(t)$ in $\overline B(\theta,s)$. We further show that $z_\theta$ has uniformly bounded derivatives through order three.

We establish existence and uniqueness using the contraction mapping theorem. At $t=\mu(\theta)$, the estimating equation has the solution $\vartheta=\theta$. Since the residual $t-\mu(\vartheta)$ vanishes at this point, differentiating $\mathcal S$ with respect to $\vartheta$ gives
\[
 \nabla_\vartheta\mathcal S(\theta,\mu(\theta))=-G(\theta)^\top\Sigma(\theta)^{-1}G(\theta)=-J(\theta).
\]
Since $J(\theta)$ is invertible by Step~1, the solutions of the estimating equation for fixed $t$ are precisely the fixed points of the map
\[
 F_{\theta,t}(\vartheta)=\vartheta+J(\theta)^{-1}\mathcal S(\vartheta,t).
\]
The factor $J(\theta)^{-1}$ makes the derivative of this map vanish at the population mean, since
\[
 \nabla_\vartheta F_{\theta,\mu(\theta)}(\theta)=I_p+J(\theta)^{-1}\nabla_\vartheta\mathcal S(\theta,\mu(\theta))=I_p-J(\theta)^{-1}J(\theta)=0.
\]

Take $s>0$ small enough that $\overline B(\theta,s)$ lies in the neighborhood from Step~1. For $\vartheta$ in this ball and $\|t-\mu(\theta)\|<\rho\le1$, we have $\|t-\mu(\vartheta)\|\le\rho+Cs$. Thus Step~1 bounds the derivatives of $\mathcal S$ through order three uniformly. By the mean value theorem,
\[
 \|\nabla_\vartheta F_{\theta,t}(\vartheta)\|_{\op}\le C(s+\rho),\qquad \|F_{\theta,t}(\theta)-\theta\|\le C\rho.
\]
Since $C$ is independent of $\theta$, $T$, and $q$, we can choose $s$ and then $\rho$ uniformly so that these bounds are less than $1/2$ and $s/2$, respectively. The first bound makes $F_{\theta,t}$ a contraction, and together the two bounds give
\[
 \|F_{\theta,t}(\vartheta)-\theta\|\le \tfrac12\|\vartheta-\theta\|+\|F_{\theta,t}(\theta)-\theta\|<s.
\]
Thus $F_{\theta,t}$ maps $\overline B(\theta,s)$ into itself. The contraction mapping theorem gives a unique fixed point in this ball and hence a unique solution $z_\theta(t)$ of the estimating equation.

Having established existence and uniqueness, we now use the implicit function theorem to derive uniform bounds on the first three derivatives of $z_\theta$. By the definition of $F_{\theta,t}$,
\[
 \nabla_\vartheta\mathcal S(\vartheta,t)=-J(\theta)\{I_p-\nabla_\vartheta F_{\theta,t}(\vartheta)\}.
\]
Since $\|\nabla_\vartheta F_{\theta,t}(\vartheta)\|_{\op}<1/2$, the matrix in braces has smallest singular value at least $1/2$. Hence $\|\{\nabla_\vartheta\mathcal S(\vartheta,t)\}^{-1}\|_{\op}\le 2\|J(\theta)^{-1}\|_{\op}$. The implicit function theorem therefore implies that $z_\theta$ is $C^3$ on $B(\mu(\theta),\rho)$.

For $j=1,2,3$, differentiating the identity $\mathcal S(z_\theta(t),t)=0$ with respect to $t$ a total of $j$ times yields a linear equation for $\nabla^j z_\theta(t)$ with coefficient matrix $\nabla_\vartheta\mathcal S(z_\theta(t),t)$. The remaining terms involve only derivatives of $\mathcal S$ and lower-order derivatives of $z_\theta$. The uniform bound on the inverse Jacobian therefore yields the desired bounds by induction on $j$.

At $t=\mu(\theta)$, uniqueness gives $z_\theta(\mu(\theta))=\theta$. Differentiating the estimating equation with respect to $t$ at this point gives
\[
 -J(\theta)\nabla z_\theta(\mu(\theta))+G(\theta)^\top\Sigma(\theta)^{-1}=0.
\]
Thus $\nabla z_\theta(\mu(\theta))=J(\theta)^{-1}G(\theta)^\top\Sigma(\theta)^{-1}=K_T(\theta)$. The uniform bound on $\nabla z_\theta$ also implies $\|z_\theta(t)-\theta\|\le C\|t-\mu(\theta)\|$, as needed in Step~3.

\smallskip\noindent\textbf{Step 3. Extension to the summary space.}
For each $\theta\in\Theta$, Step~2 gives a local solution $z_\theta:B(\mu(\theta),\rho)\to\overline B(\theta,s)$. We now construct a single $C^3$ map $z:\R^{d_T}\to\R^p$ that agrees with each $z_\theta$ near $\mu(\theta)$ and has uniformly bounded derivatives through order three.

We first show that the local solutions agree wherever their domains overlap. Suppose $\|t-\mu(\theta_i)\|<\rho$ for $i=1,2$. Both $z_{\theta_1}(t)$ and $z_{\theta_2}(t)$ solve $\mathcal S(\vartheta,t)=0$. Since $z_{\theta_2}(t)$ is the unique solution in $\overline B(\theta_2,s)$, it suffices to show that $z_{\theta_1}(t)$ also lies in this ball. By mean separation,
\[
 \|\theta_1-\theta_2\|\le c^{-1}\|\mu(\theta_1)-\mu(\theta_2)\|\le 2\rho/c.
\]
Combining this inequality with the bound at the end of Step~2 gives
\[
 \|z_{\theta_1}(t)-\theta_2\|\le\|z_{\theta_1}(t)-\theta_1\|+\|\theta_1-\theta_2\|\le C\rho+2\rho/c<s,
\]
where we decrease $\rho$ if necessary, keeping $s$ fixed. Thus $z_{\theta_1}(t)=z_{\theta_2}(t)$. We may therefore define $\widetilde z(t)=z_\theta(t)$ for any $\theta\in\Theta$ satisfying $\|t-\mu(\theta)\|<\rho$.

To define $z$ on the entire summary space, we retain $\widetilde z$ near $\mu(\Theta)$ and smoothly interpolate to a fixed $\theta_0\in\Theta$ farther away. Let $\chi:\R^{d_T}\to[0,1]$ be a smooth cutoff, constructed below, that equals one within distance $\rho/4$ of $\mu(\Theta)$ and vanishes at distances of at least $3\rho/4$. We set
\[
 z(t)=
 \begin{cases}
 \chi(t)\widetilde z(t)+\{1-\chi(t)\}\theta_0, & \operatorname{dist}(t,\mu(\Theta))<\rho,\\
 \theta_0, & \text{otherwise}.
 \end{cases}
\]
Since $z$ is constant on a neighborhood of the boundary of the domain of $\widetilde z$, the extension is $C^3$ on $\R^{d_T}$.

We now construct the cutoff function $\chi$ with uniformly bounded derivatives through order three. We first cover $\mu(\Theta)$ by a number of balls independent of $T$ and $q$. Let $C$ be a uniform Lipschitz constant for $\mu$ from Step~1. A finite $\rho/(4C)$-net $\{\theta_1,\ldots,\theta_{N_0}\}$ of the compact set $\Theta$ then gives a cover of $\mu(\Theta)$ by balls of radius $\rho/4$ centered at $\mu(\theta_j)$. Choose a fixed smooth function $\eta:[0,\infty)\to[0,1]$ such that $\eta(r^2)=1$ for $0\le r\le1/2$ and $\eta(r^2)=0$ for $r\ge3/4$. Set
\[
 \chi_j(t)=\eta\big(\|t-\mu(\theta_j)\|^2/\rho^2\big),\qquad \chi(t)=1-\prod_{j=1}^{N_0}\{1-\chi_j(t)\}.
\]
If $t$ is within distance $\rho/4$ of $\mu(\Theta)$, it is within distance $\rho/2$ of some center. Thus at least one $\chi_j(t)$ equals one, so $\chi(t)=1$. If $\operatorname{dist}(t,\mu(\Theta))\ge3\rho/4$, all $\chi_j(t)$ vanish, so $\chi(t)=0$.

The derivatives of each $\chi_j$ vanish outside the ball of radius $3\rho/4$ about its center. Inside this ball, the squared distance to the center has uniformly bounded gradient, Hessian $2I_{d_T}$, and zero third derivative. Since $N_0$ and $\rho$ are independent of $T$ and $q$, the first three derivatives of $\chi$ are uniformly bounded. The same follows for $z$ by the product rule and the bounds from Step~2.

Finally, $z(t)$ lies in the convex neighborhood of $\Theta$ from Step~1, since it is either $\theta_0$ or a convex combination of $\theta_0$ and $\widetilde z(t)$. We may therefore set $H(t)=J(z(t))$. The spectral and derivative bounds for $H$ follow from Step~1 and the chain rule. Since $z$ agrees with $z_\theta$ near each $\mu(\theta)$, Step~2 gives \eqref{eq:v3-inverse}.

\smallskip\noindent\textbf{Step 4. Linear and quadratic expansions.}
We now use the properties of $z$ and $H$ established in Steps~1--3 to prove \eqref{eq:v3-taylor} and \eqref{eq:v3-quadratic}. Equation~\eqref{eq:v3-taylor} follows directly from \eqref{eq:v3-inverse} and Taylor's theorem applied at $\mu(\theta)$.

To prove \eqref{eq:v3-quadratic}, we expand the first quadratic form on its left-hand side around $z(t)$ and use the estimating equation from Step~2 to eliminate the cross term. Suppose $\|t-\mu(\theta)\|<\rho/4$. By Step~3, $z=z(t)$ coincides with the local solution $z_\theta(t)$, so the residual $r=t-\mu(z)$ satisfies
\[
 G(z)^\top\Sigma(z)^{-1}r=0.
\]
The uniform bound on $\nabla z$ gives $\|z-\theta\|\le C\|t-\mu(\theta)\|$. Since $\mu$ is Lipschitz, $\|r\|\le \|t-\mu(\theta)\|+C\|\theta-z\|\le C'\|t-\mu(\theta)\|$. Expanding $\mu(\theta)$ and $\Sigma(\theta)^{-1}$ at $z$ gives
\[
 t-\mu(\theta)=r-G(z)(\theta-z)+O(\|t-\mu(\theta)\|^2),\qquad \Sigma(\theta)^{-1}=\Sigma(z)^{-1}+O(\|t-\mu(\theta)\|).
\]
Substituting these expansions into the quadratic form yields
\[
\begin{aligned}
 \{t-\mu(\theta)\}^\top\Sigma(\theta)^{-1}\{t-\mu(\theta)\}&=r^\top\Sigma(z)^{-1}r-2(\theta-z)^\top G(z)^\top\Sigma(z)^{-1}r\\
 &\quad+(\theta-z)^\top G(z)^\top\Sigma(z)^{-1}G(z)(\theta-z)+O(\|t-\mu(\theta)\|^3).
\end{aligned}
\]
The remainder is of third order because the first-order error in $\Sigma(\theta)^{-1}$ is multiplied by two factors of order $\|t-\mu(\theta)\|$, and the second-order error in $t-\mu(\theta)$ is multiplied by at least one such factor.

The first term on the right cancels the second term on the left-hand side of \eqref{eq:v3-quadratic}. The cross term vanishes by the estimating equation, and the remaining quadratic term has coefficient $G(z)^\top\Sigma(z)^{-1}G(z)=J(z)=H(t)$. This proves \eqref{eq:v3-quadratic}.
\end{proof}

\subsubsection{Boundary correction via Gaussian truncation and derivative bounds}\label{app:v3-derivative}

The smooth estimator $z(t)$ does not account for the effect of the boundary of $\Theta$ on the posterior mean. We introduce a boundary correction based on Gaussian truncation and establish derivative bounds for the resulting estimator. We use these bounds in \Cref{app:concrete-neural} to construct neural decoders satisfying \Cref{ass:decoder}(a)--(b).

\begin{samepage}
\begin{lemma}[First and second derivatives]\label{lem:v3-derivatives}
Let $z$ and $H$ be as in \Cref{lem:s4-smooth-estimator}. For each $t\in\R^{d_T}$, let $\phi_t$ denote the density of $N(z(t),\{mH(t)\}^{-1})$ on $\R^p$, given by
\[
 \phi_t(y)=\left(\frac{m}{2\pi}\right)^{p/2}\{\det H(t)\}^{1/2}\exp\left[-\frac{m}{2}\{y-z(t)\}^\top H(t)\{y-z(t)\}\right].
\]
Define the boundary-corrected estimator $f(t)$ as the mean of this Gaussian distribution truncated to $\Theta$,
\[
 f(t)=\frac{\displaystyle\int_\Theta y\phi_t(y)\,dy}{\displaystyle\int_\Theta\phi_t(y)\,dy}.
\]
Then there exist constants $C,D_{\mathrm{int}}>0$ such that, for all sufficiently large $m$, the following bounds hold uniformly over $T\in\cT_q^{\mathrm{reg}}(c)$.
\begin{enumerate}[label=\textup{(\alph*)}]
\item For all $t\in\R^{d_T}$, $f(t)\in\Theta$ and $\|\nabla f(t)\|_{\op}\le C$.
\item If $\operatorname{dist}(f(t),\Theta^c)\ge D_{\mathrm{int}}\sqrt{\log m/m}$, then $\|\nabla^2f(t)\|_{\op}\le C$.
\item If $\operatorname{dist}(z(t),\Theta^c)\ge(D_{\mathrm{int}}/2)\sqrt{\log m/m}$, then $\|f(t)-z(t)\|\le Cm^{-3}$.
\end{enumerate}
\end{lemma}
\end{samepage}

\begin{proof}
For each $t\in\R^{d_T}$, let $Y$ have the $N(z(t),\{mH(t)\}^{-1})$ distribution truncated to $\Theta$, so that $f(t)=\E Y$. To prove part (a), we bound the variance of $Y$ by studying its concentration around the mode of the truncated Gaussian distribution, even when $z(t)$ lies outside $\Theta$. For parts (b) and (c), we show that when $z(t)$ lies sufficiently far inside $\Theta$, the correction $f(t)-z(t)$ and its first two derivatives are uniformly small.

\smallskip\noindent\textbf{Step 1. Concentration around the constrained minimizer.}
We first establish two intermediate results for Steps~2 and~3, respectively.
\begin{enumerate}[label=\textup{(\roman*)},nosep]
\item $\tr\Cov(Y)\le C/m$.
\item $\|f(t)-y_0\|\le C/\sqrt m$, where $y_0$ is the mode of the truncated Gaussian distribution.
\end{enumerate}
Since $\E\|Y-y_0\|^2=\tr\Cov(Y)+\|f(t)-y_0\|^2$, it suffices to show that $\E\|Y-y_0\|^2\le C/m$.

Write $z=z(t)$ and $H=H(t)$. The density of $Y$ on $\Theta$ is proportional to $e^{-mV(y)}$, where $V(y)=\tfrac12(y-z)^\top H(y-z)$. Thus $y_0$ uniquely minimizes $V$ over $\Theta$, and the first-order optimality condition gives $(y-y_0)^\top H(y_0-z)\ge0$ for all $y\in\Theta$.

We compare the density at $y\in\Theta$ with its value at $y_\alpha=y_0+\alpha(y-y_0)$, a point closer to the mode. For $0<\alpha<1$, convexity ensures that $y_\alpha\in\Theta$. Expanding $V$ around $y_0$ and using the optimality condition, we obtain
\[
\begin{aligned}
 V(y)-V(y_\alpha)&=(1-\alpha)(y-y_0)^\top H(y_0-z)+\tfrac12(1-\alpha^2)(y-y_0)^\top H(y-y_0)\\
 &\ge \tfrac12(1-\alpha^2)\lambda_-\|y-y_0\|^2,
\end{aligned}
\]
where $\lambda_-$ is as in \Cref{lem:s4-smooth-estimator}. Since $Y$ has density proportional to $e^{-mV}$, we obtain
\[
 \E\exp\{\tfrac12m(1-\alpha^2)\lambda_-\|Y-y_0\|^2\}\le\frac{\int_\Theta e^{-mV(y_\alpha)}\,dy}{\int_\Theta e^{-mV(y)}\,dy}\le \alpha^{-p}.
\]
The last inequality follows by the change of variables $y\mapsto y_\alpha$, which has Jacobian determinant $\alpha^p$ and maps $\Theta$ into itself.

Using $e^x\ge 1+x$ and letting $\alpha\uparrow1$, we obtain
\[
 \E\|Y-y_0\|^2\le\lim_{\alpha\uparrow1}\frac{2(\alpha^{-p}-1)}{m(1-\alpha^2)\lambda_-}=\frac{p}{m\lambda_-}.
\]
Combining this inequality with the variance decomposition above yields
\begin{equation}\label{eq:v3-projection}
 \tr\Cov(Y)\le C/m,\qquad \|f(t)-y_0\|\le C/\sqrt m,
\end{equation}
proving (i) and (ii).

For use in the proof of \Cref{lem:v3-posterior}, we also derive a tail bound. Taking $\alpha=1/\sqrt2$ in the exponential moment bound and applying Markov's inequality, we obtain, for every $s>0$,
\begin{equation}\label{eq:v3-ray}
 \Pp(\|Y-y_0\|>s)\le 2^{p/2}e^{-m\lambda_-s^2/4}.
\end{equation}

\smallskip\noindent\textbf{Step 2. A global first derivative bound.}
We now prove part (a). Since $\Theta$ is closed and convex, $f(t)=\E Y\in\Theta$. By the variance bound in \eqref{eq:v3-projection}, it suffices to show that $\|\nabla f(t)a\|\le Cm\,\tr\Cov(Y)$ for every unit vector $a\in\R^{d_T}$.

Fix such a vector $a$. The Gaussian normalizing constant cancels in the ratio defining $f(t)$, so we may replace $\phi_t(y)$ by $e^{\ell_t(y)}$ in both integrals. Write
\[
 \ell_t(y)=-\tfrac m2\{y-z(t)\}^\top H(t)\{y-z(t)\},\qquad h_a(y)=a^\top\nabla_t\ell_t(y).
\]
Since the integrands are continuously differentiable in $t$ and $\Theta$ is compact, we may differentiate under the integral sign. The quotient rule gives
\[
 \nabla f(t)a=\E[Yh_a(Y)]-f(t)\E[h_a(Y)]=\E[\{Y-f(t)\}h_a(Y)].
\]
To control this covariance, we bound the variation of $h_a$ over $\Theta$. By the chain rule,
\[
 h_a(y)=m(\nabla z(t)a)^\top H(t)\{y-z(t)\}-\tfrac m2\{y-z(t)\}^\top(\nabla H(t))[a]\{y-z(t)\}.
\]
By \Cref{lem:s4-smooth-estimator} and the boundedness of $\Theta$, $h_a$ is $Cm$-Lipschitz on $\Theta$. Since $\E[Y-f(t)]=0$, we may subtract $h_a(f(t))$ from $h_a(Y)$ in the covariance formula. The Lipschitz bound and \eqref{eq:v3-projection} then give
\begin{equation}\label{eq:v3-lip}
\begin{aligned}
 \|\nabla f(t)a\|&\le\E\big[\|Y-f(t)\|\,|h_a(Y)-h_a(f(t))|\big]\\
 &\le Cm\,\E\|Y-f(t)\|^2=Cm\,\tr\Cov(Y)\le C.
\end{aligned}
\end{equation}
Taking the supremum over all unit vectors $a$ proves part (a).

\smallskip\noindent\textbf{Step 3. The effect of truncation in the interior.}
To prove parts (b) and (c), we establish the following two intermediate results.
\begin{enumerate}[label=\textup{(\roman*)},nosep]
\item If $\operatorname{dist}(f(t),\Theta^c)\ge D_{\mathrm{int}}\sqrt{\log m/m}$, then
\[
 \operatorname{dist}(z(t),\Theta^c)\ge\frac{D_{\mathrm{int}}}{2}\sqrt{\frac{\log m}{m}}.
\]
\item If $\operatorname{dist}(z(t),\Theta^c)\ge(D_{\mathrm{int}}/2)\sqrt{\log m/m}$, then
\[
 \|\nabla^j(f-z)(t)\|\le Cm^{-3},\qquad j=0,1,2.
\]
\end{enumerate}
To prove (i), we use the second bound in \eqref{eq:v3-projection} and the fact that the distance to $\Theta^c$ is $1$-Lipschitz. For all sufficiently large $m$, we obtain
\[
 \operatorname{dist}(y_0,\Theta^c)\ge\operatorname{dist}(f(t),\Theta^c)-C/\sqrt m\ge (D_{\mathrm{int}}/2)\sqrt{\log m/m}.
\]
At this interior minimum, $\nabla V(y_0)=H(t)\{y_0-z(t)\}=0$. Hence $y_0=z(t)$, proving (i).

To prove (ii), let $B(t)$ and $N(t)$ denote the probability and centered first moment removed by truncation,
\[
 B(t)=\int_{\Theta^c}\phi_t(y)\,dy,\qquad N(t)=\int_{\Theta^c}(y-z(t))\phi_t(y)\,dy.
\]
Since $\int_{\R^p}\{y-z(t)\}\phi_t(y)\,dy=0$, we have $f(t)-z(t)=-N(t)/\{1-B(t)\}$.

The Gaussian tail bound compensates for the factors of $m$ introduced by differentiation. With $\ell_t$ as in Step~2, we have $\log\phi_t(y)=\ell_t(y)+\tfrac12\log\det H(t)+\tfrac p2\log(m/(2\pi))$. Write $w=y-z(t)$. By \Cref{lem:s4-smooth-estimator}, the first two derivatives of $\log\phi_t(y)$ in $t$ have operator norms bounded by $Cm(1+\|w\|^2)$. Thus the integrands defining $B(t)$ and $N(t)$ and their derivatives through order two are bounded by $Cm^2(1+\|w\|^5)\phi_t(y)$. For fixed $m$, the uniform bounds on $z(t)$ and the eigenvalues of $H(t)$ give an integrable Gaussian envelope, justifying differentiation under the integral sign.

Let $d=\operatorname{dist}(z(t),\Theta^c)$. On $\Theta^c$, we have $w^\top H(t)w\ge\lambda_-\|w\|^2\ge\lambda_-d^2$. Hence
\[
 B(t)\le e^{-m\lambda_-d^2/4}\int_{\R^p}e^{mw^\top H(t)w/4}\phi_t(y)\,dy=2^{p/2}e^{-m\lambda_-d^2/4}.
\]
Since $\int_{\R^p}(1+\|w\|^5)^2\phi_t(y)\,dy\le C$, the Cauchy--Schwarz inequality and the lower bound on $d$ in (ii) give, for $j=0,1,2$,
\[
 \|\nabla^j B(t)\|+\|\nabla^j N(t)\|\le Cm^2 B(t)^{1/2}\le Cm^2 e^{-m\lambda_-d^2/8}\le C m^{2-\lambda_-D_{\mathrm{int}}^2/32}.
\]
Choose $D_{\mathrm{int}}$ so that $\lambda_-D_{\mathrm{int}}^2/32>5$. Then the last bound is $O(m^{-3})$ and $1-B(t)\ge1/2$ for large $m$. Applying the quotient rule to $f(t)-z(t)=-N(t)/(1-B(t))$ proves (ii).

Taking $j=0$ in (ii) proves part (c). By (i), the condition in part (b) allows us to apply (ii) with $j=2$. Combining this bound with the Hessian bound in \Cref{lem:s4-smooth-estimator} gives
\begin{equation}\label{eq:v3-hess}
 \|\nabla^2 f(t)\|_{\op}\le \|\nabla^2z(t)\|_{\op}+\|\nabla^2(f-z)(t)\|_{\op}\le C.
\end{equation}
This proves part (b).
\end{proof}

\subsubsection{Approximation of the posterior mean}\label{app:v3-posterior}

Having established the derivative bounds for the truncated Gaussian mean $f$ in \Cref{lem:v3-derivatives}, we now show that $f$ approximates the posterior mean at the rate in \eqref{eq:v3-net}. The $L_2$ error is averaged over $\theta\sim\Pi$ and thus includes contributions from parameters near the boundary of $\Theta$.

\begin{lemma}[Full-prior approximation]\label{lem:v3-posterior}
Fix $c>0$. There exist constants $C_0,C>0$ such that, for every $q\ge1$, $T\in\cT_q^{\mathrm{reg}}(c)$ and $m\ge C_0q^5$,
\[
 \|g^\star_{m,T}(\overline T_m)-f(\overline T^{\mathrm e}_m)\|_2\le Cq^{5/2}/m,
\]
where the $L_2$ norm is taken under $\theta\sim\Pi$ and $X_{1:m}\mid\theta\sim P_\theta^m$.
\end{lemma}

\begin{proof}
By \Cref{lem:effective-reduction}, $g^\star_{m,T}(\overline T_m)=\E_\pi[\theta\mid\overline T_m^{\mathrm e}]$. We aim to compare this posterior mean with the truncated Gaussian mean $f(\overline T_m^{\mathrm e})$ defined in \Cref{lem:v3-derivatives}.

The saddlepoint expansion in \Cref{lem:v3-sp} gives a local Gaussian approximation to the unnormalized posterior density. We use a symmetrization identity to compare the two means without controlling their normalizing constants separately, and then combine the local approximation with moment bounds.

\smallskip\noindent\textbf{Step 1. Moment bounds for the summary and its linear projections.}
We first establish the following two moment bounds for use in the subsequent steps.
\begin{enumerate}[label=\textup{(\roman*)},nosep]
\item $\sup_{\theta\in\Theta}\bigl(\E_\theta\|\overline T_m^{\mathrm e}-\mu(\theta)\|^{12}\bigr)^{1/12}\le C\sqrt{q/m}$.
\item $\sup_{\theta\in\Theta}\bigl(\E_\theta\|K_T(\theta)\{\overline T_m^{\mathrm e}-\mu(\theta)\}\|^4\bigr)^{1/4}\le C/\sqrt m$.
\end{enumerate}

Fix $\theta\in\Theta$ and a unit vector $v\in\R^{d_T}$. Under $P_\theta$, the random variable $v^\top\{T^{\mathrm e}(X)-\mu(\theta)\}$ has mean zero, variance at most $C$ and absolute value at most $Cq$ by \Cref{lem:s4-encoder-properties}. Applying Bernstein's inequality to the sample average gives, for $s>0$,
\begin{equation}\label{eq:v3-bernstein}
 P_\theta^m\bigl(|v^\top\{\overline T_m^{\mathrm e}-\mu(\theta)\}|>s\bigr)\le 2\exp\{-c' m\min(s^2,s/q)\}.
\end{equation}
Integrating this tail bound gives
\[
 \bigl(\E_\theta|v^\top\{\overline T_m^{\mathrm e}-\mu(\theta)\}|^{12}\bigr)^{1/12}\le C(m^{-1/2}+q/m)\le C'm^{-1/2},
\]
where the last inequality uses $m\ge C_0q^5$.

Applying the triangle inequality in $L_6$ to the sum of the squared coordinates of $\overline T_m^{\mathrm e}-\mu(\theta)$ and using $d_T\le q$, we obtain
\begin{equation}\label{eq:v3-mom}
 \bigl(\E_\theta\|\overline T_m^{\mathrm e}-\mu(\theta)\|^{12}\bigr)^{1/12}\le\left\{\sum_{i=1}^{d_T}\bigl(\E_\theta|(\overline T_m^{\mathrm e})_i-\mu_i(\theta)|^{12}\bigr)^{1/6}\right\}^{1/2}\le C\sqrt{q/m}.
\end{equation}
By \eqref{eq:v3-inverse} and the uniform derivative bound in \Cref{lem:s4-smooth-estimator}, the rows of $K_T(\theta)$ have uniformly bounded norms. Applying the same argument to the $p$ projections along these rows and using the monotonicity of $L_j$ norms gives
\begin{equation}\label{eq:v3-proj-mom}
 \bigl(\E_\theta\|K_T(\theta)\{\overline T_m^{\mathrm e}-\mu(\theta)\}\|^4\bigr)^{1/4}\le C\sqrt{p/m}\le C'm^{-1/2}.
\end{equation}
Both bounds hold uniformly over $\theta\in\Theta$.

\smallskip\noindent\textbf{Step 2. A symmetric representation of the difference of the means.}
We use symmetrization to express the difference between the posterior mean and the truncated Gaussian mean as the conditional expectation of a product. The first factor is the difference between two draws, one from each distribution, while the second measures how much the density ratio varies between these draws.

Let $\theta_1\sim\Pi$ and, conditional on $\theta_1$, let $X_1,\ldots,X_m$ be independent observations from $P_{\theta_1}$. By \Cref{lem:v3-sp} and Bayes' formula, for almost every $t$ the posterior density of $\theta_1$ given $\overline T_m^{\mathrm e}=t$ is proportional to
\[
 \pi(\vartheta)p_{m,T}(t\mid\vartheta),\qquad \vartheta\in\Theta.
\]
Conditional on the same summary, we draw $\theta_2$ independently of $\theta_1$ from the truncated Gaussian distribution defined in \Cref{lem:v3-derivatives}.

On $\Theta$, the conditional density of $\theta_2$ is proportional to $\phi_t$. Thus, up to a factor independent of $\vartheta$, the ratio of the two conditional densities is
\[
 w_t(\vartheta):=\frac{\pi(\vartheta)p_{m,T}(t\mid\vartheta)}{\phi_t(\vartheta)},\qquad \vartheta\in\Theta.
\]
To compare this ratio at two parameter values, define
\[
 R_t(\vartheta_1,\vartheta_2):=\frac{w_t(\vartheta_1)-w_t(\vartheta_2)}{w_t(\vartheta_1)+w_t(\vartheta_2)},
\]
with $R_t(\vartheta_1,\vartheta_2)=0$ when the denominator vanishes. The proportionality constant in the density ratio cancels in this expression.

Our goal in this step is to establish the following bound on the approximation error
\[
 \|g^\star_{m,T}(\overline T_m)-f(\overline T_m^{\mathrm e})\|_2\le\frac{C}{\sqrt m}\|R_{\overline T_m^{\mathrm e}}(\theta_1,\theta_2)\|_4.
\]
Here $\|\cdot\|_j$ denotes the $L_j$ norm under the joint law of $(\theta_1,\theta_2,\overline T_m^{\mathrm e})$.

We begin with the identity
\begin{equation}\label{eq:v3-sym}
 g^\star_{m,T}(\overline T_m)-f(\overline T_m^{\mathrm e})=\E[\theta_1-\theta_2\mid\overline T_m^{\mathrm e}]=\E[(\theta_1-\theta_2)R_{\overline T_m^{\mathrm e}}(\theta_1,\theta_2)\mid\overline T_m^{\mathrm e}].
\end{equation}
The first equality follows from the conditional laws of the two draws. For the second, observe that given $\overline T_m^{\mathrm e}=t$, their joint density on $\Theta^2$ is proportional to $w_t(\vartheta_1)\phi_t(\vartheta_1)\phi_t(\vartheta_2)$. Multiplying this density by $1-R_t(\vartheta_1,\vartheta_2)$ makes it symmetric in $\vartheta_1$ and $\vartheta_2$, since $w_t(\vartheta_1)\{1-R_t(\vartheta_1,\vartheta_2)\}=w_t(\vartheta_2)\{1-R_t(\vartheta_2,\vartheta_1)\}$. The integral of $\vartheta_1-\vartheta_2$ against this symmetric function is zero, which proves the second equality in \eqref{eq:v3-sym}.

By conditional Jensen's inequality and H\"older's inequality, the $L_2$ norm of the last conditional expectation in \eqref{eq:v3-sym} is at most $\|\theta_1-\theta_2\|_4\,\|R_{\overline T_m^{\mathrm e}}(\theta_1,\theta_2)\|_4$. It therefore suffices to show that $\|\theta_1-\theta_2\|_4\le C/\sqrt m$.

Conditional on $\theta_1=\vartheta$, the data have law $P_\vartheta^m$, so we can apply the bounds in Step~1. By \eqref{eq:v3-taylor}, \eqref{eq:v3-mom} and \eqref{eq:v3-proj-mom},
\[
\begin{aligned}
 \|z(\overline T_m^{\mathrm e})-\theta_1\|_4
 &\le\|K_T(\theta_1)\{\overline T_m^{\mathrm e}-\mu(\theta_1)\}\|_4+C\|\overline T_m^{\mathrm e}-\mu(\theta_1)\|_8^2\\
 &\le C'(m^{-1/2}+q/m).
\end{aligned}
\]

To bound the distance between the draws, we use the mode $y_0=y_0(t)$ of the truncated Gaussian distribution. Since $\phi_t(y_0)\ge\phi_t(\vartheta)$ for every $\vartheta\in\Theta$, the formula for $\phi_t$ in \Cref{lem:v3-derivatives} and the eigenvalue bounds on $H(t)$ in \Cref{lem:s4-smooth-estimator} give
\[
 \lambda_-\|y_0-z(t)\|^2\le\lambda_+\|\vartheta-z(t)\|^2.
\]
Thus $\|\vartheta-y_0\|\le(1+\sqrt{\lambda_+/\lambda_-})\|\vartheta-z(t)\|$. Applying this inequality to $\theta_1$ and integrating the conditional tail bound \eqref{eq:v3-ray} for $\theta_2$ gives
\[
 \|\theta_1-\theta_2\|_4\le C\|\theta_1-z(\overline T_m^{\mathrm e})\|_4+\|\theta_2-y_0(\overline T_m^{\mathrm e})\|_4\le C'/\sqrt m.
\]
This proves the claimed bound on the approximation error.

\smallskip\noindent\textbf{Step 3. Local comparison of the posterior and Gaussian densities.}
We now derive a local bound on $|\log w_t(\vartheta)-\log w_t(y_0)|$. We use the mode $y_0=y_0(t)$ of the truncated Gaussian distribution as a common reference point because $y_0\in\Theta$ even when $z(t)\notin\Theta$.

The quadratic terms in the saddlepoint exponent and the log Gaussian density cancel. For $\vartheta\in\Theta$ satisfying $\|t-\mu(\vartheta)\|\le c_2/q$ with $c_2>0$ sufficiently small, we first show that
\begin{equation}\label{eq:v3-rate}
 \left|m\{I_T(t,\vartheta)-I_T(t,y_0)\}+\log\frac{\phi_t(\vartheta)}{\phi_t(y_0)}\right|\le Cmq\|t-\mu(\vartheta)\|^3.
\end{equation}
We then account for the prior density and the remaining factors in \eqref{eq:v3-sp} to obtain
\begin{equation}\label{eq:v3-amplitude}
 |\log w_t(\vartheta)-\log w_t(y_0)|\le C\{q^2\|t-\mu(\vartheta)\|+mq\|t-\mu(\vartheta)\|^3+q^5/m\}.
\end{equation}

To apply the local expansions at $y_0$, we need to check that $\mu(y_0)$ is also close to $t$. Combining the bound on $\|\vartheta-y_0\|$ in Step~2 with \eqref{eq:v3-inverse} and the Lipschitz continuity of $z$, we obtain
\[
 \|\vartheta-y_0\|\le C\|\vartheta-z(t)\|=C\|z(\mu(\vartheta))-z(t)\|\le C'\|t-\mu(\vartheta)\|.
\]
By convexity of $\Theta$ and Lipschitz continuity of $\mu$, every $\vartheta'$ on the segment joining $\vartheta$ and $y_0$ satisfies
\[
 \|t-\mu(\vartheta')\|\le\|t-\mu(\vartheta)\|+C\|\vartheta-y_0\|\le C'\|t-\mu(\vartheta)\|.
\]
In particular, $\|t-\mu(y_0(t))\|\le C\|t-\mu(\vartheta)\|$ holds for all $t\in\R^{d_T}$ and $\vartheta\in\Theta$.

Since $B=1\vee 2B_q=O(q)$, choosing $c_2$ sufficiently small ensures that \eqref{eq:v3-sp}, \eqref{eq:v3-quadratic} and \eqref{eq:growing-rate-derivatives} hold along the entire segment whenever $\|t-\mu(\vartheta)\|\le c_2/q$. The derivation of \eqref{eq:growing-rate-derivatives} in Step~3 of the proof of \Cref{lem:growing-posterior-expansion} requires only the model regularity conditions and the output and covariance bounds in \Cref{lem:s4-encoder-properties}.

To prove \eqref{eq:v3-rate}, we expand $I_T(t,\vartheta)$ in its first argument about $\mu(\vartheta)$. At this point the saddlepoint is zero, so $I_T$ and $\nabla_t I_T$ vanish and $\nabla_t^2 I_T=\Sigma(\vartheta)^{-1}$. Since \eqref{eq:growing-rate-derivatives} gives $\|\nabla_t^3 I_T\|_{\op}\le Cq$ between $\mu(\vartheta)$ and $t$, Taylor's theorem yields
\[
 I_T(t,\vartheta)=\tfrac12\{t-\mu(\vartheta)\}^\top\Sigma(\vartheta)^{-1}\{t-\mu(\vartheta)\}+O(q\|t-\mu(\vartheta)\|^3).
\]
The same expansion holds at $y_0$, with a remainder of the same order by the bound on $\|t-\mu(y_0)\|$ above. Substituting \eqref{eq:v3-quadratic} into both expansions and subtracting cancels the term involving $t-\mu(z(t))$, leaving
\[
\begin{aligned}
 I_T(t,\vartheta)-I_T(t,y_0)
 &=\tfrac12\{\vartheta-z(t)\}^\top H(t)\{\vartheta-z(t)\}\\
 &\quad-\tfrac12\{y_0-z(t)\}^\top H(t)\{y_0-z(t)\}+O(q\|t-\mu(\vartheta)\|^3).
\end{aligned}
\]
By the formula for $\phi_t$ in \Cref{lem:v3-derivatives}, the difference of the two quadratic terms is $-m^{-1}\log\{\phi_t(\vartheta)/\phi_t(y_0)\}$, proving \eqref{eq:v3-rate}.

To prove \eqref{eq:v3-amplitude}, choose $C_0$ sufficiently large that $|r_{m,T}|\le 1/2$ in \eqref{eq:v3-sp} for $m\ge C_0q^5$. Both weights are then positive. Substituting \eqref{eq:v3-sp} into the definition of $w_t$ and using $|\log(1+r_{m,T})|\le 2|r_{m,T}|$, we obtain
\[
\begin{aligned}
 \log\frac{w_t(\vartheta)}{w_t(y_0)}
 &=-m\{I_T(t,\vartheta)-I_T(t,y_0)\}-\log\frac{\phi_t(\vartheta)}{\phi_t(y_0)}\\
 &\quad+\log\frac{\pi(\vartheta)a_T(t,\vartheta)}{\pi(y_0)a_T(t,y_0)}+O(q^5/m).
\end{aligned}
\]
In view of \eqref{eq:v3-rate}, it remains to bound the variation of $\log\pi$ and $\log a_T(t,\cdot)$. By \Cref{ass:prior-tail} and \Cref{ass:growing-regularity}(a), $\log\pi$ is Lipschitz on $\Theta$. Since $a_T(t,\vartheta')=\{\det V_T(t,\vartheta')\}^{-1/2}$, \eqref{eq:growing-rate-derivatives} gives $\|\nabla_{\vartheta'}\log a_T(t,\vartheta')\|\le Cq^2$ along the segment from $\vartheta$ to $y_0$. Hence, by the mean value theorem,
\[
 \left|\log\frac{\pi(\vartheta)a_T(t,\vartheta)}{\pi(y_0)a_T(t,y_0)}\right|\le Cq^2\|\vartheta-y_0\|\le C'q^2\|t-\mu(\vartheta)\|.
\]
Combining these bounds proves \eqref{eq:v3-amplitude}.

\smallskip\noindent\textbf{Step 4. The $L_2$ approximation error.}
By Step~2, it remains to show that
\[
 \|R_{\overline T_m^{\mathrm e}}(\theta_1,\theta_2)\|_4\le Cq^{5/2}/\sqrt m.
\]
We first derive a bound on $R_t$ that holds even outside the region where \eqref{eq:v3-amplitude} applies.

Suppose that $\|t-\mu(\vartheta_i)\|\le c_2/q$ for $i=1,2$. Both weights are positive, so we can compare their logarithms. For $a,b>0$, the mean value theorem gives $|a-b|\le\max\{a,b\}|\log a-\log b|$. Applying this inequality to the numerator of $R_t$ and using the triangle inequality, we obtain
\[
 |R_t(\vartheta_1,\vartheta_2)|\le|\log w_t(\vartheta_1)-\log w_t(\vartheta_2)|\le\sum_{i=1}^2|\log w_t(\vartheta_i)-\log w_t(y_0)|.
\]
It follows from \eqref{eq:v3-amplitude} that
\[
 |R_t(\vartheta_1,\vartheta_2)|\le C\sum_{i=1}^2\{q^2\|t-\mu(\vartheta_i)\|+mq\|t-\mu(\vartheta_i)\|^3+q^5/m\}.
\]
If $\|t-\mu(\vartheta_i)\|>c_2/q$ for either $i$, then $q^2\|t-\mu(\vartheta_i)\|>c_2q\ge c_2$. Since $|R_t|\le1$ by definition, the same bound holds in this case as well, after increasing $C$ if necessary.

We now apply this bound to the draws in \eqref{eq:v3-sym}. To control the cubic terms in $L_4$, we need
\[
 \|\overline T_m^{\mathrm e}-\mu(\theta_i)\|_{12}\le C\sqrt{q/m},\qquad i=1,2.
\]
The case $i=1$ follows from \eqref{eq:v3-mom} by conditioning on $\theta_1$. For $i=2$, we use the concentration of $\theta_2$ around the mode of the truncated Gaussian distribution. By the Lipschitz continuity of $\mu$ and the bound on $\|t-\mu(y_0(t))\|$ established in Step~3 for all $t$,
\[
\begin{aligned}
 \|t-\mu(\vartheta_2)\|&\le\|t-\mu(y_0(t))\|+C\|\vartheta_2-y_0(t)\|\\
 &\le C'\{\|t-\mu(\vartheta_1)\|+\|\vartheta_2-y_0(t)\|\}.
\end{aligned}
\]
Integrating the conditional tail bound \eqref{eq:v3-ray} gives $\|\theta_2-y_0(\overline T_m^{\mathrm e})\|_{12}\le C/\sqrt m$. Evaluating the preceding inequality at $(\overline T_m^{\mathrm e},\theta_1,\theta_2)$ and taking $L_{12}$ norms now gives the claim for $i=2$.

Each cubic term thus has $L_4$ norm $mq\|\overline T_m^{\mathrm e}-\mu(\theta_i)\|_{12}^3\le Cmq(q/m)^{3/2}$. Taking the $L_4$ norm in the pointwise bound on $R_t$ gives
\[
 \|R_{\overline T_m^{\mathrm e}}(\theta_1,\theta_2)\|_4\le C\{q^2\sqrt{q/m}+mq(q/m)^{3/2}+q^5/m\}\le C'q^{5/2}/\sqrt m,
\]
where the last inequality uses $m\ge C_0q^5$. Substituting this estimate into the bound from Step~2 yields
\begin{equation}\label{eq:v3-posterior}
 \|g^\star_{m,T}(\overline T_m)-f(\overline T_m^{\mathrm e})\|_2\le\frac{C}{\sqrt m}\|R_{\overline T_m^{\mathrm e}}(\theta_1,\theta_2)\|_4\le C'\frac{q^{5/2}}m.
\end{equation}
\end{proof}

\subsubsection{Neural network approximation under derivative constraints}\label{app:concrete-neural}

By \Cref{lem:v3-posterior}, the truncated Gaussian mean $f$ approximates the posterior mean at the rate in \eqref{eq:v3-net}. To complete the proof of \Cref{lem:s4-decoder}, we show that, with a suitable choice of width and parameter bounds, the decoder class in \Cref{def:s4-decoder} attains the same rate uniformly over $T\in\cT_q^{\mathrm{reg}}(c)$. We approximate $f$ together with its first two derivatives to ensure that the resulting networks satisfy \eqref{eq:s4-derivative-constraints}.

\begin{proof}[Proof of \Cref{lem:s4-decoder}]
\textbf{Step 1. Approximation for a fixed encoder.}
Fix $T\in\cT_q^{\mathrm{reg}}(c)$. Since the decoder takes the full summary as input and $f$ acts on the effective coordinates, the function to be approximated is
\[
 F_T(s):=f(U_T^\top s),\qquad s\in\R^q.
\]
We show that networks of the form in \Cref{def:s4-decoder} can approximate $F_T$ arbitrarily well in the $C^2$ norm on a fixed compact box containing $\cK_q$. We take this norm to be the maximum of the uniform norms of the function and its first two derivatives, using operator norms for the derivatives.

Consider the integral formula for $f$ in \Cref{lem:v3-derivatives}. For positive definite $H$, both the numerator and the denominator are smooth functions of $z$ and $H$, as we may differentiate under the integral sign over the compact set $\Theta$. Since the denominator is positive and the maps $z$ and $H$ are $C^3$ by \Cref{lem:s4-smooth-estimator}, $F_T$ is $C^3$ on $\R^q$.

To accommodate the output activation $R\tanh$ in \Cref{def:s4-decoder}, we first approximate the function
\[
 s\longmapsto\operatorname{arctanh}\{F_T(s)/R\},
\]
where $\operatorname{arctanh}$ acts coordinatewise. Since $F_T(s)\in\Theta$, the choice of $R$ keeps each coordinate of $F_T(s)/R$ bounded away from $\pm1$, so the transformed function is $C^2$.

The activation $\tanh$ is smooth, bounded and nonconstant. Hence, by \citet[Theorem~3]{hornik1991approximation}, a network with one $\tanh$ hidden layer and an affine output can approximate each transformed coordinate arbitrarily well in the $C^2$ norm. Combining the hidden units for all coordinates in a single layer and applying $R\tanh$ to the affine output gives the required architecture. By the chain rule, the resulting networks converge to $F_T$ in the $C^2$ norm as the coordinatewise approximation errors tend to zero.

\smallskip\noindent\textbf{Step 2. A common width and parameter box.}
The width and parameter bounds in Step~1 may depend on $T$. For fixed $m$ and $q$, we show that a common width and parameter box suffice to approximate every $F_T$ to within $m^{-2}$ in the $C^2$ norm, making the network approximation error negligible relative to $q^{5/2}/m$.

By \Cref{lem:s4-smooth-estimator}, the pairs $(z(t),H(t))$ lie in a common compact set on which $H(t)$ is uniformly positive definite. On this set the denominator in the integral formula for $f$ is bounded away from zero for fixed $m$, so the ratio has bounded derivatives through order three with respect to $z$ and $H$. Since $z$ and $H$ have uniformly bounded derivatives through order three and $\|U_T^\top\|_{\op}=1$, the chain rule gives bounds on the first three derivatives of $F_T$ that are uniform in $T$. These bounds may depend on $m$ and $q$.

Thus the functions $F_T$ and their first two derivatives are uniformly bounded and equicontinuous on the input box. By the Arzel\`a--Ascoli theorem, we can choose finitely many encoders $T_j\in\cT_q^{\mathrm{reg}}(c)$ such that, for every $T\in\cT_q^{\mathrm{reg}}(c)$, some $j$ satisfies
\[
 \|F_T-F_{T_j}\|_{C^2}\le m^{-2}/2.
\]
Apply Step~1 to approximate each $F_{T_j}$ to within $m^{-2}/2$ in the same norm. Take the largest of the resulting widths and add hidden units with zero weights and biases to the narrower networks. A single closed, bounded parameter box contains the weights and biases of these finitely many networks. For each $T$, the network $g_\phi$ approximating the corresponding $F_{T_j}$ then satisfies
\[
 \|g_\phi-F_T\|_{C^2}\le\|g_\phi-F_{T_j}\|_{C^2}+\|F_{T_j}-F_T\|_{C^2}\le m^{-2}.
\]

\smallskip\noindent\textbf{Step 3. Admissibility and approximation error.}
We verify that the networks selected in Step~2 satisfy \eqref{eq:s4-derivative-constraints} with constants independent of $m$ and $q$. Since $\|U_T^\top\|_{\op}=1$, the derivative bounds for $f$ in \eqref{eq:v3-lip} and \eqref{eq:v3-hess} carry over to $F_T$. Choose $L_q$ and $M_q$ to exceed these bounds by at least one. In particular, for every $s\in\cK_q$,
\[
 \|\nabla g_\phi(s)\|_{\op}\le\|\nabla F_T(s)\|_{\op}+m^{-2}\le L_q.
\]

For the Hessian bound, we check that the distance condition on $g_\phi(s)$ in \eqref{eq:s4-derivative-constraints} implies the corresponding condition on $F_T(s)$ in \Cref{lem:v3-derivatives}(b). Choose $D\ge4D_{\mathrm{int}}$ and increase $C_0$ if necessary so that $m^{-2}\le(D/8)\sqrt{q\log m/m}$ for $m\ge C_0q^5$. If $s\in\cK_q$ and $\operatorname{dist}(g_\phi(s),\Theta^c)>(3D/8)\sqrt{q\log m/m}$, Step~2 and the Lipschitz continuity of the distance function give
\[
 \operatorname{dist}(F_T(s),\Theta^c)\ge\operatorname{dist}(g_\phi(s),\Theta^c)-m^{-2}\ge\frac D4\sqrt{\frac{q\log m}{m}}\ge D_{\mathrm{int}}\sqrt{\frac{\log m}{m}}.
\]
Hence \eqref{eq:v3-hess} holds at $U_T^\top s$, so $\|\nabla^2g_\phi(s)\|_{\op}\le\|\nabla^2F_T(s)\|_{\op}+m^{-2}\le M_q$. This proves that $\phi\in\Phi_q$.

Since $3D/8<D/2$, the constraints in \eqref{eq:s4-derivative-constraints} ensure that every decoder in $\cG_{\Phi_q}$ satisfies \Cref{ass:decoder}(a)--(b) with $a=0$ in \eqref{eq:growing-evaluation-region}. For fixed $q$, the same bounds hold with {any boundary constant at least} $D\sqrt q$ in \eqref{eq:fixed-evaluation-region} and \Cref{ass:decoder}(b){, in particular one satisfying \eqref{eq:D-threshold}}. The network outputs lie in $(-R,R)^p$, and the decoders and their first two derivatives are jointly continuous in the parameters and inputs.

Finally, since $\overline T_m\in\cK_q$ and $F_T(\overline T_m)=f(\overline T_m^{\mathrm e})$, Step~2 and \eqref{eq:v3-posterior} give
\[
\begin{aligned}
 \|g_\phi-g^\star_{m,T}\|_{L_2(Q_{m,T})}
 &\le\|g_\phi-F_T\|_{C^2}+\|f(\overline T_m^{\mathrm e})-g^\star_{m,T}(\overline T_m)\|_2\\
 &\le m^{-2}+Cq^{5/2}/m.
\end{aligned}
\]
Taking the infimum over $g_\phi\in\cG_{\Phi_q}$ and then the supremum over $T\in\cT_q^{\mathrm{reg}}(c)$ proves \eqref{eq:v3-net}.
\end{proof}

\subsection{Joint verification and statistical efficiency}\label{app:concrete-joint}

We now combine the encoder and decoder constructions to prove \Cref{thm:s4-efficiency}.

\subsubsection{Joint verification of the encoder and decoder conditions}\label{app:joint-approximation}

The main issue is that the class $\cT_q^{\mathrm{reg}}(c_{\mu,q})$ in \Cref{ass:decoder}(c) depends on the decoder Lipschitz bound. Applying \Cref{lem:s4-decoder} at the separation level $c_*$ from \Cref{lem:v3-separation}, we choose $L_q$ so that $c_{\mu,q}=1/(4L_q)\le c_*$. The approximation bound in \eqref{eq:v3-net} then holds over $\cT_q^{\mathrm{reg}}(c_*)$, whereas the two infima in \eqref{eq:v3-approx-risk} range over the potentially larger class $\cT_q^{\mathrm{reg}}(c_{\mu,q})$. We bridge this difference by showing that an encoder with nearly optimal Bayes risk over the latter class also belongs to the former.

\begin{samepage}
\begin{lemma}\label{lem:s4-joint}
Suppose \Cref{ass:s4-model} holds and choose $R_q$ in \Cref{def:s4-encoder} as in \Cref{lem:s4-encoder-properties}. There exist $q_0,C_0,C>0$ such that, for $q\ge q_0$ and $m\ge C_0q^5$, the decoder class in \Cref{def:s4-decoder} can be chosen so that the following hold.
\begin{enumerate}[label=\textup{(\alph*)}]
\item \Cref{ass:decoder}(a)--(b) and \Cref{ass:growing-regularity}(c) hold with $a=0$. In particular, $L_q$ and $M_q$ can be chosen independently of $m,q$, and the encoder $T_q$ in \Cref{lem:s4-score} belongs to $\cT_q^{\mathrm{reg}}(c_{\mu,q})$.
\item The approximation error in \Cref{ass:decoder}(c) satisfies $\varepsilon_{\mathrm{approx},m,q}^2\le Cq^5/m^2$.
\item The infimum in \eqref{eq:oracle-risk} is attained by an encoder $T_q^\star\in\cT_q^{\mathrm{reg}}(c_{\mu,q})$, as required by \Cref{ass:decoder}(d).
\end{enumerate}
\end{lemma}
\end{samepage}

\begin{proof}
\textbf{Part (a).} Let $\xi$ and $c_*$ be the constants in \Cref{lem:v3-separation}. By \Cref{lem:s4-score}, $A(T_q)-A_{\mle}\le Cq^{-2/d_X}$, so $T_q\in\cT_q^{\mathrm{reg}}(c_*)$ for all sufficiently large $q$. We can therefore apply \Cref{lem:s4-decoder} with $c=c_*$. Choose the derivative bounds $L_q,M_q$ independently of $m$ and $q$, taking $L_q$ large enough that
\[
 c_{\mu,q}=\frac{1}{4L_q}\le c_*,\qquad
 \cT_q^{\mathrm{reg}}(c_*)\subseteq\cT_q^{\mathrm{reg}}(c_{\mu,q}).
\]
This verifies Assumptions~\ref{ass:decoder}(a)--(b) and \ref{ass:growing-regularity}(c) with $a=0$. {After fixing $L_q$ and $M_q$, we may increase $D$ to meet the requirements of \Cref{lem:growing-posterior-expansion,lem:redundant-encoder-extension}; increasing $D$ only relaxes the Hessian constraint in \eqref{eq:s4-derivative-constraints}.}

\smallskip\noindent\textbf{Part (b).} Since $T_q\in\cT_q^{\mathrm{reg}}(c_{\mu,q})$, we can choose $T^\circ\in\cT_q^{\mathrm{reg}}(c_{\mu,q})$ such that
\[
 \risk_m(g^\star_{m,T^\circ},T^\circ)\le\inf_{T\in\cT_q^{\mathrm{reg}}(c_{\mu,q})}\risk_m(g^\star_{m,T},T)+m^{-2}.
\]
If $T^\circ\in\cT_q^{\mathrm{reg}}(c_*)$, the approximation bound in \eqref{eq:v3-net}, together with the preceding inequality and the risk decomposition in \Cref{sec:learned-summary}, yields the desired bound in part (b). It therefore suffices to establish this separation condition. By \Cref{lem:v3-separation}, this holds if $A(T^\circ)-A_{\mle}\le\xi$. We use the uniform Bayes risk expansion in \Cref{lem:growing-posterior-expansion} to compare $A(T^\circ)$ with $A(T_q)$, for which \Cref{lem:s4-score} provides an upper bound on the efficiency gap.

By \Cref{ass:s4-model} and \Cref{lem:s4-encoder-properties,lem:v3-sp}, Assumptions~\ref{ass:prior-tail}--\ref{ass:encoder} and \ref{ass:growing-regularity}(a)--(b) hold. Having verified \Cref{ass:growing-regularity}(c) in part (a), we can now apply \Cref{lem:growing-posterior-expansion} with $a=0$, $b=1$ and $\nu=5$. Since $c_{\mu,q}$ is fixed and \eqref{eq:growing-exponents} gives $\omega=5/2$, the bound in \eqref{eq:growing-training-remainder-definition} tends to zero uniformly over $\cT_q^{\mathrm{reg}}(c_{\mu,q})$ as $q\to\infty$ with $q^5/m\to0$.

Consequently, by increasing $q_0$ and $C_0$ if necessary, we have
\[
 \sup_{T\in\cT_q^{\mathrm{reg}}(c_{\mu,q})}\big|m\risk_m(g^\star_{m,T},T)-A(T)\big|\le \xi/4
\]
for all $q\ge q_0$ and $m\ge C_0q^5$. Otherwise, for each $j$ we could choose $q_j\ge j$ and $m_j\ge j q_j^5$ for which the bound fails, contradicting uniform convergence since $q_j^5/m_j\le 1/j$.

Applying this bound to $T^\circ$ and $T_q$ and using the choice of $T^\circ$ gives
\begin{align*}
 A(T^\circ)&\le m\risk_m(g^\star_{m,T^\circ},T^\circ)+\xi/4\\
 &\le m\risk_m(g^\star_{m,T_q},T_q)+m^{-1}+\xi/4\\
 &\le A(T_q)+m^{-1}+\xi/2.
\end{align*}
By \Cref{lem:s4-score}, $A(T_q)-A_{\mle}\le Cq^{-2/d_X}$. Increasing $q_0$ so that $Cq^{-2/d_X}+m^{-1}\le\xi/2$, we obtain $A(T^\circ)\le A_{\mle}+\xi$. Hence $T^\circ\in\cT_q^{\mathrm{reg}}(c_*)$ by \Cref{lem:v3-separation}.

Applying \eqref{eq:v3-net} to $T^\circ$ and using the risk decomposition in \Cref{sec:learned-summary} gives
\begin{equation}\label{eq:v3-gap}
 0\le\varepsilon_{\mathrm{approx},m,q}^2\le m^{-2}+\inf_{g\in\cG_{\Phi_q}}\|g-g^\star_{m,T^\circ}\|_{L_2(Q_{m,T^\circ})}^2\le m^{-2}+Cq^5/m^2.
\end{equation}
For each fixed $q\ge q_0$, this gives the $O_q(m^{-2})$ bound in \Cref{ass:decoder}(c).

\smallskip\noindent\textbf{Part (c).} By \Cref{lem:s4-encoder-properties}, $\Psi_q$ is compact and the nonzero eigenvalues of $\Sigma_T(\theta)$ are bounded away from zero. Thus the covariance pseudoinverse and $J_T(\theta)$ depend continuously on the encoder parameters. With the value $+\infty$ at singular matrices, $J\mapsto\tr(J^{-1})$ is lower semicontinuous. Fatou's lemma then gives lower semicontinuity of $A(T)$, so a minimizer $T_q^\star$ exists.

It remains to show that $T_q^\star$ is regular. By the optimality of $T_q^\star$ and \Cref{lem:s4-score},
\[
 A(T_q^\star)-A_{\mle}\le A(T_q)-A_{\mle}\le Cq^{-2/d_X}.
\]
Hence, for all sufficiently large $q$, \Cref{lem:v3-separation} gives
\[
 T_q^\star\in\cT_q^{\mathrm{reg}}(c_*)\subseteq\cT_q^{\mathrm{reg}}(c_{\mu,q}).
\]
\end{proof}

\subsubsection{Proof of Corollary~\ref*{thm:s4-efficiency}}\label{app:joint-efficiency}

\begin{proof}
\textbf{Part (a).} \Cref{lem:s4-encoder-properties,lem:v3-sp} give \Cref{ass:encoder} and \Cref{ass:growing-regularity}(b) with $b=1$ and $\nu=5$. By \Cref{lem:s4-score} and \eqref{eq:information-loss-variational}, \Cref{ass:score-approximation}(b) holds with $\rho_q=O(q^{-2/d_X})$. For the same encoder class, \Cref{lem:s4-joint} gives \Cref{ass:decoder} and \Cref{ass:growing-regularity}(c) with $a=0$ and $\varepsilon_{\mathrm{approx},m,q}=O(q^{5/2}/m)$.

\smallskip\noindent\textbf{Part (b).} Since $m\le n$ and $q^{5/2}\sqrt n/m\to0$, we have $q^5/m\le nq^5/m^2\to0$. Together with $q\to\infty$, this ensures that $q\ge q_0$ and $m\ge C_0q^5$ for all sufficiently large $n$. By part (a), the network conditions of \Cref{thm:growing-efficiency} hold with $a=0$, $b=1$ and $\nu=5$. Substituting these values into \eqref{eq:growing-exponents} gives $\omega=5/2$.

Finally, we verify the condition on the total training error in \Cref{thm:growing-efficiency}. By \eqref{eq:v3-gap},
\[
 n\varepsilon_{\mathrm{approx},m,q}^2\le C\frac{nq^5}{m^2}=C\left(\frac{q^{5/2}\sqrt n}{m}\right)^2=o(1).
\]
Combining this bound with the assumed rate for the sum of the generalization and optimization errors in \eqref{eq:Delta_train} gives $\Delta_{N,m,q}^{\mathrm{train}}=o_{\Pp}(n^{-1})$. The conclusion now follows from \Cref{thm:growing-efficiency}.
\end{proof}
\label{measure:theory-appendix-end}

\section{Implementation Details and Additional Numerical Results}\label{app:implementation}\label{app:dgp-details}

We provide model specifications and implementation details for the simulation studies in \Cref{sec:numerics}, report additional results on bootstrap coverage, and describe the analysis of human genetic variation data.

\subsection{Sample-size transfer experiments}\label{app:transfer-dgps}

\smallskip
\noindent {\bf Experimental design.}
For the comparisons of risk and bootstrap coverage as a function of $m$ in \Cref{fig:small-m-n-risk-vs-m-overlay,fig:small-m-bootstrap-coverage}, we use the training sample sizes
\[
\mathcal M=\{5,10,15,20,30,50,75,100,150,200,300,400,500,800,1600\},
\]
and inference sample sizes $n\in\{200,400,800,1600\}$. To examine how risk changes with $n$ for a fixed fitted network (\Cref{fig:small-m-n-transfer-n-ge-m}), we use $m\in\{20,30,50,75,100,150,200,300,400,500\}$ and nested inference datasets of sizes
\[
n\in\{50,71,100,141,200,283,300,400,500,566,800,1131,1600\},
\]
In both comparisons, we report only combinations with $n\ge m$. For each model and training sample size, we train the networks independently ten times and apply each fitted network to the inference datasets without retraining. Shading, where shown, represents one sample standard deviation across training repetitions. For each training run, evaluation uses the checkpoint with the lowest validation loss.

\smallskip
\noindent {\bf Gamma model.}
We consider
\[
X_i\mid(\alpha,\beta)\stackrel{\mathrm{i.i.d.}}{\sim}
\operatorname{Gamma}(\text{shape }\alpha,\text{rate }\beta),
\qquad
p(x\mid\alpha,\beta)=\frac{\beta^\alpha}{\Gamma(\alpha)}
x^{\alpha-1}e^{-\beta x},
\]
where $\alpha$ and $\beta$ are the shape and rate parameters, respectively. The training distribution is
\[
  (\alpha,\beta)_{\mathrm{train}}
  \sim\operatorname{Unif}([0.5,6]\times[0.5,3]),
\]
and the interior evaluation distribution is
\[
  (\alpha,\beta)_{\mathrm{eval}}
  \sim\operatorname{Unif}([2,4]\times[1,2]).
\]
We compare estimators based on the sufficient statistic and a learned summary, using the same test datasets.

For the sufficient-summary estimator, the input to the decoder is
\[
  \overline T_k=\left(k^{-1}\sum_{i=1}^k\log X_i,
                      k^{-1}\sum_{i=1}^kX_i\right).
\]
For the learned-summary estimator, the encoder $T$ has three hidden ReLU layers of width 64 and a 16-dimensional output. The encoder features are averaged before being passed to the decoder. The decoder in both configurations has two hidden ReLU layers of width 64.

For each training sample size and repetition, we generate $200{,}000$ parameter--dataset pairs, of which $90\%$ are used for training and $10\%$ for validation. We use AdamW with batch size 50, initial learning rate $3\times10^{-4}$, and weight decay $10^{-5}$. A plateau scheduler with patience 3 epochs halves the learning rate down to $10^{-5}$. Training runs for at most 150 epochs, with early stopping after 8 consecutive epochs without a strict improvement in the best validation loss. We evaluate the risk on $5{,}000$ common test tasks drawn from the interior evaluation distribution, using nested datasets as $n$ varies. To compare the two estimators on a common scale, we use the sufficient-summary estimator at $(m,n)=(100,100)$ as the baseline and define
\[
B_j=100\,\operatorname{MSE}_{\mathrm{reg,suff},j}(100,100),
\qquad
R_{\mathrm{w}}(m,n)=\frac{1}{2}\sum_{j=1}^2
\frac{\operatorname{MSE}_j(m,n)}{B_j}.
\]
Here $\operatorname{MSE}_j(m,n)$ denotes the MSE for parameter coordinate $j$, and the baseline MSE is averaged over the ten training repetitions. The normalized risk $R_{\mathrm{w}}(m,n)$ gives comparable weight to the two parameter coordinates.

\smallskip
\noindent {\bf Student-$t$ location-scale model.}
We consider
\[
X_i=\mu+sZ_i,
\qquad
Z_i\stackrel{\mathrm{i.i.d.}}{\sim}t_3,
\]
where $\mu$ and $s$ are the location and scale parameters, respectively. During training, we draw $\mu\sim\operatorname{Unif}(-2,2)$ and $s\sim\operatorname{Unif}(1,3)$ independently. For evaluation, we draw the parameters independently from $\mu\sim\operatorname{Unif}(-1,1)$ and $s\sim\operatorname{Unif}(1.5,2.5)$. The encoder has three hidden ReLU layers of width 64 and a 64-dimensional output, and the decoder has two hidden ReLU layers of width 64. For each training repetition, we generate $100{,}000$ parameter--dataset pairs. We use 90\% for training and 10\% for validation, and train with AdamW using batch size 50, initial learning rate $3\times10^{-4}$, and weight decay $10^{-5}$. A plateau scheduler with patience 3 epochs halves the learning rate down to $10^{-5}$. Training runs for at most 150 epochs, with early stopping after 8 consecutive epochs without a strict improvement in the best validation loss. The reported risks are averaged over $5{,}000$ common test tasks from the interior evaluation distribution and over the ten training repetitions. As in the Gamma model, we normalize the risk using the baseline at $(m,n)=(100,100)$:
\[
B_j=100\,\operatorname{MSE}_{\mathrm{reg},j}(100,100),
\qquad
R_{\mathrm{w}}(m,n)=\frac{1}{2}\sum_{j=1}^2
\frac{\operatorname{MSE}_j(m,n)}{B_j}.
\]
Here $B_j$ is computed under the same interior evaluation distribution and averaged over the ten training repetitions.

\smallskip
\noindent {\bf Queueing model.}
We use an $M/G/1$ queue in which one observation is a vector $X=(X_1,\ldots,X_5)$ of five successive interdeparture times.  We independently draw interarrival times $W_k\sim\operatorname{Exp}(\text{rate }\theta_3)$ and service times $U_k\sim\operatorname{Unif}(\theta_1,\theta_1+\theta_2)$, and set
\[
X_1=U_1+W_1,
\qquad
X_k=U_k+\max\left\{0,\sum_{j=1}^kW_j-\sum_{j=1}^{k-1}X_j\right\},
\quad k=2,\ldots,5.
\]
Each dataset consists of independent replicates of this five-dimensional vector, so $m$ and $n$ count independent queue trajectories. The parameter $\theta_2$ is the width of the service-time interval, not its upper endpoint. The training distribution is
\[
  \theta_{\mathrm{train}}
  \sim\operatorname{Unif}\bigl([0,10]\times[0,10]\times[0.01,0.5]\bigr).
\]
The interior evaluation distribution is
\[
  \theta_{\mathrm{eval}}
  \sim\operatorname{Unif}\bigl([1,9]\times[1,9]\times[0.1,0.4]\bigr).
\]
For each training sample size and repetition, we generate $250{,}000$ parameter--dataset pairs. The encoder has four hidden ReLU layers of width 256 and a 256-dimensional output. The decoder has two hidden ReLU layers of width 256. We use 90\% of the simulated pairs for training and 10\% for validation. Training uses AdamW with batch size 50, initial learning rate $3\times10^{-4}$, and weight decay $10^{-5}$. A plateau scheduler with patience 4 epochs halves the learning rate down to $10^{-5}$. Training runs for at most 120 epochs, with early stopping after 10 consecutive epochs without a strict improvement in the best validation loss. At each inference sample size, we evaluate the risk on $5{,}000$ common test tasks from the interior evaluation distribution and average over the ten training repetitions. We normalize the risk using the matched-size estimator at $m=n=1600$ as the baseline:
\[
B_j=1600\,\operatorname{MSE}_{\mathrm{reg},j}(1600,1600),
\qquad
R_{\mathrm{w}}(m,n)=\frac{1}{3}\sum_{j=1}^3
\frac{\operatorname{MSE}_j(m,n)}{B_j},
\]
where the baseline error is computed under the same interior evaluation distribution and averaged over the ten training repetitions.

\smallskip
\noindent {\bf Bootstrap coverage.}
To assess bootstrap coverage under sample-size transfer, we evaluate the marginal confidence intervals described in \Cref{rem:bootstrap} on fixed parameter grids rather than integrating over the continuous interior evaluation distributions. The grids for the three models are
\[
\begin{array}{ll}
\text{Gamma:} & \{2,3,4\}\times\{1,1.5,2\},\\
\text{Student-$t$:} & \{-1,0,1\}\times\{1.5,2,2.5\},\\
\text{Queueing:} & \{1,5,9\}\times\{1,5,9\}\times\{0.1,0.25,0.4\}.
\end{array}
\]
These grids contain 9, 9, and 27 points, respectively. At each grid point, we generate 400 independent inference datasets, shared across fitted networks and nested as $n$ increases. We use all ten training repetitions and report results for $n\in\{200,400,800,1600\}$ and $m\in\mathcal M$ with $m\le n$.

For each inference dataset and fitted network, we generate 2,000 bootstrap datasets of size $n$ and apply the same network to each without retraining. For the Gamma and Student-$t$ models, we use the nonparametric bootstrap, resampling observations with replacement. For the queueing model, we use the parametric bootstrap at the fitted estimate in the original $(\theta_1,\theta_2,\theta_3)$ coordinates, generating an entire five-dimensional trajectory for each bootstrap observation. We use the parametric bootstrap in this model because the nonparametric bootstrap yielded lower coverage in our experiments, possibly due to the parameter-dependent support. The marginal 95\% basic bootstrap interval for coordinate $j$ is
\[
[2\widehat\theta_j-q^*_{0.975,j},\,2\widehat\theta_j-q^*_{0.025,j}],
\]
where $q^*_{a,j}$ is the empirical $a$-quantile of the bootstrap estimates for coordinate $j$. Invalid plug-in estimates or intervals are counted as noncoverage. We neither clip estimates nor exclude datasets, so the denominator of each coverage proportion is 400.

Within each training repetition, we average coverage over parameter coordinates and grid points with equal weights. We then report the mean and sample standard deviation across the ten repetitions.

As shown in \Cref{fig:small-m-bootstrap-coverage}, coverage improves as $m$ increases and approaches that of the matched-size estimator well before $m$ reaches $n$. This is consistent with the pattern observed for the MSE. At $n=200$, coverage is somewhat below the nominal level even for $m=n$, suggesting that the shortfall is at least partly due to the small inference sample size rather than sample-size transfer. Once coverage has levelled off, the intervals are no wider than those for $m=n$ (results not shown). In contrast, for a fixed small $m$, coverage may deteriorate as $n$ increases: the $O(m^{-1})$ population-level transfer error can become large relative to the $O(n^{-1/2})$ sampling error as the intervals become narrower. These results suggest that the bootstrap can remain effective under sample-size transfer when the training sample size is sufficiently large.

\begin{figure}[!htbp]
  \centering
  \includegraphics[width=\textwidth]{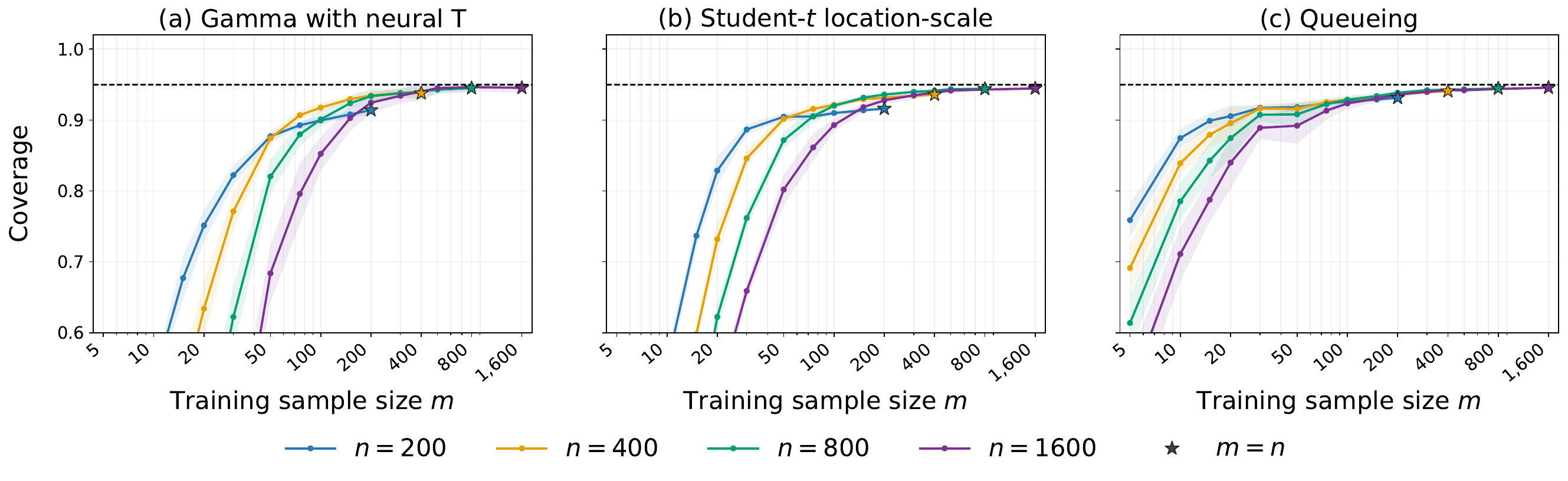}
  \caption{Coverage of nominal 95\% bootstrap intervals versus training sample size $m$ for different evaluation sample sizes $n\ge m$. Coverage is averaged over parameter coordinates and grid points. Stars mark $m=n$, the dashed line marks the nominal level, and shading shows one standard deviation across ten training repetitions.}
  \label{fig:small-m-bootstrap-coverage}
\end{figure}

\FloatBarrier

\subsection{Statistical efficiency with increasing summary dimension}\label{app:efficiency-dgps}

To isolate the effect of the summary dimension $q$ from that of sample-size transfer, we set $m=n$ in both experiments. We train the encoder and decoder jointly, generating a new batch of parameter--dataset pairs at each training step and using a fixed validation set. For each model and summary dimension, the comparison with the full-data MLE in \Cref{fig:growing-summary-relative-mse} is based on 20 independent training repetitions.

\smallskip
\noindent {\bf Heteroskedastic Gaussian model.}
Let $Z_1,Z_2\stackrel{\mathrm{i.i.d.}}{\sim}\mathcal N(0,1)$.  Each observation is generated by
\[
  X=\exp\!\left\{\tanh\!\left(\theta |Z_1|\right)\right\}Z_2,
\]
where $|Z_1|$ is latent and only $X$ is observed. During training, we draw the scalar parameter from $\theta\sim\operatorname{Unif}(-1,1)$, and for evaluation we draw from the interior distribution $\theta\sim\operatorname{Unif}(-0.8,0.8)$. We set $m=n=1000$ and vary the summary dimension over $q\in\{1,2,4,8,16,32,64\}$. Each training batch consists of $B=200$ newly simulated parameter--dataset pairs.

\smallskip
\noindent {\bf AR(2) model with logistic innovations.}
One observation is a length-five trajectory satisfying
\[
  X_t=\phi_1X_{t-1}+\phi_2X_{t-2}+\sigma\varepsilon_t,
  \quad
  \varepsilon_t\stackrel{\mathrm{i.i.d.}}{\sim}\operatorname{Logistic}(0,1),
  \quad t=1,\ldots,5,
\]
with $X_{-1}=X_0=0$. The parameter of interest is $\theta=(\phi_1,\phi_2,\log\sigma)$. To ensure that the autoregressive coefficients lie in the stationary region, we draw independent auxiliary coordinates
\[
  \kappa_1,\kappa_2\sim\operatorname{Unif}(-0.6,0.6),
  \qquad
  \log\sigma\sim\operatorname{Unif}(\log 0.5,\log 3),
\]
and set $\phi_2=\kappa_2$ and $\phi_1=\kappa_1(1-\kappa_2)$. The interior evaluation distribution restricts each auxiliary coordinate to the middle $50\%$ of its training interval. Each dataset contains $m=n=400$ independent trajectories. We vary $q$ over $\{1,2,3,6,12,24,48,96,120\}$, using $B=1000$ newly simulated parameter--dataset pairs per training batch.

\smallskip
\noindent \textbf{Network architecture and training configuration.} In both models, the encoder has four hidden ReLU layers of width 256 and a linear $q$-dimensional output, and the decoder has three hidden ReLU layers of width 256 and a linear parameter output. Only the encoder output dimension and the corresponding decoder input dimension change with $q$. We use AdamW with initial learning rate $3\times10^{-4}$ and weight decay $10^{-5}$. Each training epoch consists of 3,600 optimizer updates with fresh simulations, followed by validation on 100,000 fixed parameter--dataset pairs. A plateau scheduler with patience 3 halves the learning rate to a minimum of $10^{-6}$. Training lasts at most 150 epochs (540,000 updates). Early stopping is enabled only once an epoch has been trained at the minimum learning rate, and occurs after 15 consecutive such epochs without a strict improvement in the global best validation loss. We retain the best-validation checkpoint. Each fitted network and the corresponding MLE are evaluated on the same 10,000 independent test datasets.

\smallskip
\noindent \textbf{MLE computation.} For the heteroskedastic Gaussian model, conditional on $U=|Z_1|=u$, the observation $X$ is Gaussian with mean zero and standard deviation $e^{\tanh(\theta u)}$. Let $\varphi$ denote the standard normal density. Integrating out the unobserved $U$ gives the observed-data density
\[
p_\theta(x)=\int_0^\infty
e^{-\tanh(\theta u)}\varphi\!\left(xe^{-\tanh(\theta u)}\right)
\,2\varphi(u)\,du.
\]
The MLE maximizes the corresponding average log-likelihood,
\[
\widehat\theta_{\mathrm{MLE}}
=\operatorname*{arg\,max}_{\theta\in\mathbb R}
\frac{1}{n}\sum_{i=1}^n\log p_\theta(X_i).
\]
We approximate the integral using 64-node Gauss--Legendre quadrature on $[0,8]$ and numerically maximize the resulting average log-likelihood. To find the maximizer, we select an initial estimate from a grid spanning $[-16,16]$ and refine it by Newton steps with backtracking, allowing at most 40 iterations with finite iterates restricted to $[-40,40]$. The stopping tolerances are $10^{-7}$ for the absolute derivative of the log-likelihood objective and $10^{-8}$ for the parameter increment. We also compare the fitted likelihood with its limits as $\theta\to\pm\infty$; all 10,000 test estimates are finite and marked as converged.

For AR(2), let $f_{\mathrm{log}}(z)=e^{-z}/(1+e^{-z})^2$ denote the standard logistic density. Define the residuals
\[
r_{i,t}=X_{i,t}-\phi_1X_{i,t-1}-\phi_2X_{i,t-2}.
\]
The log-likelihood for $n$ independent trajectories is
\[
\ell_n(\phi_1,\phi_2,\sigma)
=\sum_{i=1}^n\sum_{t=1}^5
\left[-\log\sigma+\log f_{\mathrm{log}}\!\left(\frac{r_{i,t}}{\sigma}\right)\right].
\]
We maximize the log-likelihood objective $(5n)^{-1}\ell_n(\phi_1,\phi_2,\sigma)$. We initialize the parameters by ordinary least squares:
\[
\begin{aligned}
(\widetilde\phi_1,\widetilde\phi_2)
=\operatorname*{arg\,min}_{\phi_1,\phi_2}
\sum_{i=1}^n\sum_{t=1}^5 r_{i,t}^{\,2} \quad\mbox{and}\quad
\widetilde\sigma
=\left[\frac{3}{5n\pi^2}
\sum_{i=1}^n\sum_{t=1}^5\widetilde r_{i,t}^{\,2}\right]^{1/2}.
\end{aligned}
\]
Here $\widetilde r_{i,t}$ is the residual evaluated at $(\widetilde\phi_1,\widetilde\phi_2)$, and the scale initialization uses the standard logistic variance $\pi^2/3$. For optimization, we use the reparameterization $(a,b_1,b_2)=(1/\sigma,\phi_1/\sigma,\phi_2/\sigma)$, with $a>0$, so that the standardized residuals are linear in the optimization parameters. We then apply damped Newton iterations with backtracking, allowing at most 30 iterations and using tolerance $10^{-8}$ for the maximum absolute gradient or relative parameter change. The estimates are transformed back to $(\phi_1,\phi_2,\log\sigma)$.

\subsection{Population-genetics real-data experiment}\label{app:chr18-details}\label{sec:real-data}

We examine sample-size transfer in a demographic model for human genetic variation. Since the true parameters are unknown, we assess the accuracy of transfer in two ways: by comparing the transferred estimator with the estimator trained at the inference sample size, and by examining its predictive performance on held-out genomic windows as the inference sample size increases.

\smallskip
\noindent {\bf Model and data.}
We use the population-genetics simulator and data preprocessing procedure of \citet{sun2026sample}, based on 1000 Genomes Phase~3 data from ten YRI individuals. The simulator has two parameters, $\psi=(\theta,\gamma)$, where $\theta$ is the scaled mutation rate per kb and $4\gamma$ is the raw population-growth rate. Our analysis uses chromosome~18, which contains 2,607 screened, non-overlapping genomic windows of length 10\,kb. Each window is treated as one observation and is represented by three summaries: the number of segregating sites, mean pairwise differences, and folded singletons. To account for dependence among neighboring windows, we use a block bootstrap to quantify uncertainty.

\smallskip
\noindent {\bf Network architecture and training.}
We train the networks at the following twelve sample sizes:
\[
m\in\{5,10,20,30,45,60,80,100,125,150,175,200\}.
\]
For each sample size and each of ten independent training repetitions, we draw parameters independently from $\theta\sim\operatorname{Unif}(0.2,6)$ and $\gamma\sim\operatorname{Unif}(0,2)$ and generate 200,000 parameter--dataset pairs. We use the first 180,000 pairs for training and the remaining 20,000 for validation. Both observation and parameter coordinates are standardized using the training-set means and standard deviations. The encoder and decoder each have three hidden layers of width 128 with SiLU activations and a linear output layer. The mean-pooled summary has dimension 64. We use neither layer normalization nor additional handcrafted summaries. The training loss is the sum of the MSEs for the two standardized parameter coordinates.

We train using AdamW with batch size 100, initial learning rate $3\times10^{-4}$, and weight decay $10^{-5}$. We compute the validation loss after each epoch and halve the learning rate after 11 consecutive checks without a relative improvement of at least $10^{-4}$ (scheduler patience 10), subject to a minimum learning rate of $10^{-5}$. Training stops after 20 epochs without a strict improvement in the best validation loss, but not before epoch 31. Each reduction in the learning rate resets the early-stopping counter without resetting the best validation loss. We train for at most 250 epochs and retain the checkpoint with the lowest validation loss for each of the ten repetitions.

The simulated datasets are reused across epochs, so the total number of simulated windows per repetition, including validation, is $200{,}000m$. Training at $m=30$ thus requires 6 million simulated windows, compared with 40 million at $m=200$.

\smallskip
\noindent {\bf Agreement with the matched-size estimator.}
We form 242 overlapping inference datasets, each containing $n=200$ consecutive screened windows, by advancing the starting index by ten windows and including the final segment. We apply each fitted network to every segment without retraining. For each segment and training repetition, the estimator trained at $m=200$ serves as the benchmark. To quantify uncertainty, we partition the windows within each segment into blocks defined by fixed genomic-coordinate bins of length 200\,kb. For each of 2,000 bootstrap replicates, we sample nonempty blocks with replacement until 200 windows are collected, truncating the final block if necessary. We use the bootstrap estimates to construct marginal 95\% basic intervals and estimate their covariance matrices.

We measure agreement with the matched-size estimator using the standardized point-estimate difference and the marginal confidence interval overlap. For each segment and training repetition, the standardized point-estimate difference for coordinate $j$ is
\[
D_{m,j}
=\frac{|\widehat\psi_{m,j}-\widehat\psi_{200,j}|}{\widehat s_{200,j}},
\]
where $\widehat\psi_{m,j}$ is the estimate from the network trained at sample size $m$, and $\widehat s_{200,j}$ is the bootstrap standard deviation of the matched-size estimator on the same segment and training repetition. For a given parameter coordinate, the latter is defined as
\[
\frac{|I_m\cap I_{200}|}{\max\{|I_m|,|I_{200}|\}},
\]
where $I_m$ denotes the marginal bootstrap interval from the network trained at sample size $m$. We first average each measure over parameter coordinates and training repetitions within a segment, and then average over the 242 segments. Shading in \Cref{fig:chr18-small-m-transfer}(a) shows one sample standard deviation across the segment-level averages.

Agreement with the benchmark improves substantially as $m$ increases from 5 to 30, with further improvements around $m=45$--$60$. For $30\le m<200$, the average standardized difference ranges from $0.21$ to $0.27$, while the average interval overlap ranges from $0.90$ to $0.91$. Thus, even at a substantially smaller training sample size, the transferred estimator yields similar point estimates and marginal uncertainty intervals to those of the matched-size estimator.

\smallskip
\noindent {\bf Typical bootstrap uncertainty regions.}
For the remaining comparisons, we select 100 enclosing segments, each containing 500 consecutive screened windows, with starting indices evenly spaced across chromosome~18. To examine the joint uncertainty of the two parameter estimates, we fix $n=200$ and take the central 200 windows of each enclosing segment. We use the first training repetition and generate 2,000 block-bootstrap samples per segment using blocks of length 200\,kb, with the same resampling indices across training sample sizes.

For each $m$, the ellipse in \Cref{fig:chr18-small-m-transfer}(b) is centered at the average of the 100 point estimates, with its shape and size determined by the average within-segment bootstrap covariance matrix and the 95th percentile of the $\chi^2_2$ distribution. All 100 segments are retained: each has at least 18 nonempty blocks, and none of the bootstrap covariance matrices is degenerate. The ellipses illustrate typical within-segment uncertainty, not the uncertainty of the estimator averaged over segments. Their centers shift substantially as $m$ increases from 5 to 30, and for larger $m$ the ellipses nearly coincide with that of the matched-size estimator.

\smallskip
\noindent {\bf Predictive performance under sample-size transfer.}
To assess predictive performance, we use the central $n$ windows of each enclosing segment as nested inference datasets, for $n\in\{10,20,30,45,60,100,200,300,500\}$. The 2,107 windows outside the enclosing segment form the held-out dataset, which remains unchanged as $n$ varies. Windows within the enclosing segment but outside the inference dataset are not used. This design allows us to compare predictive performance across inference sample sizes using the same held-out data.

\begin{figure}[thbp]
  \centering
  \includegraphics[width=\textwidth]{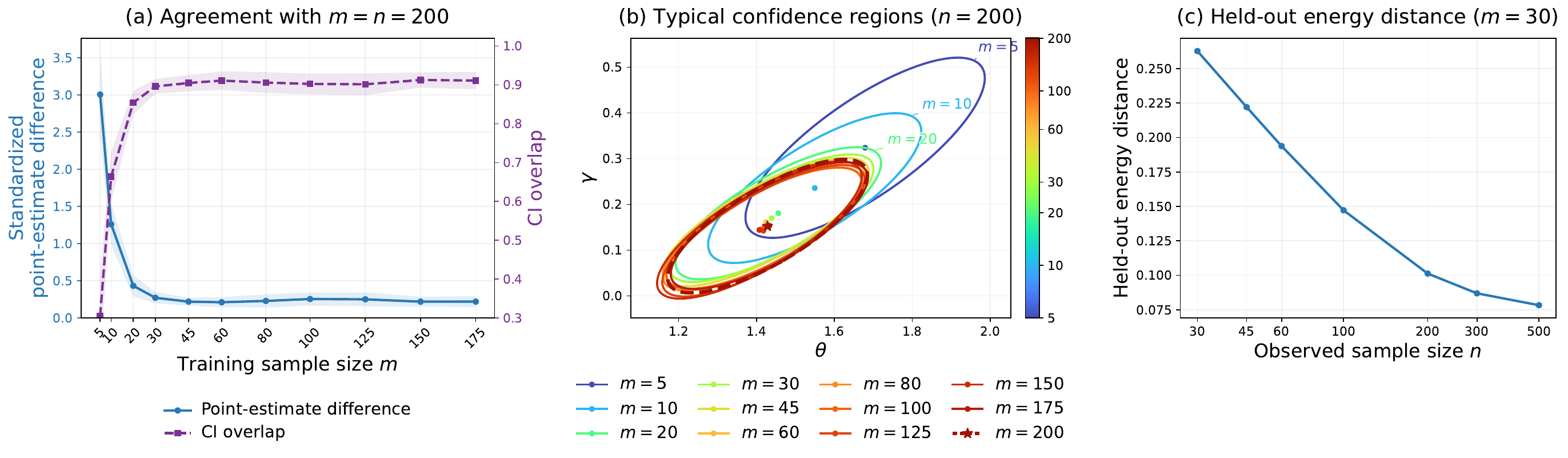}
  \caption{Chromosome~18 analysis with Deep Sets trained on $N=200{,}000$ parameter--dataset pairs per repetition. \textbf{(a)} Agreement with the matched-size estimator ($m=n=200$), measured by the standardized point-estimate difference and marginal confidence interval overlap. \textbf{(b)} Typical bootstrap uncertainty regions at $n=200$ for different training sample sizes $m$, based on the first training repetition. The dashed ellipse and star denote $m=200$. \textbf{(c)} Mean held-out energy distance as a function of $n$ for $m=30$, averaged over ten training repetitions.}
  \label{fig:chr18-small-m-transfer}
\end{figure}

\begin{figure}[thbp]
  \centering
  \includegraphics[width=0.94\textwidth]{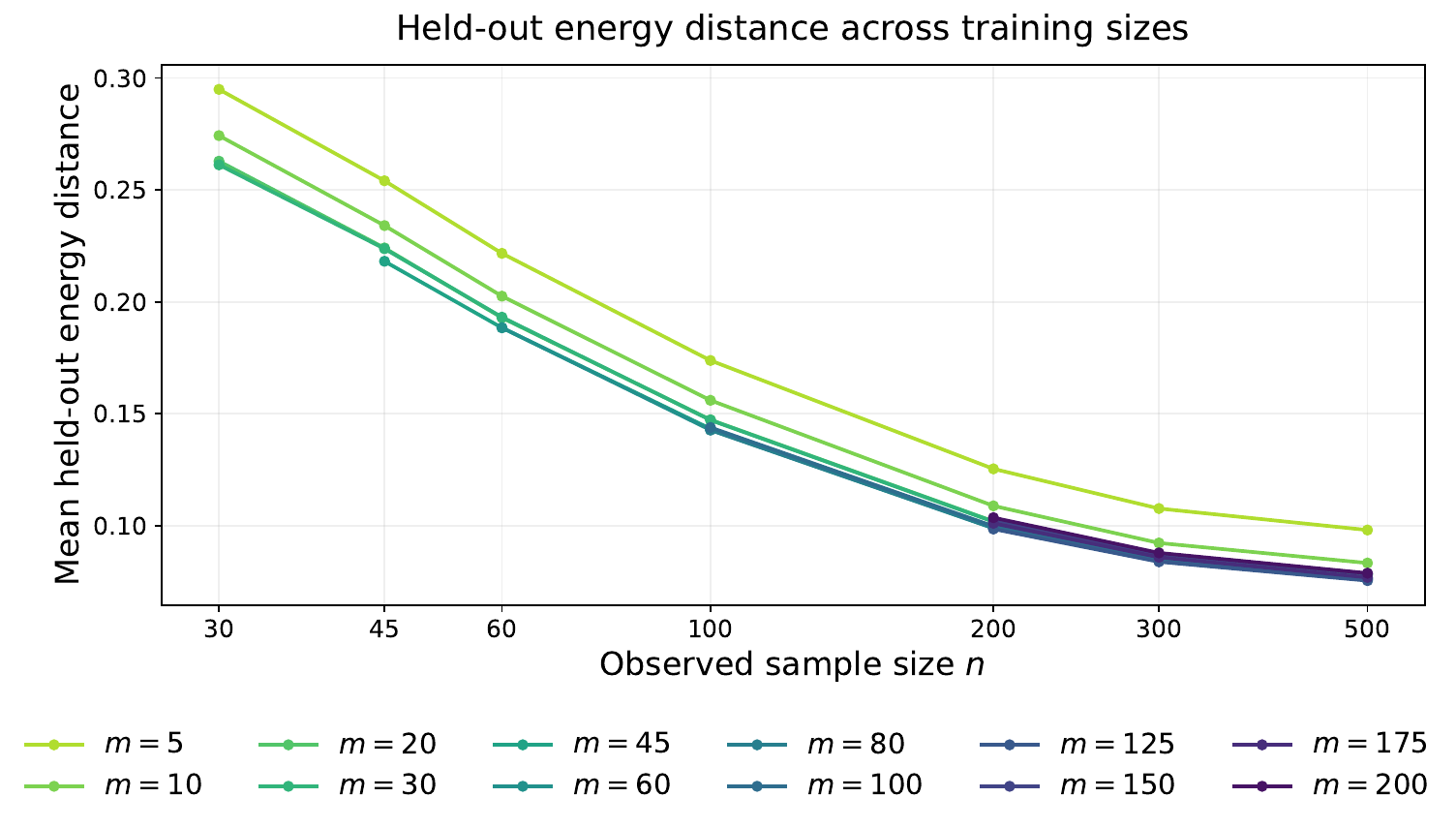}
  \caption{Mean held-out energy distance on chromosome~18 as a function of inference sample size $n$ for different training sample sizes $m$, shown for $n\ge\max\{30,m\}$. Results are averaged over ten training repetitions and the common set of segment locations with valid estimates.}
  \label{fig:chr18-energy-all-m}
\end{figure}
\FloatBarrier

For each parameter estimate, we generate ten independent datasets of size 2,107 from the fitted model and compare each with the held-out data using the empirical energy distance (the Euclidean V-statistic without the outer square root). The observation coordinates are standardized using means and population standard deviations computed from the full chromosome and held fixed across all comparisons. Nonfinite estimates and estimates with $\theta\le0$ or $\gamma<0$ are excluded without clipping or resampling. We average the ten energy distances for each estimate, then average over training repetitions within each segment, and finally over the retained segments.

\Cref{fig:chr18-small-m-transfer}(c) shows the results for $m=30$ and $n\ge30$. At each $n$, we retain segments with valid estimates in all ten training repetitions (97--100 segments). The mean energy distance continues to decrease as $n$ increases to 500, even when the inference sample size exceeds ten times the training sample size. Together with panels~(a) and~(b), these results suggest that training on relatively small datasets can yield similar estimates to matched-size training without preventing the estimator from benefiting from additional observations at inference time. The comparisons are descriptive, since the overlapping segments are not independent and agreement with the matched-size estimator does not establish coverage of the unknown true parameter.

\smallskip
\noindent {\bf Predictive performance across training sample sizes.}
We extend the predictive comparison to all twelve training sample sizes in \Cref{fig:chr18-energy-all-m}, reporting results only for $n\ge\max\{30,m\}$. To compare the curves at a given $n$, we use the same set of segment locations for all displayed training sample sizes, retaining only those with valid estimates across every training sample size and all ten repetitions (95--100 locations). The remaining aspects of the predictive evaluation are unchanged. Because of this common set of locations, the results for $m=30$ may differ slightly from those in \Cref{fig:chr18-small-m-transfer}(c). The energy distance decreases with $n$, and the curves for $m\ge20$ are broadly similar, whereas those for $m=5$ and $m=10$ generally yield larger distances. This suggests that the predictive benefit of increasing the inference sample size is largely preserved once the training sample size is sufficiently large.

\renewcommand{\refname}{Supplementary references}
\begingroup
\footnotesize
\setstretch{0.8}

\endgroup
\end{manuscriptunit}
\end{document}